\documentclass[11pt]{article}
\usepackage[a4paper,margin=3cm]{geometry}
\makeatletter\@beginparpenalty=10000 \makeatother

\usepackage[T1]{fontenc}      
\usepackage{lmodern}          
\usepackage{amsmath}          
\usepackage{amssymb}          
\usepackage{amsthm}           
\usepackage{mathtools}        
\usepackage{tikz}             
\usetikzlibrary{decorations.pathreplacing}
\usepackage{placeins}         
\usepackage{needspace}        
\usepackage[hidelinks]{hyperref} 
\hypersetup{
  pdftitle={Tractability of planar counting problems is undecidable
            on small domains},
  pdfauthor={William Whistler}}

\newtheorem{theo}{Theorem}[section]
\newtheorem{lemm}[theo]{Lemma}
\newtheorem{coro}[theo]{Corollary}
\newtheorem{obse}[theo]{Observation}
\newtheorem*{theoA}{Theorem A}
\newtheorem*{theoB}{Theorem B}
\newtheorem*{theoC}{Theorem C}
\newtheorem*{theoD}{Theorem D}

\newcommand{\alg}{\overline{\mathbb{Q}}}          
\newcommand{\dom}[1]{[#1]}                        
\newcommand{\cyc}[1]{\mathbb{Z}/#1}               
\newcommand{\cF}{\mathcal{F}}                     
\newcommand{\cS}{\mathcal{S}}                     
\newcommand{\sigset}[1]{\mathcal{P}_{#1}}         
\newcommand{\EQ}{\mathcal{EQ}}                    
\newcommand{\eqk}[1]{({=}_{#1})}                  
\newcommand{\PlHol}[2]{\operatorname{Pl-Holant}(#1\mid#2)}
\newcommand{\PlHolant}[1]{\operatorname{Pl-Holant}(#1)}
\newcommand{\PlCSP}[1]{\operatorname{Pl-\#CSP}(#1)}
\newcommand{\val}{Z}                              
\newcommand{\FP}{\mathrm{FP}}
\newcommand{\sharpP}{\#\mathrm{P}}
\newcommand{\alphabet}{\mathcal{A}}               
\newcommand{\lettergp}{\Gamma}                    
\newcommand{\dual}[1]{#1^{*}}                     
\newcommand{\tile}[1]{\lvert#1\rangle}            
\newcommand{\cotile}[1]{\langle#1\rvert}          
\newcommand{\inv}[1]{#1^{-1}}
\newcommand{\invp}[1]{{#1}^{-1}}                 
\newcommand{\rd}{\operatorname{rd}}               
\newcommand{\basegp}{G}                           
\newcommand{\freeext}{L}                          
\newcommand{\testword}[1]{c(#1)}                  
\newcommand{\carrier}{K}                          
\newcommand{\qm}{\varphi}                         
\newcommand{\defect}[1]{D(#1)}                    
\newcommand{\homog}[1]{\overline{#1}}             
\newcommand{\sylcount}{\psi}                      
\newcommand{\switch}[1]{F_{#1}}                   
\newcommand{\payload}{\Lambda}                    
\newcommand{\pairing}{J}                          
\newcommand{\klein}{\mathbb{F}_{2}^{2}}           
\newcommand{\twcross}{\rho_{\nu}}                 
\newcommand{\route}[1]{P_{#1}}                   
\newcommand{\sroute}[1]{P^{\varepsilon}_{#1}}     
\newcommand{\closure}[3]{\val_{#1}(#2;#3)}       
\newcommand{\GLtwo}{\mathrm{GL}_{2}}
\newcommand{\Mtwo}{\mathrm{Mat}_{2}}               
\newcommand{\hbase}{M}                           
\newcommand{\assoc}[1]{M_{#1}}                   
\newcommand{\hiso}{\alpha}                       
\newcommand{\pind}[1]{\delta_{\mathrm{#1}}}        
\newcommand{\tind}[1]{\tau_{\mathrm{#1}}}          
\newcommand{\stem}[1]{\eta_{#1}}                 
\newcommand{\pad}[1]{\zeta_{#1}}                  
\newcommand{\paircount}{\varphi_{2}}             
\newcommand{\windowcount}{\varphi_{3}}           
\newcommand{\flip}{\iota}                        
\newcommand{\testwordb}[1]{c'(#1)}               
\newcommand{\tripgp}{\Delta}                     
\newcommand{\testwordc}[1]{\check{c}'(#1)}       
\newcommand{\perms}{\mathfrak{P}}                
\newcommand{\sqgp}{\mathfrak{D}}                 
\newcommand{\symthree}{\mathfrak{S}_{3}}         
\newcommand{\one}[1]{#1^{(1)}}                   
\newcommand{\corner}[1]{\mathfrak{t}_{#1}}       
\newcommand{\sqlettergp}{\lettergp_{\ast}}       
\newcommand{\sqlettersub}[1]{\lettergp_{\ast,#1}} 
\newcommand{\sqcount}{\qm_{\ast}}                
\newcommand{\mirrorgp}{\tripgp_{\ast}}           
\newcommand{\oddcount}{\qm_{\ast}^{-}}           
\newcommand{\evencount}{\qm_{\ast}^{+}}          
\newcommand{\codeword}[1]{\vartheta_{#1}}        
\newcommand{\testwordd}[1]{c_{\ast}(#1)}         
\newcommand{\bc}{\operatorname{bc}}               
\newcommand{\comp}{\kappa}                        
\newcommand{\tutte}[3]{T(#1;#2,#3)}               

\title{Tractability of planar counting problems is undecidable\\
on small domains}
\author{William Whistler\\
\texttt{will@whistler.uk}}
\date{}

\begin{document}
\maketitle

\begin{abstract}
A complexity dichotomy ordinarily comes with a decidable criterion
that tells its two sides apart. We show that for planar counting
problems no such criterion can exist, even on small domains: unless
$\FP=\sharpP$, their tractability is undecidable. We construct
computable families of finite sets of constraint tensors, indexed by
the words of a finitely presented group with undecidable word
problem; the sets of a family differ in a single tensor, which
carries the word. When the word is nontrivial, one polynomial-time
algorithm, the same for the whole family, solves the counting
problem. When the word is trivial, that algorithm fails and the
problem is $\sharpP$-hard. What cannot be decided is whether the
algorithm is correct. The settings are bipartite planar Holant on
two values and planar Holant on three, both with entries in
$\{0,1\}$, and planar \#CSP on five, with entries that are zero or
sixth roots of unity; the arity of the tensors is unbounded, and
tensors may be rotated but not reflected. Unconditionally, it is
undecidable whether a set of tensors has finitely many gadget values
up to scalars at each arity; it is $\Pi^{0}_{1}$-complete to decide
whether two sets of tensors agree on every planar instance, and
whether every planar instance containing a given tensor has value
zero; and no computable function bounds the size of the smallest
such instance of nonzero value. The proof reads a planar network of
rank-one tensors as a van Kampen diagram, so that whether a tensor
can be used at all is a word problem; a quasimorphism controls the
networks with many copies of it. The three domain sizes are the
least on which such a reading reaches a group that is not virtually
abelian. For planar \#CSP on at most four values no such
construction is possible: every nonzero tensor has a closed planar
network of its own copies with nonzero value. The results are
machine-checked in Lean~4.


\end{abstract}

\setcounter{tocdepth}{2}
\tableofcontents

\section{Introduction}\label{sec:intro}

A complexity dichotomy for a class of counting problems asserts that
every problem of the class is either computable in polynomial time
or $\sharpP$-hard. Such theorems have been proved for ever wider classes:
for Boolean constraint satisfaction by Creignou and Hermann
\cite{CH96}; for counting constraint satisfaction over arbitrary
finite domains by Bulatov \cite{Bul13}, with nonnegative weights by
Cai, Chen and Lu \cite{CCL16} and with complex weights by Cai and
Chen \cite{CC17}; and for large families of Holant problems, the
framework that Cai, Lu and Xia \cite{CLX11} built on Valiant's
holographic algorithms \cite{Val08} (see, e.g., \cite{CCbook}). A
dichotomy is read as a classification, and a classification is
expected to be effective: given the constraints, one should be able
to tell on which side the problem falls. Where the criterion of a
dichotomy was not evidently decidable, its decidability was treated
as the outstanding question. Dyer and Richerby describe the
effectiveness of Bulatov's dichotomy as `the most important open
question' concerning it, and settle it \cite{DR13}; the dichotomy of
Cai, Chen and Lu is effective \cite{CCL16}; and for the criterion of
Cai and Chen, whose decidability they left open, a decision procedure
has recently been given by Liu and Meng \cite{LM26}.

This paper concerns planar counting problems, whose instances are
networks drawn in the plane. For constraints on Boolean variables the
planar classifications obtained so far are effective: Cai and Fu
\cite{CF22} classify planar \#CSP with arbitrary complex-valued
constraints, and Cai, Fu, Guo and Williams \cite{CFGW15} planar
Holant problems with symmetric ones; the six-vertex and the
eight-vertex model on planar graphs, whose constraint is not
symmetric, are classified in \cite{CFS21} and \cite{CFST26}. Each of
these classifications has an explicit criterion. On larger domains
Cai and Tang \cite{CT26} and, independently, Liu and Meng
\cite{LM26b} classify planar graph homomorphisms with nonnegative
weights, the problems of a single symmetric binary constraint, again
by an explicit criterion; the classification includes the matrices
at which Cai, Maran and Young \cite{CMY26} had identified an
obstruction of a new kind, arising from quantum groups, to which we
return below. In general the planar classification on larger domains
is open.
We show that, unless $\FP=\sharpP$, no classification of planar
problems with constraint tensors of unbounded arity can come with a
procedure for carrying it out: on domains of two, three and five values, according
to the way in which the networks are wired, there are computable
families of problems, each of which is computable in polynomial time
or $\sharpP$-hard, for which deciding the side is the word problem of a
finitely presented group.

\subsection{The main results}\label{subsec:results}

Fix an integer $q\ge1$ and the \emph{domain}
$\dom{q}=\{0,1,\dotsc,q-1\}$. A \emph{tensor} of arity $n\ge1$ is a function
$F\colon\dom{q}^{n}\to\alg$ with values in the field $\alg$ of
algebraic numbers, whose $n$ arguments, its \emph{legs}, are taken in
a fixed cyclic order. An instance is a \emph{network}: a plane graph
whose vertices carry copies of the tensors of a finite set, the
\emph{signature set} of the problem, so that the legs of each copy
meet its edges in anticlockwise order. A copy may thus be rotated,
but it may not be reflected. This is the convention of Cai and Fu
for planar problems with asymmetric constraints \cite[\S2]{CF22};
the convention in which reflections are allowed as well is treated
in Section~\ref{subsec:reflection}. The \emph{value} of a
network is its full contraction: the sum, over all assignments of
domain values to the edges, of the product of the entries of the
tensors. We consider the three standard ways of wiring, defined
precisely in Section~\ref{sec:networks}:
\begin{itemize}
\item \emph{bipartite planar Holant}, $\PlHol{\cF}{\cS}$, in which the
  network is bipartite, the vertices of one side carrying tensors of
  $\cF$ and those of the other tensors of $\cS$;
\item \emph{planar Holant}, $\PlHolant{\cF}$, in which tensors of
  $\cF$ sit at the vertices of a plane graph and the edges are
  variables; this is the case in which $\cS$ consists of the binary
  equality;
\item \emph{planar \#CSP}, $\PlCSP{\cF}$, in which $\cS$ consists of
  the equalities of all arities, so that the vertices of that side
  are variables and the tensors of $\cF$ are constraints.
\end{itemize}
An open network, with $n$ dangling edges, is a \emph{gadget}, and its
value is a tensor of arity $n$. A signature set has \emph{finite type} if,
for every $n\ge1$, its gadgets with $n$ dangling edges take only finitely
many values up to scalar multiples.

\begin{theoA}[the switch families; \S\ref{sec:first}, \S\ref{sec:families}]
In each of the three settings below there are a finitely presented
group $\basegp$ with undecidable word problem and a computable map
$w\mapsto\sigset{w}$ from words in the generators of $\basegp$ to
signature sets, which differ from one another only in a single tensor
$\switch{w}$, with the following properties.
\begin{enumerate}
\item If $w\neq1$ in $\basegp$, then every closed network containing
  $\switch{w}$ has value $0$, the problem of $\sigset{w}$ is computable
  in polynomial time, and $\sigset{w}$ has finite type.
\item If $w=1$ in $\basegp$, then some closed network containing
  $\switch{w}$ has nonzero value, the problem of $\sigset{w}$ is
  $\sharpP$-hard, and $\sigset{w}$ has infinite type.
\end{enumerate}
The settings are: bipartite planar Holant on two values, with entries
in $\{0,1\}$; planar Holant on three values, with entries in
$\{0,1\}$; and planar \#CSP on five values, with entries in
$\{0,\pm1,\pm\omega,\pm\omega^{2}\}$, where $\omega$ is a primitive cube root of unity.
\end{theoA}

Each family is carried to all larger domains by padding: the
constraint tensors, and in the bipartite framework the structural
tensors, are extended by zero to the new values. Planar \#CSP on six
values admits a family with entries in $\{0,\pm1\}$
(Theorem~\ref{theo:explicitsix} and Section~\ref{subsec:entries}).
The families are explicit: the
groups are built from $\basegp$ by hand, the quasimorphisms are
counts on normal forms, and the word carried by $\switch{w}$ is a
fixed power of a word whose length is linear in that of $w$, the
cube in the first two settings and the seventh power in the third
(Sections \ref{sec:groups} and~\ref{sec:families}). To compute
$\sigset{w}$ one substitutes $w$ into that fixed word and writes out
the tables of finitely many tensors; the groups and the counts
belong to the proofs, and no word problem is solved on the way.
Finally,
reflections can be admitted: there are families whose signature sets
are closed under reflection on the same three domains, with entries
in $\{0,1\}$ in the bipartite framework, with entries in
$\{0,\pm1,\pm i\}$ in planar Holant, and with the entries of
Theorem~A in planar \#CSP
(Theorem~\ref{theo:reflection}); in them two tensors vary with the
word, the switch and its mirror image. These families are explicit in
the same sense, the switch carrying the cube again on two and on three
values, and the hundredth power on five
(Section~\ref{subsec:mirror}).

It is worth saying exactly what Theorem~A means. Every signature
set $\sigset{w}$ lies on one side of the dichotomy or the other, and
the word $w$ determines which; the theorem does \emph{not} provide a
problem that is neither computable in polynomial time nor
$\sharpP$-hard. On the
easy side the algorithm is the same for every $w$ and could hardly
be simpler: answer $0$ if the tensor $\switch{w}$ occurs; otherwise
all the constraint tensors of the network have rank one, and the
contraction factors into a product over the vertices of the other
side. What depends on the word problem is whether that algorithm is
correct. Each
problem is an ordinary computational problem, and the undecidability
lies in the passage from the tables of a signature set to the
complexity of its problem.

\begin{theoB}[undecidability; \S\ref{subsec:consequences}]
In each of the three settings of Theorem~A, the following hold.
\begin{enumerate}
\item Unless $\FP=\sharpP$, no algorithm decides, given a signature set,
  whether its problem is computable in polynomial time.
\item No algorithm decides whether a signature set has finite type.
\item It is $\Pi^{0}_{1}$-complete to decide whether a designated
  constraint tensor of a signature set has value $0$ in every closed
  network containing it, and likewise to decide whether two signature sets with
  matching labels and arities take the same value on every closed
  network.
\item No computable function of $w$ bounds the number of vertices of
  the smallest closed network over $\sigset{w}$ that contains
  $\switch{w}$ and has nonzero value, as $w$ ranges over the words for
  which such a network exists.
\end{enumerate}
\end{theoB}

The hypothesis of (1) cannot be dropped, since if $\FP=\sharpP$ then
every problem in sight is computable in polynomial time; statements
(2) to (4) need no hypothesis. The trivial words of $\basegp$ are
recursively enumerable, and so, since the word problem is
undecidable, the nontrivial ones are not; hence, unless $\FP=\sharpP$, the
signature sets with tractable problems are not recursively enumerable, and
there is no sound and complete system of checkable certificates of
tractability. Statement (4) answers most directly the expectation
set by the classical dichotomies, whose hardness proofs produce
gadgets of bounded size. It is stated for closed networks, and in
the families of Theorem~A it holds for the gadgets of the hardness
proof as well: a gadget that realises the tensor from which hardness
is proved exists exactly when $w=1$ in $\basegp$, it contains a copy
of $\switch{w}$, and no computable function of $w$ bounds the size
of the smallest (Section~\ref{subsec:entries}).

Table~\ref{tab:results} records the state of the three problems. The
entries marked decidable for one value are trivial, since a tensor
is then a number; the decidability of Boolean planar \#CSP is the
theorem of Cai and Fu \cite{CF22}. The table takes no account of the
entries of the tensors. In planar \#CSP the family on five values
has entries that are not real, and with real entries we know a switch family only on
six values and more; but the two problems of statement~(3) are
$\Pi^{0}_{1}$-complete on five values already for signature sets
with entries in $\{0,\pm1\}$ (Theorem~\ref{theo:integer}).

\begin{table}[htbp]
\centering
\begin{tabular}{@{}cccc@{}}
domain size & bipartite planar Holant & planar Holant &
  planar \#CSP\\
\hline
$1$ & decidable & decidable & decidable\\
$2$ & \textbf{undecidable} & open & decidable\\
$3$ & undecidable & \textbf{undecidable} & open\\
$4$ & undecidable & undecidable & open\\
$5$ & undecidable & undecidable & \textbf{undecidable}\\
$\ge6$ & undecidable & undecidable & undecidable
\end{tabular}
\caption{Recognition of tractability, assuming $\FP\neq\sharpP$; the
unconditional statements of Theorem~B hold in every cell marked
undecidable.}
\label{tab:results}
\end{table}

The domain sizes $2$, $3$ and $5$ are not accidents of the
construction. Two further results, Theorems C and~D, explain them
and say what is true below them. They are stated in
Section~\ref{subsec:thresholds}, after an example and a sketch of
the proof, in whose terms they are most easily read.

\subsection{An example}\label{subsec:example}

The phenomenon behind Theorem~A can be seen in a single explicit
tensor, without any group theory, and we describe it before the
general construction. Work in planar \#CSP on five values, let
\[
u\coloneqq(1,-1,0,0,0),\qquad
s\coloneqq(0,0,1,\omega,\omega^{2}),
\]
regarded as unary functions on $\dom{5}$, and for $m\ge1$ let
\[
F_{m}(x_{1},y_{1},\dotsc,x_{m},y_{m})\coloneqq
\prod_{i=1}^{m}u(x_{i})\,s(y_{i}),
\]
a constraint of arity $2m$ whose arguments are alternately
\emph{$u$-legs} and \emph{$s$-legs}. As a tensor,
$F_{m}=(u\otimes s)^{\otimes m}$ has rank one: in the terminology of
the subject it is degenerate, and on general graphs a degenerate
constraint may be replaced by its unary factors, which constrain
their variables one at a time. In the plane the factors are tied together in their cyclic
order, and the constraint acquires a life of its own.

\begin{obse}[the tiles $F_{m}$]\label{obse:platonic}
For $1\le m\le5$ there is a closed planar network of copies of
$F_{m}$ with nonzero value. For $m\ge6$ every closed planar network
containing a copy of $F_{m}$, all of whose constraints are copies of
$F_{m}$, has value $0$; yet $F_{6}$ has a closed network with
crossings whose value is $6$.
\end{obse}

\begin{figure}[htbp]
\centering
\begin{tikzpicture}[scale=1.35,
  con/.style={circle,fill,inner sep=2.1pt},
  uvar/.style={circle,draw,fill=white,inner sep=1.5pt},
  svar/.style={rectangle,draw,fill=white,inner sep=2pt},
  uleg/.style={},
  sleg/.style={densely dashed}]
  \coordinate (A) at (90:2.4);
  \coordinate (B) at (210:2.4);
  \coordinate (C) at (330:2.4);
  \coordinate (D) at (0,0);
  \coordinate (uAB) at (150:1.2);
  \coordinate (uBC) at (270:1.2);
  \coordinate (uCA) at (30:1.2);
  \coordinate (uAD) at (90:1.2);
  \coordinate (uBD) at (210:1.2);
  \coordinate (uCD) at (330:1.2);
  \coordinate (sABD) at (150:0.72);
  \coordinate (sBCD) at (270:0.72);
  \coordinate (sCAD) at (30:0.72);
  \coordinate (sO) at (90:3.2);
  \foreach \p/\u/\r in {A/uAB/B, B/uBC/C, C/uCA/A, A/uAD/D, B/uBD/D,
                        C/uCD/D}{
    \draw[uleg] (\p) -- (\u) -- (\r);}
  \foreach \s/\x/\y/\z in {sABD/A/B/D, sBCD/B/C/D, sCAD/C/A/D}{
    \draw[sleg] (\s) -- (\x);
    \draw[sleg] (\s) -- (\y);
    \draw[sleg] (\s) -- (\z);}
  \draw[sleg] (sO) -- (A);
  \draw[sleg] (sO) to[out=195,in=125,looseness=1.15] (B);
  \draw[sleg] (sO) to[out=-15,in=55,looseness=1.15] (C);
  \foreach \p in {A,B,C,D}{\node[con] at (\p) {};}
  \foreach \u in {uAB,uBC,uCA,uAD,uBD,uCD}{\node[uvar] at (\u) {};}
  \foreach \s in {sABD,sBCD,sCAD,sO}{\node[svar] at (\s) {};}
  \begin{scope}[shift={(3.5,1.2)}]
    \node[con] at (0,0) {};
    \node[anchor=west,font=\small] at (0.25,0) {a copy of $F_{3}$};
    \node[uvar] at (0,-0.55) {};
    \draw[uleg] (-0.35,-0.55) -- (-0.08,-0.55);
    \node[anchor=west,font=\small] at (0.25,-0.55)
      {variable on an edge ($u$-legs)};
    \node[svar] at (0,-1.1) {};
    \draw[sleg] (-0.35,-1.1) -- (-0.08,-1.1);
    \node[anchor=west,font=\small] at (0.25,-1.1)
      {variable in a face ($s$-legs)};
  \end{scope}
\end{tikzpicture}
\caption{The closed network of four copies of $F_{3}$ on the
tetrahedron.}
\label{fig:tetra}
\end{figure}
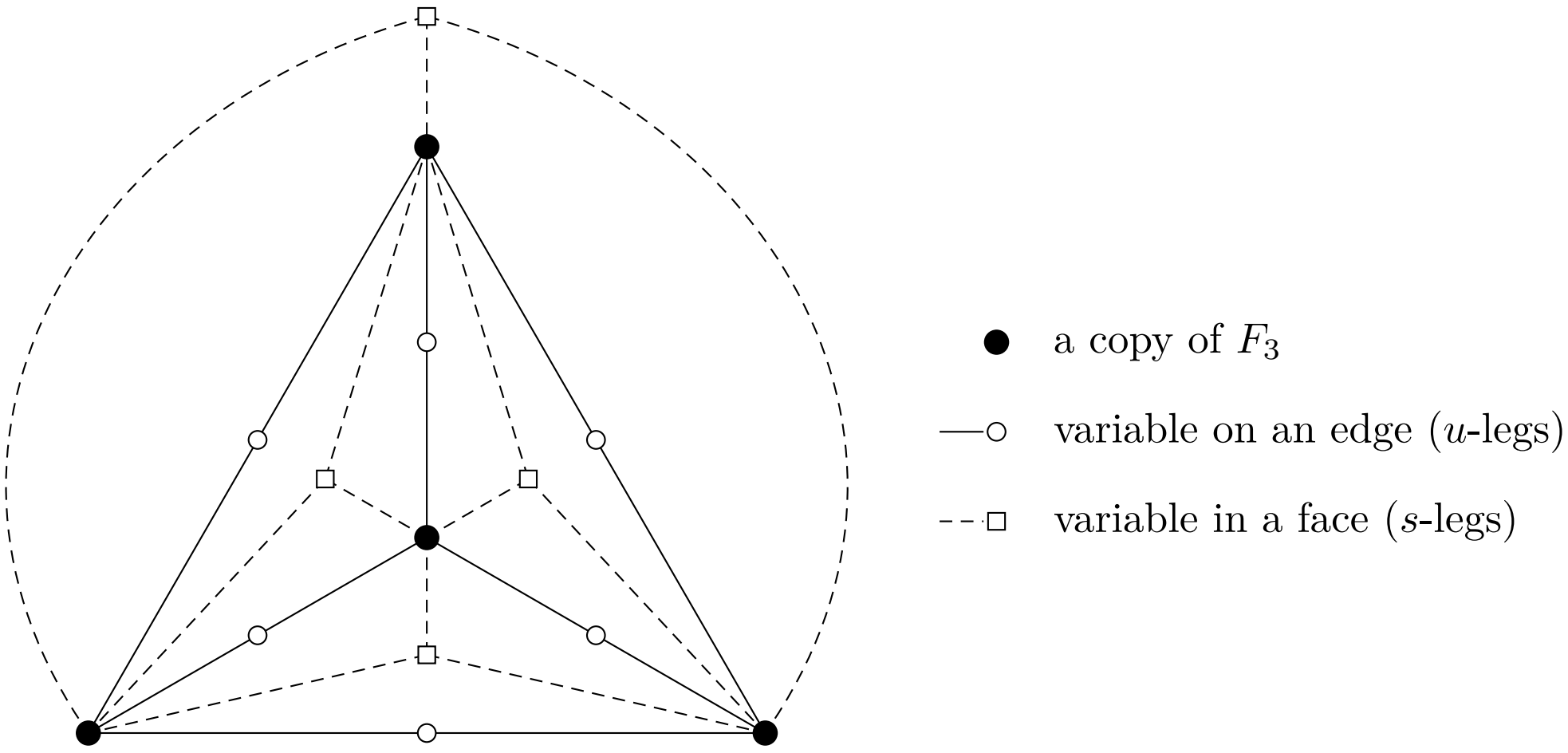

\begin{proof}
A network all of whose constraints are copies of $F_{m}$ has value
equal to the product, over its variables, of the sums
$\sum_{x\in\dom{5}}u(x)^{i}s(x)^{j}$, where $i$ and $j$ count the
$u$-legs and $s$-legs attached to the variable. This sum is $0$ if
$i,j\ge1$, because the supports of $u$ and $s$ are disjoint; it is
$1+(-1)^{i}$ if $j=0$ and $i\ge1$; and it is
$1+\omega^{j}+\omega^{2j}$ if $i=0$ and $j\ge1$, which is $3$ if $3$
divides $j$ and $0$ otherwise. The value is therefore nonzero
precisely when every variable of positive degree meets legs of one
kind only,
an even number of $u$-legs or a multiple of three $s$-legs.

Let $2\le m\le5$ and take the triangle, the tetrahedron, the
octahedron or the icosahedron respectively, drawn on the sphere; the
triangle is the circuit of three edges, which divides the sphere
into two faces. Every vertex has degree $m$ and every face is a
triangle. Place a copy of $F_{m}$ at
each vertex, a variable on each edge and a variable in each face,
and join each constraint to the variables of its $m$ edges by its
$u$-legs and to those of its $m$ faces by its $s$-legs; around a
vertex edges and faces alternate, as the legs do
(Figure~\ref{fig:tetra}). Every edge variable meets two $u$-legs and
every face variable three $s$-legs, so the value is
$2^{3}3^{2}$, $2^{6}3^{4}$, $2^{12}3^{8}$ and $2^{30}3^{20}$
respectively. For $m=1$ join the $u$-legs of six copies of $F_{1}$
to one variable and their $s$-legs to another. The value is
$2\cdot3=6$, and the network is planar, a constraint with two legs
imposing no order on them. Fewer copies will not do here: by the
first paragraph the number of copies of $F_{1}$ in a network of
nonzero value is even, as the number of its $u$-legs, and divisible
by three, as that of its $s$-legs.

Let $m\ge6$, and suppose that a closed planar network of copies of
$F_{m}$ has nonzero value. Consider a connected component with
$k\ge1$ constraints, as a connected bipartite plane graph on its
constraints and variables. It has $2mk$ edges. Its variables are of
two kinds, by the first paragraph: those meeting $u$-legs have
degree at least $2$ and those meeting $s$-legs degree at least $3$,
so there are at most $mk/2$ of the former and $mk/3$ of the latter,
and at most $k+5mk/6$ vertices in all. No face has length two: as the
graph is bipartite, such a face would be bounded either by two
parallel edges, which join one variable to two legs of one
constraint consecutive in its cyclic order, hence to a $u$-leg and
an $s$-leg, or by a single edge traversed twice, which would have an
end of degree one. Every face therefore has length at least four,
and
Euler's formula gives $2mk\le2(k+5mk/6)-4$, that is,
$m\le6-12/k$, contradicting $m\ge6$.

Finally, join the six $u$-legs of one copy of $F_{6}$ to one
variable and its six $s$-legs to another. The value is $2\cdot3=6$,
and the network is not planar, the two kinds of leg alternating
around the constraint.
\end{proof}

The inequality $m\le6-12/k$ says a little more: for $m\le5$ a nonzero
closed planar network needs at least $12/(6-m)$ copies, which the
triangle and the three solids attain. The reader may recognise the
count: writing $u$ and $s$ for abstract generators of orders $2$ and
$3$, the tensor
$F_{m}$ carries the word $(us)^{m}$, the variables enforce the
relations $u^{2}=1$ and $s^{3}=1$ and no others, and the triangle
and the three solids are the tessellations of the sphere by the
triangle groups $\langle u,s\mid u^{2},s^{3},(us)^{m}\rangle$ with
$2\le m\le5$; these groups are finite exactly when
$\tfrac12+\tfrac13+\tfrac1m>1$. In the language
introduced below, a closed planar network of copies of $F_{m}$ with
nonzero value exhibits $1$ as a product of conjugates of $(us)^{m}$
in the modular group $\langle u,s\mid u^{2},s^{3}\rangle$.

The example has every feature of the general construction but one.
The signature set $\{F_{6}\}$ defines a problem that is trivially
computable in polynomial time, every planar instance having value
$0$ or containing no constraint; this owes nothing to the entries of
$F_{6}$ as such and everything to a word that cannot be closed up in
the plane. A tensor that makes a hard problem can be locked away
behind it. Attach to $F_{6}$, as four further legs, the tensor
$[x_{1}=x_{2}][x_{3}=x_{4}]+[x_{1}=x_{4}][x_{2}=x_{3}]$, which by
itself makes a problem that is $\sharpP$-hard
(Section~\ref{subsec:payload}). Each of its two terms joins the four
legs in pairs without crossing. So the value of a planar instance of
copies of the product is a sum of terms, each a power of $5$ times
the value of a planar instance of copies of $F_{6}$, and it is $0$
if the instance contains a constraint at all. What the example lacks
is a second case. Replace the word
$(us)^{6}$ by a word $v(w)$, depending on a word $w$ of a group with
undecidable word problem, which is trivial if $w$ is and which can
no more be closed up than $(us)^{6}$ if $w$ is not; and replace
Euler's formula, which will not survive the change, by something
that will. This is the plan of the paper.

\needspace{7\baselineskip}
\subsection{The idea}\label{subsec:idea}

Three pictures carry the argument.

\emph{The jigsaw.} A tensor that is a single basis vector,
$e_{x_{1}}\otimes\dotsb\otimes e_{x_{n}}$, may be drawn as a disc
with the letters $x_{1},\dotsc,x_{n}$ written anticlockwise around
it. In a network of such tensors every wire receives a letter from
each end, and the value is $1$ if the letters agree across every
wire and $0$ if they do not. Nothing is computed: the only question
is whether the pieces fit. A set of such tensors is a box of jigsaw
pieces, with an unlimited supply of each, and a closed network of
nonzero value is a jigsaw completed on the sphere. As with a
cardboard jigsaw, a piece may be turned but not turned over.
Combinatorial group theory has studied this jigsaw since van Kampen
\cite{vK33}. Read each piece as a word in the letters; the pieces
then present a group, in which every letter is its own inverse,
because the letters at the two ends of a wire agree. If a disc whose
boundary carries a word $v$ can be filled in with pieces, then $v$
is trivial in that group; and if $v$ is trivial, the disc can be
filled in with the pieces and their mirror images, a piece that has
been turned over being one that reads the inverse word. In the dual
drawing, in which the pieces are discs and the
letters label arcs between them, the filling is called a
\emph{picture} \cite{Rou79,BP93}, and a planar network of such
tensors is a picture as it stands. We call a rank-one
tensor in the chosen letters a \emph{tile}
(Section~\ref{sec:tiles}).

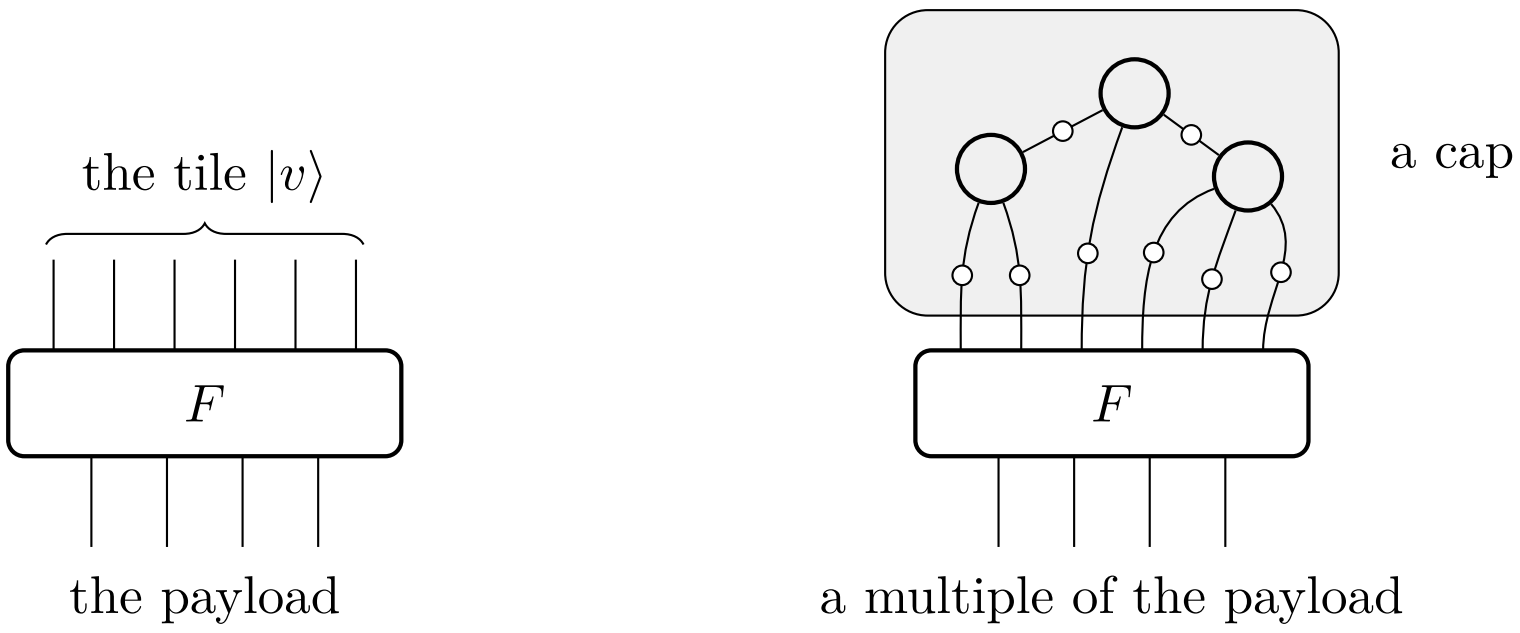
\begin{figure}[htbp]
\centering
\begin{tikzpicture}[
  sw/.style={draw,thick,rounded corners=3pt,minimum width=26mm,
             minimum height=7mm,inner sep=0pt},
  tilenode/.style={circle,draw,thick,minimum size=4.5mm,inner sep=0pt},
  str/.style={circle,draw,fill=white,inner sep=1.3pt},
  lab/.style={font=\small}]
  \begin{scope}
    \node[sw] (F) at (0,0) {};
    \foreach \x in {-1.0,-0.6,-0.2,0.2,0.6,1.0}{
      \draw (\x,0.35) -- (\x,0.95);}
    \foreach \x in {-0.75,-0.25,0.25,0.75}{
      \draw (\x,-0.35) -- (\x,-0.95);}
    \draw[decorate,decoration={brace,amplitude=4pt}]
      (-1.05,1.05) -- (1.05,1.05);
    \node[lab] at (0,1.5) {the tile $\tile{v}$};
    \node[lab] at (0,-1.3) {the payload};
    \node[lab] at (0,0) {$F$};
  \end{scope}
  \begin{scope}[shift={(6.0,0)}]
    \node[sw] (G) at (0,0) {};
    \node[lab] at (0,0) {$F$};
    \foreach \x in {-0.75,-0.25,0.25,0.75}{
      \draw (\x,-0.35) -- (\x,-0.95);}
    \draw[rounded corners=8pt,fill=gray!12]
      (-1.5,0.58) rectangle (1.5,2.6);
    \node[tilenode] (p1) at (-0.8,1.55) {};
    \node[tilenode] (p2) at (0.15,2.05) {};
    \node[tilenode] (p3) at (0.9,1.5) {};
    \draw (p1) -- node[str,midway] {} (p2)
               -- node[str,midway] {} (p3);
    \draw (-1.0,0.35) to[out=90,in=250] node[str,pos=0.5] {} (p1);
    \draw (-0.6,0.35) to[out=90,in=290] node[str,pos=0.5] {} (p1);
    \draw (-0.2,0.35) to[out=90,in=250] node[str,pos=0.42] {} (p2);
    \draw (0.2,0.35) to[out=90,in=200] node[str,pos=0.5] {} (p3);
    \draw (0.6,0.35) to[out=90,in=250] node[str,pos=0.5] {} (p3);
    \draw (1.0,0.35) to[out=90,in=310] node[str,pos=0.5] {} (p3);
    \node[lab] at (2.25,1.6) {a cap};
    \node[lab] at (0,-1.3) {a multiple of the payload};
  \end{scope}
\end{tikzpicture}
\caption{A switch, and the same switch with a key in place. The key
is a picture, which from Section~\ref{subsec:caps} on we call a
cap.}
\label{fig:switch}
\end{figure}

\emph{The lock.} Now tensor a tile with a tensor $\payload$ whose
problem is $\sharpP$-hard by itself:
$\switch{}=\tile{v}\otimes\payload$. For $\payload$ we take the
tensor that was attached to $F_{6}$ in
Section~\ref{subsec:example}, or one like it: each of its terms joins
its legs in pairs without crossing, so that it brings no letters of
its own to the jigsaw. The tile is a lock on $\payload$, and a
picture filling its boundary is a key, which turns a copy of
$\switch{}$ into a copy of $\payload$ (Figure~\ref{fig:switch}). Let
the other pieces of the box come with their mirror images. If $v=1$
in the group that they present, keys exist, and the problem is as
hard as that of $\payload$. If no closed network of nonzero value
can contain the tile, then none can contain $\switch{}$, which might
as well be deleted, and what remains is a jigsaw. We call
$\switch{}$ a \emph{switch} and $\payload$ its \emph{payload}
(Section~\ref{sec:switch}).

\begin{figure}[htbp]
\centering
\begin{tikzpicture}[
  tilenode/.style={circle,draw,thick,minimum size=7mm,inner sep=0pt},
  lab/.style={font=\scriptsize}]
  \begin{scope}
    \node[tilenode] (t) at (0,0) {};
    \draw (t.east) to[out=0,in=0,looseness=2.2] (0,1.0)
          to[out=180,in=180,looseness=2.2] (t.west);
    \node[lab,anchor=south west] at (0.42,0.02) {$0$};
    \node[lab,anchor=south east] at (-0.42,0.02) {$1$};
    \node[font=\small] at (0,-0.9) {value $0$};
  \end{scope}
  \begin{scope}[shift={(4.2,0.35)}]
    \node[tilenode] (a) at (0,0) {};
    \node[tilenode] (b) at (2.4,0) {};
    \draw (a.north east) to[out=35,in=145] (b.north west);
    \draw (a.south east) to[out=-35,in=-145] (b.south west);
    \node[lab,anchor=south] at (0.55,0.38) {$0$};
    \node[lab,anchor=south] at (1.85,0.38) {$0$};
    \node[lab,anchor=north] at (0.55,-0.38) {$1$};
    \node[lab,anchor=north] at (1.85,-0.38) {$1$};
    \node[font=\small] at (1.2,-1.25) {value $1$};
  \end{scope}
\end{tikzpicture}
\caption{Two copies of a tile closing against each other.}
\label{fig:closing}
\end{figure}
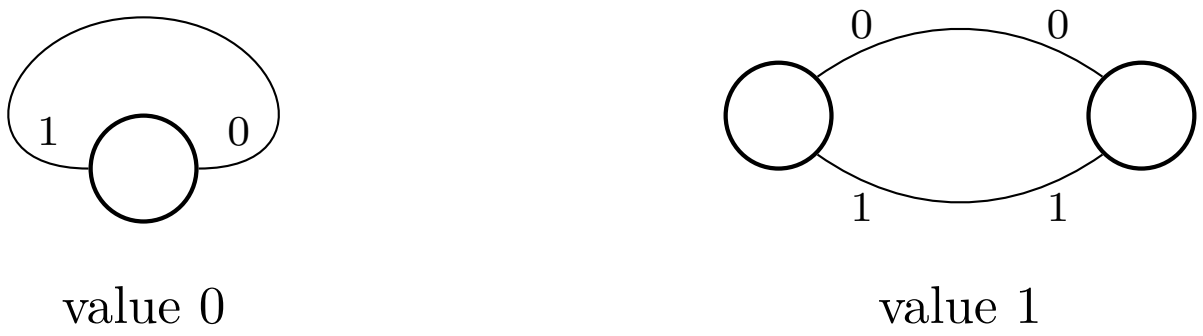

\emph{The charge.} The second alternative needs more than $v\neq1$,
because locks might open one another. A closed network of nonzero
value may contain $k$ copies of the switch, and the jigsaw then
shows only that $1$ is a product of $k$ conjugates of $v$. This can
happen with $v$
nontrivial, and Figure~\ref{fig:closing} shows the smallest
instance: the Boolean tile $e_{0}\otimes e_{1}$ cannot be closed up
by itself, since a wire would join $0$ to $1$, but two copies close
against each other. What is wanted is a quantity to which every copy
of the switch contributes with the same sign. Were there a
homomorphism $\chi$ from the group to $\mathbb{Z}$ with $\chi(v)>0$,
a closed network of nonzero value with $k$ copies would give
$0=k\chi(v)$; this is
the manner in which vanishing arises in the Boolean Holant
literature (see, e.g., \cite{CGW16}): a wire pairs the vector $(1,i)$
only with $(1,-i)$, so a network of tensor products
of these two vectors in which the former outnumber the latter has
value $0$. But a homomorphism to an abelian group sees only the
abelianisation, in which the word problem is decidable, and none can
be positive on $v(w)$ for exactly the nontrivial $w$. A
\emph{quasimorphism} is the next best thing: a real function on the
group that is additive up to an error bounded by a constant $D$, and
that may be taken to vanish at the identity and to be constant on
conjugacy classes. If its value $\mu$ on $v$ exceeds $D$, then its
value on a product of $k$ conjugates of $v$ is at least
$k(\mu-D)+D>0$, and the product is not the identity; so every closed
network that contains the switch has value $0$. And since the
boundary of a gadget with $n$ legs can absorb a charge at most
linear in $n$, a gadget of nonzero value contains at most a constant
times $n$ copies of the switch, which gives finite type
(Lemma~\ref{lemm:switch}).

It is in the third picture that the plane is used. A tensor in the
plane is rotated and never reflected. So every copy of the switch
spells the word $v$ in the prescribed cyclic order, and the box,
which holds the mirror images of its other pieces, does not hold
that of the switch. In the
jigsaw as we have described it, with letters that are their own
inverses, the switch would close up against its mirror image
whatever its word. In a network with crossings the readings of the
vertices no longer combine into a product of conjugates. The two
ends of every edge still cancel, but this gives a relation in the
abelianisation only, and the argument has nothing to hold on to;
accordingly, on unrestricted networks the questions of vanishing and
of indistinguishability are decidable, by a theorem of Cai and Young
\cite[Theorem~19 and Corollary~20]{CY26}.

In the simplest case the quasimorphism is no more mysterious than a
count. In the
free product $\basegp*\langle a\rangle$ one adds up the signs of the
exponents of the powers of $a$ occurring in the normal form of an
element, and the word
\[
\testword{w}\coloneqq w\,a\,w\,a\,w\,a^{-2}
\]
explains itself: if $w$ is nontrivial it keeps the three powers of
$a$ apart, and two positive ones outvote a negative one of twice the
size, since the count is indifferent to sizes; if $w$ is trivial
they
merge into $a\,a\,a^{-2}$ and cancel. For readers of a
group-theoretic bent, we note here that the third picture is an
argument about stable commutator length; its place in group theory
is described in Section~\ref{subsec:related}.

With one pair of mutually inverse letters for each generator of
$\basegp*\langle a\rangle$, these three pictures already give a
complete and elementary proof that, unless $\FP=\sharpP$,
tractability is undecidable for bipartite planar Holant problems on
a fixed domain, six values sufficing (Section~\ref{sec:first}). Beyond the normal form of the
elements of a free product, it rests on two theorems: that of
Novikov and Boone \cite{Nov55,Boo59}, and Vertigan's classification
of the planar Tutte polynomial \cite{Ver05}. To reach
the domains of Theorem~A the group must be respelt in the few
letters that a small domain affords, without losing the
quasimorphism. We do this by hand. Explicit groups, built from
extensions in the sense of Higman, Neumann and Neumann \cite{HNN49}
and generated by two letters, by three involutions, or by an
involution and an element of order three, take the place of
$\basegp*\langle a\rangle$, and the quasimorphisms are again counts,
now on the normal forms that Britton's lemma provides for the
extensions; the third group is obtained from the second by a
construction of Hall \cite{Hal74} (Sections \ref{sec:groups}
and~\ref{sec:families}).

\subsection{The thresholds}\label{subsec:thresholds}

How few letters will do depends on the framework, and our second
pair of results says how. In the jigsaw of
Section~\ref{subsec:idea} the letters were the values of the domain.
In the example of Section~\ref{subsec:example} their part was played
by the functions $u$ and $s$, and this is the general situation: the
construction equips
the domain with an alphabet, a basis of $\alg^{q}$ each of whose
vectors is assigned a \emph{degree} in a group $\lettergp$. We call
such a basis a \emph{lettering} (Section~\ref{subsec:letterings}).
What the construction asks of a lettering is that the tensors of the
structural side $\cS$ be supported only where the inverses of the
degrees of the letters around them, taken in anticlockwise order,
multiply to $1$; we then say that these tensors \emph{read
trivially}.

\begin{theoC}[the alphabets; \S\ref{sec:small}]
Let a lettering of $\dom{q}$ have its degrees in a group
$\lettergp$, which they generate, and let the structural tensors of
the framework read trivially in it.
\begin{enumerate}
\item For bipartite planar Holant, in which no structural tensor is
  prescribed, every group generated by $q$ elements occurs.
\item For planar Holant, $\lettergp$ is a quotient of a free product
  of $i$ copies of $\mathbb{Z}$ and $j$ copies of $\cyc{2}$ with
  $2i+j\le q$.
\item For planar \#CSP, $\lettergp$ is a quotient of a free product
  of finite abelian groups whose orders add up to $q$.
\end{enumerate}
In particular $\lettergp$ is virtually abelian if $q\le1$, $q\le2$
or $q\le4$ respectively, whereas $\cyc{2}*\cyc{3}$ occurs for
bipartite planar Holant at $q=2$ and for planar \#CSP at $q=5$, and
$\cyc{2}*\cyc{2}*\cyc{2}$ for planar Holant at $q=3$.
\end{theoC}

Here a group is called \emph{virtually abelian} if it has an abelian
subgroup of finite index; in a finitely generated group of this kind
the word problem is decidable. The theorem says that the domain is
an alphabet, and that the framework decides which
groups the alphabet can spell. In a bipartite network a wire has two
distinguishable ends, a letter read from the far end is its inverse,
and the letters are subject to no condition; our construction will
ask only that their inverses be positive words, so that every
element of the group is spelt by a tile. In a Holant network a wire
is an equality, and in an orthonormal basis each letter is its own
inverse. In a \#CSP network the letters meeting at a variable must
multiply to $1$ in every order, which forces the degrees found on
each block of a partition of the domain to form a finite abelian
group; the characters of these groups then serve as letters. Five
values are the first that can be cut into blocks whose groups have a
free product containing a nonabelian free group: for blocks of sizes
$2$ and $3$
the free product is the modular group
$\cyc{2}*\cyc{3}\cong\mathrm{PSL}_{2}(\mathbb{Z})$, and the
characters of the two blocks are a lettering with this group. It is
the lettering of the example, in which $u$ and $s$ are characters of
a block of two values and of a block of three.
Part~(3) is in
substance a theorem of Bichon \cite{Bic08} on the gradings of the
algebra of functions on a finite set, as we explain in
Section~\ref{sec:small}.

Theorem~C bounds a mechanism, and says nothing of signature sets that
encode difficulty in other ways. For planar \#CSP more is true.

\needspace{9\baselineskip}
\begin{theoD}[planar \#CSP below five values; \S\ref{sec:below}]
On a domain of at most four values, every nonzero tensor $F$ has a
closed planar network, built from at least one copy of $F$ and from
equalities, whose value is not $0$; on at most three values three
copies suffice, and on four values $32\,n^{3}$ copies, where $n$ is
the arity of $F$. On five values the tensor $F_{6}$ of
Observation~\ref{obse:platonic}, which is not zero and has entries
in $\{0,\pm1,\pm\omega,\pm\omega^{2}\}$, has no such network.
\end{theoD}

The bound on four values rests on one for the degrees of the
invariants of binary forms, which is due to Derksen \cite{Der01} and,
in the form that binary forms of even degree allow, to Derksen and
Kemper \cite[\S4.7.1]{DK15}. Appendix~\ref{app:cubic} gives a
proof of the latter, and divides it by four for the forms that arise
here, which have a symmetry. For tensors of arity one and two the number of copies can be lowered
to $4$ and to $16$, by an elementary argument that applies on every
domain, and for arity one $4$ is the least possible
(Theorem~\ref{theo:four}).
Consequently no signature set for planar \#CSP on at most four
values can contain a nonzero tensor that vanishes in the sense of
Theorem~A(1), whatever else it contains; an undecidability result on
such a domain would have to be of a different kind, and whether there is one is
open. The entries of $F_{6}$ are not real. On five values there are
nonzero tensors with entries in $\{0,\pm1\}$, too, that have no
network of the kind described in the theorem: one of rank one and
arity $10$ is written down in Observation~\ref{obse:ten}, and no
real tensor of rank one has this property at a smaller arity
(Lemma~\ref{lemm:nine}).

Theorems A to D, and with them all the numbered statements of the
paper, have been machine-checked in Lean~4 over mathlib \cite{Whi26};
Section~\ref{subsec:formal} records what the development covers and
how its conventions relate to those of the paper.

\subsection{Relation to earlier work}\label{subsec:related}

Undecidability has been met before in the neighbourhood of planar
counting, in a complementary regime. Man\v{c}inska and Roberson
\cite{MR20} proved that two graphs admit the same number of
homomorphisms from every planar graph if and only if they are
quantum isomorphic, in the commuting operator framework. Quantum
isomorphism in this sense is undecidable, by a theorem
of Atserias et al.\ \cite[Corollary~6.9]{AMRSSV19} that rests on
Slofstra's embedding of finitely presented groups into the solution
groups of linear system games
\cite[Theorem~3.1 and Corollary~3.3]{Slo20}.
Consequently the existence of a planar graph that distinguishes two given graphs is
undecidable \cite[Corollary~7.17]{MR20}, and, as is observed there,
no computable function of the two graphs bounds the size of the
planar graphs that must be examined. Cai, Maran and Young
\cite[Theorem~39]{CMY26} deduced that it is undecidable whether some
planar edge gadget separates two given diagonal entries of a
symmetric matrix with positive entries; the separation of all such
pairs is the hypothesis under which their dichotomy for planar graph
homomorphisms is proved. Cai and Tang \cite{CT26} and Liu and Meng
\cite{LM26b} have since proved the dichotomy without this
hypothesis. In these statements there is a single
constraint, binary and symmetric, and the domain is part of the
input. Statements (3) and (4) of Theorem~B are their counterparts at
the other extreme, a fixed domain of at most five values with
constraints of growing arity. The undecidability has the same origin
in the two regimes, the word problem for groups, but it travels
differently: there through an embedding theorem, non-local games and
a quantum group; here directly, since a planar network of tiles is
a picture over the group. Pictures are also the instrument of
Slofstra's proof \cite[\S\S6--7]{Slo20}.

Cai and Young \cite[Theorem~1]{CY24} extended the theorem of
Man\v{c}inska and Roberson to planar \#CSP: two sets of constraints
of arbitrary arity, each closed under complex conjugation, agree on
all planar instances if and only if they are quantum isomorphic.
Their planar instances are more permissive than ours in one respect.
A constraint may meet its variables in clockwise or in anticlockwise
order, so that every tensor is available together with its mirror
image. The difference is decisive for sets closed under conjugation.
Under their convention no nonzero tensor of such a set vanishes,
since a tensor $F$ closes against the conjugate of its mirror image
with value $\sum\lvert F\rvert^{2}$. Under ours, which is that of
the classification of Cai and Fu \cite{CF22}, there are nonzero
tensors with real entries that vanish, in planar Holant even with
entries in $\{0,1\}$. For sets that are not closed under conjugation it is
not decisive: Theorem~\ref{theo:reflection} gives the statements of
Theorem~B under their convention as well, on five values.
We return to this point in Section~\ref{subsec:scope}.

On unrestricted networks, where neither rotation nor reflection has
a meaning, Cai and Young \cite[Theorem~19 and Corollary~20]{CY26}
show that the agreement of two signature sets on all bipartite
networks is decidable through orbit closures. The vanishing of a
designated tensor is a case of it, the tensor being replaced by
zero; and the signature sets that cannot be told apart in this way
from sets of zero tensors are those whose orbit closure contains
zero \cite[Corollary~21]{CY26}. A theorem of this form was obtained earlier, for the tensor networks of
physics, by Acuaviva et al.\
\cite[Theorem~4.11 of the arXiv version]{AMN23}: two tensors whose
virtual legs are contracted in matching pairs give the same state on
every contraction graph if and only if their orbit closures under
changes of basis of these legs meet, and graphs of bounded size
suffice. For \#CSP, Young \cite{You25} shows that two sets of
constraints agree on all instances if and only if they are
isomorphic.

In the results just described the undecidable question is whether a
gadget or an instance with a certain property exists. In statements
(1) and (2) of Theorem~B it is the complexity of the problem itself,
and we know of no predecessor for them in counting complexity. For
decision problems, undecidability of membership in polynomial time
is known in classes that are expressive enough to
have no dichotomy: Lutz and Wolter \cite[Theorems~7.3 and~7.4]{LW17}
prove it, unless $\mathrm{P}=\mathrm{NP}$, for the evaluation of
queries relative to ontologies in a certain description logic, by
reduction from a tiling problem.

Nearer to the present setting are results on the composition of
relations and of tensors. Cook and Bruck \cite{CB05} place relations
at the vertices of a graph, not necessarily planar, with an
existentially quantified variable on each edge, and prove that it is
undecidable whether one relation can be implemented from another.
Implementability becomes decidable as soon as an equality of arity
three is available, by an argument that they attribute to Pippenger
\cite[Theorems~1 to~4 and~8]{CB05}. Morton and Biamonte
\cite[Theorem~8]{MB12} show, by reduction from the mortality problem
for matrices, that it is undecidable whether some chain of given
gates with postselection contracts to zero. Scarpa et al.\
\cite{SMG20} show, by reduction from the tiling problem, that it is
undecidable whether the contraction of a given tensor over the
rectangular grid is nonzero at every size, for a boundary condition
that may depend on the size; with periodic boundary conditions it is
undecidable whether the contraction is nonzero at some size
\cite[\S4.4 of the arXiv version]{AMN23}. In the first of these
results the networks are chains, and the gates have a fixed size and
arbitrary integer entries; in the others the networks are grids, and the dimension of
the indices is part of the input. In our families the domain and the
set of entries are fixed and finite, the arity alone is unbounded,
all planar networks are admitted, and the equalities of all arities,
when present, do not restore decidability.

On the side of group theory, the third picture has a name and a
history. A nontrivial element of a group of which some product of
conjugates is trivial is called a \emph{generalised torsion
element}, and the argument of that picture, applied to a single
element, is the one by which Ito, Motegi and Teragaito prove that a
generalised torsion element has stable commutator length less than
$\tfrac12$ \cite[Theorem~2.4]{IMT19}. By Bavard duality, the
existence of a quasimorphism whose value on the word of the switch
exceeds its defect amounts to that word having stable commutator
length greater than $\tfrac12$, this length being infinite by
convention when no power of the element is a product of commutators
\cite{Bav91}, \cite[\S2.1]{Cal09}. The counts and the groups that we
use have predecessors too, which are named where they occur
(Sections \ref{subsec:sylcount}, \ref{subsec:hnn}
and~\ref{subsec:twothree}). That groups on few letters with the
required properties exist follows also, though not in explicit form,
from a theorem of Osin \cite{Osi10} on small cancellation over
relatively hyperbolic groups and the extension theorem of Hull and
Osin \cite{HO13} for quasimorphisms
(Section~\ref{subsec:carriers}).

\subsection{Reading guide}\label{subsec:guide}

The paper assumes basic familiarity with graphs, with the notion of
$\sharpP$-hardness, and with group presentations; van Kampen diagrams and
quasimorphisms are introduced from scratch, and what we need of free
products, of the extensions of Higman, Neumann and Neumann and of
semidirect products is recalled where it is first used.
Section~\ref{sec:below} quotes in addition one theorem of invariant
theory, on $2\times2$ matrices, and the appendix uses some
commutative algebra and the complete reducibility of the
representations of $\mathrm{SL}_{2}$.

The paper can be read along three routes. The first is that of the
mechanism. In
Section~\ref{sec:networks} we fix the frameworks and the
computational model, and recall what we need of groups. In
Section~\ref{sec:tiles} we define letterings and tiles and prove the
two lemmas that identify networks of tiles with pictures. In
Section~\ref{sec:switch} we prove the switch lemma and treat the
payload. In Section~\ref{sec:first} we construct the first family,
on one pair of letters for each generator, and deduce Theorem~B
from the properties of a family. Sections~\ref{sec:tiles}
to~\ref{sec:first} contain the whole idea, and a reader content with
undecidability on some fixed domain may stop there.

The second route goes on to the domains of Theorem~A. In
Section~\ref{sec:small} we determine which groups each framework can
spell (Theorem~C). In Section~\ref{sec:groups} we build groups on
the letters that the smallest domains afford, with their
quasimorphisms; this
is the longest argument of the paper, and the sequel uses of it only
what is collected at its opening, in Table~\ref{tab:groups} and the
remarks that accompany it. In
Section~\ref{sec:families} we construct the families of Theorem~A,
and families whose signature sets are closed under reflection.

The third route is that of the thresholds. In
Section~\ref{sec:below} we prove Theorem~D, for which
Section~\ref{sec:networks} is the only prerequisite, and we then
determine what a lettering can do below the three thresholds, which
uses Sections \ref{sec:tiles}, \ref{sec:switch}
and~\ref{sec:small} as well. That section can be read independently
of Sections \ref{sec:groups} and~\ref{sec:families}, with the
exception of its last subsection, on integer entries on five values,
which uses the group of Section~\ref{subsec:mirror} and the letters
of Section~\ref{subsec:csp}.

Section~\ref{sec:remarks} collects remarks and questions, and
records what has been formalised. Appendix~\ref{app:cubic} proves
the degree bound for the invariants of binary forms on which the
bound of Theorem~D on four values rests; nothing else depends on
it.

\section{Planar networks}\label{sec:networks}

In this section we fix the three frameworks, with their gadgets and
the computational model, and we recall what we shall need about
groups: presentations, the word problem, and quasimorphisms.

\subsection{Tensors}\label{subsec:tensors}

Throughout, $q\ge1$ is an integer, the \emph{domain} is
$\dom{q}=\{0,1,\dotsc,q-1\}$, and $V\coloneqq\alg^{q}$ is the space
of functions on the domain with values in the field $\alg$ of
algebraic numbers, with its standard basis $e_{0},\dotsc,e_{q-1}$. A
\emph{tensor} of \emph{arity} $n\ge1$ is a function
$F\colon\dom{q}^{n}\to\alg$, which we identify with the element
$\sum_{x}F(x_{1},\dotsc,x_{n})\,e_{x_{1}}\otimes\dotsb\otimes
e_{x_{n}}$ of $V^{\otimes n}$. Its $n$ argument positions are its
\emph{legs}, and they carry the cyclic order $(1,2,\dotsc,n)$. In the
literature on Holant problems a tensor is called a signature, and in
that on constraint satisfaction a constraint function. The
\emph{equality} of arity $k\ge1$ is the tensor $\eqk{k}$ with value
$1$ when its arguments coincide and $0$ otherwise. The
\emph{reflection} of $F$ is the tensor
$(x_{1},\dotsc,x_{n})\mapsto F(x_{n},\dotsc,x_{1})$. A set of
tensors is not assumed to contain the reflections of its members;
sets that do are the subject of Section~\ref{subsec:reflection}.

\subsection{Networks and the three frameworks}\label{subsec:frameworks}

Intuitively, a network is a drawing in the plane in which copies of
tensors are joined by wires, each wire joining a leg of a tensor of
one kind to a leg of a tensor of the other; the two kinds are the
constraints, which carry the content of the problem, and the
structural tensors, which say how constraints may be joined.
Formally, let $\cF$ and $\cS$ be sets of tensors on $\dom{q}$. A
\emph{network} $\Omega$ over $(\cF\mid\cS)$ consists of a finite
bipartite multigraph embedded in the oriented plane, whose two
classes of vertices we call \emph{constraint vertices} and
\emph{structural vertices}, together with a labelling that assigns
to each constraint vertex $p$ a tensor $F_{p}\in\cF$, and to each
structural vertex $p$ a tensor $F_{p}\in\cS$, of arity equal to the
degree of $p$, and a bijection from the legs of $F_{p}$ to the edges
at $p$ which carries the cyclic order of the legs to the
anticlockwise order of the edges around $p$. Every edge thus has a
\emph{constraint end} and a \emph{structural end}. A \emph{state} is
a map $\sigma$ from the edge set $E$ to $\dom{q}$, and the
\emph{value} of the network is
\[
\val(\Omega)\coloneqq\sum_{\sigma\colon E\to\dom{q}}\;
\prod_{p}F_{p}(\sigma|_{p}),
\]
where $\sigma|_{p}$ is the tuple of the states of the edges at $p$,
in the order of the legs of $F_{p}$. Note that the bijection at a
vertex is determined by the drawing only up to a rotation of the
legs: a network may use a tensor in any of its rotations, and it may
not use the reflection of a tensor unless $\cF$ or $\cS$ contains
it. The empty network has value $1$, and the value is multiplicative
over connected components.

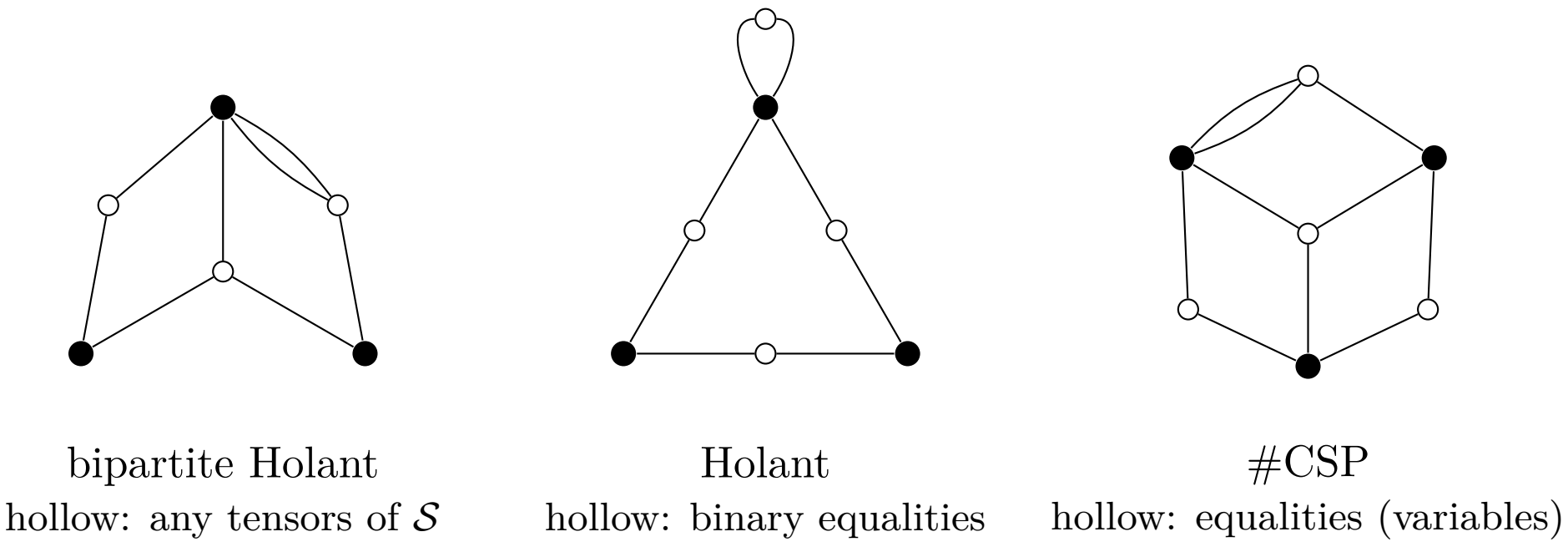
\begin{figure}[htbp]
\centering
\begin{tikzpicture}[
  con/.style={circle,fill,inner sep=2pt},
  str/.style={circle,draw,fill=white,inner sep=1.6pt},
  capt/.style={font=\small,align=center}]
  \begin{scope}
    \node[con] (a1) at (90:1.3) {};
    \node[con] (a2) at (210:1.3) {};
    \node[con] (a3) at (330:1.3) {};
    \node[str] (s0) at (0,0) {};
    \node[str] (s1) at (150:1.05) {};
    \node[str] (s2) at (30:1.05) {};
    \draw (a1) -- (s0) -- (a2); \draw (s0) -- (a3);
    \draw (a1) -- (s1) -- (a2);
    \draw (a1) to[bend left=12] (s2);
    \draw (a1) to[bend right=12] (s2);
    \draw (s2) -- (a3);
    \node[capt] at (0,-1.75) {bipartite Holant\\
      {\footnotesize hollow: any tensors of $\cS$}};
  \end{scope}
  \begin{scope}[shift={(4.3,0)}]
    \node[con] (b1) at (90:1.3) {};
    \node[con] (b2) at (210:1.3) {};
    \node[con] (b3) at (330:1.3) {};
    \node[str] (e12) at (150:0.65) {};
    \node[str] (e23) at (270:0.65) {};
    \node[str] (e31) at (30:0.65) {};
    \node[str] (lp) at (90:2.0) {};
    \draw (b1) -- (e12) -- (b2) -- (e23) -- (b3) -- (e31) -- (b1);
    \draw (b1) to[out=125,in=180] (lp);
    \draw (b1) to[out=55,in=0] (lp);
    \node[capt] at (0,-1.75) {Holant\\
      {\footnotesize hollow: binary equalities}};
  \end{scope}
  \begin{scope}[shift={(8.6,0)}]
    \node[con] (c1) at (-1.0,0.9) {};
    \node[con] (c2) at (1.0,0.9) {};
    \node[con] (c3) at (0,-0.75) {};
    \node[str] (x) at (0,0.3) {};
    \node[str] (y) at (0,1.55) {};
    \node[str] (z) at (-0.95,-0.3) {};
    \node[str] (w) at (0.95,-0.3) {};
    \draw (c1) -- (x) -- (c2); \draw (x) -- (c3);
    \draw (c1) to[bend left=14] (y);
    \draw (c1) to[bend right=14] (y);
    \draw (y) -- (c2);
    \draw (c1) -- (z) -- (c3);
    \draw (c2) -- (w) -- (c3);
    \node[capt] at (0,-1.75) {\#CSP\\
      {\footnotesize hollow: equalities (variables)}};
  \end{scope}
\end{tikzpicture}
\caption{The three ways of wiring a network.}
\label{fig:wirings}
\end{figure}

We call $\cF$ the \emph{constraint side} and $\cS$ the
\emph{structural side}. The problem $\PlHol{\cF}{\cS}$, \emph{bipartite
planar Holant}, takes a network over $(\cF\mid\cS)$ as input and
asks for its value; in the literature it is written
$\operatorname{Pl-Holant}(\cF\mid\mathcal{G})$, and we write $\cS$
for the second set, keeping the letter $\basegp$ for a group. The
other two frameworks are the specialisations
\[
\PlHolant{\cF}\coloneqq\PlHol{\cF}{\{\eqk{2}\}},
\qquad
\PlCSP{\cF}\coloneqq\PlHol{\cF}{\EQ},
\]
where $\EQ\coloneqq\{\eqk{k}:k\ge1\}$ is the set of all equalities.
In a network over $(\cF\mid\{\eqk{2}\})$ every structural vertex has
degree two and may be suppressed, its two edges merging into one,
possibly a loop; this is the usual formulation of a planar Holant
problem, with a tensor of $\cF$ at each vertex of a plane graph and
the edges as variables. In a network over $(\cF\mid\EQ)$ the
structural vertices are the variables and the constraint vertices
the constraints of an instance of $\#\mathrm{CSP}(\cF)$, a variable
occurring in a constraint once for each edge between them, and the
drawing is a plane embedding of the incidence graph; this is the
usual notion of a planar instance \cite[\S2]{CF22}. The three
wirings are shown in Figure~\ref{fig:wirings}; from this point on we
draw constraint vertices filled and structural vertices hollow, and
where a constraint tensor is to be named, or its letters shown, we
draw it as a larger disc or as a box. The frameworks differ in the tensors that the hollow vertices may
carry.

A \emph{signature set} is a pair $(\cF\mid\cS)$ in which $\cF$ is
finite and $\cS$ is either finite or equal to $\EQ$; the term is
that of the literature on Holant problems, in which a tensor is
called a signature. In the second and third frameworks we also call
$\cF$ itself the signature set. We speak of \emph{the problem of} a
signature set, meaning $\PlHol{\cF}{\cS}$.

When two signature sets are compared, as in Theorem~B(3), their
tensors carry labels. The constraint side of each is then a list of
tensors indexed by one and the same set of labels, with the same
arities in the two lists, and likewise the structural side if it is
finite; a network over the one is read over the other by replacing
each tensor by the tensor with the same label. Two labels of one
list may carry the same table.

\subsection{Gadgets and finite type}\label{subsec:gadgets}

A \emph{gadget} with $n$ \emph{legs} is defined as a network is,
except that it has in addition $n$ \emph{dangling} edges, each with
one end at a vertex and the other on the boundary of a closed disc
which contains the rest of the drawing in its interior. The dangling
edges are numbered anticlockwise around the disc, and the
\emph{value} of the gadget is the tensor of arity $n$ given by
\[
\val(\Omega)(x_{1},\dotsc,x_{n})\coloneqq
\sum_{\sigma}\prod_{p}F_{p}(\sigma|_{p}),
\]
the sum being over the states $\sigma$ that take the values
$x_{1},\dotsc,x_{n}$ on the dangling edges. A dangling edge may hang
from a constraint vertex or from a structural one. A gadget with no
legs is a network, and for emphasis we call it \emph{closed}.
Gadgets are used in the customary way: if the value of a gadget
over a signature set is the tensor $F'$, and all its dangling edges
hang from constraint vertices, then a constraint vertex carrying
$F'$ may be replaced by the gadget without changing the value of a
network or of a larger gadget; likewise for a gadget all of whose
dangling edges hang from structural vertices.

We say that a signature set has \emph{finite type} if, for every $n\ge1$,
there are finitely many tensors of arity $n$ such that the value of
every gadget with $n$ legs over the signature set is a scalar multiple of
one of them; otherwise it has \emph{infinite type}. Finite type is a
property of the signature set that involves no notion of complexity.
In the switch families of this paper the signature sets of finite
type have problems computable in polynomial time, and those of
infinite type
have $\sharpP$-hard problems. In general a problem computable in
polynomial time need not have finite type. In planar \#CSP on two
values, the signature set
consisting of the unary constraint $(1,2)$ has a problem computable
in polynomial time, for the value of an instance is the product
over its variables $x$ of $1+2^{\deg x}$; but the gadget in which one
variable meets $k$ copies of the constraint and one dangling edge
has value $(1,2^{k})$, and these tensors are pairwise
non-proportional.

\subsection{The computational model}\label{subsec:model}

The entries of the tensors of a signature set generate a number field, in
which they are represented exactly; the value of every network lies
in this field. For a fixed signature set, the problem is \emph{computable
in polynomial time}, or \emph{in $\FP$}, if the value of a network
can be computed in time polynomial in its number of vertices and
edges, and it is \emph{$\sharpP$-hard} if every function in
$\sharpP$ can be computed in polynomial time with an oracle for it;
that is, hardness is under polynomial-time Turing reductions. If
$\FP=\sharpP$, the problem of every signature set is computable in
polynomial time. To see this, write the entries as integer
combinations of the powers of an algebraic integer that generates
the number field, over a common denominator. Multiply the value of a
network by that denominator once for each of its vertices. Every
coordinate of the result is a sum, over the states, of integers that
are computed from the state in polynomial time, and such a sum is
the difference of two functions in $\sharpP$. In the
\emph{recognition} problems of Theorem~B the input is the signature set
itself, with each tensor given by the table of its $q^{n}$ entries.
Our statements about recognition concern decidability only, so any
encoding of the entries will do in which arithmetic and the test for
equality are computable. We write $\Sigma^{0}_{1}$
for the class of recursively enumerable sets and $\Pi^{0}_{1}$ for
the class of their complements, and completeness in these classes
is under many-one reductions.

\subsection{Groups and the word problem}\label{subsec:groups}

Let $X$ be a finite set. A \emph{word} over $X$ is a finite sequence
of elements of $X$ and of their formal inverses, and a finite
\emph{presentation} $\langle X\mid R\rangle$, where $R$ is a finite
set of nonempty words, the \emph{relators}, defines the quotient of
the free group on $X$ by the normal subgroup generated by $R$. For a word $v$
we write `$v=1$ in $\basegp$' if $v$ represents the identity of the
group $\basegp$ so presented; the \emph{word problem} of $\basegp$
is to decide this, given $v$. The words that are trivial in
$\basegp$ form a recursively enumerable set, for they are the
consequences of the relators.

\begin{theo}[Novikov \cite{Nov55}, Boone \cite{Boo59}]
\label{theo:novikovboone}
There is a finitely presented group whose word problem is
undecidable. It may be chosen so that the set of words that are
trivial in it is $\Sigma^{0}_{1}$-complete.
\end{theo}

The second assertion is implicit in the standard proofs, which
reduce the halting problem of a Turing machine to the word problem
by a many-one reduction; see \cite[Corollary~12.9]{Rot95}, applied
to a machine enumerating a $\Sigma^{0}_{1}$-complete set.

Recall that every element of a free product of two groups has a
unique \emph{normal form}, as a product of nontrivial elements taken
alternately from the two factors, its \emph{syllables}; the normal
form of a product $gh$ is obtained from those of $g$ and $h$ by
cancelling mutually inverse syllables at the junction for as long as
possible and then, if the two syllables that meet lie in the same
factor, merging them into their product
\cite[Ch.~IV, Theorem~1.2]{LS77}.

We say that a group is \emph{virtually abelian} if it has an abelian
subgroup of finite index. Such a group has an abelian normal
subgroup of finite index, namely the intersection of the conjugates
of the first, which are finite in number.

\subsection{Quasimorphisms}\label{subsec:quasimorphisms}

Intuitively, a quasimorphism is a real-valued function on a group
that would be a homomorphism but for a bounded error. Formally, a
\emph{quasimorphism} on a group $\lettergp$ is a function
$\qm\colon\lettergp\to\mathbb{R}$ whose \emph{defect}
\[
\defect{\qm}\coloneqq\sup_{g,h\in\lettergp}
\lvert\qm(gh)-\qm(g)-\qm(h)\rvert
\]
is finite. It is \emph{antisymmetric} if $\qm(\inv{g})=-\qm(g)$ for
all $g$, and \emph{homogeneous} if $\qm(g^{n})=n\,\qm(g)$ for all
$g\in\lettergp$ and $n\in\mathbb{Z}$. A homomorphism to $\mathbb{R}$
is a homogeneous quasimorphism of defect $0$. Examples that are not
homomorphisms require some work, and we shall meet the first in
Section~\ref{subsec:sylcount}. The following facts are standard
\cite[\S2.2]{Cal09}; we include the proofs. In the first lemma it is
the constant $2$ that matters later, for it decides which power of
a test word a switch must carry. It is established in the second
paragraph of the proof, which the reader may prefer to take on trust
at first.

\begin{lemm}[homogenisation]\label{lemm:homog}
Let $\qm$ be an antisymmetric quasimorphism on $\lettergp$. Then the
limit
\[
\homog{\qm}(g)\coloneqq\lim_{n\to\infty}\frac{\qm(g^{n})}{n}
\]
exists for every $g\in\lettergp$, and $\homog{\qm}$ is a homogeneous
quasimorphism with
$\lvert\homog{\qm}-\qm\rvert\le\defect{\qm}$ and
$\defect{\homog{\qm}}\le2\,\defect{\qm}$.
\end{lemm}

\begin{proof}
Write $D=\defect{\qm}$ and fix $g$. For $i,n\ge1$ we have
$\lvert\qm(g^{i+n})-\qm(g^{i})-\qm(g^{n})\rvert\le D$, so the
sequence $(\qm(g^{n})+D)$ is subadditive and $(\qm(g^{n})-D)$ is
superadditive. By Fekete's lemma $\qm(g^{n})/n$ converges, and its
limit lies between $(\qm(g^{n})-D)/n$ and $(\qm(g^{n})+D)/n$ for
every $n\ge1$; the case $n=1$ is the first inequality. For $k\ge1$ we have
$\homog{\qm}(g^{k})=\lim_{n}\qm(g^{kn})/n=k\,\homog{\qm}(g)$, and
$\homog{\qm}(\inv{g})=-\homog{\qm}(g)$ by antisymmetry, so
$\homog{\qm}$ is homogeneous. The triangle inequality gives
$\lvert\homog{\qm}(gh)-\homog{\qm}(g)-\homog{\qm}(h)\rvert\le
\lvert\qm(gh)-\qm(g)-\qm(h)\rvert+3D\le4D$, so $\homog{\qm}$ is a
quasimorphism, with a defect $\overline{D}\le4D$.

It remains to improve the constant, for which we follow
\cite[Lemma~2.58]{Cal09}. Write
$[g,h]\coloneqq g\,h\,\inv{g}\,\inv{h}$. For $g,h\in\lettergp$ and
$n\ge0$ put $E_{n}\coloneqq g^{n}h^{n}(gh)^{-n}$. Then
$E_{0}=E_{1}=1$, and one verifies directly that
\[
E_{n+2}=g^{2}E_{n}\,g^{-2}\cdot
g\,\bigl[g\,(gh)^{n},\ \inv{g}\,(gh)\,\inv{g}\bigr]\,\inv{g};
\]
both sides reduce to $g^{n+2}\,h^{n+1}\,\inv{g}\,(gh)^{-n-1}$.
Hence $E_{2n}$ is a product of $n$ commutators, a conjugate of a
commutator being a commutator. Three applications
of the defining inequality, and antisymmetry, show that $\qm$ is at
most $3D$ in absolute value on a commutator. So
$\lvert\qm(E_{2n})\rvert\le3nD+(n-1)D$, and
$\lvert\homog{\qm}(E_{2n})\rvert\le4nD$ by the first inequality of
the lemma. On the other hand, by homogeneity and two applications
of the defining inequality for $\homog{\qm}$,
\[
\bigl\lvert\homog{\qm}(E_{2n})
-2n\bigl(\homog{\qm}(g)+\homog{\qm}(h)-\homog{\qm}(gh)\bigr)\bigr\rvert
\le2\overline{D}.
\]
Therefore
$2n\,\lvert\homog{\qm}(gh)-\homog{\qm}(g)-\homog{\qm}(h)\rvert
\le4nD+2\overline{D}$ for every $n\ge1$; dividing by $2n$ and
letting $n$ grow gives the bound $2D$.
\end{proof}

\begin{lemm}[homogeneous quasimorphisms]\label{lemm:classfn}
Let $\qm$ be a homogeneous quasimorphism on $\lettergp$ with defect
$D$.
\begin{enumerate}
\item The function $\qm$ is constant on conjugacy classes, and
  vanishes on elements of finite order.
\item If each of $k\ge1$ elements is a conjugate of an element on
  which $\qm$ is at least $\mu$, then $\qm$ is at least
  $k\mu-(k-1)D$ on their product.
\item If $\lvert\qm\rvert$ is at most $\gamma$ on each of $n\ge1$
  elements, then $\lvert\qm\rvert$ is at most $n\gamma+(n-1)D$ on
  their product.
\end{enumerate}
\end{lemm}

\begin{proof}
(1) For $g,h\in\lettergp$ and $n\ge1$ we have
$(hg\inv{h})^{n}=hg^{n}\inv{h}$, and two applications of the
defining inequality give
$\lvert\qm(hg^{n}\inv{h})-\qm(g^{n})\rvert\le2D$, since
$\qm(h)+\qm(\inv{h})=0$. Dividing by $n$ and letting $n$ grow gives
$\qm(hg\inv{h})=\qm(g)$. If $g^{n}=1$ with $n\ge1$ then
$n\,\qm(g)=\qm(1)=0$. Statements (2) and (3) follow by induction
from the defining inequality, using (1) for (2).
\end{proof}

Statement (2) is the form in which quasimorphisms enter this paper:
if $\mu>D$, a product of $k\ge1$ conjugates of elements of value at
least $\mu$ has value at least $k(\mu-D)+D>0$, and so is not the
identity.

\section{Tiles and pictures}\label{sec:tiles}

The purpose of this section is twofold: to say what it means to
equip the domain with letters, and to prove the two lemmas which
make a planar network of rank-one tensors a picture in the sense of
combinatorial group theory. The first lemma extracts an identity in
a group from any network with a nonzero term
(Lemma~\ref{lemm:pictures}); the second builds, for any trivial
word, a network that closes it up (Lemma~\ref{lemm:caps}).

\subsection{Letterings and tiles}\label{subsec:letterings}

Intuitively, a lettering is a choice of basis of the space $V$ of
functions on the domain in which the tensors of interest have few
nonzero coefficients, together with a name in a group for each basis
vector. Formally, a \emph{lettering} of $\dom{q}$ in a group
$\lettergp$ is a basis $\alphabet$ of $V$, the \emph{alphabet},
whose elements we call \emph{letters}, together with a map
$\deg\colon\alphabet\to\lettergp$, the \emph{degree}. Note that
several letters may have the same degree, and that a letter may have
degree $1$.

Fix a lettering. A constraint tensor $F\in V^{\otimes n}$ has a
unique expansion
$F=\sum F[\ell_{1},\dotsc,\ell_{n}]\,
\ell_{1}\otimes\dotsb\otimes\ell_{n}$
over the $n$-tuples of letters, and we regard a structural tensor
$S$ of arity $k$ as a multilinear form, writing
$S(\ell_{1},\dotsc,\ell_{k})\coloneqq
\sum_{x}S(x_{1},\dotsc,x_{k})\prod_{j}\ell_{j}(x_{j})$.
Thus square brackets hold the coefficients of a constraint tensor in
the letters, and round brackets the values of a structural tensor on
letters. Substituting the expansions into the definition of the value of a
network over $(\cF\mid\cS)$, and using that every edge has one
constraint end and one structural end, we obtain
\begin{equation}\label{eq:expansion}
\val(\Omega)=\sum_{\lambda\colon E\to\alphabet}\;
\prod_{p\text{ constraint}}F_{p}[\lambda|_{p}]
\prod_{p\text{ structural}}F_{p}(\lambda|_{p}).
\end{equation}
The sum is over the assignments of letters to the edges, where the
definition of the value had a sum over the assignments of states. A
letter is a function on the domain and not a value of it, and one
letter may be supported on several values.
The terms of this sum are what we shall work with, and we name
them, beginning with a single tensor. A \emph{configuration} of a
constraint tensor $F$ is a tuple $(\ell_{1},\dotsc,\ell_{n})$ of
letters with $F[\ell_{1},\dotsc,\ell_{n}]\neq0$, and it \emph{reads}
the element $\deg(\ell_{1})\dotsm\deg(\ell_{n})$ of $\lettergp$. A
configuration of a structural tensor $S$ is a tuple with
$S(\ell_{1},\dotsc,\ell_{k})\neq0$, and it reads
$\inv{\deg(\ell_{1})}\dotsm\inv{\deg(\ell_{k})}$: seen from the
structural end of an edge, a letter is its inverse. Since the legs
of a tensor are given only up to rotation, what a configuration
reads is determined up to conjugacy. We say that a tensor
\emph{reads trivially} if each of its configurations reads $1$.

A \emph{configuration} of a network, or of a gadget, is a map
$\lambda$ from its edges, dangling ones included, to the alphabet,
and it is \emph{supported} if the tuple of letters that it places
around each vertex is a configuration of the tensor there. For a
network these are the maps whose term in \eqref{eq:expansion} is
not zero. A network of nonzero value therefore has a supported
configuration. The same is true of a gadget whose value is not the
zero tensor. To see this,
expand the constraint tensors of the gadget as before. This assigns
letters to all edges other than the dangling edges at structural
vertices, and the term of an assignment is a product over the
vertices, in which the factor of a structural vertex is the form
obtained from its tensor by substituting the letters at its other
edges. In a term that is not zero these forms are not zero; and a
multilinear form that is not zero is not zero on some letters,
because the letters are a basis, which extends the assignment to a
supported configuration. The converse is false, for the terms of
several supported configurations may cancel. The switch lemma will
use only the implication just proved, from a nonzero value to a
supported configuration, and this is why cancellation between terms
will not concern us there.

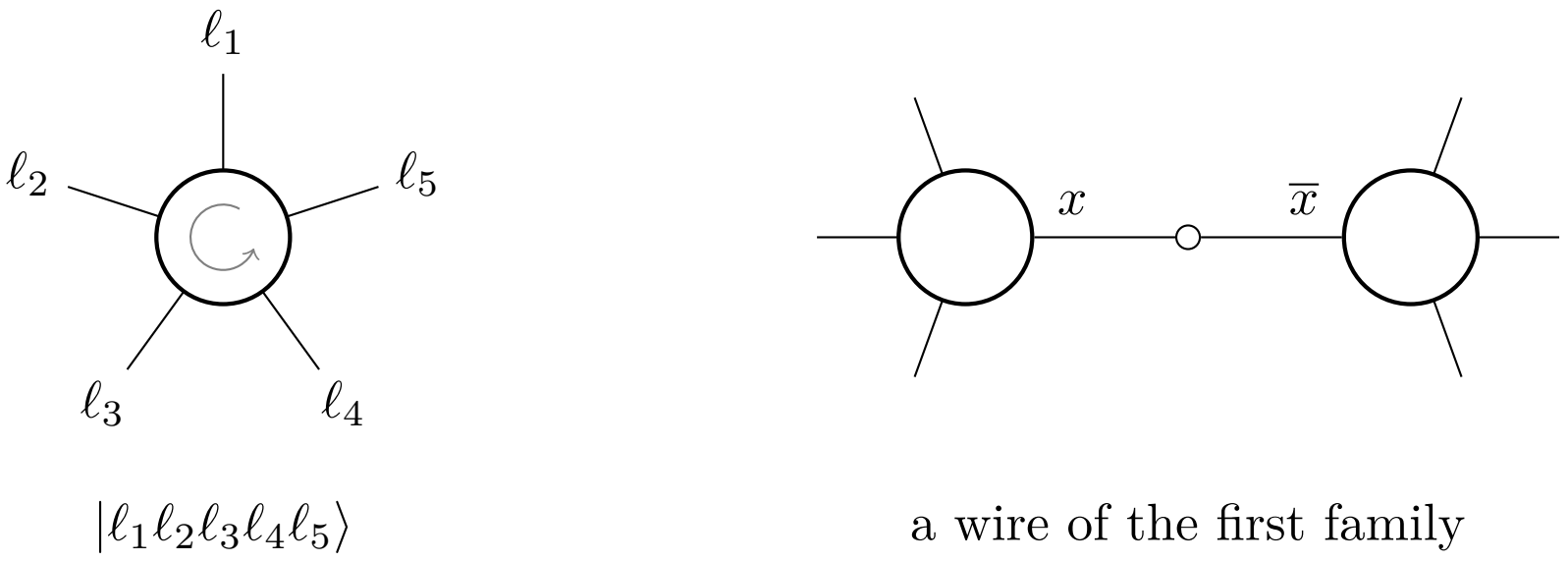
\begin{figure}[htbp]
\centering
\begin{tikzpicture}[
  tilenode/.style={circle,draw,thick,minimum size=9mm,inner sep=0pt},
  str/.style={circle,draw,fill=white,inner sep=1.6pt},
  lab/.style={font=\small}]
  \begin{scope}
    \node[tilenode] (t) at (0,0) {};
    \foreach \ang/\name in {90/1,162/2,234/3,306/4,18/5}{
      \draw (t) ++(\ang:0.45) -- ++(\ang:0.65);
      \node[lab] at (\ang:1.38) {$\ell_{\name}$};}
    \draw[->,gray] (60:0.22) arc[start angle=60,end angle=340,radius=0.22];
    \node[lab] at (0,-1.95)
      {$\tile{\ell_{1}\ell_{2}\ell_{3}\ell_{4}\ell_{5}}$};
  \end{scope}
  \begin{scope}[shift={(5.0,0)}]
    \node[tilenode] (a) at (0,0) {};
    \node[tilenode] (b) at (3.0,0) {};
    \node[str] (j) at (1.5,0) {};
    \draw (a) -- (j) -- (b);
    \node[lab,anchor=south] at (0.72,0.02) {$x$};
    \node[lab,anchor=south] at (2.28,0.02) {$\overline{x}$};
    \foreach \ang in {110,180,250}{
      \draw (a) ++(\ang:0.45) -- ++(\ang:0.55);}
    \foreach \ang in {70,0,-70}{
      \draw (b) ++(\ang:0.45) -- ++(\ang:0.55);}
    \node[lab] at (1.5,-1.95) {a wire of the first family};
  \end{scope}
\end{tikzpicture}
\caption{A tile, and two tiles joined by a wire of the first
family.}
\label{fig:tile}
\end{figure}

A \emph{tile} is a constraint tensor with exactly one configuration,
that is, a nonzero scalar multiple of
$\ell_{1}\otimes\dotsb\otimes\ell_{n}$ for letters
$\ell_{1},\dotsc,\ell_{n}$. For a word $v=\ell_{1}\dotsm\ell_{n}$ in
the letters we write
\[
\tile{v}\coloneqq\ell_{1}\otimes\dotsb\otimes\ell_{n},
\]
and call it \emph{the tile of} $v$; it reads the element of
$\lettergp$ that $v$ spells. We draw a tile as a disc with its
letters written anticlockwise around it
(Figure~\ref{fig:tile}).

Two letterings will serve as examples until Section~\ref{sec:families}.
The first is the \emph{standard lettering}, in which the alphabet is
the standard basis; its tiles are the tensors with a single nonzero
entry, and it is the lettering of the first family
(Section~\ref{sec:first}). The second is the lettering behind the
example of Section~\ref{subsec:example}, on five values: its letters
are
\[
f_{2,j}\coloneqq\tfrac{1}{\sqrt2}\bigl(1,(-1)^{j},0,0,0\bigr)
\quad(j\in\{0,1\}),
\qquad
f_{3,j}\coloneqq\tfrac{1}{\sqrt3}\bigl(0,0,1,\omega^{j},\omega^{2j}\bigr)
\quad(j\in\{0,1,2\}),
\]
with degrees $\deg f_{2,0}=\deg f_{3,0}=1$, $\deg f_{2,1}=u$,
$\deg f_{3,1}=s$ and $\deg f_{3,2}=\inv{s}$ in the group
$\langle u,s\mid u^{2},s^{3}\rangle$. The tensor $F_{m}$ of
Observation~\ref{obse:platonic} is $6^{m/2}$ times the tile
$\tile{(f_{2,1}f_{3,1})^{m}}$, which reads $(us)^{m}$: a tensor
with $6^{m}$ nonzero entries has, in these letters, a single
configuration. The first
paragraph of the proof of that observation computes the equalities
on the letters $f_{2,1}$ and $f_{3,1}$. That every equality reads
trivially in this lettering, a product of letters having nonzero sum
over the domain only if the letters lie in one block and their
degrees multiply to $1$, is Lemma~\ref{lemm:fourier}; we return to
this lettering in Section~\ref{subsec:csp}.

\subsection{The pictures lemma}\label{subsec:pictures}

The lemma of this subsection concerns plane graphs alone. Let
$\lettergp$ be a group. A \emph{$\lettergp$-labelled gadget} is a
plane multigraph, with loops permitted and possibly with dangling
edges as in Section~\ref{subsec:gadgets}, in which every end of an
edge at a vertex carries a \emph{label} in $\lettergp$, in such a
way that the two ends of each edge that is not dangling carry
mutually inverse labels. The \emph{reading} $\rd(p)$ of a vertex $p$
is the product of the labels of the ends at $p$, taken anticlockwise
from one of them; it is determined up to a cyclic rotation of its
factors, hence up to conjugacy. The \emph{boundary reading} is the
product of the labels of the ends of the dangling edges, in their
anticlockwise order around the disc, likewise determined up to
conjugacy; for a closed gadget it is $1$.

\begin{lemm}[pictures]\label{lemm:pictures}
Let a connected $\lettergp$-labelled gadget have vertices
$p_{1},\dotsc,p_{k}$, with $k\ge1$. Then its boundary reading is
conjugate to a product of conjugates of the readings
$\rd(p_{1}),\dotsc,\rd(p_{k})$, one conjugate of each, taken in a
suitable order. In particular, if the gadget is closed, then $1$ is
such a product.
\end{lemm}

\begin{proof}
By induction on $k$. Let $k=1$, and let $p$ be the vertex, so that
every edge that is not dangling is a loop at $p$. A loop is a closed
curve through $p$; the dangling edges leave $p$ for the boundary of
the disc, and so depart on one and the same side of the loop, its
outer side. Hence the ends at $p$ on the inner side of a loop belong
to loops, and a loop with no other loop on its inner side has its
two ends consecutive in the anticlockwise order at $p$. Their labels
are mutually inverse, so deleting such a loop does not change the
conjugacy class of $\rd(p)$. Deleting loops in this way one after another, we are left
with the product of the labels of the dangling ends in their
anticlockwise order at $p$, which is their order around the disc.
So the boundary reading is conjugate to $\rd(p)$.

Let $k\ge2$. As the gadget is connected, some edge joins two
distinct vertices $p$ and $p'$. Contract it. The new vertex $p''$
meets, in anticlockwise order, the ends at $p$ other than that of
the contracted edge, beginning with the one that follows it, and
then the ends at $p'$ other than that of the contracted edge,
beginning with the one that follows it. If $h$ is the label of the
contracted edge at $p$, and $g$ and $g'$ are the products of the
labels of these two sequences, then $\rd(p)=hg$ and
$\rd(p')=\inv{h}g'$, so that
\[
\rd(p'')=gg'=\inv{h}\,\rd(p)\,h\cdot\rd(p').
\]
The contracted gadget is connected, has $k-1$ vertices, and has the
same dangling edges with the same labels in the same order. By the
induction hypothesis its boundary reading is conjugate to a product
of conjugates of the readings of its vertices, and substituting the
displayed expression for the conjugate of $\rd(p'')$ that occurs in
it gives the claim.
\end{proof}

Lemma~\ref{lemm:pictures} is one half of van Kampen's lemma, in the
dual form in which the relators are drawn as discs and not as faces
(see \cite[Ch.~V, Theorem~1.1 and Lemma~1.2]{LS77} for the lemma and
\cite{Rou79,BP93} for pictures). We have included a proof because
its precise form matters. It is worth stating exactly what the lemma
means. It gives a necessary condition only; and it is
\emph{oriented}: each vertex contributes one conjugate of its own
reading, taken anticlockwise, and none of the inverse of its
reading. The order in which the conjugates are taken, on the other
hand, is of no consequence: as $xy=y\cdot\inv{y}xy$, a product of
conjugates of given elements can be rearranged into any order, at
the cost of changing the conjugating elements.

The lemma applies to networks through the following observation,
which needs no proof.

\begin{obse}[networks are labelled gadgets]\label{obse:labelled}
Let $\Omega$ be a gadget over a signature set with a lettering in
$\lettergp$, and let $\lambda$ be a supported configuration of
$\Omega$. Label the constraint end of each edge by the degree of the
letter that $\lambda$ assigns to the edge, and its structural end by
the inverse of that degree.
Then $\Omega$ becomes a $\lettergp$-labelled gadget, in which the
reading of each vertex is the element read by a configuration of
its tensor.
\end{obse}

\subsection{Caps}\label{subsec:caps}

For the converse direction we need the letters to come with the
information of which letter may face which across a wire. An
\emph{alphabet with duality} is a finite set $\alphabet_{0}$ with an
involution $\ell\mapsto\dual{\ell}$, which may have fixed points.
The \emph{inverse} of a word $v=\ell_{1}\dotsm\ell_{n}$ over
$\alphabet_{0}$ is the word
$\inv{v}\coloneqq\dual{\ell_{n}}\dotsm\dual{\ell_{1}}$. For a finite
set $R$ of nonempty words over $\alphabet_{0}$ we consider the
group
\[
\lettergp_{0}\coloneqq\bigl\langle\alphabet_{0}\bigm|
\ell\dual{\ell}\ (\ell\in\alphabet_{0}),\ R\bigr\rangle,
\]
in which $\dual{\ell}$ is the inverse of $\ell$, the inverse of a
word represents the inverse element, and every element is
represented by a word over $\alphabet_{0}$, without formal
inverses.

A \emph{picture} over $(\alphabet_{0},R)$ is a plane multigraph in
which loops are permitted, with one distinguished vertex, the
\emph{hub}, which has a marked corner, and in which every end of an
edge carries a letter of $\alphabet_{0}$, such that the two ends of
each edge carry mutually dual letters, and every vertex other than
the hub reads, anticlockwise from one of its ends, a word of $R$ or
the inverse of a word of $R$. The word that the hub reads,
anticlockwise from its marked corner, is the \emph{hub word} of the
picture.

\begin{lemm}[caps]\label{lemm:caps}
Let $v$ be a word over $\alphabet_{0}$ with $v=1$ in
$\lettergp_{0}$. Then there is a picture over $(\alphabet_{0},R)$
with hub word $v$.
\end{lemm}

\begin{figure}[htbp]
\centering
\begin{tikzpicture}[
  hub/.style={circle,fill=black,inner sep=1.8pt},
  vtx/.style={circle,draw,thick,minimum size=3.6mm,inner sep=0pt},
  lab/.style={font=\small},
  let/.style={font=\scriptsize}]
  \begin{scope}
    \foreach \ang in {205,250,290,335}{
      \draw[gray] (0,0) -- (\ang:0.55);}
    \draw (0,0) .. controls (60:1.5) and (120:1.5) .. (0,0);
    \node[hub] at (0,0) {};
    \node[let] at (48:0.62) {$\ell$};
    \node[let] at (132:0.66) {$\dual{\ell}$};
    \node[lab] at (0,-1.15) {insertion of $\ell\dual{\ell}$};
  \end{scope}
  \begin{scope}[shift={(3.5,0)}]
    \foreach \ang in {205,250,290,335}{
      \draw[gray] (0,0) -- (\ang:0.55);}
    \node[vtx] (q1) at (0.95,1.35) {};
    \node[vtx] (p1) at (-0.95,1.35) {};
    \draw (0,0) -- (q1);
    \draw (0,0) -- (p1);
    \node[hub] at (0,0) {};
    \node[let] at (38:0.62) {$\ell$};
    \node[let] at (142:0.66) {$\dual{\ell}$};
    \node[let] at (0.50,1.22) {$\dual{\ell}$};
    \node[let] at (-0.52,1.22) {$\ell$};
    \node[lab] at (1.75,-1.15) {deletion of $\ell\dual{\ell}$};
    \draw[->,gray] (1.35,0.5) -- (2.15,0.5);
  \end{scope}
  \begin{scope}[shift={(7.0,0)}]
    \foreach \ang in {205,250,290,335}{
      \draw[gray] (0,0) -- (\ang:0.55);}
    \node[vtx] (q2) at (0.95,1.35) {};
    \node[vtx] (p2) at (-0.95,1.35) {};
    \draw (q2) .. controls (0.35,0.45) and (-0.35,0.45) .. (p2);
    \node[hub] at (0,0) {};
    \node[let] at (0.50,1.22) {$\dual{\ell}$};
    \node[let] at (-0.52,1.22) {$\ell$};
  \end{scope}
  \begin{scope}[shift={(10.5,0)}]
    \foreach \ang in {205,250,290,335}{
      \draw[gray] (0,0) -- (\ang:0.55);}
    \node[vtx] (r) at (0,1.5) {};
    \draw (0,0) -- (r);
    \draw (0,0) to[out=30,in=-30,looseness=1.5] (r);
    \draw (0,0) to[out=150,in=210,looseness=1.5] (r);
    \node[hub] at (0,0) {};
    \node[let] at (0.60,0.20) {$\ell_{1}$};
    \node[let] at (0.19,0.42) {$\ell_{2}$};
    \node[let] at (-0.62,0.20) {$\ell_{3}$};
    \node[let] at (0.66,1.32) {$\dual{\ell_{1}}$};
    \node[let] at (0.21,1.05) {$\dual{\ell_{2}}$};
    \node[let] at (-0.66,1.32) {$\dual{\ell_{3}}$};
    \node[lab] at (0,-1.15) {insertion of $\ell_{1}\ell_{2}\ell_{3}$};
  \end{scope}
\end{tikzpicture}
\caption{The three moves in the proof of Lemma~\ref{lemm:caps}.}
\label{fig:moves}
\end{figure}
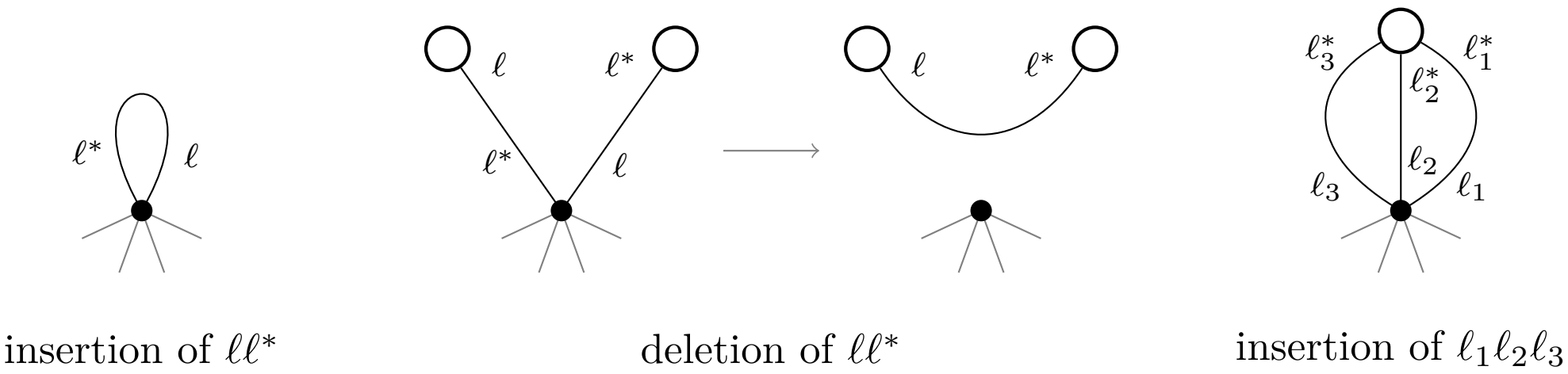

\begin{proof}
Two words over $\alphabet_{0}$ represent the same element of
$\lettergp_{0}$ if and only if one is obtained from the other by
finitely many insertions and deletions of factors $\ell\dual{\ell}$,
for $\ell\in\alphabet_{0}$, and $r$, for $r\in R$: the monoid so
presented is a group, since $\dual{\ell}$ is a two-sided inverse of
$\ell$, and its relations are those of $\lettergp_{0}$. The deletion
of a factor $r$ may be replaced by the insertion of $\inv{r}$
directly after it, followed by the deletion of $\lvert r\rvert$
factors of the form $\ell\dual{\ell}$. Thus $v$ is obtained from the
empty word by moves of three kinds. The hub alone is a picture,
whose hub word is empty, and it suffices to show that the set of hub
words of pictures is closed under these moves. They are shown in
Figure~\ref{fig:moves}, in which the hub is drawn filled, with grey
stubs for its other ends.

\emph{Insertion of $\ell\dual{\ell}$.} Add a loop at the hub, drawn
in a small neighbourhood of the hub at the place in question, with
the letters $\ell$ and $\dual{\ell}$ at its ends in this
anticlockwise order.

\emph{Deletion of a factor $\ell\dual{\ell}$.} The two ends
concerned are consecutive at the hub. If they are the ends of one
loop, delete the loop. Otherwise they belong to two edges, whose
other ends carry $\dual{\ell}$ and $\ell$ respectively. Detach the two
ends concerned from the hub and join the two edges there into a
single edge, which runs
along the first, round the corner of the hub between the two ends,
and along the second. It crosses nothing, and its ends carry
mutually dual letters.

\emph{Insertion of a word $\ell_{1}\dotsm\ell_{j}$ of $R$, or of the
inverse of one.} Add $j$ new ends at the hub at the place in
question, carrying $\ell_{1},\dotsc,\ell_{j}$ in anticlockwise
order, a new vertex in the face at that place, and $j$ edges from
the new ends to the new vertex, whose ends there carry
$\dual{\ell_{1}},\dotsc,\dual{\ell_{j}}$. Around the new vertex
these ends occur in the anticlockwise order
$\dual{\ell_{j}},\dotsc,\dual{\ell_{1}}$, so it reads the inverse of
the
inserted word, which is again a word of $R$ or the inverse of one.
\end{proof}

Lemma~\ref{lemm:caps} is the other half of van Kampen's lemma. Note
the last step of the proof: to insert a relator at the hub one
needs a vertex reading its inverse. This is why the signature sets below
contain the tiles of the inverses of their relators along with the
tiles of the relators, and it is the only purpose that the former
serve.

Pictures become gadgets once the framework says what an edge of a
picture is. Suppose that the signature set has a lettering, that its
structural side contains a symmetric binary tensor $\beta$, which we
call \emph{the wire}, and that $\alphabet_{0}$ is a subset of the
alphabet with an involution such that
\begin{equation}\label{eq:wire}
\beta(\ell,\dual{\ell})\neq0\qquad
\text{for every }\ell\in\alphabet_{0}.
\end{equation}
To avoid confusion with the informal descriptions of Sections
\ref{sec:intro} and~\ref{sec:networks}, in which a wire was any edge
of a network, from this point on a wire is always such a tensor.
Given a picture over $(\alphabet_{0},R)$, replace every vertex other
than the hub by the tile of the word that it reads, subdivide every
edge by a structural vertex carrying $\beta$, and remove the hub,
leaving its edges dangling. The result is a gadget over the tiles of
$R$ and of the inverses of the words of $R$, with the wire as its
only structural tensor, each of whose legs hangs from a copy of the
wire; its disc is the complement, on the sphere, of a small disc
around the hub. We call it a \emph{cap} of the hub word. A cap need
not be connected, since the moves in the proof of
Lemma~\ref{lemm:caps} may detach part of a picture from the hub.
Figure~\ref{fig:switch} showed a cap in place on a tensor
$\tile{v}\otimes F'$, with the legs of $F'$ leaving at the marked
corner of the hub; this is the situation of the next lemma.

\begin{lemm}[capping]\label{lemm:capping}
Let $v$ be a nonempty word over $\alphabet_{0}$ that has a cap, and
let $F=\tile{v}\otimes F'$, where $F'$ is a tensor on further legs.
Put a copy of $F$ in the place of the hub, joining the legs of its
factor $\tile{v}$ to the legs of the cap in the cyclic order in
which the hub met them, and let the legs of $F'$ dangle: they leave
the copy at the marked corner of the hub, and the drawing is taken
with the face at that corner as its outer face. The value of the
resulting gadget is a nonzero scalar multiple of $F'$.
\end{lemm}

\begin{proof}
In the expansion \eqref{eq:expansion} of the gadget, the tiles and
the factor $\tile{v}$ fix the letters on all edges other than those
at the legs of $F'$, in every component, and these are the letters
of the picture. Each
copy of the wire therefore meets two edges carrying mutually dual
letters of $\alphabet_{0}$ and contributes a nonzero factor, by
\eqref{eq:wire}. So the value is the product of these factors and of
the scalars of the tiles, times $F'$.
\end{proof}

In the first family the wire pairs each generator with its formal
inverse; in planar Holant and planar \#CSP it is the binary
equality, and the involution is the duality that the standard
bilinear form induces on the letters in use. Bipartite planar Holant
on two values has no wire, and there the edges of a picture will be
the edges of the network itself (Section~\ref{subsec:boolean}).

\section{The switch}\label{sec:switch}

This section contains the two halves of the mechanism. A tensor all
of whose configurations read elements of large value under a
quasimorphism can occur in no closed network of nonzero value, and
only boundedly often in a gadget (Lemma~\ref{lemm:switch}); this
makes the problem easy and the type finite. A particular tensor, the
loop tensor, makes a problem $\sharpP$-hard by itself and has infinite
type (Section~\ref{subsec:payload}). In our families the designated tensor, the \emph{switch}, is a tile
tensored with the loop tensor or with a variant of it, and the
families of the following sections differ only in the alphabet in
which the tile is written. The first half of the mechanism applies
to the switch when the word of its tile is not trivial, and the
second when it is; we call the tensor a switch in either case.

\subsection{Positivity and the switch lemma}\label{subsec:switchlemma}

Throughout this subsection and the next we fix a signature set
$(\cF\mid\cS)$ with a lettering in a group $\lettergp$, and a tensor
$F\in\cF$. The lemma of this subsection has two hypotheses.
\begin{itemize}
\item[(S1)] Every tensor of $\cF$ other than $F$, and every tensor
  of $\cS$, reads trivially.
\item[(S2)] There are a homogeneous quasimorphism $\qm$ on
  $\lettergp$, with defect $D$, and a real number $\mu>D$ such that
  $\qm(g)\ge\mu$ for every element $g$ read by a configuration of
  $F$.
\end{itemize}
We call (S2) \emph{positivity}, and we call the signature set with $F$
removed the \emph{background}. In the first family both hypotheses
will hold for the switch when the word of its tile is not trivial;
when it is, positivity fails, the switch then reading the identity.
Some of the later families need the lemma in a more general form,
which is given in Section~\ref{subsec:finiteindex}.

\begin{lemm}[the switch lemma]\label{lemm:switch}
Let $F$ satisfy (S1) and (S2), and put
$C\coloneqq D+\max_{\ell\in\alphabet}\lvert\qm(\deg\ell)\rvert$.
\begin{enumerate}
\item Every closed network containing a copy of $F$ has value $0$.
\item A connected gadget with $n\ge1$ legs and nonzero value
  contains at most $Cn/(\mu-D)$ copies of $F$.
\end{enumerate}
\end{lemm}

\begin{proof}
Let $\Omega$ be a connected gadget with $n\ge0$ legs and nonzero
value which contains $k\ge1$ copies of $F$. It has a supported
configuration, and Observation~\ref{obse:labelled} makes it a
$\lettergp$-labelled gadget in which, by (S1), every vertex other
than the copies of $F$ reads $1$, while by (S2) the copies of $F$
read elements on which $\qm$ is at least $\mu$. By
Lemma~\ref{lemm:pictures}, the boundary reading $b$ is conjugate to
a product of $k$ conjugates of these elements, the conjugates of $1$
dropping out, and by Lemma~\ref{lemm:classfn}(1) and~(2),
\[
\qm(b)\ge k\mu-(k-1)D=k(\mu-D)+D>0.
\]
If $n=0$ then $b=1$ and $\qm(b)=0$, a contradiction. Hence a
connected closed network containing $F$ has value $0$, and (1)
follows, because the value of a network is the product of the values
of its components. If $n\ge1$ then $b$ is a product of $n$ degrees of
letters and inverses of such, so
$\qm(b)\le n\max_{\ell}\lvert\qm(\deg\ell)\rvert+(n-1)D=Cn-D$ by
Lemma~\ref{lemm:classfn}(3). Comparing the two bounds gives
$k(\mu-D)\le Cn-2D\le Cn$, which is (2).
\end{proof}

We say that a tensor of a signature set \emph{vanishes} if every
closed network containing a copy of it has value $0$; part~(1) of
the lemma says that $F$ vanishes.

Two features of the argument should be noted. First, the numerical
values of the tensors played no part beyond the existence of a
supported configuration; the lemma is a statement about supports.
Secondly, the argument used the orientation of
Lemma~\ref{lemm:pictures}: every copy of $F$ contributed an element
of value at least $\mu$, and none the inverse of such an element.
The orientation is essential. In planar Holant or planar \#CSP, if a
signature set contains, with a nonzero tensor $F$, the complex
conjugate of the reflection of $F$, then joining the two leg to leg
gives a closed network of value $\sum_{x}\lvert F(x)\rvert^{2}>0$;
so $F$ does not vanish, and the hypotheses of the lemma hold for it
in no lettering. Closure under reflection
alone is compatible with the lemma, as we shall see in
Section~\ref{subsec:reflection}.

The example of Section~\ref{subsec:example} is an instance of the
lemma, in a boundary case. With the letters of
Section~\ref{subsec:csp}, the tensor $F_{m}$ is a tile that reads
$(us)^{m}$ in the modular group
$\cyc{2}*\cyc{3}\cong\mathrm{PSL}_{2}(\mathbb{Z})$, the free
product of the groups generated by $u$ and by $s$. On that group,
count the syllables of the normal form of an element that are equal
to $s$, minus those that are equal to $\inv{s}$. This count is an
antisymmetric quasimorphism with defect at most $3$, so its
homogenisation has defect at most $6$, and the homogenisation takes
the value $1$ on $us$ (Lemma~\ref{lemm:sylcountthree}).

The proof of part~(1) gives a little more than was stated. If the
identity is a product of $k\ge1$ conjugates of elements on which
$\qm$ is at least $\mu>0$, then $k\ge2$, and the product of the first
$k-1$ of them is the inverse of the last; so
$(k-1)\mu-(k-2)D\le-\mu$ by Lemma~\ref{lemm:classfn}, that is,
\[
k\mu\le(k-2)D.
\]
As $\mu>0$, this cannot hold when $\mu\ge D$; so part~(1) requires
no more than $\mu>0$ and $\mu\ge D$. With $D=6$ and $\mu=m$ it
reads $m\le6-12/k$, which is the inequality that Euler's formula gave
in Observation~\ref{obse:platonic}. So every closed network of copies
of $F_{m}$ has value $0$ when $m\ge6$, and for $m\le5$ one of nonzero
value has at least $12/(6-m)$ copies. Part~(2)
requires $\mu>D$, and at $m=6$ its conclusion fails: the finite
patches of the tessellation of the plane by triangles, six at each
vertex, are gadgets of nonzero value in which the number of copies of
$F_{6}$ grows quadratically in the number of legs: the patch that
consists of the vertices at distance at most $r$ from a given one,
with the edges and the triangles that join them, has $1+3r(r+1)$
copies and $30r+12$ legs.

The count and the inequality have a place in the theory of the
modular group and of stable commutator length, which we now
describe; the reader interested only in the counting problems may
skip the rest of this subsection. The displayed inequality is the
one by which Ito, Motegi and
Teragaito bound the stable commutator length of a generalised
torsion element \cite[Theorem~2.4]{IMT19}. On the hyperbolic
elements of $\mathrm{PSL}_{2}(\mathbb{Z})$ the homogenised count is
the Rademacher function, in the description of Ghys
\cite[\S3.5]{Ghy07}. Its defect is exactly $6$: were it smaller,
part~(2) of the lemma would apply at $m=6$. More directly, in the
modular group,
\[
\bigl[u\inv{s}us,\ usu\inv{s}\bigr]
=(u\inv{s})\,(us)^{6}\,\inv{(u\inv{s})},
\]
where $[g,h]=g\,h\,\inv{g}\,\inv{h}$, as one sees by writing out the
left side and using $s^{-2}=s$; and a homogeneous quasimorphism
$\qm$ with defect $D$ is at most $D$ in absolute value on a
commutator, because
$\qm(g\,h\,\inv{g}\cdot\inv{h})$ differs by at most $D$ from
$\qm(g\,h\,\inv{g})+\qm(\inv{h})=0$. The homogenised count, which
takes the value $6$ on $(us)^{6}$, therefore has defect at least
$6$. That homogenisation exactly doubles the defect of such a count
was proved by Rolli \cite[Theorem~14]{Rol13}, to whose split
quasimorphisms we come in Section~\ref{subsec:sylcount}. By Bavard
duality, the count and the identity together say that the stable
commutator length of $us$ is $\tfrac1{12}$; Clay, Forester and
Louwsma record this value \cite[\S6]{CFL16}, as showing that the
bound $6$ for the defect of their counting quasimorphisms on trees
cannot be lowered.

\subsection{The easy side}\label{subsec:easy}

The switch lemma makes the problem of a signature set easy as soon
as its background is easy, and it is so when the constraints of the
background are tiles. The two lemmas of this subsection use only the
conclusions of the switch lemma, not its hypotheses, and we state
them accordingly, for in Section~\ref{sec:families} the same conclusions
will be reached under other hypotheses. We say that a set $\cF_{1}$
of constraint tensors of the signature set is \emph{inert} if
\begin{itemize}
\item[(I1)] every closed network containing a copy of a tensor of
  $\cF_{1}$ has value $0$, and
\item[(I2)] there is a constant $C_{0}$ such that every connected
  gadget with $n\ge1$ legs and nonzero value contains at most
  $C_{0}n$ copies of tensors of $\cF_{1}$;
\end{itemize}
and we say that a tensor is inert if the set consisting of it alone
is. By Lemma~\ref{lemm:switch}, the tensor $F$ is inert if (S1)
and (S2) hold.

\begin{lemm}[tractability]\label{lemm:easy}
Let $\cF_{1}$ be an inert set of constraint tensors, and suppose
that every tensor of $\cF$ outside $\cF_{1}$ is a tile. Then the
problem of the signature set is computable in polynomial time.
\end{lemm}

\begin{proof}
A network containing a copy of a tensor of $\cF_{1}$ has value $0$,
by (I1). In any other network every constraint
vertex carries a tile, so \eqref{eq:expansion} has a single term,
which is the product of the scalars of the tiles and of the values
of the structural tensors on the letters that the tiles place
around them. Each such value is a sum of at most $q^{k}$ products
for a structural tensor of arity $k$ in a finite $\cS$, and a sum of
$q$ products for an equality of any arity. All these numbers lie in
the number field generated by the entries of the tensors and the
coordinates of the letters, which is fixed with the signature set
and the lettering, and their bit lengths are at most a constant
times the size of the network.
\end{proof}

For finite type we need a mild condition on the structural side.
We say that $\cS$ is \emph{tame} for the lettering if, for every
$j\ge1$, the multilinear forms in $j$ arguments obtained from the
tensors of $\cS$ by substituting letters for all but $j$ of their
arguments form a finite set up to scalar multiples. A finite set
$\cS$ is tame; the set $\EQ$ will be seen to be tame for the
letterings that we use (Lemma~\ref{lemm:fourier}).

\begin{lemm}[finite type]\label{lemm:finitetype}
Let $\cF_{1}$ be an inert set of constraint tensors, and suppose
that every tensor of $\cF$ outside $\cF_{1}$ is a tile and that
$\cS$ is tame for the lettering. Then the signature set has finite
type.
\end{lemm}

\begin{proof}
Let $\Omega$ be a gadget with $n\ge1$ legs and nonzero value. Its
closed components contain no copy of a tensor of $\cF_{1}$, by (I1),
and contribute nonzero scalars. A component with $n'\ge1$ legs
contains at most $C_{0}n'$ such copies, by (I2), so $\Omega$
contains at most $k_{0}\coloneqq C_{0}n$ of them in all.
Let $n_{0}$ be the largest arity of a tensor of $\cF_{1}$, or $0$ if
$\cF_{1}$ is empty. Call an edge \emph{pinned} if its constraint end
is a leg of a copy of a tensor outside $\cF_{1}$, which is a tile;
in every supported configuration a pinned edge carries the letter
that the tile dictates. The edges that are not pinned are the edges at
the copies of tensors of $\cF_{1}$, at most $n_{0}k_{0}$ in number,
and the dangling edges at structural vertices, at most $n$. Call a
structural vertex \emph{free} if it meets an edge that is not
pinned; there are at most $n_{0}k_{0}+n$ free vertices, each meeting
at most $n_{0}k_{0}+n$ such edges. By \eqref{eq:expansion}, the
value of $\Omega$ is a scalar multiple of the contraction of the
following tensors: the copies of the tensors of $\cF_{1}$; for each
free vertex, the form
obtained from its tensor by substituting the dictated letters for
the arguments at its pinned edges; and the letters dictated at the
pinned dangling edges. By tameness these forms lie in a finite set
up to scalars, and the number of tensors contracted is bounded in
terms of $n$. Hence the values of the gadgets with $n$ legs lie in a
finite set up to scalars.
\end{proof}

\subsection{The payload}\label{subsec:payload}

We now turn to the tensor that a switch locks away. It must make a
hard problem without help from other tensors, and it must read
trivially in every lettering we shall use; the second requirement is
met by building it from the wire itself.

Let $\beta$ be a symmetric binary tensor on $\dom{q}$ whose matrix
is invertible, and let $\beta^{\sharp}$ be the binary tensor whose
matrix is the inverse. The \emph{loop tensor} of $\beta$ is the
tensor of arity four
\[
\payload_{\beta}(x_{1},x_{2},x_{3},x_{4})\coloneqq
\beta^{\sharp}(x_{1},x_{2})\,\beta^{\sharp}(x_{3},x_{4})
+\beta^{\sharp}(x_{1},x_{4})\,\beta^{\sharp}(x_{2},x_{3}),
\]
the sum of the two ways of joining four cyclically ordered legs in
pairs without crossing. It is invariant under rotation of its legs.
When $\beta$ is the binary equality we write simply $\payload$, so
that
$\payload(x_{1},x_{2},x_{3},x_{4})
=[x_{1}=x_{2}][x_{3}=x_{4}]+[x_{1}=x_{4}][x_{2}=x_{3}]$.

\begin{figure}[htbp]
\centering
\begin{tikzpicture}[
  con/.style={circle,fill,inner sep=2pt},
  str/.style={circle,draw,fill=white,inner sep=1.5pt},
  hvert/.style={circle,draw=gray,fill=gray!30,inner sep=1.8pt}]
  \begin{scope}
    \node[con] (v) at (0,0) {};
    \foreach \ang in {45,135,225,315}{\draw (v) -- (\ang:0.75);}
    \node at (1.15,0) {$=$};
    \begin{scope}[shift={(2.2,0)}]
      \draw (135:0.75) to[out=-45,in=45] (225:0.75);
      \draw (45:0.75) to[out=225,in=135] (315:0.75);
    \end{scope}
    \node at (3.25,0) {$+$};
    \begin{scope}[shift={(4.3,0)}]
      \draw (135:0.75) to[out=-45,in=225] (45:0.75);
      \draw (225:0.75) to[out=45,in=135] (315:0.75);
    \end{scope}
  \end{scope}
  \begin{scope}[shift={(8.3,-0.25)}]
    \coordinate (A) at (90:1.5);
    \coordinate (B) at (210:1.5);
    \coordinate (C) at (330:1.5);
    \draw[gray,dashed] (A) -- (B) -- (C) -- cycle;
    \foreach \p in {A,B,C}{\node[hvert] at (\p) {};}
    \node[con] (mAB) at (150:0.75) {};
    \node[con] (mBC) at (270:0.75) {};
    \node[con] (mCA) at (30:0.75) {};
    \draw (mAB) -- node[str,pos=0.5] {} (mBC);
    \draw (mBC) -- node[str,pos=0.5] {} (mCA);
    \draw (mCA) -- node[str,pos=0.5] {} (mAB);
    \draw (mAB) to[out=120,in=180] (90:2.05) to[out=0,in=60] (mCA);
    \draw (mBC) to[out=240,in=300] (210:2.05) to[out=120,in=180] (mAB);
    \draw (mCA) to[out=0,in=60] (330:2.05) to[out=240,in=300] (mBC);
    \foreach \ang in {90,210,330}{\node[str] at (\ang:2.05) {};}
    \node[gray,font=\small] at (0,-0.05) {$H$};
  \end{scope}
\end{tikzpicture}
\caption{The loop tensor, and the network $\Omega_{H}$ on the medial
graph of a triangle.}
\label{fig:medial}
\end{figure}
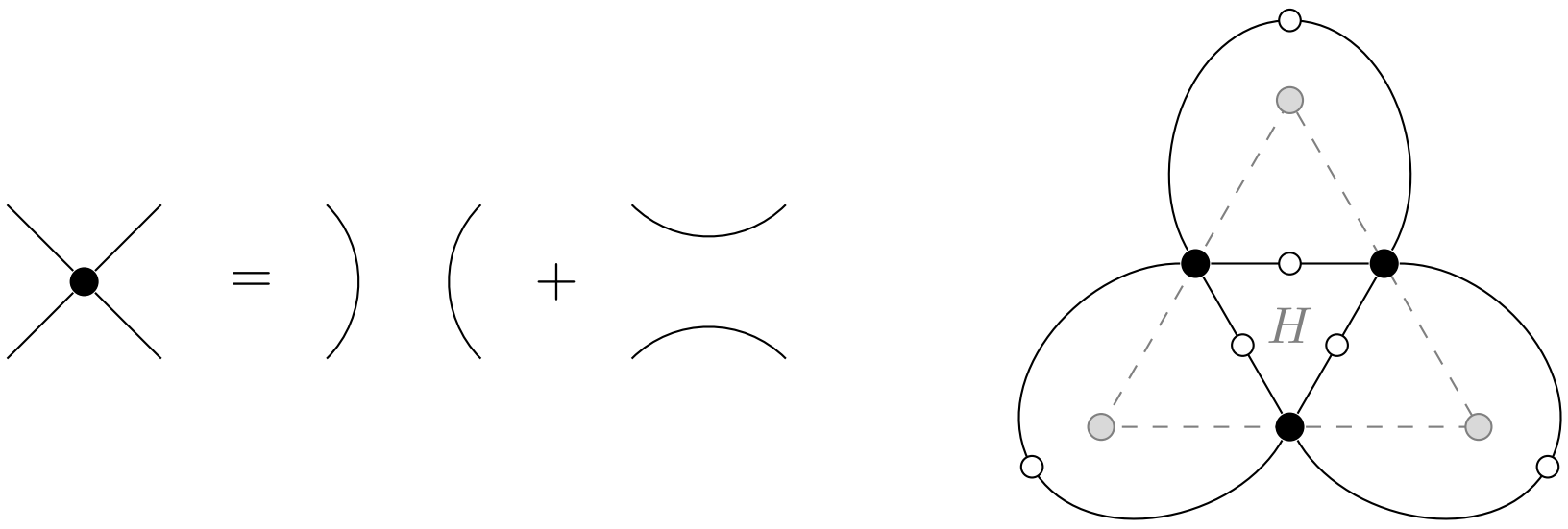

Recall the Tutte polynomial of a graph $H$ with edge set $E(H)$ and
$\lvert H\rvert$ vertices,
\[
\tutte{H}{x}{y}\coloneqq\sum_{A\subseteq E(H)}
(x-1)^{\comp(A)-\comp(E(H))}\,(y-1)^{\comp(A)+\lvert A\rvert
-\lvert H\rvert},
\]
where $\comp(A)$ is the number of connected components of the
subgraph with all the vertices of $H$ and the edges of $A$. Let $H$
be a connected plane graph with at least one
edge. Its \emph{medial graph} has a vertex on each edge of $H$ and,
for each corner of each face of $H$, an edge joining the vertices on
the two edges of $H$ that bound the corner; it is a $4$-regular
plane graph. Let $\Omega_{H}$ be the network over
$(\{\payload_{\beta}\}\mid\{\beta\})$ with a copy of
$\payload_{\beta}$ at each vertex of the medial graph and a copy of
$\beta$ on each of its edges (Figure~\ref{fig:medial}).

The value of this network is the subject of an identity of Martin
\cite[Chapter~III]{Mar77} on the partitions of the edges of the medial
graph into circuits; see Moore and Russell \cite[eq.~(11)]{MoR10}, who
combine it with Vertigan's theorem, as we shall, to show that a
contraction of tensors along a graph is $\sharpP$-hard to compute. We
include the short proof, for an arbitrary wire $\beta$.

\begin{lemm}[the loop expansion]\label{lemm:loops}
For a connected plane graph $H$ with at least one edge,
\[
\val(\Omega_{H})=q\cdot\tutte{H}{q+1}{q+1}.
\]
\end{lemm}

\begin{proof}
Expand each copy of $\payload_{\beta}$ into its two terms. A choice
of a term at every vertex of the medial graph replaces that vertex
by two strands, and so resolves the medial graph into disjoint
closed curves. Along a closed curve copies of $\beta^{\sharp}$ and
of $\beta$ alternate, and since their matrices are mutually inverse
the contraction around the curve is the trace of the identity,
namely $q$. So the value is the sum, over the $2^{\lvert
E(H)\rvert}$ choices, of $q$ to the number of closed curves. At the
vertex of the medial graph on an edge of $H$, one of the two terms
joins the legs in pairs along that edge and the other across it;
let $A$ be the set of edges at which the first is chosen. The closed
curves are then the boundary curves of a thin neighbourhood of the
plane graph with all the vertices of $H$ and the edges of $A$. A
connected plane graph with $j$ vertices and $i$ edges has $i-j+2$
faces, and its neighbourhood has as many boundary curves; summing
over the components of that graph gives
\[
\bc(A)\coloneqq2\,\comp(A)+\lvert A\rvert-\lvert H\rvert
\]
closed curves. Hence $\val(\Omega_{H})=\sum_{A}q^{\bc(A)}$, which is
$q\cdot\tutte{H}{q+1}{q+1}$ by the definition of the Tutte
polynomial, as $\comp(E(H))=1$.
\end{proof}

\begin{theo}[Vertigan {\cite[Theorem~5.1]{Ver05}}]\label{theo:vertigan}
For every integer $d\ge2$, the evaluation of
$\tutte{H}{d+1}{d+1}$ for connected planar graphs $H$ is
$\sharpP$-hard.
\end{theo}

Vertigan's theorem states that the evaluation of the Tutte
polynomial of planar graphs at a fixed algebraic point $(x,y)$ is
$\sharpP$-hard unless $(x-1)(y-1)\in\{1,2\}$ or $(x,y)$ is one of
the four points $(1,1)$, $(-1,-1)$, $(\omega,\omega^{2})$ and
$(\omega^{2},\omega)$, none of which has the form $(d+1,d+1)$ with
$d\ge2$; and the Tutte polynomial is multiplicative over connected
components, so the restriction to connected graphs costs nothing.

\begin{coro}[hardness and infinite type]\label{coro:hard}
Let $q\ge2$, and let $(\cF\mid\cS)$ be a signature set with
$\beta\in\cS$ which has a gadget with four legs, hanging from
constraint vertices, whose value is a nonzero multiple of
$\payload_{\beta}$. Then some closed network containing a copy of
the gadget has nonzero value, the problem of the signature set is
$\sharpP$-hard, and the signature set has infinite type.
\end{coro}

\begin{proof}
Let the gadget have value $\gamma\,\payload_{\beta}$ with
$\gamma\neq0$. For a
connected plane graph $H$ with at least one edge, replacing each
copy of $\payload_{\beta}$ in $\Omega_{H}$ by the gadget gives a
network over the signature set, of size linear in that of $H$, whose value
is $\gamma^{\lvert E(H)\rvert}q\cdot\tutte{H}{q+1}{q+1}$ by
Lemma~\ref{lemm:loops}. This value is not zero, since every term of
the sum defining the Tutte polynomial is positive at the point
$(q+1,q+1)$. And the evaluation of $\tutte{H}{q+1}{q+1}$ reduces to
the problem of the signature set, so Theorem~\ref{theo:vertigan}
applies.

For infinite type, regard a tensor of arity four as having its
first two legs on the left and its last two on the right, and for
two such tensors $F$ and $F'$ let $F\circ F'$ be the value of the
gadget in which the right legs of $F$ are joined by two copies of
$\beta$ to the left legs of $F'$, the fourth leg of $F$ to the first
of $F'$ and the third to the second. Write
$\payload'_{\beta}(x_{1},\dotsc,x_{4})\coloneqq
\beta^{\sharp}(x_{1},x_{4})\beta^{\sharp}(x_{2},x_{3})$ and
$\payload''_{\beta}(x_{1},\dotsc,x_{4})\coloneqq
\beta^{\sharp}(x_{1},x_{2})\beta^{\sharp}(x_{3},x_{4})$ for the two
terms of $\payload_{\beta}=\payload'_{\beta}+\payload''_{\beta}$.
Then $\payload'_{\beta}\circ F=F=F\circ\payload'_{\beta}$ and
$\payload''_{\beta}\circ\payload''_{\beta}=q\,\payload''_{\beta}$,
the latter because a closed curve is formed, and so the $k$-fold
composite of $\payload_{\beta}$ with itself is
\[
\payload'_{\beta}+\frac{(q+1)^{k}-1}{q}\,\payload''_{\beta}.
\]
As $q\ge2$, the tensors $\payload'_{\beta}$ and $\payload''_{\beta}$
are linearly independent, and the coefficients are pairwise
distinct, so these composites are pairwise non-proportional.
Chaining $k$ copies of the gadget realises $\gamma^{k}$ times the
$k$-fold composite, for every $k\ge1$.
\end{proof}

We close this section with the remark that lets the loop tensor
serve as a payload: it reads trivially as soon as the letters that
the wire pairs have mutually inverse degrees.

\begin{obse}[the loop tensor reads trivially]\label{obse:loopreads}
Let a lettering be given, and suppose that $\beta^{\sharp}$, as an
element of $V\otimes V$, is a linear combination of tensors
$\ell\otimes\ell'$ in which $\ell$ and $\ell'$ are letters with
$\deg\ell\,\deg\ell'=1$. Then $\payload_{\beta}$ reads trivially.
\end{obse}

\begin{proof}
Expanding the two factors $\beta^{\sharp}$ of each term of
$\payload_{\beta}$ shows that a configuration of $\payload_{\beta}$
is of the form $(\ell_{1},\ell'_{1},\ell_{2},\ell'_{2})$ or
$(\ell_{1},\ell_{2},\ell'_{2},\ell'_{1})$, where
$\deg\ell_{i}\,\deg\ell'_{i}=1$ for both $i$; in either case it
reads $1$.
\end{proof}

\section{A first family}\label{sec:first}

In this section we carry out the construction in its most
transparent form, with one letter for each generator of a group and
one for its inverse. The purpose is twofold: to give a complete
proof that, unless $\FP=\sharpP$, tractability is undecidable on a
fixed domain, using
nothing beyond the lemmas of Sections \ref{sec:tiles}
and~\ref{sec:switch} and the two quoted theorems; and to deduce
Theorem~B from the properties of a family, in a form that applies
unchanged to the families of Section~\ref{sec:families}.

For the remainder of the paper,
$\basegp=\langle g_{1},\dotsc,g_{m}\mid R\rangle$ is a finitely
presented group whose set of trivial words is
$\Sigma^{0}_{1}$-complete (Theorem~\ref{theo:novikovboone}), and
$\freeext\coloneqq\basegp*\langle a\rangle$ is its free product with
an infinite cyclic group, generated by $g_{1},\dotsc,g_{m}$ and $a$.

\subsection{The syllable count}\label{subsec:sylcount}

The function we need counts the powers of $a$ that occur in an
element of $\freeext$, with their signs and without regard to their
sizes. Precisely, for $g\in\freeext$ let
$\sylcount(g)$ be the number of syllables of the normal form of $g$
that are positive powers of $a$, minus the number that are negative
powers of $a$; the syllables in $\basegp$ contribute nothing. For
example $\sylcount(a)=\sylcount(a^{2})=1$, so $\sylcount$ is not a
homomorphism.

\begin{lemm}[the syllable count]\label{lemm:sylcount}
The function $\sylcount$ is an antisymmetric quasimorphism on
$\freeext$ with defect at most $1$.
\end{lemm}

\begin{proof}
Inverting an element reverses its normal form and inverts its
syllables, so $\sylcount(\inv{g})=-\sylcount(g)$. For
$g,h\in\freeext$, the normal form of $gh$ is obtained from those of
$g$ and $h$ by cancelling mutually inverse syllables at the junction
and then, possibly, merging the two syllables that meet. Cancelled
syllables are mutually inverse and contribute opposite signs to
$\sylcount(g)+\sylcount(h)$. If two powers $a^{i}$ and $a^{j}$ of
$a$ are merged, then $i+j\neq0$, and the sign of $i+j$ differs from
the sum of the signs of $i$ and $j$ by at most $1$ in absolute
value. Two syllables in $\basegp$ that are merged contribute
nothing, before or after. Every other syllable of $g$ and of $h$
survives unchanged.
Hence
$\lvert\sylcount(gh)-\sylcount(g)-\sylcount(h)\rvert\le1$.
\end{proof}

The lemma is an instance of a general construction. Given
antisymmetric quasimorphisms on the two factors of a free product,
the sum of their values on the syllables of the normal form of an
element is an antisymmetric quasimorphism on the product, and its
defect is the larger of the two defects. This is the \emph{split
quasimorphism} of Rolli \cite[Proposition~4]{Rol13}, found
independently by Thom \cite[Lemma~5.1]{Tho09}; the syllable count is
the case of the sign of the exponent on $\langle a\rangle$ and of
the zero function on $\basegp$, and the count of
Lemma~\ref{lemm:sylcountthree} below is another. The oldest
functions of the kind are the counting functions of Brooks on free
groups \cite{Bro81}. By
Lemma~\ref{lemm:homog}, the homogenisation
$\homog{\sylcount}$ is a homogeneous quasimorphism on $\freeext$
with defect at most $2$.

For a word $w$ in the generators of $\basegp$, the \emph{test word}
of $w$ is the word
\[
\testword{w}\coloneqq w\,a\,w\,a\,w\,a^{-2}
\]
in the generators of $\freeext$, the last factor standing for
$a^{-1}a^{-1}$.

\begin{lemm}[the test word]\label{lemm:testword}
If $w=1$ in $\basegp$, then $\testword{w}=1$ in $\freeext$. If
$w\neq1$ in $\basegp$, then
$\homog{\sylcount}(\testword{w})=1$.
\end{lemm}

\begin{proof}
If $w=1$ then $\testword{w}=a\,a\,a^{-2}=1$. If $w\neq1$, then for
every $k\ge1$ the normal form of $\testword{w}^{k}$ has the
syllables $w,a,w,a,w,a^{-2}$ repeated $k$ times, because the element
$w$ of $\basegp$ is nontrivial; so
$\sylcount(\testword{w}^{k})=k(1+1-1)=k$, and the limit defining
$\homog{\sylcount}(\testword{w})$ is $1$.
\end{proof}

The exponents $1,1,-2$ are what make so crude a count suffice. A
commutator $wa\inv{w}\inv{a}$ would also be trivial when $w$ is, but
its two powers of $a$ have opposite signs, and the count sees
nothing in it.

A variant of the count serves where a letter of order three is
available in place of the free letter $a$. It is the count behind
the remark that closes Section~\ref{subsec:switchlemma}.

\begin{lemm}[the count for a letter of order three]
\label{lemm:sylcountthree}
Let $\lettergp$ be a group, and let $\lettergp*\langle s\rangle$ be
its free product with a group of order three generated by $s$. For
$g\in\lettergp*\langle s\rangle$ let $\sylcount_{s}(g)$ be the
number of syllables of the normal form of $g$ that are equal to $s$,
minus the number that are equal to $\inv{s}$. Then $\sylcount_{s}$
is an antisymmetric quasimorphism with defect at most $3$, and
$\homog{\sylcount_{s}}\bigl((hs)^{k}\bigr)=k$ for every nontrivial
$h\in\lettergp$ and every $k\ge1$.
\end{lemm}

\begin{proof}
Inverting an element reverses its normal form and inverts its
syllables, so the count changes sign under inversion. In a product,
the syllables cancelled at the junction are mutually inverse and
contribute opposite signs, and the only merging of two syllables
that changes the count is that of $s\cdot s$ into $\inv{s}$, or of
$\inv{s}\cdot\inv{s}$ into $s$, which changes it by $3$. This gives
the defect. For $k\ge1$ the normal form of $(hs)^{k}$
consists of $k$ syllables $h$ and $k$ syllables $s$, so
$\sylcount_{s}\bigl((hs)^{k}\bigr)=k$, and the homogenisation takes
the value $1$ on $hs$.
\end{proof}

By Lemma~\ref{lemm:homog} the homogenisation
$\homog{\sylcount_{s}}$ has defect at most $6$.

\subsection{The signature sets}\label{subsec:firstsets}

Let $X\coloneqq\{g_{1},\dotsc,g_{m},a\}$, let
$\overline{X}=\{\overline{x}:x\in X\}$ be a disjoint copy of $X$, and
let the domain be $X\sqcup\overline{X}$, of size $q=2m+2$. The bar
extends to an involution of the domain, and a word in the generators
of $\freeext$ becomes a sequence of domain values when each
$\inv{x}$ is written $\overline{x}$. We use the standard lettering,
write $y$ for the letter $e_{y}$ of a value $y$, and give the
letters the degrees $\deg x\coloneqq x$ and
$\deg\overline{x}\coloneqq\inv{x}$ for $x\in X$, in $\freeext$, so that a tile $\tile{v}$ is a tensor with a single
entry $1$ and reads the element of $\freeext$ that the word $v$
represents. The structural side consists of one tensor, the
\emph{pairing}
\[
\pairing(y,z)\coloneqq[z=\overline{y}],
\]
which joins each generator to its formal inverse. Its matrix is a
symmetric permutation matrix and is its own inverse, so that the
loop tensor of the pairing is
$\payload_{\pairing}(y_{1},y_{2},y_{3},y_{4})
=[y_{2}=\overline{y_{1}}][y_{4}=\overline{y_{3}}]
+[y_{4}=\overline{y_{1}}][y_{3}=\overline{y_{2}}]$.
For a word $w$ in the generators of $\basegp$ we define
\[
\switch{w}\coloneqq\tile{\testword{w}^{3}}\otimes\payload_{\pairing},
\qquad
\sigset{w}\coloneqq
\bigl(\{\tile{r},\tile{\inv{r}}:r\in R\}\cup\{\switch{w}\}
\bigm|\{\pairing\}\bigr).
\]
The entries of these tensors lie in $\{0,1,2\}$. Only the tensor
$\switch{w}$ depends on $w$, and its arity is
$9\lvert w\rvert+16$. A switch and a capped switch were shown schematically in
Figure~\ref{fig:switch}; in the present family the hollow vertices
of the cap are copies of the pairing, and the tile has at least
twelve legs.

\begin{theo}[the first family]\label{theo:first}
Let $w$ be a word in the generators of $\basegp$.
\begin{enumerate}
\item If $w\neq1$ in $\basegp$, then every closed network over
  $\sigset{w}$ containing $\switch{w}$ has value $0$, the problem of
  $\sigset{w}$ is computable in polynomial time, and $\sigset{w}$ has
  finite type.
\item If $w=1$ in $\basegp$, then some closed network over $\sigset{w}$
  containing $\switch{w}$ has nonzero value, the problem of
  $\sigset{w}$ is $\sharpP$-hard, and $\sigset{w}$ has infinite type.
\end{enumerate}
\end{theo}

\begin{proof}
We first determine what the tensors read. The tiles $\tile{r}$ and
$\tile{\inv{r}}$ read $r$ and $\inv{r}$, which are trivial in
$\freeext$. The configurations of the pairing are the pairs
$(y,\overline{y})$, which read
$\inv{\deg y}\,\inv{\deg\overline{y}}=1$. The
configurations of $\payload_{\pairing}$ are the quadruples
$(y,\overline{y},z,\overline{z})$ and
$(y,z,\overline{z},\overline{y})$, which read $1$.
The background therefore reads trivially, and every configuration
of $\switch{w}$ reads $\testword{w}^{3}$.

(1) Let $w\neq1$. By Lemma~\ref{lemm:testword} the homogeneous
quasimorphism $\homog{\sylcount}$ takes the value $3$ on
$\testword{w}^{3}$, and its defect is at most $2$, by Lemmas
\ref{lemm:sylcount} and~\ref{lemm:homog}. So (S1) and (S2) hold
for $\switch{w}$, with $\mu=3$, and the three assertions are
Lemma~\ref{lemm:switch}(1), Lemma~\ref{lemm:easy} and
Lemma~\ref{lemm:finitetype}; the background constraints are tiles
and the structural side is finite.

(2) Let $w=1$. Then $\testword{w}^{3}=1$ in $\freeext$ by
Lemma~\ref{lemm:testword}. The domain with its bar is an alphabet
with duality, and the group
$\langle X\sqcup\overline{X}\mid y\overline{y},\ R\rangle$
is $\freeext$. By Lemma~\ref{lemm:caps} there is a picture over this
alphabet and the relators $R$ with hub word $\testword{w}^{3}$; the
pairing is a wire in the sense of \eqref{eq:wire}, so the picture
gives a cap, and by Lemma~\ref{lemm:capping} capping $\switch{w}$
gives a gadget over $\sigset{w}$ whose value is a nonzero multiple of
$\payload_{\pairing}$ and whose four legs hang from the copy of
$\switch{w}$. As $q\ge2$, Corollary~\ref{coro:hard} gives the three
assertions.
\end{proof}

The two halves of the proof are of different kinds. The first is a
statement about all
networks, proved by a count that makes no reference to any
particular network; the second exhibits one gadget, whose existence
is guaranteed by the triviality of a word and whose size is governed
by the number of applications of relators needed to trivialise it.
That number is not bounded by any computable function of the length
of the word, and the fourth statement of Theorem~B records the fact.

A group with undecidable word problem needs at least two
generators, and can be taken to have exactly two: by a theorem of
Higman, Neumann and Neumann, every finitely presented group is a
subgroup of a finitely presented group generated by two elements
\cite{HNN49}, \cite[Ch.~IV, Theorem~3.1]{LS77}, and if the subgroup is $\basegp$
then the set of trivial words of the larger group is
$\Sigma^{0}_{1}$-complete as well. The domain of the first family
then has six values. A group of this kind is written down in
Section~\ref{subsec:twoletters}.

The family is one of bipartite planar Holant problems. Since the
pairing is a nondegenerate symmetric form, a change of basis that
carries it to the binary equality turns $\sigset{w}$ into a signature set for
planar Holant on the same domain, with the same values on all
networks; the tiles then become rank-one tensors in a basis of
isotropic vectors. We shall not use this, as
Section~\ref{subsec:holant} gives a family for planar Holant on
three values.

\subsection{Consequences of a family}\label{subsec:consequences}

Theorem~B follows from the two properties of
Theorem~\ref{theo:first} alone. To state this once for all the
families of the paper, let us say that a \emph{switch family}, in
one of the three frameworks on a given domain, is a computable map
$w\mapsto(\sigset{w},\switch{w})$ from the words in the generators of
$\basegp$ to signature sets with a designated tensor, the switch,
such that statements
(1) and~(2) of Theorem~\ref{theo:first} hold for every $w$.

\begin{theo}[undecidability from a family]\label{theo:undecidable}
Suppose that there is a switch family in a framework on a domain
$\dom{q}$. Then, for that framework and domain, the four statements
of Theorem~B hold.
\end{theo}

\begin{proof}
(1) By the two properties of a family, if $w\neq1$ the problem of
$\sigset{w}$ is in $\FP$, and if $w=1$ it is $\sharpP$-hard, hence not
in $\FP$ unless $\FP=\sharpP$. An algorithm recognising the signature sets
with problems in $\FP$, applied to $\sigset{w}$, would therefore decide
the word problem of $\basegp$.

(2) The signature set $\sigset{w}$ has finite type if and only if $w\neq1$.

(3) The tensor $\switch{w}$ has value $0$ in every closed network
over $\sigset{w}$ containing it if and only if $w\neq1$. This is a
many-one reduction of the set of nontrivial words to the vanishing
problem; and that set is $\Pi^{0}_{1}$-complete, the set of trivial
words of $\basegp$ being $\Sigma^{0}_{1}$-complete by our choice of
$\basegp$. That problem is in
$\Pi^{0}_{1}$, because the closed networks over a signature set can be
enumerated and their values computed exactly. For
indistinguishability, let $\sigset{w}^{0}$ be $\sigset{w}$ with
$\switch{w}$ replaced, under the same label, by the zero tensor of
the same arity; the labels are those of
Section~\ref{subsec:frameworks}, and they keep this tensor apart
from any other tensor with the same table. The two signature sets
take the same value on every closed network if and only if
$\switch{w}$ vanishes in the above sense. Indistinguishability is
in $\Pi^{0}_{1}$ for the same reason.

(4) Suppose that a computable function of $w$ bounded the number of
vertices of the smallest closed network over $\sigset{w}$ that
contains $\switch{w}$ and has nonzero value, for every $w$ for which
one exists, that is, for every $w$ that is trivial in $\basegp$. The
closed networks over $\sigset{w}$ with at most that number of
vertices are finite in number, also when the structural side is
$\EQ$, because every edge has an end at a constraint vertex and the
constraint side is finite; evaluating them all would decide whether
$w=1$.
\end{proof}

In the families of this paper the reduction $w\mapsto\sigset{w}$
produces tables whose size is exponential in the length of $w$, the switch having arity linear in
that length. In the first family the switch has at most $2q^{2}$
nonzero entries, and if tensors are given by lists of their nonzero
entries the reduction is computable in polynomial time. The same
is true of the other families of this paper that use a standard
lettering; in those for planar \#CSP the number of nonzero entries
of a tile grows exponentially with its arity.

\section{Small alphabets}\label{sec:small}

The first family spends two values of the domain on each generator.
In this section we determine the groups in which a lettering can
take its degrees in each framework. This gives Theorem~C, and it
accounts for the sizes $2$, $3$ and $5$: it tells us which letters
the smallest domains afford. Groups on such letters are built in
Section~\ref{sec:groups}, and the families of Theorem~A in
Section~\ref{sec:families}.

We say that a lettering \emph{grades} a structural tensor if the
tensor reads trivially in it. Condition (S1) requires the lettering
to grade the whole structural side, and for planar Holant and
planar \#CSP the structural side is given in advance; this
constrains the group. For planar \#CSP the constraint was found by Bichon
\cite[Proposition~5.2]{Bic08}, who determined the gradings by a
group of the algebra of functions on a finite set; part~(2) of the
following theorem is in substance his result, in the present
terms.

\begin{theo}[the alphabets]\label{theo:alphabets}
Let a lettering of $\dom{q}$ have degrees in a group $\lettergp$,
which they generate.
\begin{enumerate}
\item If the lettering grades $\eqk{2}$, then $\lettergp$ is
    generated by $j$ elements of order at most two and $i$ further
  elements, with $2i+j\le q$.
\item If the lettering grades $\eqk{1}$, $\eqk{2}$ and $\eqk{3}$,
  then there are a partition of $\dom{q}$ into blocks and, for each
  block $B$, a finite abelian subgroup of $\lettergp$ of order
  $\lvert B\rvert$, such that these subgroups generate $\lettergp$.
\end{enumerate}
\end{theo}

\begin{proof}
For $g\in\lettergp$ let $V_{g}$ be the span of the letters of degree
$g$, so that $V$ is the direct sum of the $V_{g}$. Write
$\langle\xi,\xi'\rangle\coloneqq\sum_{x}\xi(x)\xi'(x)$ for the
standard bilinear form on $V$, which is the form $\eqk{2}$, and
recall that it is nondegenerate.

(1) A configuration $(\ell,\ell')$ of $\eqk{2}$ reads
$\inv{\deg\ell}\,\inv{\deg\ell'}$, so the grading says that
$\langle V_{g},V_{h}\rangle=0$ unless $h=\inv{g}$. As the form is
nondegenerate on $V$, it pairs $V_{g}$ with $V_{\inv{g}}$
nondegenerately. Hence the set of degrees that occur is closed
under inversion; its elements of order at most two occur singly and
the others in mutually inverse pairs, and the number of letters is
at least the number of degrees that occur.

(2) Regard $V$ as the algebra of functions on $\dom{q}$ under
pointwise multiplication, and write
$\operatorname{tr}\xi\coloneqq\sum_{x}\xi(x)$, so that $\eqk{1}$ is
the form $\operatorname{tr}$,
$\langle\xi,\xi'\rangle=\operatorname{tr}(\xi\xi')$, and $\eqk{3}$
is the form
$(\xi,\xi',\xi'')\mapsto\operatorname{tr}(\xi\xi'\xi'')$. We use the
pairing of
$V_{g}$ with $V_{\inv{g}}$ from (1), and proceed in steps.

\emph{The grading is multiplicative.} Let $\xi\in V_{g}$ and
$\xi'\in V_{g'}$. For $\xi''\in V_{g''}$ we have
$\langle\xi\xi',\xi''\rangle=\operatorname{tr}(\xi\xi'\xi'')$,
which vanishes unless $g\,g'\,g''=1$: the form $\eqk{3}$ is
symmetric and graded, and a configuration whose letters have the
degrees $g'$, $g$, $g''$, in this order, reads $\inv{(g''gg')}$.
Thus $\xi\xi'$ is orthogonal to $V_{g''}$ unless
$g''=\inv{(gg')}$; by the nondegenerate pairings of (1), the
components of $\xi\xi'$ in the spaces $V_{h}$ with $h\neq gg'$
vanish, and $\xi\xi'\in V_{gg'}$.

\emph{The unit has degree $1$.} For $\xi''\in V_{g''}$ we have
$\langle1,\xi''\rangle=\operatorname{tr}\xi''$, which vanishes
unless $g''=1$, because the form $\eqk{1}$ is graded; so the
constant
function $1$ lies in $V_{1}$, as before.

\emph{Blocks.} By the two preceding steps $V_{1}$ is a unital
subalgebra of the algebra of functions on $\dom{q}$. Such a
subalgebra consists of the functions that are constant on the
blocks of a partition of $\dom{q}$: let the blocks be the sets of
values that no function of the subalgebra separates; a suitable
linear combination $f$ of functions of the subalgebra takes distinct
values on distinct blocks, and the indicator of each block is a
polynomial in $f$, by interpolation. Let $B$ be a block and $1_{B}$
its indicator; then $1_{B}V$ is the algebra of functions on $B$, it
is graded by the subspaces $1_{B}V_{g}$, and its part of degree $1$
is spanned by $1_{B}$.

\emph{Homogeneous elements are invertible.} Let $\xi$ be a nonzero
element of $1_{B}V_{g}$. By (1) there is $\xi'\in V_{\inv{g}}$ with
$\operatorname{tr}(\xi\xi')\neq0$, and we may replace $\xi'$ by
$1_{B}\xi'$. Then $\xi\xi'$ is a multiple of $1_{B}$ with nonzero
trace, so $\xi$ is invertible in $1_{B}V$, with inverse of degree
$\inv{g}$.

\emph{The degrees on a block form a finite abelian group.}
Multiplication by the inverse of a nonzero element of $1_{B}V_{g}$
embeds $1_{B}V_{g}$ in the part of degree $1$, so each nonzero
$1_{B}V_{g}$ has dimension one. The degrees $g$ for which it is
nonzero are closed under products and inverses, by invertibility,
so they form a subgroup $\lettergp_{B}$ of $\lettergp$, of order
$\dim1_{B}V=\lvert B\rvert$. It is abelian: if $\xi$ and $\xi'$
are nonzero of degrees $g$ and $g'$ in $1_{B}V$, then
$\xi\xi'=\xi'\xi$ is nonzero and lies in the degrees $gg'$ and
$g'g$.

\emph{Conclusion.} Every letter $\ell$ is the sum of the functions
$1_{B}\ell$, each of which is zero or homogeneous of degree
$\deg\ell$ in $1_{B}V$. So $\deg\ell$ lies in some $\lettergp_{B}$, and the
subgroups $\lettergp_{B}$ generate $\lettergp$.
\end{proof}

Theorem~C follows. For planar Holant, part~(1) makes $\lettergp$ a
quotient of a free product of $i$ copies of $\mathbb{Z}$ and $j$
copies of $\cyc{2}$ with $2i+j\le q$; for $q\le2$ such a group is a
quotient of $\mathbb{Z}$ or of the infinite dihedral group
$\cyc{2}*\cyc{2}$, and is virtually abelian. For planar \#CSP,
part~(2) makes $\lettergp$ a quotient of the free product of the
groups $\lettergp_{B}$, whose orders add up to $q$; for $q\le4$ the
nontrivial ones are a single group of order at most four or two
groups of order two, and $\lettergp$ is finite or a quotient of
$\cyc{2}*\cyc{2}$. In bipartite planar Holant no structural tensor
is prescribed, so there is nothing to grade in advance, and any $q$
elements generating a group will do as degrees. The groups named in Theorem~C at the sizes $2$, $3$ and $5$ occur:
for the standard letterings of $\dom{2}$ and $\dom{3}$, and for the
Fourier letters on five values (Section~\ref{subsec:csp}), take the
generators of the free product as the degrees.

In a finitely generated virtually abelian group the word problem is
decidable; what this implies for the method is the subject of
Section~\ref{subsec:limits}.

The first two steps of the proof of part~(2) show that a lettering
which grades the three equalities is a grading in the sense of
Bichon, and the remaining steps follow his argument. For readers
acquainted with quantum groups, we add that in his setting
the result describes the group algebras
among the quotients of the Hopf algebra of the quantum permutation
group on $q$ points \cite[Corollary~5.3]{Bic08}. For unitary bases
the conditions that the three equalities impose on the degrees are
those of Banica, Bhowmick and De Commer, who also obtain the free
products of cyclic groups from bases of Fourier matrices
\cite[Theorem~5.3 and Proposition~5.4]{BBD12}; and the condition of
part~(1) is that of Banica and Patri for the free orthogonal quantum
group \cite[Proposition~2.2]{BP17}. This
suggests a second description of the thresholds. The value of a planar gadget
built from equalities alone is, up to a scalar, the indicator of the
tuples that are constant on each block of a noncrossing partition of
its legs, and with the binary equality alone the partition is a
noncrossing pairing; these indicators span the spaces of
intertwiners of the quantum permutation group and of the free
orthogonal quantum group respectively \cite[Theorem~3.13]{BS09}.
The former quantum group is coamenable if and only if $q\le4$
\cite{Wan98}, \cite[Corollary~4.2]{Ban99}, and the latter if and
only if $q\le2$, a result of Skandalis \cite[Corollary~1]{Ban97}. Thus the two quantum
groups cease to be coamenable at the very sizes of the domain
at which the letterings of planar \#CSP and of planar Holant first
reach groups that are not virtually abelian.

\FloatBarrier
\section{Groups on few letters}\label{sec:groups}

Theorem~C tells us which letters the smallest domains afford: two
letters of any kind, in bipartite planar Holant on two values, of
which we shall ask that their inverses be positive words; three
involutions, in planar Holant on three values with the standard
lettering; and a letter of order two with a letter of order three,
in planar \#CSP on five values. To construct families on these
domains we must respell $\freeext$ in such letters without losing
the quasimorphism. In this section we construct four groups for the
purpose. Each is generated by letters of one of the three kinds and
contains a copy of $\basegp$, and each comes with a quasimorphism
that is positive on a test word. The first two, on two letters and
on three involutions, are extensions in the sense of Higman, Neumann
and Neumann, and they are finitely presented. The third and the
fourth are both generated by an element of order two and an element
of order three, and both are obtained from the second by a
construction of Hall, in which a finite group permutes the
coordinates of tuples: the third with three coordinates, and the
fourth in two steps, with eight coordinates and then with six. The
fourth has the symmetry that is needed when tensors may be
reflected, which the third is not known to have. Of these two groups
we shall use only finitely many relations. The quasimorphisms are
again counts, as in Section~\ref{sec:first}; the price of a small
alphabet is a longer argument. A shorter and inexplicit route to
groups of this kind is mentioned in Section~\ref{subsec:carriers}.

Section~\ref{sec:families} uses of this section only its results,
which are collected in Table~\ref{tab:groups}: for each of the four
groups, the letters, the quasimorphism with the subgroup on which it
is defined, the test word with the value of the quasimorphism on it
when $w\neq1$ in $\basegp$, and a bound for the defect $D$ of the
quasimorphism. The
notation is that of the subsections named in the table. In each of
the four cases we shall prove the following.
\begin{itemize}
\item The letters generate the group, and each generator of
  $\basegp$ is represented by a fixed word in the letters and their
  inverses.
\item The quasimorphism is homogeneous. The subgroup on which it is
  defined is normal of finite index, and the quasimorphism is
  invariant under conjugation by every element of the group.
\item The test word is a word in the letters and their inverses,
  obtained from a word $w$ in the generators of $\basegp$ by means
  of the words of the first item, and it represents an element of
  that subgroup. If $w\neq1$ in $\basegp$, the quasimorphism takes
  the value shown on it. If $w=1$ in $\basegp$, it represents the
  identity.
\end{itemize}

\begin{table}[htbp]
\centering
\begin{tabular}{@{}lllllll@{}}
letters & group & quasimorphism & word & value & $D\le$ &
  statements\\
\hline
$a$, $\inv{a}u_{0}$ & $\lettergp$ of \S\ref{subsec:twoletters} &
  $\homog{\paircount}$ on $\lettergp$ & $\testword{w}$ & $1$ & $2$ &
  \ref{lemm:counts}, \ref{coro:testhnn}\\
$t_{0}$, $t_{1}$, $t_{2}$ & $\lettergp$ of \S\ref{subsec:threeinv} &
  $\homog{\windowcount}$ on $\lettergp'$ & $\testwordb{w}$ & $2$ &
  $4$ & \ref{lemm:counts}, \ref{coro:testsym}\\
$\hat{t}_{0}$, $s$ & $\tripgp$ of \S\ref{subsec:twothree} &
  $\qm_{\tripgp}$ on $\tripgp'$ & $\testwordc{w}$ & $2$ & $12$ &
  \ref{lemm:triple}\\
$u$, $s$ & $\mirrorgp$ of \S\ref{subsec:mirror} &
  $\oddcount$ on $\mirrorgp'$ & $\testwordd{w}$ & $2$ & $192$ &
  \ref{lemm:square}, \ref{lemm:mirror}
\end{tabular}
\caption{The groups on few letters, with their quasimorphisms and
test words.}
\label{tab:groups}
\end{table}

The words of the first two rows are
\[
\testword{w}=w\,a\,w\,a\,w\,a^{-2}\qquad\text{and}\qquad
\testwordb{w}=w\,a\,w\,a^{2}\,w\,\inv{a}\,w\,a^{-2}.
\]
Those of the last two rows are obtained from $\testwordb{w}$ on substituting
fixed words in the two letters for the generators of $\basegp$ and
for $a$ (Sections \ref{subsec:twothree} and~\ref{subsec:mirror}),
and in these two rows $\basegp$ is perfect, as
Lemma~\ref{lemm:perfect} permits. The first two groups are given by
the finite presentations \eqref{eq:prestwo}
and~\eqref{eq:presthree}, in whose relators each generator of
$\basegp$ has been replaced by the word that represents it; and in
the first the inverses of the two letters are positive words in
them, by \eqref{eq:positive}. The second group serves again in
Section~\ref{subsec:reflection}, where its subgroup $\lettergp'$,
with two generators and the pair count, takes the place of the first
group; what is used there is \eqref{eq:flipcounts}. Of the relations
of the third group, Section~\ref{subsec:csp} uses those which say
that the two letters have orders two and three, and those which the
relators of $\basegp$ become when each generator is replaced by its
word. The fourth group has an automorphism of order two that fixes
the first of its two letters and inverts the second, and its
quasimorphism changes sign under this automorphism
(Lemma~\ref{lemm:mirror}); of its relations,
Section~\ref{subsec:reflection} uses those of the same two kinds and
their images under the automorphism. A second quasimorphism on the same
subgroup, with the same bound for its defect and the same value on
the test word, is invariant under the automorphism; it serves in
Section~\ref{subsec:integer}. Readers who are prepared
to take these statements on trust may pass directly to
Section~\ref{sec:families}.

\subsection{Two counts on an HNN extension}\label{subsec:hnn}

We recall the extensions of Higman, Neumann and Neumann
\cite{HNN49}, and define two counts on them. Both are read off from the reduced expressions
of an element, as the syllable count was read off from its normal
form. The first, the pair count, does for an extension what the
syllable count did for a free product, and it serves the group on
two letters. The second, the window count, is there for the sake of
a symmetry: the group on three involutions will have an automorphism
that inverts the stable letter, and under it the pair count changes
sign, whereas the window count does not
(Section~\ref{subsec:threeinv}).

Let $\hbase$ be a group, the \emph{base}, let $\assoc{+}$ and
$\assoc{-}$ be subgroups of $\hbase$, the \emph{associated
subgroups}, and let $\hiso\colon\assoc{+}\to\assoc{-}$ be an
isomorphism. The \emph{HNN extension} of $\hbase$ by $\hiso$ is the
group
\[
\lettergp\coloneqq\bigl\langle\hbase,a\bigm|
\inv{a}\,z\,a=\hiso(z)\ \ (z\in\assoc{+})\bigr\rangle,
\]
generated by $\hbase$ and one further element $a$, the \emph{stable
letter}, subject to the relations of $\hbase$ and those displayed.
We write $\varepsilon$ for a sign, $+1$ or $-1$, and
$\assoc{\varepsilon}$ for the corresponding subgroup, so that
$a^{-\varepsilon}\assoc{\varepsilon}\,a^{\varepsilon}
=\assoc{-\varepsilon}$ for both signs. Every element of $\lettergp$
is represented by an \emph{expression}
\[
y_{0}\,a^{\varepsilon_{1}}\,y_{1}\,a^{\varepsilon_{2}}\dotsm
a^{\varepsilon_{n}}\,y_{n}
\]
with $n\ge0$, elements $y_{0},\dotsc,y_{n}$ of $\hbase$ and signs
$\varepsilon_{1},\dotsc,\varepsilon_{n}$. A \emph{pinch} is a factor
$a^{-\varepsilon}\,y\,a^{\varepsilon}$ of an expression in which
$y\in\assoc{\varepsilon}$; it is equal to an element of
$\assoc{-\varepsilon}$, by which it may be replaced. An expression
is \emph{reduced} if it contains no pinch. By Britton's lemma
\cite[Ch.~IV, Theorem~2.1]{LS77}, a reduced expression with $n\ge1$ does
not represent the identity; in particular $\hbase$ is a subgroup of
$\lettergp$. It follows that the signs of a reduced expression depend
only on the element that it represents
\cite[Ch.~IV, Lemma~2.3]{LS77}. We need to know also how far the
elements between the stable letters are determined.

\begin{lemm}[signs and classes]\label{lemm:classes}
Let two reduced expressions, with signs
$\varepsilon_{1},\dotsc,\varepsilon_{n}$ and elements
$y_{0},\dotsc,y_{n}$, and with signs
$\varepsilon'_{1},\dotsc,\varepsilon'_{n'}$ and elements
$y'_{0},\dotsc,y'_{n'}$, represent the same element of $\lettergp$.
Then $n=n'$, $\varepsilon_{i}=\varepsilon'_{i}$ for all $i$, and
$y'_{i}\in\assoc{-\varepsilon_{i}}\,y_{i}\,
\assoc{\varepsilon_{i+1}}$ for $0<i<n$.
\end{lemm}

\begin{proof}
We prove a little more, namely that also
$y'_{0}\in y_{0}\,\assoc{\varepsilon_{1}}$ if $n\ge1$, by induction
on $n+n'$. If $n=n'=0$ there is nothing to prove. Otherwise the
expression
\[
\invp{y'_{n'}}\,a^{-\varepsilon'_{n'}}\dotsm a^{-\varepsilon'_{1}}
\,\bigl(\invp{y'_{0}}\,y_{0}\bigr)\,a^{\varepsilon_{1}}\dotsm
a^{\varepsilon_{n}}\,y_{n}
\]
represents the identity and has $n+n'\ge1$ stable letters, so it
contains a pinch, by Britton's lemma. As the two given expressions
are reduced, the pinch is the factor
$a^{-\varepsilon'_{1}}\,(\invp{y'_{0}}y_{0})\,a^{\varepsilon_{1}}$;
hence $n\ge1$ and $n'\ge1$, $\varepsilon'_{1}=\varepsilon_{1}$, and
$\invp{y'_{0}}y_{0}\in\assoc{\varepsilon_{1}}$. Let
$z\in\assoc{-\varepsilon_{1}}$ be the element equal to the pinch.
Replacing the pinch by $z$ shows that the reduced expressions
$(zy_{1})\,a^{\varepsilon_{2}}\,y_{2}\dotsm
a^{\varepsilon_{n}}\,y_{n}$ and
$y'_{1}\,a^{\varepsilon'_{2}}\,y'_{2}\dotsm
a^{\varepsilon'_{n'}}\,y'_{n'}$ represent the same element, and the
induction hypothesis applies to them. It gives $n=n'$, the equality
of the remaining signs, the assertion on $y'_{i}$ for $i\ge2$, and,
if $n\ge2$, that
$y'_{1}\in zy_{1}\,\assoc{\varepsilon_{2}}\subseteq
\assoc{-\varepsilon_{1}}\,y_{1}\,\assoc{\varepsilon_{2}}$.
\end{proof}

Consequently the signs of a reduced expression of an element $g$
of $\lettergp$, and for $0<i<n$ the double coset
$\assoc{-\varepsilon_{i}}\,y_{i}\,\assoc{\varepsilon_{i+1}}$, depend
only on $g$. We call the stable letters in the positions $i$ and
$i+1$ of a reduced expression a \emph{pair}, and we call the pair
\emph{trivial} if $\varepsilon_{i}=\varepsilon_{i+1}$ and
$y_{i}\in\assoc{-\varepsilon_{i}}\assoc{\varepsilon_{i}}$, that is,
if its two stable letters have the same sign and the element
between them lies in the double coset of the identity. A trivial pair is one whose two stable letters can be brought
together: if $y_{i}\in\assoc{-\varepsilon}\assoc{\varepsilon}$, then
$a^{\varepsilon}\,y_{i}\,a^{\varepsilon}$ is the product of an
element of $\assoc{\varepsilon}$, of $a^{2\varepsilon}$, and of an
element of $\assoc{-\varepsilon}$. The \emph{sign} of a trivial pair is
that of its stable letters.

The \emph{pair count} $\paircount(g)$ is the number of trivial pairs
of $g$ of sign $-1$ minus the number of those of sign $+1$. The
\emph{window count} $\windowcount(g)$ is the number of trivial pairs
of $g$ that are immediately followed by a stable letter of the
opposite sign, minus the number of those that are immediately
preceded by one; it is a count on windows of three consecutive
stable letters. For example, if $\assoc{+}$ and $\assoc{-}$ are
trivial, then $\lettergp=\hbase*\langle a\rangle$, a pair is trivial
when its stable letters have the same sign and nothing between
them, and for a nontrivial element $y$ of $\hbase$ we have
$\paircount(a^{3})=-2$, $\windowcount(a^{3})=0$,
$\windowcount(a^{2}y\inv{a})=1$ and
$\windowcount(ay\,a^{-2})=-1$.

\begin{lemm}[the two counts]\label{lemm:counts}
The functions $\paircount$ and $\windowcount$ are antisymmetric
quasimorphisms on $\lettergp$, with defect at most $1$ and at
most $2$ respectively.
\end{lemm}

\begin{proof}
Inverting a reduced expression reverses the order of its stable
letters, changes their signs and inverts the elements between them.
The result is reduced, and the element between its stable letters of
signs $-\varepsilon_{i+1}$ and $-\varepsilon_{i}$ is $\inv{y_{i}}$,
whose double coset
$\assoc{\varepsilon_{i+1}}\,\inv{y_{i}}\,\assoc{-\varepsilon_{i}}$
is the inverse of that of $y_{i}$. Thus the pairs of $\inv{g}$ are
those of $g$ in the reverse order and with the opposite signs, and
trivial pairs correspond to trivial pairs. Both counts therefore
change sign under inversion.

The rest of the proof compares the pairs of a product $gh$ with
those of $g$ and of $h$. The strategy is to assemble the three
reduced expressions from three pieces: a pair inside a piece
contributes equally to the two sides of the comparison, and only the
places where two pieces meet remain.

Let $g$ and $h$ have reduced expressions with signs
$\varepsilon_{1},\dotsc,\varepsilon_{n}$ and elements $y_{i}$, and
with signs $\varepsilon'_{1},\dotsc,\varepsilon'_{n'}$ and elements
$y'_{i}$. Multiply the two expressions, and remove pinches at the
junction for as long as possible. If $j$ pinches are removed, then
for $0\le i<j$ the pinch removed after the first $i$ is
\[
a^{\varepsilon_{n-i}}\,\bigl(y_{n-i}\,z_{i}\,y'_{i}\bigr)\,
a^{\varepsilon'_{i+1}},
\qquad\text{with }\varepsilon'_{i+1}=-\varepsilon_{n-i},
\]
where $z_{0}=1$ and, for $i\ge1$, the element
$z_{i}\in\assoc{\varepsilon_{n-i+1}}$ is the one by which the
preceding pinch was replaced; and the result is the reduced
expression
\begin{equation}\label{eq:product}
y_{0}\,a^{\varepsilon_{1}}\dotsm a^{\varepsilon_{n-j}}\,
\bigl(y_{n-j}\,z_{j}\,y'_{j}\bigr)\,
a^{\varepsilon'_{j+1}}\dotsm a^{\varepsilon'_{n'}}\,y'_{n'}
\end{equation}
of $gh$.

We call the first $n-j$ stable letters of $g$ its \emph{head} and
the last $j$ its \emph{middle}, and we call the last $n'-j$ stable
letters of $h$ its \emph{tail}. For $0<i<j$ the
displayed pinch gives
$y'_{i}\in\inv{z_{i}}\,\inv{y_{n-i}}\,\assoc{-\varepsilon_{n-i}}$,
so the double coset of $y'_{i}$ in $h$ is the inverse of that of
$y_{n-i}$ in $g$. Hence the first $j$ stable letters of $h$, with
the pairs among them, are the middle of $g$ inverted, in the sense
of the first paragraph. Every pair of $gh$ other than the one at the
junction in \eqref{eq:product} is a pair within the head or within
the tail, and it is trivial in $gh$ if and only if it is trivial in
$g$ or in $h$ respectively. So $g$, $h$ and $gh$ consist of the head
followed by the middle, of the inverted middle followed by the tail,
and of the head followed by the tail, and beyond this they differ
only in three \emph{junction pairs}, at which these parts meet.

Let $\pind{hm}$, $\pind{mt}$ and $\pind{ht}$ be $1$ or $0$ according
as the junction pair of $g$, where the head meets the middle, that
of $h$, where the inverted middle meets the tail, and that of $gh$,
where the head meets the tail, is trivial or not. Let
$\varepsilon_{\mathrm{h}}$, $\varepsilon_{\mathrm{m}}$ and
$\varepsilon_{\mathrm{t}}$ be the last sign of the head, the first
sign of the middle and the first sign of the tail, so that the three
junction pairs have the signs
$(\varepsilon_{\mathrm{h}},\varepsilon_{\mathrm{m}})$,
$(-\varepsilon_{\mathrm{m}},\varepsilon_{\mathrm{t}})$ and
$(\varepsilon_{\mathrm{h}},\varepsilon_{\mathrm{t}})$. If
$\pind{hm}=1$ then
$\varepsilon_{\mathrm{h}}=\varepsilon_{\mathrm{m}}$; if
$\pind{mt}=1$ then
$\varepsilon_{\mathrm{t}}=-\varepsilon_{\mathrm{m}}$; and if
$\pind{ht}=1$ then
$\varepsilon_{\mathrm{h}}=\varepsilon_{\mathrm{t}}$. These three
equations are incompatible, so at most two of $\pind{hm}$,
$\pind{mt}$, $\pind{ht}$ are $1$.
Figure~\ref{fig:junctions} shows the three expressions as strips of
stable letters divided into their parts, with the signs of the two
stable letters that meet at each junction above it and the indicator
of the junction pair below.
We assume for the moment that each of the three parts has at least
two stable letters.

\begin{figure}[htbp]
\centering
\begin{tikzpicture}[
  strip/.style={draw,thick},
  lab/.style={font=\small},
  sgn/.style={font=\scriptsize}]
  \node[lab,anchor=east] at (-0.35,0) {$g$};
  \draw[strip] (0,-0.3) rectangle (3.0,0.3);
  \draw[strip] (3.0,-0.3) rectangle (5.9,0.3);
  \node[lab] at (1.5,0) {head};
  \node[lab] at (4.45,0) {middle};
  \node[sgn,anchor=south east] at (2.97,0.32) {$\varepsilon_{\mathrm{h}}$};
  \node[sgn,anchor=south west] at (3.03,0.32) {$\varepsilon_{\mathrm{m}}$};
  \node[sgn,anchor=north] at (3.0,-0.34) {$\pind{hm}$};
  \node[lab,anchor=east] at (-0.35,-1.7) {$h$};
  \draw[strip] (0,-2.0) rectangle (2.9,-1.4);
  \draw[strip] (2.9,-2.0) rectangle (6.3,-1.4);
  \node[lab] at (1.45,-1.7) {inverted middle};
  \node[lab] at (4.6,-1.7) {tail};
  \node[sgn,anchor=south east] at (2.87,-1.38) {$-\varepsilon_{\mathrm{m}}$};
  \node[sgn,anchor=south west] at (2.93,-1.38) {$\varepsilon_{\mathrm{t}}$};
  \node[sgn,anchor=north] at (2.9,-2.04) {$\pind{mt}$};
  \node[lab,anchor=east] at (-0.35,-3.4) {$gh$};
  \draw[strip] (0,-3.7) rectangle (3.0,-3.1);
  \draw[strip] (3.0,-3.7) rectangle (6.4,-3.1);
  \node[lab] at (1.5,-3.4) {head};
  \node[lab] at (4.7,-3.4) {tail};
  \node[sgn,anchor=south east] at (2.97,-3.08) {$\varepsilon_{\mathrm{h}}$};
  \node[sgn,anchor=south west] at (3.03,-3.08) {$\varepsilon_{\mathrm{t}}$};
  \node[sgn,anchor=north] at (3.0,-3.74) {$\pind{ht}$};
\end{tikzpicture}
\caption{The parts of $g$, $h$ and $gh$ in the proof of
Lemma~\ref{lemm:counts}.}
\label{fig:junctions}
\end{figure}
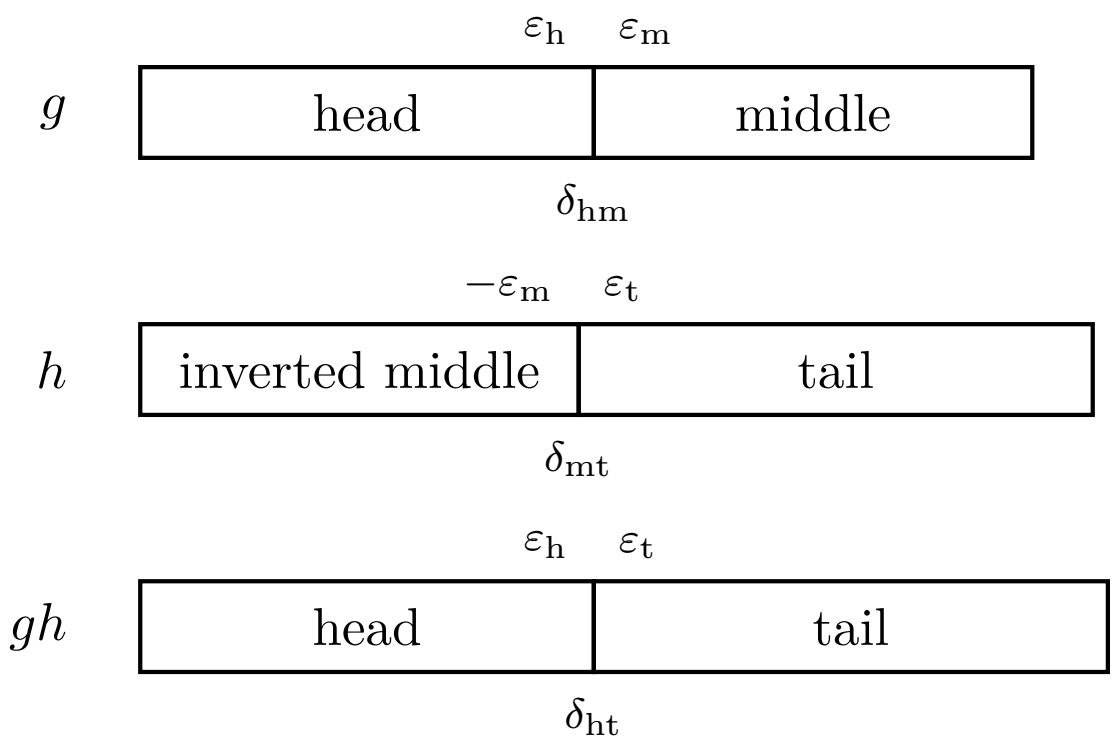

\emph{The pair count.} The pairs within the head and within the
tail contribute equally to $\paircount(gh)$ and to
$\paircount(g)+\paircount(h)$, and the pairs within the middle
contribute to $\paircount(g)$ and to $\paircount(h)$ with opposite
signs. Hence
\[
\paircount(gh)-\paircount(g)-\paircount(h)
=-\varepsilon_{\mathrm{h}}\,\pind{ht}+\varepsilon_{\mathrm{h}}\,\pind{hm}
-\varepsilon_{\mathrm{m}}\,\pind{mt},
\]
where a trivial junction pair of $h$ has the sign
$-\varepsilon_{\mathrm{m}}$. If two of $\pind{hm}$, $\pind{mt}$, $\pind{ht}$ are $1$, the
two corresponding terms cancel, by the equations just noted. So the
right side is $0$ or $\pm1$.

\emph{The window count.} Call the place between two consecutive
stable letters of opposite signs a \emph{turn}. By its definition,
$\windowcount$ is the sum, over the turns, of $1$ if the pair that
ends at the turn is trivial, minus $1$ if the pair that begins at
the turn is trivial. Inversion exchanges the pair ending at a turn
with the pair beginning at it. The turns within the three parts
therefore contribute to the three counts as the pairs did, except through the
junction pairs, and two kinds of contribution to
$\windowcount(gh)-\windowcount(g)-\windowcount(h)$ remain.

The first comes from the turns next to a junction. Let $\tind{h}$, $\tind{m}$
and $\tind{t}$ be $1$ or $0$ according as there is a turn between the last
two stable letters of the head, between the first two of the
middle, and between the first two of the tail. A turn of the first
kind is followed by the junction pair in $g$ and in $gh$, and
contributes $-\pind{hm}$ and $-\pind{ht}$ there. A turn of the second kind is
preceded by the junction pair in $g$, where it contributes $\pind{hm}$, and
its inverse is followed by the junction pair in $h$, where it
contributes $-\pind{mt}$. A turn of the third kind is preceded by the
junction pair in $h$ and in $gh$, and contributes $\pind{mt}$ and $\pind{ht}$.
Together these give
\begin{align*}
&\tind{h}\,(\pind{hm}-\pind{ht})+\tind{m}\,(\pind{mt}-\pind{hm})
+\tind{t}\,(\pind{ht}-\pind{mt})\\
&\qquad=\pind{hm}\,(\tind{h}-\tind{m})+\pind{mt}\,(\tind{m}-\tind{t})
+\pind{ht}\,(\tind{t}-\tind{h}).
\end{align*}
If one of $\pind{hm}$, $\pind{mt}$, $\pind{ht}$ is $1$, this is a difference of two of the
numbers $\tind{h}$, $\tind{m}$, $\tind{t}$; if two are, the sum telescopes to such a
difference. This contribution is therefore $0$ or $\pm1$.

The second comes from the turns at the junctions themselves. Let
$\pind{h}$, $\pind{m}$ and $\pind{t}$ be $1$ or $0$ according as the last pair of the
head, the first pair of the middle, and the first pair of the tail
is trivial. There is a turn at the junction of $g$ if
$\varepsilon_{\mathrm{h}}\neq\varepsilon_{\mathrm{m}}$, and it
contributes $\pind{h}-\pind{m}$; at the junction of $h$ if
$\varepsilon_{\mathrm{m}}=\varepsilon_{\mathrm{t}}$, contributing
$\pind{m}-\pind{t}$; and at the junction of $gh$ if
$\varepsilon_{\mathrm{h}}\neq\varepsilon_{\mathrm{t}}$, contributing
$\pind{h}-\pind{t}$. Either the three signs are equal or one of them
differs from the other two, and Table~\ref{tab:turns} lists, for
each of the four cases, the turns that are present and their total
contribution to $\windowcount(gh)-\windowcount(g)-\windowcount(h)$.
In every case it is $0$ or $\pm1$, and so
$\lvert\windowcount(gh)-\windowcount(g)-\windowcount(h)\rvert\le2$.

\begin{table}[htbp]
\centering
\begin{tabular}{@{}lll@{}}
signs & turns at the junctions of & contribution\\
\hline
$\varepsilon_{\mathrm{h}}=\varepsilon_{\mathrm{m}}
  =\varepsilon_{\mathrm{t}}$ & $h$ & $-(\pind{m}-\pind{t})$\\
$\varepsilon_{\mathrm{h}}=\varepsilon_{\mathrm{m}}
  \neq\varepsilon_{\mathrm{t}}$ & $gh$ & $\pind{h}-\pind{t}$\\
$\varepsilon_{\mathrm{h}}=\varepsilon_{\mathrm{t}}
  \neq\varepsilon_{\mathrm{m}}$ & $g$ & $-(\pind{h}-\pind{m})$\\
$\varepsilon_{\mathrm{m}}=\varepsilon_{\mathrm{t}}
  \neq\varepsilon_{\mathrm{h}}$ & $g$, $h$ and $gh$ &
  $(\pind{h}-\pind{t})-(\pind{h}-\pind{m})-(\pind{m}-\pind{t})=0$
\end{tabular}
\caption{The turns at the junctions in the proof of
Lemma~\ref{lemm:counts}.}
\label{tab:turns}
\end{table}

Finally, let one of the three parts be short. If it has a single
stable letter, the pairs and turns that are thereby absent are
omitted from the two computations, the corresponding numbers being
$0$, and the same estimates hold. If it is empty, the two junctions
at which it should meet another part are absent, and at most one
junction remains: the three terms of the comparison for the pair
count reduce to one, and each of the two contributions to the
window count reduces to a single difference of two numbers that are
$0$ or $1$, or to nothing. No pair and
no turn is counted twice, however short the parts, because each of
the expressions of $g$, $h$ and $gh$ has a single junction.
\end{proof}

By Lemma~\ref{lemm:homog}, the homogenisations
$\homog{\paircount}$ and $\homog{\windowcount}$ are homogeneous
quasimorphisms on $\lettergp$ with defects at most $2$ and at
most $4$. Like the syllable count, they are counting functions in
the manner of Brooks \cite{Bro81}. Fujiwara \cite{Fuj00} constructed
counting quasimorphisms on free products with amalgamation and on
HNN extensions; and Clay, Forester and Louwsma
\cite[Theorem~6.6]{CFL16} show that, whenever a group acts on a
tree, the following function is a quasimorphism with defect at most
$6$: on an element that shifts an axis, the greatest number of
non-overlapping copies of an oriented segment in the circuit that is
the quotient of the axis by the element, less that of the reversed
segment; and $0$ on an element that fixes a point. The homogenised pair count is a function of this
kind. In the Bass--Serre tree of the extension the stable letter
shifts an axis, and so does every element that is not conjugate into
the base. Such an element has a conjugate with a reduced expression
all of whose powers are reduced; the stable letters of that
expression are the edges of the circuit, and the
homogenised count is the number of its trivial pairs of sign $-1$,
less the number of those of sign $+1$, where the pair formed by the
last stable letter and the first is included. Each of these pairs
is a copy of the segment which joins the midpoints of two
consecutive edges of the axis of the stable letter, or of its
reverse, according to the sign of the pair. Two such copies have
disjoint interiors, even when, on a circuit of two edges, they have
both their endpoints in common; and two segments overlap, in the
sense of these authors, only if their intersection is a segment of
positive length. So every trivial pair is counted. A segment of two whole edges would not do, for the
copies at two trivial pairs that follow one another, as in a power
of the stable letter, share an edge. On the elements that are
conjugate into the base both functions vanish. We have estimated
the two counts directly because the powers of the test words that
are used in Section~\ref{sec:families} depend on the constants.

Each count has its test word. For the pair count it is the word
$\testword{w}=w\,a\,w\,a\,w\,a^{-2}$ of Section~\ref{sec:first},
with the stable letter for the free letter; for the window count it
is
\[
\testwordb{w}\coloneqq w\,a\,w\,a^{2}\,w\,\inv{a}\,w\,a^{-2},
\]
in which $a^{2}$ and $a^{-2}$ stand for $a\,a$ and
$\inv{a}\,\inv{a}$. The counts see these words as soon as the base
contains $\basegp$ and keeps it apart from the associated subgroups,
in the following sense.

\begin{lemm}[the test words]\label{lemm:testwords}
Suppose that $\basegp$ is a subgroup of $\hbase$, and that the only
element of $\basegp$ in the set $\assoc{-}\assoc{+}$ is the
identity. Let $w$ be a word in the generators of $\basegp$. If $w=1$
in $\basegp$, then $\testword{w}=1$ and $\testwordb{w}=1$ in
$\lettergp$. If $w\neq1$ in $\basegp$, then
$\homog{\paircount}(\testword{w})=1$ and
$\homog{\windowcount}(\testwordb{w})=2$.
\end{lemm}

\begin{proof}
If $w=1$ then $\testword{w}=a\,a\,a^{-2}=1$ and
$\testwordb{w}=a^{3}a^{-3}=1$. Let $w\neq1$. The set
$\assoc{+}\assoc{-}$ consists of the inverses of the elements of
$\assoc{-}\assoc{+}$, so the element $w$ of $\basegp$ lies in
neither set, and in particular in neither of the subgroups
$\assoc{+}$ and $\assoc{-}$.

Let $k\ge1$. As an expression in the stable letter,
$\testword{w}^{k}$ has the signs $+1,+1,-1,-1$ repeated $k$ times,
and between consecutive stable letters the elements $w$, $w$, $1$
and, from one period to the next, $w$. A pinch in it would be a
factor $a\,w\,\inv{a}$ with $w\in\assoc{-}$ or a factor
$\inv{a}\,w\,a$ with $w\in\assoc{+}$, and there is none. So the
expression is reduced. Its pairs of equal signs are the pairs
$a\,w\,a$, which are not trivial because
$w\notin\assoc{-}\assoc{+}$, and the pairs $\inv{a}\,1\,\inv{a}$,
which are trivial of sign $-1$. Hence
$\paircount(\testword{w}^{k})=k$, and the limit defining
$\homog{\paircount}(\testword{w})$ is $1$.

The expression $\testwordb{w}^{k}$ has the signs
$+1,+1,+1,-1,-1,-1$ repeated $k$ times, and between consecutive
stable letters the elements $w$, $1$, $w$, $w$, $1$ and, from one
period to the next, $w$. It is reduced, for the reason just given.
Its pairs $a\,w\,a$ and $\inv{a}\,w\,\inv{a}$ are not trivial,
because $w$ lies neither in $\assoc{-}\assoc{+}$ nor in
$\assoc{+}\assoc{-}$, and its trivial pairs are the pairs
$a\,1\,a$ and $\inv{a}\,1\,\inv{a}$, one of each in every period.
Each of them is immediately followed by a stable letter of the
opposite sign, except the last pair of the expression, and none is
immediately preceded by one, the stable letter before it having the
same sign with $w$ in between. Hence
$\windowcount(\testwordb{w}^{k})=2k-1$, and the limit defining
$\homog{\windowcount}(\testwordb{w})$ is $2$.
\end{proof}

\subsection{A group on two letters}\label{subsec:twoletters}

We may and do assume that the generators $g_{1},\dotsc,g_{m}$ of
$\basegp$ are nontrivial and pairwise distinct as elements of
$\basegp$. A generator that is trivial, or equal to another, can be
eliminated from the presentation; we cannot compute which generators
these are, but the presentation that results is finite and is fixed
once and for all. The assumption can also be met without any
knowledge of $\basegp$. Let $\mathfrak{A}_{5}$ be the alternating
group on five letters, which is perfect and is generated by two
elements, and pass from $\basegp$ to the group
$\basegp\times\mathfrak{A}_{5}^{m+1}$, with the generators
$(g_{j},d_{j})$ for $j\le m$, where $d_{j}$ has one fixed nontrivial
element of $\mathfrak{A}_{5}$ in the coordinates $j$ and $m+1$ and
is trivial in the others, and with two generators of each of the
$m+1$ factors $\mathfrak{A}_{5}$. These generators are nontrivial
and pairwise distinct, whatever $\basegp$ is. The new group is
finitely presented, and it is perfect if $\basegp$ is; and a word in
the generators of $\basegp$ is trivial in $\basegp$ exactly when the
word obtained from it on replacing each $g_{j}$ by the product of
$(g_{j},d_{j})$ and a word for $(1,\inv{d_{j}})$ is trivial in the
new group, whose set of trivial words is therefore
$\Sigma^{0}_{1}$-complete as well.

Intuitively, we adjoin three involutions to $\basegp$ and let the
stable letter carry the first to the second and the second to the
third, so that all three are conjugates of the first by powers of
$a$; and for each generator of $\basegp$ we let it carry one word in
the involutions to the product of the generator with another, so
that the generator too becomes a word in $a$ and the first
involution. The words are chosen so that these assignments define
an isomorphism between two subgroups, and so that no nontrivial
element of $\basegp$ is a product of an element of the one subgroup
and an element of the other. It is the second property that the
pair count will detect.

Formally, let $u_{0}$, $u_{1}$ and $u_{2}$ generate a free product
of three groups of order two, which we write
$\langle u_{0},u_{1},u_{2}\rangle$. The involutions $u_{i}$ are not
to be confused with the generator $u$ of $\cyc{2}*\cyc{3}$, which
does not occur in this section. An element of
$\langle u_{0},u_{1},u_{2}\rangle$ is an alternating product of
letters $u_{2}$ and of nontrivial elements of
$\langle u_{0},u_{1}\rangle$, which we call its \emph{gaps}; this is
its normal form with respect to the subgroups
$\langle u_{0},u_{1}\rangle$ and $\langle u_{2}\rangle$. For
$j\ge1$ let
\[
\stem{j}\coloneqq u_{2}\,(u_{0}u_{1})^{j}\,u_{2}\,
(u_{0}u_{1})^{j+1}\,u_{2}.
\]
Two lemmas prepare the associated subgroups: the first concerns the
elements $\stem{j}$, and the second the way in which the generators
of $\basegp$ are attached. Both will serve again in
Section~\ref{subsec:threeinv}, the first for another triple of
involutions that generate their free product.

\begin{lemm}[stems]\label{lemm:stems}
The subgroup of $\langle u_{0},u_{1},u_{2}\rangle$ generated by
$u_{0}$, $u_{1}$ and $\stem{1},\dotsc,\stem{m}$ is the free product
of $\langle u_{0},u_{1}\rangle$ and the free group on
$\stem{1},\dotsc,\stem{m}$. In the normal form of each of its
elements, every letter $u_{2}$ is next to a gap that is a nontrivial
power of $u_{0}u_{1}$.
\end{lemm}

\begin{proof}
Consider a product
\[
z_{0}\,\stem{j_{1}}^{\varepsilon_{1}}\,z_{1}\dotsm
\stem{j_{k}}^{\varepsilon_{k}}\,z_{k}
\]
with $k\ge1$, elements $z_{i}$ of $\langle u_{0},u_{1}\rangle$ and
signs $\varepsilon_{i}$, in which no $z_{i}$ is trivial between two
mutually inverse factors. The normal forms of the factors are
\[
\stem{j}=u_{2}\cdot(u_{0}u_{1})^{j}\cdot u_{2}\cdot
(u_{0}u_{1})^{j+1}\cdot u_{2},
\qquad
\inv{\stem{j}}=u_{2}\cdot(u_{0}u_{1})^{-j-1}\cdot u_{2}\cdot
(u_{0}u_{1})^{-j}\cdot u_{2},
\]
each with two gaps, which are nontrivial powers of $u_{0}u_{1}$.
Nothing cancels across a nontrivial $z_{i}$. Across a trivial
$z_{i}$ the two letters $u_{2}$ that meet cancel, and the gaps on
either side of them merge into a power of $u_{0}u_{1}$ whose
exponent is $j+j'+1$, $j-j'$, $j'-j$ or $-j-j'-1$, where $j$ and
$j'$ are the indices of the two factors, according to their signs.
As the factors are not mutually inverse, this exponent is not $0$,
and nothing further cancels. Hence the normal form of the product
contains the letter $u_{2}$, so that the product does not lie in
$\langle u_{0},u_{1}\rangle$; this proves the first assertion.
Moreover, each letter $u_{2}$ of the normal form is next to a gap of
one of the factors, merged or not, which proves the second.
\end{proof}

For the second lemma let $N$ be a group. Every element of the free
product $\basegp*N$ is an alternating product of nontrivial elements
of $\basegp$ and of $N$, its syllables.

\begin{lemm}[pads]\label{lemm:pads}
Let $N_{0}$ be a subgroup of $N$, and let
$\pad{1},\dotsc,\pad{m}$ be elements of $N$ such that
$\pad{j}\notin N_{0}$ for every $j$ and
$\inv{\pad{j}}\pad{j'}\notin N_{0}$ for $j\neq j'$. Then the
subgroup of $\basegp*N$ generated by $N_{0}$ and the elements
$g_{1}\pad{1},\dotsc,g_{m}\pad{m}$ has the following properties.
\begin{enumerate}
\item It is the free product of $N_{0}$ and the free group on
  $g_{1}\pad{1},\dotsc,g_{m}\pad{m}$.
\item Each of its elements outside $N_{0}$ has a syllable in
  $\basegp$.
\item Each of its elements whose normal form begins with a syllable
  in $\basegp$, and has no other syllable in $\basegp$, is of the
  form $g_{j}\pad{j}z$ with $z\in N_{0}$.
\end{enumerate}
\end{lemm}

\begin{proof}
Consider a product
$z_{0}\,(g_{j_{1}}\pad{j_{1}})^{\varepsilon_{1}}\,z_{1}\dotsm
(g_{j_{k}}\pad{j_{k}})^{\varepsilon_{k}}\,z_{k}$
with $k\ge1$, elements $z_{i}$ of $N_{0}$ and signs
$\varepsilon_{i}$, in which no $z_{i}$ is trivial between two
mutually inverse factors. Its syllables in $\basegp$ are the
elements $g_{j}^{\pm1}$ of its factors, except that two factors
$\inv{(g_{j}\pad{j})}$ and $g_{j'}\pad{j'}$ with a trivial $z_{i}$
between them give the single syllable $\inv{g_{j}}g_{j'}$, in which
$j\neq j'$; all these elements are nontrivial, by our assumption on
the generators. They are separated by elements $\pad{j}z$,
$z\,\inv{\pad{j'}}$ and $\pad{j}z\,\inv{\pad{j'}}$ of $N$, with
$z\in N_{0}$, and by nontrivial elements $z$ of $N_{0}$. The first
two are not trivial, because $\pad{j}\notin N_{0}$. The third is not
trivial if $j\neq j'$, because $\inv{\pad{j}}\pad{j'}\notin N_{0}$;
and if $j=j'$ it is a conjugate of $z$, which is then not trivial,
because the two factors on either side of it are mutually inverse.
Hence
the normal form of the product has the syllables in $\basegp$ just
listed; there is at least one, and the product does not lie in $N$.
This proves (1) and~(2). The normal form begins with a syllable in
$\basegp$ only if $z_{0}=1$ and $\varepsilon_{1}=1$, since
$z_{0}\,\inv{\pad{j_{1}}}$ is not trivial; the first factor then
contributes the syllable $g_{j_{1}}$ by itself, and further factors,
if there are any, contribute at least one further syllable in
$\basegp$. This proves (3).
\end{proof}

Now put
$\hbase\coloneqq\basegp*\langle u_{0},u_{1},u_{2}\rangle$, let
\[
\pad{j}\coloneqq u_{0}\,(u_{1}u_{2})^{j+2}\,u_{0}
\qquad(1\le j\le m),
\]
and let
\[
\assoc{+}\coloneqq\langle u_{0},u_{1},\stem{1},\dotsc,\stem{m}
\rangle,
\qquad
\assoc{-}\coloneqq\langle u_{1},u_{2},g_{1}\pad{1},\dotsc,
g_{m}\pad{m}\rangle.
\]

\begin{lemm}[the associated subgroups]\label{lemm:assoc}
The subgroups $\assoc{+}$ and $\assoc{-}$ of $\hbase$ have the
following properties.
\begin{enumerate}
\item The subgroup $\assoc{+}$ is the free product of
  $\langle u_{0},u_{1}\rangle$ and the free group on
  $\stem{1},\dotsc,\stem{m}$, and $\assoc{-}$ is the free product
  of $\langle u_{1},u_{2}\rangle$ and the free group on
  $g_{1}\pad{1},\dotsc,g_{m}\pad{m}$. Consequently there is an
  isomorphism $\hiso\colon\assoc{+}\to\assoc{-}$ with
  $\hiso(u_{0})=u_{1}$, $\hiso(u_{1})=u_{2}$ and
  $\hiso(\stem{j})=g_{j}\pad{j}$ for all $j$.
\item The only element of $\basegp$ in the set
  $\assoc{-}\assoc{+}$ is the identity.
\end{enumerate}
\end{lemm}

\begin{proof}
(1) The assertion on $\assoc{+}$ is Lemma~\ref{lemm:stems}. For
$\assoc{-}$ we apply Lemma~\ref{lemm:pads} with
$N=\langle u_{0},u_{1},u_{2}\rangle$ and
$N_{0}=\langle u_{1},u_{2}\rangle$. Its hypotheses hold: with
respect to the subgroups $\langle u_{0}\rangle$ and
$\langle u_{1},u_{2}\rangle$, the normal forms of $\pad{j}$ and, for
$j\neq j'$, of $\inv{\pad{j}}\pad{j'}=u_{0}(u_{1}u_{2})^{j'-j}u_{0}$
contain the letter $u_{0}$. The two free products of the statement
are free products of two groups of order two and of a free group of
rank $m$, and $\hiso$ is defined on the free factors.

(2) Let $y\in\assoc{-}$ and $z\in\assoc{+}$ be such that $yz$ is a
nontrivial element $h$ of $\basegp$. Then $y=h\,\inv{z}$, and as
$\inv{z}$ lies in $\langle u_{0},u_{1},u_{2}\rangle$ the normal form
of $y$ in $\hbase$ is $h$, followed by the syllable $\inv{z}$ unless
$z=1$. By Lemma~\ref{lemm:pads}(3), $y=g_{j}\pad{j}z'$ for some
$j$ and some $z'\in\langle u_{1},u_{2}\rangle$, so that
$\pad{j}z'=\inv{z}$ lies in $\assoc{+}$. But
$\pad{j}z'=u_{0}(u_{1}u_{2})^{j+2}u_{0}z'$, and since $j+2\ge3$ the
second letter $u_{2}$ of this element has the gap $u_{1}$ on both
sides, which is not a power of $u_{0}u_{1}$. This contradicts
Lemma~\ref{lemm:stems}.
\end{proof}

Let $\lettergp$ be the HNN extension of $\hbase$ by the isomorphism
$\hiso$ of Lemma~\ref{lemm:assoc}, with stable letter $a$. In
$\lettergp$ we have
\[
u_{1}=\inv{a}\,u_{0}\,a,\qquad u_{2}=a^{-2}\,u_{0}\,a^{2},\qquad
g_{j}=\inv{a}\,\stem{j}\,a\,\inv{\pad{j}},
\]
so that $\lettergp$ is generated by $a$ and $u_{0}$; and eliminating
the other generators by means of these equations shows that
\begin{equation}\label{eq:prestwo}
\lettergp=\langle a,u_{0}\mid u_{0}^{2},\ R'\rangle,
\end{equation}
where $R'$ consists of the relators of $\basegp$ with each $g_{j}$
replaced by the word $\inv{a}\,\stem{j}\,a\,\inv{\pad{j}}$ in $a$
and $u_{0}$. The group $\basegp$ is a subgroup of $\hbase$, hence of
$\lettergp$.

\begin{coro}[the test word on two letters]\label{coro:testhnn}
Let $w$ be a word in the generators of $\basegp$. If $w=1$ in
$\basegp$, then $\testword{w}=1$ in $\lettergp$. If $w\neq1$ in
$\basegp$, then $\homog{\paircount}(\testword{w})=1$.
\end{coro}

\begin{proof}
By Lemma~\ref{lemm:assoc}(2) the subgroup $\basegp$ of $\hbase$
satisfies the hypothesis of Lemma~\ref{lemm:testwords}.
\end{proof}

The group $\lettergp$ is generated by the two elements $a$ and
$\inv{a}u_{0}$, and the inverses of these are positive words in
them:
\begin{equation}\label{eq:positive}
\inv{a}=(\inv{a}u_{0})\,a\,(\inv{a}u_{0}),
\qquad
\inv{(\inv{a}u_{0})}=a\,(\inv{a}u_{0})\,a.
\end{equation}
Both equations are consequences of the relator $u_{0}^{2}$. These
are the two letters that we shall use in
Section~\ref{subsec:boolean}.

\subsection{A group on three involutions}\label{subsec:threeinv}

In planar Holant with the standard lettering the degrees of the
letters are involutions, and the group of Section~\ref{subsec:twoletters} will
not do as it stands. Suppose that three involutions generate a
group in which every relator has even length. The products of an
even number of generators form a subgroup of index two, and
conjugation by a generator is an automorphism of it. We shall need
a quasimorphism on the subgroup that is invariant under this
automorphism. We therefore make the HNN
extension symmetric, so that it has an automorphism of order two
inverting the stable letter. The pair count changes sign under such
an automorphism, and the window count is invariant.

Let $\basegp'$ be a second copy of $\basegp$, with generators
$g'_{1},\dotsc,g'_{m}$, let $u_{-1}$, $u_{0}$ and $u_{1}$ now
generate a free product of three groups of order two, written
$\langle u_{-1},u_{0},u_{1}\rangle$, and put
$\hbase\coloneqq\basegp*\basegp'*\langle u_{-1},u_{0},u_{1}\rangle$. Let
$\flip$ be the automorphism of $\hbase$ of order two that exchanges
$g_{j}$ with $g'_{j}$ for every $j$, exchanges $u_{-1}$ with
$u_{1}$, and fixes $u_{0}$. For $1\le j\le m$ let
\[
\stem{j}\coloneqq u_{1}\,(u_{-1}u_{0})^{j}\,u_{1}\,
(u_{-1}u_{0})^{j+1}\,u_{1},
\qquad
\pad{j}\coloneqq(u_{1}u_{-1})^{j+5},
\]
so that $\flip(\pad{j})=\inv{\pad{j}}$, and let
\begin{align*}
\assoc{+}&\coloneqq\langle u_{-1},u_{0},\ \stem{j},\
g'_{j}\inv{\pad{j}}\ (1\le j\le m)\rangle,\\
\assoc{-}&\coloneqq\flip(\assoc{+})
=\langle u_{1},u_{0},\ \flip(\stem{j}),\
g_{j}\pad{j}\ (1\le j\le m)\rangle.
\end{align*}

\begin{lemm}[the symmetric associated subgroups]\label{lemm:assocsym}
For the subgroups $\assoc{+}$ and $\assoc{-}=\flip(\assoc{+})$ just
defined the following hold.
\begin{enumerate}
\item The group $\assoc{+}$ is the free product of
  $\langle u_{-1},u_{0}\rangle$ and the free group on the $2m$
  elements $\stem{j}$ and $g'_{j}\inv{\pad{j}}$. Consequently there
  is an isomorphism $\hiso\colon\assoc{+}\to\assoc{-}$ with
  \[
  \hiso(u_{-1})=u_{0},\qquad\hiso(u_{0})=u_{1},\qquad
  \hiso(\stem{j})=g_{j}\pad{j},\qquad
  \hiso(g'_{j}\inv{\pad{j}})=\flip(\stem{j}),
  \]
  and it satisfies $\flip\circ\hiso\circ\flip=\inv{\hiso}$.
\item The only element of $\basegp$ in the set
  $\assoc{-}\assoc{+}$ is the identity.
\end{enumerate}
\end{lemm}

\begin{proof}
Let $\assoc{+}^{\circ}\coloneqq
\langle u_{-1},u_{0},\stem{1},\dotsc,\stem{m}\rangle$, a subgroup of
$\langle u_{-1},u_{0},u_{1}\rangle$. By Lemma~\ref{lemm:stems},
applied to the involutions $u_{-1},u_{0},u_{1}$ in this order,
$\assoc{+}^{\circ}$ is the free product of
$\langle u_{-1},u_{0}\rangle$ and the free group on the elements
$\stem{j}$, and in the normal form of each of its elements every
letter $u_{1}$ is next to a gap that is a nontrivial power of
$u_{-1}u_{0}$; here the gaps are the maximal factors in
$\langle u_{-1},u_{0}\rangle$. Applying $\flip$, we see that in the
normal form of an element of $\flip(\assoc{+}^{\circ})$ every letter
$u_{-1}$ is next to a maximal factor in
$\langle u_{0},u_{1}\rangle$ that is a nontrivial power of
$u_{1}u_{0}$.

We claim that $\pad{j}\notin
\assoc{+}^{\circ}\,\flip(\assoc{+}^{\circ})$ for every $j$, and that
$\inv{\pad{j}}\pad{j'}\notin\flip(\assoc{+}^{\circ})$ for
$j\neq j'$. An element of $\langle u_{-1},u_{0},u_{1}\rangle$ is a word in the three
generators without two equal consecutive letters, and words are
multiplied by cancelling equal letters at the junction. Thus if
$\pad{j}=zz'$ with $z\in\assoc{+}^{\circ}$ and
$z'\in\flip(\assoc{+}^{\circ})$, then the word
$\pad{j}=u_{1}u_{-1}u_{1}u_{-1}\dotsm u_{1}u_{-1}$ is the
concatenation of an initial piece of the word $z$ and a final piece
of the word $z'$. If the initial piece had at least five letters,
the second letter $u_{1}$ of $z$ would have the single letter
$u_{-1}$ on both sides, which is not a power of $u_{-1}u_{0}$; and
if the final piece had at least five letters, the last letter
$u_{-1}$ but one of $z'$ would have the single letter $u_{1}$ on
both sides, which is not a power of $u_{1}u_{0}$. Both pieces therefore
have at most four letters, whereas $\pad{j}$ has $2j+10$. For the second
part of the claim, $\inv{\pad{j}}\pad{j'}=(u_{1}u_{-1})^{j'-j}$ is a
nonempty word in $u_{1}$ and $u_{-1}$ alone, in which every maximal
factor in $\langle u_{0},u_{1}\rangle$ is the single letter $u_{1}$,
not a power of $u_{1}u_{0}$.

(1) Regard $\hbase$ as the free product of $\basegp$ and
$N\coloneqq\basegp'*\langle u_{-1},u_{0},u_{1}\rangle$, and put
$N_{0}\coloneqq\flip(\assoc{+}^{\circ})$. The subgroup generated by
$N_{0}$ and the elements $g_{j}\pad{j}$ is $\assoc{-}$, and by the
claim $\pad{j}\notin N_{0}$ for every $j$ and
$\inv{\pad{j}}\pad{j'}\notin N_{0}$ for $j\neq j'$. So
Lemma~\ref{lemm:pads} applies: $\assoc{-}$ is the free product of
$\flip(\assoc{+}^{\circ})$ and the free group on the elements
$g_{j}\pad{j}$; every element of $\assoc{-}$ outside
$\flip(\assoc{+}^{\circ})$ has a syllable in $\basegp$; and an
element of $\assoc{-}$ whose normal form begins with a syllable in
$\basegp$ and has no other is of the form $g_{j}\pad{j}z$ with
$z\in\flip(\assoc{+}^{\circ})$. Applying $\flip$, we obtain the
first assertion, and also that every element of $\assoc{+}$ outside
$\assoc{+}^{\circ}$ has a syllable in $\basegp'$. The isomorphism
$\hiso$ is defined on the free factors, and the identity
$\flip\circ\hiso\circ\flip=\inv{\hiso}$ is checked on the generators
$u_{0}$, $u_{1}$, $\flip(\stem{j})$ and $g_{j}\pad{j}$ of
$\assoc{-}$, which $\flip\circ\hiso\circ\flip$ sends to $u_{-1}$,
$u_{0}$, $g'_{j}\inv{\pad{j}}$ and $\stem{j}$ respectively.

(2) Let $y\in\assoc{-}$ and $z\in\assoc{+}$ be such that $yz$ is a
nontrivial element $h$ of $\basegp$. Then $z=\inv{y}h$ lies in
$\basegp*\langle u_{-1},u_{0},u_{1}\rangle$ and has no syllable in
$\basegp'$, so $z\in\assoc{+}^{\circ}$, and the normal form of
$y=h\,\inv{z}$ is $h$, followed by the syllable $\inv{z}$ unless
$z=1$. By Lemma~\ref{lemm:pads}(3), $y=g_{j}\pad{j}z'$ with
$z'\in\flip(\assoc{+}^{\circ})$, so that
$\pad{j}=\inv{z}\,\inv{z'}$ lies in
$\assoc{+}^{\circ}\,\flip(\assoc{+}^{\circ})$, contrary to the
claim.
\end{proof}

Let $\lettergp'$ be the HNN extension of $\hbase$ by the isomorphism
$\hiso$ of Lemma~\ref{lemm:assocsym}, with stable letter $a$. Since
$\flip\circ\hiso\circ\flip=\inv{\hiso}$, the automorphism $\flip$ of
$\hbase$ extends to an automorphism of $\lettergp'$ of order two
with $\flip(a)=\inv{a}$: it carries the relation
$\inv{a}\,z\,a=\hiso(z)$ to the relation
$a\,\flip(z)\,\inv{a}=\inv{\hiso}(\flip(z))$, which holds in
$\lettergp'$. Let
\[
\lettergp\coloneqq\lettergp'\rtimes\langle\flip\rangle
\]
be the corresponding semidirect product: the group generated by
$\lettergp'$ and an element of order two, again written $\flip$,
with $\flip\,g\,\flip=\flip(g)$ for $g\in\lettergp'$. In it
$\lettergp'$ has index two. In $\lettergp'$ we have
\[
u_{\pm1}=a^{\mp1}\,u_{0}\,a^{\pm1},\qquad
g_{j}=\inv{a}\,\stem{j}\,a\,\inv{\pad{j}},\qquad
g'_{j}=a\,\flip(\stem{j})\,\inv{a}\,\pad{j},
\]
so $\lettergp'$ is generated by $a$ and $u_{0}$, and $\lettergp$ by
the three involutions
\[
t_{0}\coloneqq a\,\flip,\qquad t_{1}\coloneqq\flip,\qquad
t_{2}\coloneqq\flip\,u_{0},
\]
for which $a=t_{0}t_{1}$ and $u_{0}=t_{1}t_{2}$. Eliminating the
other generators as before, we find
\begin{equation}\label{eq:presthree}
\lettergp=\langle t_{0},t_{1},t_{2}\mid
t_{0}^{2},\ t_{1}^{2},\ t_{2}^{2},\ (t_{1}t_{2})^{2},\ R'\rangle,
\end{equation}
where $R'$ consists of the relators of $\basegp$ with each $g_{j}$
replaced by the word $\inv{a}\,\stem{j}\,a\,\inv{\pad{j}}$, written
in the $t_{i}$; the relators of $\basegp'$ are the conjugates of
these by $t_{1}$. Every relator has even length, and $\lettergp'$
consists of the elements that are products of an even number of the
$t_{i}$.

Under $\flip$ the two counts of $\lettergp'$ behave as announced.
Indeed $\flip$ carries a reduced expression to a reduced expression
with the opposite signs, and it exchanges $\assoc{+}$ with
$\assoc{-}$; so it carries trivial pairs to trivial pairs of the
opposite sign, and it preserves the relations of following and of
preceding among stable letters. Hence
\begin{equation}\label{eq:flipcounts}
\homog{\paircount}\circ\flip=-\homog{\paircount},
\qquad
\homog{\windowcount}\circ\flip=\homog{\windowcount}.
\end{equation}
As $\homog{\windowcount}$ is constant on the conjugacy classes of
$\lettergp'$, it is invariant under conjugation by every element of
$\lettergp$.

The group $\basegp$ is a subgroup of $\hbase$, hence of
$\lettergp'$, and both test words are words in the generators of
$\lettergp'$.

\begin{coro}[the test words in the symmetric extension]
\label{coro:testsym}
Let $w$ be a word in the generators of $\basegp$. If $w=1$ in
$\basegp$, then $\testword{w}=1$ and $\testwordb{w}=1$ in
$\lettergp'$. If $w\neq1$ in $\basegp$, then
$\homog{\paircount}(\testword{w})=1$ and
$\homog{\windowcount}(\testwordb{w})=2$.
\end{coro}

\begin{proof}
By Lemma~\ref{lemm:assocsym}(2) the subgroup $\basegp$ of $\hbase$
satisfies the hypothesis of Lemma~\ref{lemm:testwords}.
\end{proof}

\subsection{A group on an involution and an element of order three}
\label{subsec:twothree}

For planar \#CSP on five values we shall use the letters of two
blocks, of two values and of three, whose nontrivial degrees have
orders two and three (Theorem~C). That every countable group is a subgroup
of a quotient of $\cyc{2}*\cyc{3}$, that is, of a group generated by
an element of order at most two and an element of order at most
three, is a theorem of Levin \cite{Lev68}; McCool
\cite[Theorem~2]{McC70} and Hall \cite{Hal74} gave further proofs,
and in the book of Lyndon and Schupp it is an application of small
cancellation theory \cite[Ch.~V, Theorem~10.3]{LS77}. We need such a
group together with a quasimorphism that is positive on a test word.

The counts of this section do not reach such a group directly, for a
group generated by an element of order two and an element of order
three cannot be obtained as in the two preceding subsections. Unless
it is $\cyc{2}*\cyc{3}$ itself, it
fixes a point whenever it acts on a tree without inverting an edge:
the two generators have fixed points
\cite[Ch.~I, \S6.3.1]{Ser80}, and if their sets of fixed points were
disjoint, a ping-pong argument on the two sides of an edge of the
path that joins these sets would show the group to be the free
product of the groups generated by the two elements. It is therefore neither an HNN
extension nor a nontrivial free product with amalgamation
\cite[Ch.~I, Theorem~15]{Ser80}.

We let such a group act on three
trees at once instead, by a construction that we take from Hall
\cite[\S5.8, Lemma~20]{Hal74}. In his lemma the element of order two
is a triple of involutions which generate a group containing the
given one, the element of order three permutes the three coordinates
cyclically, and elements with a single nontrivial coordinate are
obtained from commutators. We apply the construction to the three
involutions of Section~\ref{subsec:threeinv}, so that the window
count is at hand in each coordinate: the group will be a subgroup of
the product of three copies of the group on three involutions,
extended by a cyclic permutation of the coordinates. The
construction requires the base group to be \emph{perfect}, that is,
equal to its commutator subgroup, so that each of its elements is a
product of commutators; and we begin by providing such a group.

Finitely presented perfect groups with undecidable word problem are
known: Gonz\'alez-Acu\~na, Gordon and Simon
\cite[Proposition~3.1]{GGS10} embed every finitely presented group,
effectively, in a finitely presented perfect group, which they
obtain as a free product with amalgamation. The group on three
involutions gives another proof, in which coordinates permuted by a
finite group, and commutators that isolate a coordinate, make a
first appearance.

\begin{lemm}[a perfect base group]\label{lemm:perfect}
There is a finitely presented perfect group whose set of trivial
words is $\Sigma^{0}_{1}$-complete.
\end{lemm}

\begin{proof}
Let $\lettergp$ be the group on three involutions of
Section~\ref{subsec:threeinv}. It is finitely presented and contains
$\basegp$, and its abelianisation, being generated by involutions,
has exponent at most two; so $h^{2}$ is a product of commutators
for every $h\in\lettergp$. Let the alternating group
$\mathfrak{A}_{5}$ permute the coordinates of $\lettergp^{5}$, and
form the semidirect product $\lettergp^{5}\rtimes\mathfrak{A}_{5}$,
which is finitely presented. Multiplying the coordinates of a tuple
and passing to the abelianisation of $\lettergp$ defines a
homomorphism from this group to a finite group. Its kernel
$\widehat{\basegp}$ consists of the elements
$(h_{1},\dotsc,h_{5})\,\sigma$, with $\sigma\in\mathfrak{A}_{5}$, for
which $h_{1}\dotsm h_{5}$ is a product of commutators, and it is
finitely presented \cite[Ch.~II, Proposition~4.2]{LS77}. The map
$h\mapsto(h,h,1,1,1)$ embeds $\lettergp$, and with it $\basegp$, in
$\widehat{\basegp}$; so the set of trivial words of
$\widehat{\basegp}$ is $\Sigma^{0}_{1}$-complete. It remains to show
that $\widehat{\basegp}$ is perfect.

For $h\in\lettergp$ and distinct indices $i$ and $j$ write
$h^{(i,j)}$ for the tuple with $h$ in position $i$, $\inv{h}$ in
position $j$ and $1$ elsewhere; it lies in $\widehat{\basegp}$.
Given three distinct indices $i$, $j$ and $j'$, let
$\sigma\in\mathfrak{A}_{5}$ exchange $j$ with $j'$ and the two
remaining indices with each other. Then
\[
\inv{\bigl(h^{(i,j)}\bigr)}\cdot\sigma\,h^{(i,j)}\,\inv{\sigma}
=\inv{\bigl(h^{(i,j)}\bigr)}\,h^{(i,j')}=h^{(j,j')},
\]
so every tuple $h^{(j,j')}$ is a commutator of elements of
$\widehat{\basegp}$. So is the tuple
$([h,h'],1,1,1,1)=[h^{(1,2)},h'^{(1,3)}]$, for all
$h,h'\in\lettergp$. Now a tuple $(h_{1},\dotsc,h_{5})$ of
$\widehat{\basegp}$, multiplied on the right by $h_{2}^{(1,2)}$,
$h_{3}^{(1,3)}$, $h_{4}^{(1,4)}$ and $h_{5}^{(1,5)}$ in turn,
becomes $(h_{1}\dotsm h_{5},1,1,1,1)$, whose first coordinate is a
product of commutators. Hence every tuple of $\widehat{\basegp}$ is
a product of commutators of elements of $\widehat{\basegp}$; and
every element of $\mathfrak{A}_{5}$ is one, as that group is perfect.
\end{proof}

By Lemma~\ref{lemm:perfect} we may take for $\basegp$ a perfect
group, and we do so in the rest of this section and in the
constructions on five values of Sections \ref{subsec:csp},
\ref{subsec:reflection} and~\ref{subsec:integer}. The
construction of Section~\ref{subsec:threeinv} is thus carried out
twice: with the group of Theorem~\ref{theo:novikovboone} it gives
the perfect group $\widehat{\basegp}$ of the lemma, and with
$\widehat{\basegp}$ as the group $\basegp$ it gives the group
$\lettergp$ that we use from now on. Sections \ref{subsec:hnn}
to~\ref{subsec:threeinv} ask of $\basegp$ only that it be finitely
presented, with a complete set of trivial words and with generators
that are nontrivial and pairwise distinct; so they apply both times.
Let
$\lettergp$ be the group on three involutions built from this
$\basegp$, with its generators $t_{0},t_{1},t_{2}$, its subgroup
$\lettergp'$ of index two, and the elements $a=t_{0}t_{1}$ and
$u_{0}=t_{1}t_{2}$.

Let a group of order three, generated by $s$, permute the
coordinates of $\lettergp^{3}$ cyclically, and let
$\lettergp^{3}\rtimes\langle s\rangle$ be the semidirect product, in
which $s\,(h_{0},h_{1},h_{2})\,\inv{s}=(h_{1},h_{2},h_{0})$. For a
word $x$ in $t_{0},t_{1},t_{2}$ we write $\hat{x}$ for the same word
in the three elements
\[
\hat{t}_{i}\coloneqq(t_{i},t_{i+1},t_{i+2})
\qquad(i\in\{0,1,2\}),
\]
with indices modulo $3$; the first coordinate of $\hat{x}$ is $x$.
Note that $\hat{x}$ depends on the word $x$, and not only on the
element of $\lettergp$ that $x$ represents: the word
$(t_{1}t_{2})^{2}$ represents the identity, whereas the second
coordinate of its hat is $(t_{2}t_{0})^{2}$, which is not trivial.
The elements $\hat{t}_{i}$ are involutions, and
$s\,\hat{t}_{i}\,\inv{s}=\hat{t}_{i+1}$. Let $\tripgp$ be the
subgroup generated by $\hat{t}_{0}$ and $s$, an element of order
two and an element of order three. It contains $\hat{t}_{1}$ and
$\hat{t}_{2}$, and hence $\hat{x}$ for every word $x$. As
$t_{2}t_{0}=\inv{(au_{0})}$, we have
\[
\hat{a}=\hat{t}_{0}\hat{t}_{1}
=\bigl(a,\ u_{0},\ \inv{(au_{0})}\bigr),
\qquad
\widehat{au_{0}}=\hat{t}_{0}\hat{t}_{2}
=\bigl(au_{0},\ \inv{a},\ u_{0}\bigr),
\]
and therefore, $u_{0}$ being an involution,
\begin{equation}\label{eq:squares}
\hat{a}^{2}=\bigl(a^{2},\ 1,\ (au_{0})^{-2}\bigr),
\qquad
\bigl(\widehat{au_{0}}\bigr)^{2}
=\bigl((au_{0})^{2},\ a^{-2},\ 1\bigr).
\end{equation}
Each of these two elements has a trivial coordinate, in a different
place, and the construction rests on this.

\begin{lemm}[lifts to one coordinate]\label{lemm:triple}
Let $\basegp$ be perfect.
\begin{enumerate}
\item For each generator $g_{j}$ of $\basegp$ there is a word
  $\check{g}_{j}$ in $\hat{t}_{0},\hat{t}_{1},\hat{t}_{2}$ which
  represents the element $(g_{j},1,1)$ of $\tripgp$.
\item The subgroup $\tripgp'\coloneqq\tripgp\cap(\lettergp')^{3}$
  is normal of finite index in $\tripgp$, and
  \[
  \qm_{\tripgp}(h_{0},h_{1},h_{2})\coloneqq
  \homog{\windowcount}(h_{0})+\homog{\windowcount}(h_{1})
  +\homog{\windowcount}(h_{2})
  \]
  is a homogeneous quasimorphism on $\tripgp'$, with defect at most
  $12$, which is invariant under conjugation by every element of
  $\tripgp$.
\end{enumerate}
\end{lemm}

\begin{proof}
(1) Let $\lettergp_{a}$ and $\lettergp_{au_{0}}$ be the normal
subgroups of $\lettergp$ generated by $a^{2}$ and by $(au_{0})^{2}$.
Modulo $a^{2}=(t_{0}t_{1})^{2}$ the involutions $t_{0}$ and $t_{1}$
commute, and $t_{1}$ commutes with $t_{2}$ in $\lettergp$. So in
$\lettergp/\lettergp_{a}$ the generator $t_{1}$ is central, and this
quotient is a quotient of the product of a group of order two with
the infinite dihedral group $\cyc{2}*\cyc{2}$. Likewise $t_{2}$ is
central in $\lettergp/\lettergp_{au_{0}}$, because
$(au_{0})^{2}=(t_{0}t_{2})^{2}$. Both quotients are solvable, and a
perfect group has trivial image in a solvable group; hence
$\basegp\subseteq\lettergp_{a}\cap\lettergp_{au_{0}}$.

Let $p\in\lettergp_{a}$. It is a product of elements
$x\,a^{\pm2}\,\inv{x}$, for words $x$ in $t_{0},t_{1},t_{2}$. The
product of the elements $\hat{x}\,\hat{a}^{\pm2}\,\inv{\hat{x}}$ of
$\tripgp$, taken in the same order and with the same signs, has
first coordinate $p$ and, by \eqref{eq:squares}, second coordinate
$1$. In the same way every $p'\in\lettergp_{au_{0}}$ is the first
coordinate of a product of conjugates of
$(\widehat{au_{0}})^{\pm2}$ in $\tripgp$, whose third coordinate is
$1$. The commutator of two such products is $([p,p'],1,1)$. Now
each $g_{j}$ is a product of commutators $[p,p']$ of elements of
$\basegp$, because $\basegp$ is perfect, and these elements lie in
$\lettergp_{a}\cap\lettergp_{au_{0}}$. This gives a word for
$(g_{j},1,1)$.

(2) The subgroup $(\lettergp')^{3}$ is normal of finite index in
$\lettergp^{3}\rtimes\langle s\rangle$, so its intersection with
$\tripgp$ is normal of finite index in $\tripgp$. The function
$\qm_{\tripgp}$ is the sum of three homogeneous quasimorphisms with
defect at most $4$, each of which depends on one coordinate; so it
is a homogeneous quasimorphism with defect at most $12$. It is
invariant under conjugation by $\lettergp^{3}$, because
$\homog{\windowcount}$ is invariant under conjugation by
$\lettergp$ (Section~\ref{subsec:threeinv}), and under conjugation
by $s$, which permutes its three terms.
\end{proof}

We fix words $\check{g}_{j}$ as in the lemma. For a word $w$ in the
generators of $\basegp$ let $\check{w}$ be the word obtained from
$w$ by replacing each $g_{j}$ by $\check{g}_{j}$, and put
\[
\testwordc{w}\coloneqq
\check{w}\,\hat{a}\,\check{w}\,\hat{a}^{2}\,\check{w}\,
\hat{a}^{-1}\,\check{w}\,\hat{a}^{-2},
\]
the second test word with $\check{w}$ in place of $w$ and $\hat{a}$
in place of $a$. The second and third coordinates of $\check{w}$ are
trivial, and the exponents of $\hat{a}$ add up to $0$; hence
\begin{equation}\label{eq:triplecoords}
\testwordc{w}=\bigl(\testwordb{w},\,1,\,1\bigr)
\qquad\text{in }\tripgp.
\end{equation}
In particular $\testwordc{w}$ lies in $\tripgp'$, and
$\qm_{\tripgp}(\testwordc{w})=\homog{\windowcount}(\testwordb{w})=2$
if $w\neq1$ in $\basegp$, by Corollary~\ref{coro:testsym}.

The words $\check{g}_{j}$ depend on finitely many choices: an
expression of each generator $g_{j}$ as a product of commutators in
$\basegp$; for the first entry of each of these commutators, an
expression as a product of conjugates of $a^{\pm2}$ in $\lettergp$;
and for the second entry, one as a product of conjugates of
$(au_{0})^{\pm2}$. Such expressions exist by the proof just given,
and a search finds them: the groups $\basegp$ and $\lettergp$ are
finitely presented, so the products of commutators, and of
conjugates, that are equal to a given word can be enumerated. We
choose them once and for all, as we chose the presentation of
$\basegp$.

\subsection{A group with a reflection}\label{subsec:mirror}

In Section~\ref{subsec:reflection} tensors may be reflected, and the
word of a tile is then read in both directions. For words in an
element $u$ of order two and an element $s$ of order three, with its
inverse, this has the following meaning. The reversal of such a word
is the inverse of the word in which $s$ and $\inv{s}$ have been
exchanged. So if the group has an automorphism that fixes $u$ and
inverts $s$, the reversed word represents the inverse of the image
of the original one, and a homogeneous quasimorphism that changes
sign under the automorphism takes the same value on both. The group
$\tripgp$ of Section~\ref{subsec:twothree} has no evident symmetry
of this kind: its three coordinates show the involutions
$t_{0},t_{1},t_{2}$ in their three cyclic orders, and a symmetry
that inverts $s$ would have to reverse the order. In this subsection
we construct a second group on an involution and an element of order
three, which has such a symmetry.

The idea is to take six coordinates in the place of three, one for
each order of the three involutions. The symmetric group permutes
them, and a transposition provides the symmetry. What does not carry
over at once is the lifting of $\basegp$ to a single coordinate. In
Lemma~\ref{lemm:triple} the first coordinate was told apart from
each of the other two by the relation $(t_{1}t_{2})^{2}=1$, because
the two involutions that commute stand in different places in the
three cyclic orders. In the orders $t_{0},t_{1},t_{2}$ and
$t_{0},t_{2},t_{1}$ they stand in the same places. These are the two
orders that the symmetry exchanges, and we know no relation of
$\lettergp$ that would separate them. We therefore pass first to
another group on three involutions, in which the product of the
first and the third has order four. It is obtained by the same
construction once more, with the eight symmetries of a square in the
place of the three cyclic permutations. The two constructions have a
common form, and we begin with three lemmas on it.

Let $\perms$ be a finite group and $\lettergp$ a group; in Lemmas
\ref{lemm:isolate} and~\ref{lemm:coordsum} the group $\lettergp$ is
arbitrary, and from Lemma~\ref{lemm:square} on it is again the group
on three involutions. We write $\lettergp^{\perms}$ for the group of the
tuples $h=(h_{\sigma})_{\sigma\in\perms}$ of elements of
$\lettergp$, which have one coordinate for each element of $\perms$,
and we call the coordinate of the identity of $\perms$ the
\emph{first coordinate}. For $g\in\lettergp$ we write $\one{g}$ for
the tuple with $g$ in the first coordinate and $1$ in all the
others. The group
$\perms$ permutes the coordinates, and
$\lettergp^{\perms}\rtimes\perms$ denotes the semidirect product in
which
\[
\sigma\,h\,\inv{\sigma}=(h_{\sigma'\sigma})_{\sigma'\in\perms}
\qquad(\sigma\in\perms,\ h\in\lettergp^{\perms}).
\]
For the group of order three generated by $s$ this is the group
$\lettergp^{3}\rtimes\langle s\rangle$ of
Section~\ref{subsec:twothree}, the coordinate of $s^{i}$ being the
one that was written $h_{i}$ there, so that the first coordinate is
the one that was so called.

\begin{lemm}[isolating a coordinate]\label{lemm:isolate}
Let $\mathcal{T}$ be a subgroup of $\lettergp^{\perms}$ such that
every element of $\lettergp$ is the first coordinate of some
$h\in\mathcal{T}$, and for $\sigma\in\perms$ let
$\lettergp_{\sigma}$ be the set of the first coordinates of the
elements $h\in\mathcal{T}$ with $h_{\sigma}=1$.
\begin{enumerate}
\item Every $\lettergp_{\sigma}$ is a normal subgroup of
  $\lettergp$.
\item Let $N$ be a perfect subgroup of $\lettergp$ that is contained
  in $\lettergp_{\sigma}$ for every $\sigma\neq1$. Then
  $\one{g}\in\mathcal{T}$ for every $g\in N$.
\end{enumerate}
\end{lemm}

\begin{proof}
(1) Taking the first coordinate is a homomorphism from $\mathcal{T}$
onto $\lettergp$, and $\lettergp_{\sigma}$ is the image under it of
the kernel of the homomorphism $h\mapsto h_{\sigma}$, a normal
subgroup of $\mathcal{T}$.

(2) We prove the following for every set of elements of $\perms$
other than the identity, by induction on the number of its elements:
every element of $N$ is the first coordinate of some
$h\in\mathcal{T}$ that is trivial in all the coordinates of the set.
For the empty set this is the hypothesis on $\mathcal{T}$. Let it
hold for a set, and let $\sigma\neq1$ be a further element of
$\perms$. Given two elements $g$ and $g'$ of $N$, choose
$h\in\mathcal{T}$ whose first coordinate is $g$ and which is trivial
in the coordinates of the set, and $h'\in\mathcal{T}$ whose first
coordinate is $g'$ and which is trivial in the coordinate of
$\sigma$; the latter exists because
$N\subseteq\lettergp_{\sigma}$. The commutator
$[h,h']$ lies in $\mathcal{T}$. It is trivial in the coordinates of
the set and in that of $\sigma$, and its first coordinate is
$[g,g']$. Now the elements of $N$ that are the first coordinate of
some $h\in\mathcal{T}$ trivial in these coordinates form a subgroup
of $N$. It contains all
commutators of elements of $N$, and these generate $N$. This proves
the statement for the enlarged set; and for the set of all the
elements other than the identity it is the assertion.
\end{proof}

The lemma turns the lifting of a perfect group into a question about
relations. Let an element of $\mathcal{T}$ be trivial in the
coordinate of $\sigma$. Its first coordinate lies in
$\lettergp_{\sigma}$; and if imposing that coordinate on $\lettergp$
as a relation leaves a solvable quotient, then
$\lettergp/\lettergp_{\sigma}$ is solvable, and
$N\subseteq\lettergp_{\sigma}$ because a perfect group has trivial
image in a solvable one. Part~(1) of Lemma~\ref{lemm:triple} was
proved in this way, with the two elements displayed in
\eqref{eq:squares}. For
three involutions the relations that will serve are the following.

\begin{lemm}[three involutions]\label{lemm:solvable}
Let a group be generated by elements $z_{0}$, $z_{1}$ and $z_{2}$ of
order at most two, of which $z_{1}$ and $z_{2}$ commute. Then the
group is solvable in each of the following cases:
\begin{enumerate}
\item one of the three generators is trivial;
\item the generator $z_{0}$ commutes with $z_{1}$ or with $z_{2}$;
\item $(z_{0}z_{1})^{4}=1$ and $(z_{0}z_{2})^{4}=1$.
\end{enumerate}
\end{lemm}

\begin{proof}
A group generated by two elements of order at most two is a quotient
of the infinite dihedral group $\cyc{2}*\cyc{2}$, which has an
infinite cyclic subgroup of index two, and is therefore solvable.
This is case~(1). In case~(2) one of $z_{1}$ and $z_{2}$ commutes
with all three generators; it generates a central subgroup, the
quotient by which is generated by the other two generators, and the
group is solvable again.

In case~(3) put $z'_{1}\coloneqq z_{0}z_{1}z_{0}$ and
$z'_{2}\coloneqq z_{0}z_{2}z_{0}$. As
$(z_{1}z'_{1})^{2}=(z_{1}z_{0})^{4}=1$, the elements $z_{1}$ and
$z'_{1}$, of order at most two, commute; likewise $z_{2}$ and
$z'_{2}$ commute; and $z'_{1}$ and $z'_{2}$ commute because $z_{1}$
and $z_{2}$ do. Hence each of $z_{1}$ and $z'_{2}$ commutes with
each of $z_{2}$ and $z'_{1}$, and the elements $z_{1}z'_{2}$ and
$z_{2}z'_{1}$ generate an abelian subgroup. It is normal.
Conjugation by $z_{0}$ exchanges $z_{1}$ with $z'_{1}$ and $z_{2}$
with $z'_{2}$, and so carries $z_{1}z'_{2}$ to
$z'_{1}z_{2}=\inv{(z_{2}z'_{1})}$ and $z_{2}z'_{1}$ to
$z'_{2}z_{1}=\inv{(z_{1}z'_{2})}$; conjugation by $z_{1}$ inverts
$z_{1}z'_{2}$ and fixes $z_{2}z'_{1}$; and conjugation by $z_{2}$
fixes the first and inverts the second. In the quotient by this
subgroup the image of $z_{2}$ is that of $z'_{1}=z_{0}z_{1}z_{0}$,
so the quotient is generated by the images of $z_{0}$ and $z_{1}$
and is solvable.
\end{proof}

In case~(3) the group is a quotient of the group of symmetries of
the tessellation of the plane by squares, which is generated by the
reflections in the sides of a triangle with the angles $\pi/4$,
$\pi/4$ and $\pi/2$; there the two elements $z_{1}z'_{2}$ and
$z_{2}z'_{1}$ of the proof are translations.

Quasimorphisms pass from $\lettergp$ to
$\lettergp^{\perms}\rtimes\perms$ by summation over the coordinates.

\begin{lemm}[sums over coordinates]\label{lemm:coordsum}
Let $\lettergp'$ be a normal subgroup of finite index in
$\lettergp$, and $\qm$ a homogeneous quasimorphism on $\lettergp'$,
with defect at most $D$, which is invariant under conjugation by
every element of $\lettergp$. Let $\varepsilon$ be a homomorphism
from $\perms$ to the group $\{1,-1\}$. Then $(\lettergp')^{\perms}$
is a normal subgroup of finite index in
$\lettergp^{\perms}\rtimes\perms$, and
\[
\qm_{\varepsilon}(h)\coloneqq
\sum_{\sigma\in\perms}\varepsilon(\sigma)\,\qm(h_{\sigma})
\]
is a homogeneous quasimorphism on it, with defect at most
$\lvert\perms\rvert\,D$, where $\lvert\perms\rvert$ is the order of
$\perms$; and
\[
\qm_{\varepsilon}\bigl(h'\sigma\cdot h\cdot\inv{(h'\sigma)}\bigr)
=\varepsilon(\sigma)\,\qm_{\varepsilon}(h)
\]
for all $h\in(\lettergp')^{\perms}$, $h'\in\lettergp^{\perms}$ and
$\sigma\in\perms$.
\end{lemm}

\begin{proof}
Reducing every coordinate modulo $\lettergp'$ is a homomorphism from
$\lettergp^{\perms}\rtimes\perms$ to the finite group
$(\lettergp/\lettergp')^{\perms}\rtimes\perms$, and
$(\lettergp')^{\perms}$ is its kernel. For each $\sigma$ the
function $h\mapsto\qm(h_{\sigma})$ is the composite of a
homomorphism with $\qm$, hence a homogeneous quasimorphism with
defect at most $D$; and $\qm_{\varepsilon}$ is a combination of
$\lvert\perms\rvert$ such functions with coefficients $\pm1$.
Conjugation by $h'$ conjugates each coordinate of $h$ by an element
of $\lettergp$, and does not change $\qm_{\varepsilon}(h)$.
Conjugation by $\sigma$ gives the tuple with the coordinate
$h_{\sigma'\sigma}$ at $\sigma'$, and
\[
\sum_{\sigma'}\varepsilon(\sigma')\,\qm(h_{\sigma'\sigma})
=\sum_{\sigma'}\varepsilon(\sigma'\inv{\sigma})\,\qm(h_{\sigma'})
=\varepsilon(\sigma)\,\qm_{\varepsilon}(h).\qedhere
\]
\end{proof}

When $\varepsilon$ is trivial the sum is invariant under conjugation
by the whole semidirect product; part~(2) of
Lemma~\ref{lemm:triple} is the case of a group of order three.

\begin{figure}[htbp]
\centering
\begin{tikzpicture}[
  cvtx/.style={circle,fill=black,inner sep=1.6pt},
  num/.style={font=\scriptsize},
  lab/.style={font=\small}]
  \coordinate (c0) at (0,0);
  \coordinate (c1) at (2.4,0);
  \coordinate (c2) at (2.4,2.4);
  \coordinate (c3) at (0,2.4);
  \draw[thick] (c0) -- (c1) -- (c2) -- (c3) -- cycle;
  \draw[dashed] (1.2,-0.55) -- (1.2,2.95);
  \draw[dashed] (-0.45,-0.45) -- (2.85,2.85);
  \node[lab,above] at (1.2,2.95) {$t'_{0}$};
  \node[lab,anchor=south west] at (2.8,2.8) {$t'_{2}$};
  \foreach \i in {0,1,2,3}{\node[cvtx] at (c\i) {};}
  \node[num] at (0.48,0.22) {$0$};
  \node[num,anchor=south east] at (2.26,0.08) {$1$};
  \node[num] at (1.92,2.18) {$2$};
  \node[num,anchor=north west] at (0.14,2.32) {$3$};
  \node[lab,anchor=east] at (-0.5,-0.12) {$1$};
  \node[lab,anchor=north west] at (2.48,-0.02) {$t_{0}$};
  \node[lab,anchor=west] at (2.56,2.2) {$t_{2}$};
  \node[lab,anchor=south east] at (-0.08,2.42) {$t_{1}$};
\end{tikzpicture}
\caption{The square, with its corners numbered inside and labelled
outside, and the axes of the reflections $t'_{0}$ and $t'_{2}$.}
\label{fig:square}
\end{figure}
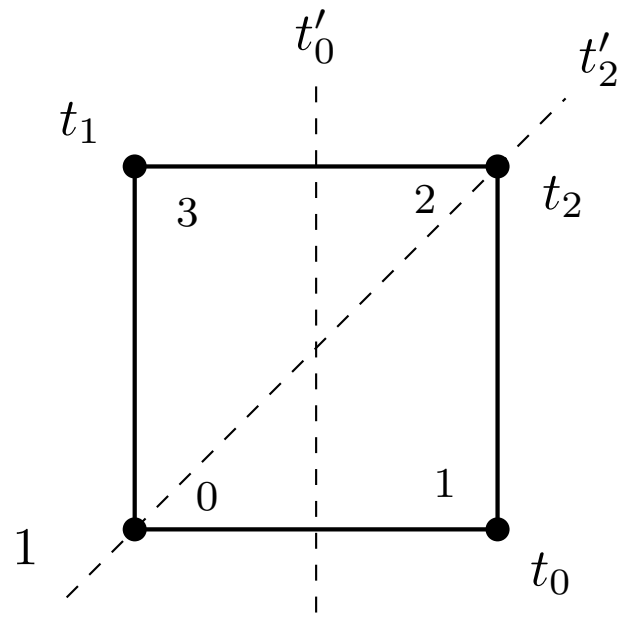

We now turn to the square. Let $\lettergp$ be the group on three
involutions that was fixed in Section~\ref{subsec:twothree}, with
its generators $t_{0},t_{1},t_{2}$, its subgroup $\lettergp'$ and
the element $a=t_{0}t_{1}$; it is built from a perfect group
$\basegp$. Let the corners of a square be numbered $0,1,2,3$ in
their cyclic order, as integers modulo $4$, and let $\sqgp$ be the
group of the eight symmetries of the square, regarded as the
permutations $k\mapsto\pm k+j$ of its corners. We label the corners
$0$, $1$, $2$ and $3$ by the elements $1$, $t_{0}$, $t_{2}$ and
$t_{1}$ of $\lettergp$ (Figure~\ref{fig:square}). One corner thus
carries the trivial element, the two involutions that commute are
neighbours, and $t_{0}$ and $t_{1}$, whose product is $a$, are
opposite to each other.

For a corner $k$ let
\[
\corner{k}\in\lettergp^{\sqgp}
\]
be the tuple whose coordinate at $\sigma$ is the label of the corner
$\sigma(k)$. With the coordinates written in the order of the
symmetries $k\mapsto k$, $k+1$, $k+2$, $k+3$, $-k$, $1-k$, $2-k$,
$3-k$, the four tuples are
\begin{align*}
\corner{0}&=(1,\ t_{0},\ t_{2},\ t_{1},\ \ 1,\ t_{0},\ t_{2},\ t_{1}),\\
\corner{1}&=(t_{0},\ t_{2},\ t_{1},\ 1,\ \ t_{1},\ 1,\ t_{0},\ t_{2}),\\
\corner{2}&=(t_{2},\ t_{1},\ 1,\ t_{0},\ \ t_{2},\ t_{1},\ 1,\ t_{0}),\\
\corner{3}&=(t_{1},\ 1,\ t_{0},\ t_{2},\ \ t_{0},\ t_{2},\ t_{1},\ 1).
\end{align*}
The eight coordinates show the four labels in the eight positions
into which the symmetries of the square bring them, as the three
coordinates of Section~\ref{subsec:twothree} showed the three
involutions in their cyclic orders. The coordinates of $\corner{k}$
have order at most two, and its first coordinate is the label of
$k$. Moreover
\begin{equation}\label{eq:corners}
\sigma\,\corner{k}\,\inv{\sigma}=\corner{\sigma(k)}
\qquad(\sigma\in\sqgp),
\end{equation}
because the coordinate of the left side at $\sigma'$ is the label of
the corner $\sigma'(\sigma(k))$.

Let
\[
t'_{0}\coloneqq(k\mapsto1-k),\qquad
t'_{1}\coloneqq\corner{0},\qquad
t'_{2}\coloneqq(k\mapsto-k),
\]
two reflections of the square and a tuple. The first reflection
exchanges the corners $0$ and $1$, and the corners $2$ and $3$; the
second fixes the corners $0$ and $2$ and exchanges the other two.
Let $\sqlettergp$ be the subgroup of $\lettergp^{\sqgp}\rtimes\sqgp$
generated by these three elements, and put
\[
\sqlettergp'\coloneqq\sqlettergp\cap(\lettergp')^{\sqgp},
\qquad
a_{\ast}\coloneqq\corner{1}\,\corner{3}.
\]
For $h\in\sqlettergp'$ let $\sqcount(h)$ be the sum of the numbers
$\homog{\windowcount}(h_{\sigma})$ over the eight coordinates of
$h$.

\begin{lemm}[a relation of order four]\label{lemm:square}
Let $\basegp$ be perfect.
\begin{enumerate}
\item The elements $t'_{0}$, $t'_{1}$ and $t'_{2}$ are involutions,
  and $(t'_{1}t'_{2})^{2}=1$ and $(t'_{0}t'_{2})^{4}=1$.
\item The group $\sqlettergp$ contains the four tuples $\corner{k}$,
  and for every $g\in\basegp$ the tuple $\one{g}$ is a product of
  these tuples.
\item The subgroup $\sqlettergp'$ is normal of finite index in
  $\sqlettergp$, and $\sqcount$ is a homogeneous quasimorphism on
  it, with defect at most $32$, which is invariant under conjugation
  by every element of $\sqlettergp$.
\item For every word $w$ in the generators of $\basegp$,
  \[
  \one{w}\,a_{\ast}\,\one{w}\,a_{\ast}^{2}\,\one{w}\,
  \inv{a_{\ast}}\,\one{w}\,a_{\ast}^{-2}=\one{\testwordb{w}}.
  \]
  This element lies in $\sqlettergp'$. It is trivial if $w=1$ in
  $\basegp$, and $\sqcount$ takes the value $2$ on it if $w\neq1$.
\end{enumerate}
\end{lemm}

\begin{proof}
(1) The two reflections are involutions. So is $t'_{1}$, a tuple of
elements of order at most two whose coordinate at the rotation
$k\mapsto k+1$ is $t_{0}$. By \eqref{eq:corners}, conjugation by
$t'_{2}$ carries $t'_{1}=\corner{0}$ to itself, since $t'_{2}$ fixes
the corner $0$; so $t'_{1}$ and $t'_{2}$ commute. The product
$t'_{0}t'_{2}$ is the rotation $k\mapsto k+1$, of order four.

(2) By \eqref{eq:corners} the conjugate of $t'_{1}$ by the $k$th
power of this rotation is $\corner{k}$. So $\sqlettergp$ contains
the subgroup $\mathcal{T}$ of $\lettergp^{\sqgp}$ generated by the
four tuples $\corner{k}$, each of which is its own inverse. Their
first coordinates are $1$, $t_{0}$, $t_{2}$ and $t_{1}$,
so Lemma~\ref{lemm:isolate} applies to $\mathcal{T}$. Let
$\sigma\in\sqgp$ be different from the identity; we show that
$\lettergp/\lettergp_{\sigma}$ is solvable, by
Lemma~\ref{lemm:solvable} for the images of $t_{0}$, $t_{1}$ and
$t_{2}$, of which the last two commute. If $\sigma(0)\neq0$, let $k$
be the corner with $\sigma(k)=0$. The coordinate of $\corner{k}$ at
$\sigma$ is the label of the corner $0$, which is $1$, and its
first coordinate is the label of $k$, one of
$t_{0},t_{1},t_{2}$. That involution therefore lies in
$\lettergp_{\sigma}$, and we are in case~(1) of the lemma. If
$\sigma(0)=0$, then $\sigma$ is the reflection $t'_{2}$, which
exchanges the corners $1$ and $3$ and fixes the corner $2$; its
coordinate is the fifth in the display. The coordinate of
$(\corner{1}\corner{2})^{2}$ at $\sigma$ is $(t_{1}t_{2})^{2}=1$,
and its first coordinate is $(t_{0}t_{2})^{2}$. So $(t_{0}t_{2})^{2}\in\lettergp_{\sigma}$, and
we are in case~(2). Now $\basegp$ is perfect and has trivial image
in a solvable group; hence $\basegp\subseteq\lettergp_{\sigma}$ for
every $\sigma\neq1$, and Lemma~\ref{lemm:isolate}(2) gives
$\one{g}\in\mathcal{T}$ for every $g\in\basegp$.

(3) This is Lemma~\ref{lemm:coordsum} for the subgroup $\lettergp'$
of $\lettergp$, for the window count $\homog{\windowcount}$, whose
defect is at most $4$ (Lemmas \ref{lemm:counts}
and~\ref{lemm:homog}) and which is invariant under conjugation by
$\lettergp$ (Section~\ref{subsec:threeinv}), for the group $\sqgp$
and for the trivial homomorphism; the subgroup and the quasimorphism
are restricted to $\sqlettergp$.

(4) The tuple $\one{w}$ is trivial in every coordinate but the
first, and the exponents of $a_{\ast}$ add up to $0$. So the left
side is trivial in every coordinate but the first, where it is the
word $\testwordb{w}$, because the first coordinate of $a_{\ast}$ is
$t_{0}t_{1}=a$. By (2) it lies in $\sqlettergp$.
By Corollary~\ref{coro:testsym} the element $\testwordb{w}$ of
$\lettergp'$ is trivial if $w=1$, and
$\homog{\windowcount}(\testwordb{w})=2$ if $w\neq1$; and
$\sqcount(\one{h})=\homog{\windowcount}(h)$ for $h\in\lettergp'$.
\end{proof}

In part~(2) six of the seven coordinates other than the first are
separated from it by the corner with the trivial label,
and the seventh by the relation $(t_{1}t_{2})^{2}=1$, as in
Section~\ref{subsec:twothree}.

Thus $\sqlettergp$ is a group on three involutions that offers all
that Section~\ref{subsec:twothree} used of $\lettergp$. Two of its
involutions commute. It contains a copy of $\basegp$, the tuples
$\one{g}$. It has a normal subgroup of finite index with a
homogeneous quasimorphism that is invariant under conjugation, and
an element $a_{\ast}$ with which the second test word can be formed.
In addition it satisfies the relation $(t'_{0}t'_{2})^{4}=1$. For
the defect of its quasimorphism, on the other hand, our bound is
that of eight window counts.

We now repeat the construction of Section~\ref{subsec:twothree}
with $\sqlettergp$ and with the group $\symthree$ of all
permutations of the indices $0,1,2$. For an index $i$ let
\[
\hat{t}'_{i}\coloneqq(t'_{\sigma(i)})_{\sigma\in\symthree}
\in\sqlettergp^{\symthree},
\]
so that the coordinate of $\sigma$ shows the three involutions in
the order $t'_{\sigma(0)},t'_{\sigma(1)},t'_{\sigma(2)}$, and the
six coordinates show them in all their orders. As in
\eqref{eq:corners},
\begin{equation}\label{eq:orders}
\sigma\,\hat{t}'_{i}\,\inv{\sigma}=\hat{t}'_{\sigma(i)}
\qquad(\sigma\in\symthree).
\end{equation}
For a word $x$ in $t'_{0},t'_{1},t'_{2}$ we write $\hat{x}$ for the
same word in the elements $\hat{t}'_{i}$; its coordinate at $\sigma$
is the word $x$ with every $t'_{i}$ replaced by $t'_{\sigma(i)}$,
and its first coordinate is $x$. Let $s\in\symthree$ be
the cyclic permutation $i\mapsto i+1$ of the indices, taken modulo
$3$, let
\[
u\coloneqq\hat{t}'_{0},
\]
and let $\mirrorgp$ be the subgroup of
$\sqlettergp^{\symthree}\rtimes\symthree$ generated by $u$ and $s$.
By \eqref{eq:orders} we have $s^{i}\,u\,s^{-i}=\hat{t}'_{i}$, so
$\mirrorgp$ contains $\hat{x}$ for every word $x$. The symmetry
$\flip$ of Section~\ref{subsec:threeinv} does not occur in this
subsection, and we use its name for another symmetry of order two,
which plays the same part: let $\flip$ be conjugation by the
transposition $(1\,2)$ of the indices $1$ and $2$, an automorphism
of $\sqlettergp^{\symthree}\rtimes\symthree$. Put
\[
\mirrorgp'\coloneqq\mirrorgp\cap(\sqlettergp')^{\symthree},
\]
and for $h\in\mirrorgp'$ let
\[
\oddcount(h)\coloneqq\sum_{\sigma\in\symthree}
\operatorname{sgn}(\sigma)\,\sqcount(h_{\sigma}),
\qquad
\evencount(h)\coloneqq\sum_{\sigma\in\symthree}\sqcount(h_{\sigma}),
\]
where $\operatorname{sgn}(\sigma)$ is the sign of the permutation
$\sigma$.

\begin{lemm}[a group with a reflection]\label{lemm:mirror}
Let $\basegp$ be perfect.
\begin{enumerate}
\item The elements $u$ and $s$ have the orders two and three, and
  $\flip$ maps $\mirrorgp$ onto itself, with $\flip(u)=u$ and
  $\flip(s)=\inv{s}$.
\item For every $g\in\basegp$ the tuple $\one{(\one{g})}$, which has
  $\one{g}$ in the first coordinate and $1$ in the five others, is a
  product of the elements $\hat{t}'_{0}$,
  $\hat{t}'_{1}$ and $\hat{t}'_{2}$ of $\mirrorgp$.
\item The subgroup $\mirrorgp'$ is normal of finite index in
  $\mirrorgp$, and $\flip$ maps it onto itself. The functions
  $\oddcount$ and $\evencount$ are homogeneous quasimorphisms on it,
  with defect at most $192$, which are invariant under conjugation
  by every element of $\mirrorgp$; and
  \[
  \oddcount\circ\flip=-\oddcount,\qquad
  \evencount\circ\flip=\evencount.
  \]
\item Let $v$ be a word in $u$, $s$ and $\inv{s}$. Then its reversal
  $\widetilde{v}$ represents the element $\inv{\flip(v)}$ of
  $\mirrorgp$. Consequently, if $v$ represents an element of
  $\mirrorgp'$, then so does $\widetilde{v}$, and
  $\oddcount(\widetilde{v})=\oddcount(v)$.
\end{enumerate}
\end{lemm}

\begin{proof}
(1) The element $u$ is a tuple of involutions, and $s$ has order
three in $\symthree$. By \eqref{eq:orders},
$\flip(u)=\hat{t}'_{0}=u$, because the transposition fixes the index
$0$; and $(1\,2)\,s\,\inv{(1\,2)}=\inv{s}$ in $\symthree$. So
$\flip$ maps the generators $u$ and $s$ of $\mirrorgp$ to $u$ and
$\inv{s}$.

(2) Let $\mathcal{T}$ be the subgroup of $\sqlettergp^{\symthree}$
generated by $\hat{t}'_{0}$, $\hat{t}'_{1}$ and $\hat{t}'_{2}$, each
of which is its own inverse. The first coordinates of these tuples
generate $\sqlettergp$, so Lemma~\ref{lemm:isolate} applies
to $\mathcal{T}$, with $\sqlettergp$ and $\symthree$ for the two
groups. Let $\sigma\in\symthree$ be different from the identity, and
let $\sqlettersub{\sigma}$ be the normal subgroup of $\sqlettergp$
that the lemma assigns to it. We show that
$\sqlettergp/\sqlettersub{\sigma}$ is solvable, by
Lemma~\ref{lemm:solvable} for the images of $t'_{0}$, $t'_{1}$ and
$t'_{2}$, of which the last two commute. If $\sigma(0)=0$, then
$\sigma$ is the transposition $(1\,2)$. The coordinate of
$(\hat{t}'_{0}\hat{t}'_{1})^{4}$ at $\sigma$ is
$(t'_{0}t'_{2})^{4}$, which is $1$ by Lemma~\ref{lemm:square}(1),
and its first coordinate is $(t'_{0}t'_{1})^{4}$. So
$(t'_{0}t'_{1})^{4}\in\sqlettersub{\sigma}$, and as
$(t'_{0}t'_{2})^{4}=1$ we are in case~(3) of the lemma. If
$\sigma(0)\neq0$, then $\sigma(0)$ and $\sigma(j)$ are the indices
$1$ and $2$, in some order, for an index $j\neq0$. The coordinate of
$(\hat{t}'_{0}\hat{t}'_{j})^{2}$ at $\sigma$ is then
$(t'_{1}t'_{2})^{2}$ or $(t'_{2}t'_{1})^{2}$, which is $1$, and its
first coordinate is $(t'_{0}t'_{j})^{2}$. So $t'_{0}$
commutes with $t'_{j}$ modulo $\sqlettersub{\sigma}$, and we are in
case~(2). The tuples $\one{g}$ with $g\in\basegp$ form a perfect
subgroup of $\sqlettergp$, a copy of $\basegp$
(Lemma~\ref{lemm:square}(2)). It has trivial image in each of the
solvable groups $\sqlettergp/\sqlettersub{\sigma}$, and
Lemma~\ref{lemm:isolate}(2) gives the assertion.

(3) We apply Lemma~\ref{lemm:coordsum} to the subgroup $\sqlettergp'$
of $\sqlettergp$ and the quasimorphism $\sqcount$, whose defect is
at most $32$ and which is invariant under conjugation by
$\sqlettergp$ (Lemma~\ref{lemm:square}(3)), to the group
$\symthree$, and to the homomorphism $\operatorname{sgn}$ and the
trivial one. So $(\sqlettergp')^{\symthree}$ is normal of finite
index in $\sqlettergp^{\symthree}\rtimes\symthree$, and both sums
are homogeneous quasimorphisms on it with defect at most
$6\cdot32=192$. The subgroup $\mirrorgp'$ is therefore normal of
finite index in $\mirrorgp$; and $\flip$ maps it onto itself, since
it maps $\mirrorgp$ and $(\sqlettergp')^{\symthree}$ onto
themselves. Every element of $\mirrorgp$ is the product of a tuple
and of a power of $s$, which is an even permutation. So both sums
are invariant under conjugation by $\mirrorgp$. The transposition is
odd: conjugation by it changes the sign of the first sum and leaves
the second unchanged.

(4) The automorphism $\flip$ exchanges $s$ with $\inv{s}$ and fixes
$u$. Inversion reverses the order of the letters of a word,
exchanges $s$ with $\inv{s}$ once more, and replaces $u$ by
$\inv{u}=u$. Thus the word $\widetilde{v}$ represents
$\inv{\flip(v)}$. If $v$ represents an element of $\mirrorgp'$, so
does $\widetilde{v}$, by (3), and
$\oddcount(\inv{\flip(v)})=-\oddcount(\flip(v))=\oddcount(v)$.
\end{proof}

Only the transposition $(1\,2)$ called for the relation of order
four. Its coordinate shows the involutions in the order
$t'_{0},t'_{2},t'_{1}$, in which the two that commute stand where
they stand in the first coordinate, and this is the coordinate that
$\flip$ exchanges with the first. The
fourth power of $\hat{t}'_{0}\hat{t}'_{1}$ separates the two: it is
trivial in the one, and its coordinate in the other, imposed as a
relation, leaves a solvable quotient.

It remains to write the test word in the letters $u$ and $s$. As
$\hat{t}'_{i}=s^{i}\,u\,s^{-i}$, a product of the elements
$\hat{t}'_{i}$ is represented by a word in $u$, $s$ and $\inv{s}$.
We fix such a word $\codeword{j}$ for the element
$\one{(\one{g_{j}})}$, for each generator $g_{j}$ of $\basegp$. We
also fix such a word $\codeword{0}$ for the element $\hat{x}$, where
$x$ is the word
\[
(t'_{0}t'_{2})\,t'_{1}\,(t'_{0}t'_{2})^{2}\,t'_{1}\,(t'_{0}t'_{2})
\]
in the three involutions. As $t'_{0}t'_{2}$ is a rotation of order
four, this word represents the element $\corner{1}\,\corner{3}$ of
$\sqlettergp$, by \eqref{eq:corners}; so the first coordinate of
$\hat{x}$ is $a_{\ast}$. For a word $w$ in the generators of
$\basegp$ let $\testwordd{w}$ be the word obtained from the second
test word
$\testwordb{w}=w\,a\,w\,a^{2}\,w\,\inv{a}\,w\,a^{-2}$ on replacing
every $g_{j}$ by $\codeword{j}$ and $a$ by $\codeword{0}$, and their
inverses by the inverses of these words. The words $\codeword{j}$
with $j\ge1$ are trivial in every coordinate but the first, and the
exponents of $a$ add up to $0$; so by
Lemma~\ref{lemm:square}(4)
\begin{equation}\label{eq:mirrortest}
\testwordd{w}=\one{\bigl(\one{\testwordb{w}}\bigr)}
\qquad\text{in }\mirrorgp.
\end{equation}
In particular $\testwordd{w}$ lies in $\mirrorgp'$. If $w=1$ in
$\basegp$ it is trivial; and if $w\neq1$, then
\[
\oddcount(\testwordd{w})=\evencount(\testwordd{w})
=\sqcount\bigl(\one{\testwordb{w}}\bigr)=2,
\]
again by Lemma~\ref{lemm:square}(4).

For the defect of the two quasimorphisms our bound is that of
forty-eight window counts, where for $\tripgp$ it was that of three;
this is the price of the symmetry. The value $2$ of the test word exceeds the bound
$192$ from its ninety-seventh power on. In
Section~\ref{subsec:reflection} the switch will carry the hundredth
power, on which both quasimorphisms take the value $200$; the first
of them is used there, and the second in
Section~\ref{subsec:integer}. Like the words $\check{g}_{j}$ of
Section~\ref{subsec:twothree}, the words $\codeword{j}$ depend on
finitely many choices, of expressions of elements as products of
commutators and of conjugates, which exist by the proofs of Lemmas
\ref{lemm:isolate}, \ref{lemm:square} and~\ref{lemm:mirror} and
which a search finds as before. For a proposed word one first
compares the permutations of the coordinates, a finite matter; what
remains is finitely many equalities between elements of the finitely
presented group $\lettergp$, one for each coordinate, and an
equality that holds is found by enumerating the consequences of the
relators. The search runs through the proposed words and these
enumerations side by side. We make these choices once and for all.

\FloatBarrier
\section{Families on small domains}\label{sec:families}

In this section we construct the switch families of Theorem~A from
the groups of Section~\ref{sec:groups}, which
Table~\ref{tab:groups} lists. In each framework the
construction is that of Section~\ref{sec:first}: tiles for
relators of the group, a wire, and a switch which carries a power
of a test word. What changes from one framework to the next is the
alphabet, and with it the way in which a picture becomes a gadget.
We then bring the entries into the sets named in Theorem~A, and we
construct families that are closed under reflection.
Table~\ref{tab:families} collects, for all the switch families of
the paper, the group of the lettering, the quasimorphism, and the
word
carried by the switch, with the value of the quasimorphism on that
word when $w\neq1$ and the bound for its defect which that value
exceeds.

\begin{table}[htbp]
\centering
\begin{tabular}{@{}lllllll@{}}
framework, values & group & quasimorphism & word & value &
  $D\le$ & Theorem\\
\hline
bipartite, $2m+2$ & $\freeext$ & $\homog{\sylcount}$ &
  $\testword{w}^{3}$ & $3$ & $2$ & \ref{theo:first}\\
bipartite, $2$ & $\lettergp$ of \S\ref{subsec:twoletters} &
  $\homog{\paircount}$ & $\testword{w}^{3}$ & $3$ & $2$ &
  \ref{theo:boolean}\\
Holant, $3$ & $\lettergp$ of \S\ref{subsec:threeinv} &
  $\homog{\windowcount}$ on $\lettergp'$ & $\testwordb{w}^{3}$ &
  $6$ & $4$ & \ref{theo:holant}\\
\#CSP, $5$ & $\tripgp$ & $\qm_{\tripgp}$ on $\tripgp'$ &
  $\testwordc{w}^{7}$ & $14$ & $12$ & \ref{theo:csp}\\
\#CSP, $6$ & $\lettergp$ of \S\ref{subsec:threeinv} &
  $\homog{\windowcount}$ on $\lettergp'$ & $\testwordb{w}^{3}$ &
  $6$ & $4$ & \ref{theo:explicitsix}\\
bipartite, $2$, reflected & $\lettergp'$ of \S\ref{subsec:threeinv}
  & $\homog{\paircount}$ & $\testword{w}^{3}$ & $3$ & $2$ &
  \ref{theo:reflection}(1)\\
Holant, $3$, reflected & $\lettergp'$ of \S\ref{subsec:threeinv} &
  $\homog{\paircount}$ & $\testword{w}^{3}$ & $3$ & $2$ &
  \ref{theo:reflection}(2)\\
\#CSP, $5$, reflected & $\mirrorgp$ & $\oddcount$ on $\mirrorgp'$ &
  $\testwordd{w}^{100}$ & $200$ & $192$ &
  \ref{theo:reflection}(3)
\end{tabular}
\caption{The switch families of the paper, with the value of the
quasimorphism on the word of the switch for $w\neq1$ and a bound for
its defect $D$.}
\label{tab:families}
\end{table}

In every case the map $w\mapsto\sigset{w}$ is computed by
substituting $w$ into a fixed word and writing out the tables of
finitely many tensors. The normal forms and the quasimorphisms
belong to the proofs: no word problem is solved in computing the
map.

\subsection{Subgroups of finite index}\label{subsec:finiteindex}

The switch lemma was stated for a single tensor and for a
quasimorphism on the whole group of the lettering. In the groups of
Sections \ref{subsec:threeinv} to~\ref{subsec:mirror} the
quasimorphism is defined on a subgroup of finite index, and in
Section~\ref{subsec:reflection} two tensors will satisfy positivity
at once; we therefore need the lemma in a more general form.

\begin{lemm}[the switch lemma for a subgroup of finite index]
\label{lemm:switchrel}
Let a signature set have a lettering in a group $\lettergp$, and
let $\cF_{1}$ be a set of its constraint tensors such that every
other tensor of the signature set reads trivially. Suppose that
there are a normal subgroup $\lettergp'$ of finite index in
$\lettergp$, a homogeneous quasimorphism $\qm$ on $\lettergp'$ with
defect $D$ that is invariant under conjugation by every element of
$\lettergp$, and a real number $\mu>D$, such that every element $g$
read by a configuration of a tensor of $\cF_{1}$ lies in
$\lettergp'$ and satisfies $\qm(g)\ge\mu$. Then $\cF_{1}$ is inert.
\end{lemm}

\begin{proof}
Let $\Omega$ be a connected gadget with $n\ge0$ legs and nonzero
value which contains $k\ge1$ copies of tensors of $\cF_{1}$. It has
a supported configuration, and Observation~\ref{obse:labelled} makes
it a $\lettergp$-labelled gadget in which every vertex other than
these copies reads $1$, while the copies read elements of
$\lettergp'$ on which $\qm$ is at least $\mu$. By
Lemma~\ref{lemm:pictures}, its boundary reading $b$ is conjugate in
$\lettergp$ to a product of $k$ conjugates of these elements by
elements of $\lettergp$, the conjugates of $1$ dropping out. These
conjugates lie in $\lettergp'$, and $\qm$ takes the same values on
them, by its invariance. Hence their product lies in $\lettergp'$
and has value at least $k\mu-(k-1)D$ under $\qm$, by
Lemma~\ref{lemm:classfn}(2) applied in $\lettergp'$, and the same
holds for $b$, again by invariance. If $n=0$ then $b=1$ and
$\qm(b)=0$, a contradiction; so a connected closed network
containing a copy of a tensor of $\cF_{1}$ has value $0$, and (I1)
follows, the value of a network being the product of the values of
its components. Let $n\ge1$. Then $b=b_{1}\dotsm b_{n}$ for certain
elements $b_{i}$ of the finite set of the degrees of the letters
and of their inverses. Fix a representative of each coset of
$\lettergp'$ in $\lettergp$, taking $1$ for $\lettergp'$ itself, and
let $y_{i}$ be the representative of the coset of
$b_{1}\dotsm b_{i}$, so that $y_{0}=y_{n}=1$. Then
\[
b=\prod_{i=1}^{n}y_{i-1}\,b_{i}\,\inv{y_{i}}
\]
is a product of $n$ elements of $\lettergp'$ taken from a finite
set that does not depend on $\Omega$, and
$\qm(b)\le Cn-D$ by Lemma~\ref{lemm:classfn}(3), where $C$ is the
sum of $D$ and the largest absolute value of $\qm$ on that set.
Comparing the two bounds gives $k(\mu-D)\le Cn-2D\le Cn$, which is
(I2) with the constant $C/(\mu-D)$.
\end{proof}

The lemma contains Lemma~\ref{lemm:switch}, as the case of a single
tensor and of the subgroup $\lettergp'=\lettergp$. With the two
lemmas of Section~\ref{subsec:easy} it gives the easy side of every
family of this section.

\begin{coro}[the easy side]\label{coro:easyside}
Under the hypotheses of Lemma~\ref{lemm:switchrel}, suppose that
every constraint tensor outside $\cF_{1}$ is a tile, and that the
structural side is tame for the lettering. Then every closed network
containing a copy of a tensor of $\cF_{1}$ has value $0$, the
problem of the signature set is computable in polynomial time, and
the signature set has finite type.
\end{coro}

\begin{proof}
The set $\cF_{1}$ is inert, by Lemma~\ref{lemm:switchrel}. The first
assertion is (I1), and the other two are Lemmas \ref{lemm:easy}
and~\ref{lemm:finitetype}.
\end{proof}

\subsection{Bipartite planar Holant on two values}
\label{subsec:boolean}

Let $\lettergp$ be the group on two letters of
Section~\ref{subsec:twoletters}, with the presentation
\eqref{eq:prestwo}. We use the standard lettering of $\dom{2}$
with $\deg e_{0}\coloneqq a$ and
$\deg e_{1}\coloneqq\inv{a}u_{0}$. By \eqref{eq:positive}, every
word in $a$, $u_{0}$ and their inverses can be rewritten as a
\emph{positive word}, in $a$ and $\inv{a}u_{0}$ alone, that is, as
a string of bits. We write $\tile{v}$ for the tile of a string $v$
on the constraint side and $\cotile{v}$ for the tensor with a
single entry $1$, at $v$, on the structural side; the latter reads
the inverse of the reversal of $v$. We write $\widetilde{v}$ for
the reversal of a string $v$. Let $R^{+}$ consist of the string
$0101$, which reads $u_{0}^{2}$, and of a string of bits for each
word of $R'$, and let $v_{w}$ be such a string for
$\testword{w}^{3}$. The strings of $R^{+}$ present $\lettergp$ on
the generators $a$ and $\inv{a}u_{0}$, since the two equations
\eqref{eq:positive} are consequences of the relator $0101$.

On two values there is no wire, in the sense of
Section~\ref{subsec:caps}, to place on the edges of a picture, and
they become the edges of the network itself.

\begin{lemm}[capping a string]\label{lemm:capstring}
Let a standard lettering of $\dom{2}$ have its degrees in a group
which a finite set $R^{+}$ of nonempty strings of bits presents on
the generators $\deg e_{0}$ and $\deg e_{1}$. Let $v$ be a nonempty
string that spells $1$ in this group, and let
$F=\tile{v}\otimes F'$, where $F'$ is a tensor on further legs. Then
there is a gadget over
$\bigl(\{\tile{r}:r\in R^{+}\}\cup\{F\}\bigm|
\{\cotile{\widetilde{r}}:r\in R^{+}\}\bigr)$
whose value is $F'$ and whose legs hang from a copy of $F$.
\end{lemm}

\begin{proof}
Consider the alphabet with duality
$\{e_{0},e_{1},\dual{e_{0}},\dual{e_{1}}\}$, whose starred letters
stand for bits seen from the structural side, and the relators
$R^{+}$; the group they present is the group of the lettering. By
Lemma~\ref{lemm:caps} there is a picture with hub word $v$. In
it every vertex other than the hub reads a word of $R^{+}$, with
all its letters unstarred, or the inverse of one, with all its
letters starred; every edge joins an unstarred end to a starred
end; and the hub, all of whose ends are unstarred, carries no loop.
Replace each vertex reading $r\in R^{+}$ by the tile $\tile{r}$,
each vertex reading the inverse of $r$ by the structural tensor
$\cotile{\widetilde{r}}$, and the hub by a copy of $F$, which meets
the picture in the legs of its factor $\tile{v}$ and whose other
legs leave at the marked corner, as in Lemma~\ref{lemm:capping}.
The result is a gadget in which every edge joins a constraint end to
a structural end with the same bit; its value is $F'$.
\end{proof}

\begin{figure}[htbp]
\centering
\begin{tikzpicture}[
  cvtx/.style={circle,fill=black,inner sep=2.2pt},
  svtx/.style={circle,draw,thick,fill=white,inner sep=2.2pt},
  bit/.style={font=\scriptsize}]
  \node[cvtx] (p) at (0,0) {};
  \node[svtx] (j) at (3,0) {};
  \node[cvtx] (pp) at (6,0) {};
  \draw (p) to[bend left=28] node[bit,above] {$1$} (j);
  \draw (p) to[bend right=28] node[bit,below] {$0$} (j);
  \draw (j) to[bend left=28] node[bit,above] {$0$} (pp);
  \draw (j) to[bend right=28] node[bit,below] {$1$} (pp);
\end{tikzpicture}
\caption{Two cables in the state $P_{0}$, joined by a junction.}
\label{fig:cables}
\end{figure}
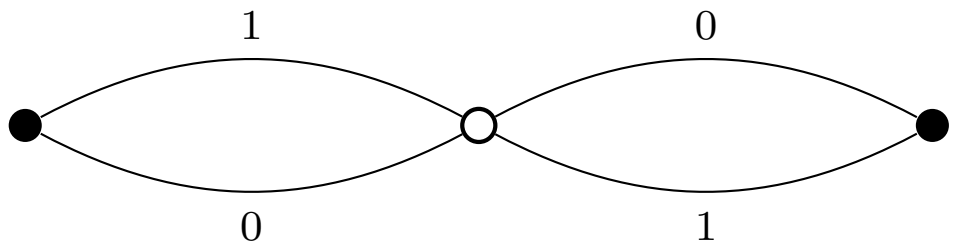

The edges of a network on two values carry bits, which read $a$ or
$\inv{a}u_{0}$, and a bit cannot serve as a value to be summed over
without changing what a tensor reads. We therefore carry data on
\emph{cables} of two edges, in one of the two \emph{states}
\[
P_{0}\coloneqq01,\qquad P_{1}\coloneqq10,
\]
which read $u_{0}$ and $\inv{a}u_{0}a$, both of them involutions of
$\lettergp$. Two cables are joined by the \emph{junction}, the
structural tensor of arity four
\[
\cotile{\widetilde{P_{0}}\widetilde{P_{0}}}
+\cotile{\widetilde{P_{1}}\widetilde{P_{1}}},
\]
which is nonzero exactly when the two cables are in the same state;
the reversals are there because the edges of a cable reach a tensor
on the other side in the opposite cyclic order
(Figure~\ref{fig:cables}). The payload is the
loop tensor written on cables,
\[
\payload^{\mathrm{c}}\coloneqq\sum_{i,j\in\{0,1\}}
\bigl(\tile{P_{i}P_{i}P_{j}P_{j}}+\tile{P_{i}P_{j}P_{j}P_{i}}\bigr),
\]
of arity eight. It does on cables what the loop tensor does on
single legs.

\begin{lemm}[hardness on cables]\label{lemm:cablehard}
Let a signature set on $\dom{2}$ have the junction on its structural
side, and suppose that it has a gadget whose value is a nonzero
multiple of $\payload^{\mathrm{c}}$, with its eight legs hanging
from constraint vertices. Then some closed network containing a copy
of the gadget has nonzero value, the problem of the signature set is
$\sharpP$-hard, and the signature set has infinite type.
\end{lemm}

\begin{proof}
Let the gadget have value $\gamma\,\payload^{\mathrm{c}}$ with
$\gamma\neq0$, and let $\payload$ be the loop tensor of the binary
equality on two values. Read a cable as a single edge with two
states, the value $i$ standing for the state $P_{i}$. The junction
vanishes unless its two cables are in one and the same of these
states, where it is $1$, and $\payload^{\mathrm{c}}$ vanishes unless
its four cables are in such states, where it is $\payload$. Hence
every network over $(\{\gamma\payload\}\mid\{\eqk{2}\})$ on the
domain $\dom{2}$ becomes a network over our signature set, with the
same value, when each vertex carrying $\gamma\payload$ is replaced
by the gadget, each edge by a cable, and each copy of the binary
equality by a junction. Gadgets are carried to gadgets in the same way: a leg
with the value $i$ becomes a cable in the state $P_{i}$ if it hangs
from a constraint vertex, and in the state $\widetilde{P_{i}}$ if it
hangs from a junction. The value of a gadget is thus rewritten by an
injective linear map, which depends only on the sides from which the
legs hang. Now Corollary~\ref{coro:hard}, applied on the domain
$\dom{2}$ to the signature set
$(\{\gamma\payload\}\mid\{\eqk{2}\})$ with a single vertex as the
gadget, shows that some closed network over that signature set has
nonzero value, that its problem is $\sharpP$-hard, and that it has
infinite type. The first two assertions follow. For the third, among
infinitely many gadgets with the same number of legs and pairwise
non-proportional values there are infinitely many whose legs hang
from the same sides, and their values remain pairwise
non-proportional when they are rewritten on cables.
\end{proof}

We put
\[
\switch{w}\coloneqq\tile{v_{w}}\otimes\payload^{\mathrm{c}},
\qquad
\sigset{w}\coloneqq\bigl(\{\tile{r}:r\in R^{+}\}\cup\{\switch{w}\}
\bigm|\{\cotile{\widetilde{r}}:r\in R^{+}\}\cup
\{\text{the junction}\}\bigr).
\]

\begin{theo}[bipartite planar Holant on two values]\label{theo:boolean}
The map $w\mapsto(\sigset{w},\switch{w})$ is a switch family for
bipartite planar Holant on two values, and the arity of
$\switch{w}$ is bounded by a linear function of the length of $w$.
\end{theo}

\begin{proof}
The tiles $\tile{r}$ read the relators $r$, and the tensors
$\cotile{\widetilde{r}}$ read their inverses. The junction reads
$(\inv{P_{0}})^{2}$ and $(\inv{P_{1}})^{2}$, and the configurations
of $\payload^{\mathrm{c}}$ read $P_{i}^{2}P_{j}^{2}$ and
$P_{i}P_{j}^{2}P_{i}$; all of these are trivial, because the states
are involutions. Thus the background reads trivially and every
configuration of $\switch{w}$ reads $v_{w}$.

Let $w\neq1$. By Corollary~\ref{coro:testhnn} the homogeneous
quasimorphism $\homog{\paircount}$ takes the value $3$ on $v_{w}$,
and its defect is at most $2$, by Lemmas \ref{lemm:counts}
and~\ref{lemm:homog}. So (S1) and (S2) hold for $\switch{w}$, with
$\mu=3$. The background constraints are tiles and the structural side is
finite, so Lemmas \ref{lemm:switch}, \ref{lemm:easy}
and~\ref{lemm:finitetype} give statement~(1) of
Theorem~\ref{theo:first}.

Let $w=1$, so that $v_{w}=1$ in $\lettergp$. By
Lemma~\ref{lemm:capstring}, with $\payload^{\mathrm{c}}$ for $F'$,
there is a gadget over $\sigset{w}$ whose value is
$\payload^{\mathrm{c}}$, on eight legs hanging from a copy of
$\switch{w}$, and Lemma~\ref{lemm:cablehard} gives statement~(2).
Finally, the string of each generator of $\basegp$ is fixed, so the
length of $v_{w}$ is bounded by a linear function of that of $w$.
\end{proof}

\subsection{Planar Holant on three values}\label{subsec:holant}

Let $\lettergp$ be the group on three involutions of
Section~\ref{subsec:threeinv}, with the presentation
\eqref{eq:presthree} and its subgroup $\lettergp'$ of index two. We
use the standard lettering of $\dom{3}$ with
$\deg e_{i}\coloneqq t_{i}$. As the generators are involutions,
every word in them and their inverses is a word in the $t_{i}$
alone, that is, a string over $\dom{3}$. Let $R''$ consist of the
string $1212$, which reads $(t_{1}t_{2})^{2}$, and of the strings
of the words of $R'$, and let $v_{w}$ be the string of
$\testwordb{w}^{3}$. The structural side is $\{\eqk{2}\}$. Its
configurations are the pairs $(e_{i},e_{i})$, which read
$t_{i}^{-2}=1$, and the configurations of its loop tensor
$\payload$ are the quadruples $(e_{i},e_{i},e_{j},e_{j})$ and
$(e_{i},e_{j},e_{j},e_{i})$, which read $1$. We put
\[
\switch{w}\coloneqq\tile{v_{w}}\otimes\payload,
\qquad
\sigset{w}\coloneqq\{\tile{r},\tile{\widetilde{r}}:r\in R''\}
\cup\{\switch{w}\}.
\]

\begin{theo}[planar Holant on three values]\label{theo:holant}
The map $w\mapsto(\sigset{w},\switch{w})$ is a switch family for
planar Holant on three values, and the arity of $\switch{w}$ is
bounded by a linear function of the length of $w$.
\end{theo}

\begin{proof}
The background reads trivially, as just computed, the tiles reading
relators and their inverses; and every configuration of
$\switch{w}$ reads $v_{w}$, an element of $\lettergp'$.

If $w\neq1$, then $\homog{\windowcount}(v_{w})=6$ by
Corollary~\ref{coro:testsym}, which exceeds the defect of
$\homog{\windowcount}$, at most $4$ by Lemmas \ref{lemm:counts}
and~\ref{lemm:homog}. So the hypotheses of
Lemma~\ref{lemm:switchrel} hold for the tensor $\switch{w}$, with
the subgroup $\lettergp'$ of index two and the quasimorphism
$\homog{\windowcount}$, which is invariant under conjugation by
$\lettergp$. The background constraints are tiles and the structural
side is finite, and Corollary~\ref{coro:easyside} gives
statement~(1) of Theorem~\ref{theo:first}.

If $w=1$, then $v_{w}=1$ in $\lettergp$. The three letters with the
trivial involution form an alphabet with duality, in which the
inverse of a word is its reversal and which, with the strings of
$R''$, presents $\lettergp$; the binary equality is a wire, as
$\eqk{2}(e_{i},e_{i})=1$. Lemmas \ref{lemm:caps}
and~\ref{lemm:capping} give a gadget of value a nonzero multiple of
$\payload$ with four legs hanging from $\switch{w}$, and
Corollary~\ref{coro:hard} applies with $q=3$.
\end{proof}

\subsection{Planar \#CSP on five and on six values}\label{subsec:csp}

In planar \#CSP the structural side consists of the equalities of
all arities, and Theorem~\ref{theo:alphabets}(2) says where to look
for a lettering that grades them: among the characters of abelian
groups. Let the domain be
partitioned into blocks, let each block $B$ be identified with a
finite abelian group, and for a character $\chi$ of that group let
$f_{B,\chi}$ be the function equal to
$\lvert B\rvert^{-1/2}\chi$ on $B$ and to $0$ elsewhere. These $q$
functions form a basis of $V$, the \emph{Fourier letters} of the
blocks, and we give $f_{B,\chi}$ the degree $\chi$ in a group
$\lettergp$ that receives a homomorphism from the character group of
each block.

\begin{lemm}[Fourier letters]\label{lemm:fourier}
For Fourier letters $f_{B_{1},\chi_{1}},\dotsc,f_{B_{k},\chi_{k}}$,
the value of $\eqk{k}$ on them is $\lvert B\rvert^{1-k/2}$ if they
lie in one block $B$ and $\chi_{1}\dotsm\chi_{k}=1$, and $0$
otherwise. Consequently the following hold.
\begin{enumerate}
\item Every equality reads trivially, and $\EQ$ is tame for the
  lettering.
\item For every block $B$ and every character $\chi$ of $B$ we have
  $\eqk{2}(f_{B,\chi},f_{B,\overline{\chi}})=1$, and
  \[
  \sum_{x\in B}e_{x}\otimes e_{x}
  =\sum_{\chi}f_{B,\chi}\otimes f_{B,\overline{\chi}},
  \]
  the sum being over the characters of $B$.
\item The loop tensor $\payload$ of the binary equality reads
  trivially.
\end{enumerate}
\end{lemm}

\begin{proof}
The value is $\sum_{x}\prod_{j}f_{B_{j},\chi_{j}}(x)$, which
vanishes unless the blocks coincide, and is then
$\lvert B\rvert^{-k/2}\sum_{x\in B}(\chi_{1}\dotsm\chi_{k})(x)$; the
sum of a character over the group is the order of the group if the
character is trivial and $0$ otherwise. A configuration therefore
has $\chi_{1}\dotsm\chi_{k}=1$ and reads
$\inv{\chi_{1}}\dotsm\inv{\chi_{k}}=1$. For tameness, substitute
letters for all but $j\ge1$ of the arguments of $\eqk{k}$: the
result is zero unless the letters lie in one block $B$, and is then
a scalar multiple of the form
$(x_{1},\dotsc,x_{j})\mapsto[x_{1}=\dotsb=x_{j}\in B]\,\chi(x_{1})$,
where $\chi$ is the product of their characters. For each $j$ there
are finitely many such forms, together with $\eqk{j}$ itself. This
proves (1). By the first assertion, the value of $\eqk{2}$ on
$f_{B,\chi}$ and $f_{B',\chi'}$ is $1$ if $B'=B$ and
$\chi'=\overline{\chi}$, and $0$ otherwise. So the Fourier letters
of a block $B$ and their conjugates are dual bases, for the standard
bilinear form, of the space of functions on $B$, of which the
vectors $e_{x}$ with $x\in B$ are an orthonormal basis; this gives
(2). Summing the identity of (2) over the blocks expresses
$\sum_{x}e_{x}\otimes e_{x}$ as a combination of tensors
$f_{B,\chi}\otimes f_{B,\overline{\chi}}$, whose two letters have
the mutually inverse degrees $\chi$ and $\overline{\chi}$, and (3)
follows from Observation~\ref{obse:loopreads}.
\end{proof}

On five values we take the blocks $B_{0}\coloneqq\{0,1\}$ and
$B_{1}\coloneqq\{2,3,4\}$, cyclic of orders two and three; the
Fourier letters are the vectors
$f_{2,0},f_{2,1},f_{3,0},f_{3,1},f_{3,2}$ of
Section~\ref{subsec:letterings}. Let $\basegp$ be perfect, and let
$\tripgp$ be the group of Section~\ref{subsec:twothree}, generated
by the involution $\hat{t}_{0}$ and the element $s$ of order three.
We give the letters the degrees
$\deg f_{2,1}\coloneqq\hat{t}_{0}$, $\deg f_{3,1}\coloneqq s$,
$\deg f_{3,2}\coloneqq\inv{s}$ and
$\deg f_{2,0}=\deg f_{3,0}\coloneqq1$ in $\tripgp$. The letters
$f_{2,1},f_{3,1},f_{3,2}$, with $\dual{f_{2,1}}=f_{2,1}$ and
$\dual{f_{3,1}}=f_{3,2}$, form an alphabet with duality, and a word
in $\hat{t}_{0}$, $s$ and $\inv{s}$ is a word in these letters. As
$\hat{t}_{i}=s^{i}\,\hat{t}_{0}\,s^{-i}$, the elements $\hat{a}$ and
$\check{g}_{j}$ are represented by such words, which we fix. Let
$\check{R}$ consist of the word $f_{3,1}f_{3,1}f_{3,1}$ and of the
words $r(\check{g}_{1},\dotsc,\check{g}_{m})$ obtained from the
relators $r$ of $\basegp$, and let $v_{w}$ be the word of
$\testwordc{w}^{7}$. Let $\payload$ be the loop tensor of the binary
equality on five values. We put
\[
\switch{w}\coloneqq\tile{v_{w}}\otimes\payload,
\qquad
\sigset{w}\coloneqq\{\tile{r},\tile{\inv{r}}:r\in\check{R}\}
\cup\{\switch{w}\}.
\]
A tile may be rescaled without affecting any of the properties in
question, and if each letter $f_{2,1}$, $f_{3,1}$, $f_{3,2}$ is replaced
by its multiple $(1,-1,0,0,0)$, $(0,0,1,\omega,\omega^{2})$,
$(0,0,1,\omega^{2},\omega)$, the entries of the tiles lie in
$\{0,\pm1,\pm\omega,\pm\omega^{2}\}$.

Two groups enter the proof. The degrees lie in $\tripgp$, where the
quasimorphism $\qm_{\tripgp}$ certifies the easy side. The hard side
is capped in the finitely presented group given by the alphabet and
the words of $\check{R}$, of which $\tripgp$ is a quotient.

\begin{theo}[planar \#CSP on five values]\label{theo:csp}
The map $w\mapsto(\sigset{w},\switch{w})$ is a switch family for
planar \#CSP on five values, and the arity of $\switch{w}$ is
bounded by a linear function of the length of $w$.
\end{theo}

\begin{proof}
The equalities and the payload read trivially, by
Lemma~\ref{lemm:fourier}. The word $f_{3,1}f_{3,1}f_{3,1}$ reads
$s^{3}=1$, and the word $r(\check{g}_{1},\dotsc,\check{g}_{m})$
reads $(r(g_{1},\dotsc,g_{m}),1,1)=1$, by
Lemma~\ref{lemm:triple}(1); so the tiles read trivially. Thus the
background reads trivially, and every configuration of $\switch{w}$
reads $\testwordc{w}^{7}$, an element of $\tripgp'$.

If $w\neq1$, then
$\qm_{\tripgp}(\testwordc{w}^{7})
=7\,\homog{\windowcount}(\testwordb{w})=14$, by
\eqref{eq:triplecoords} and Corollary~\ref{coro:testsym}, which
exceeds
the defect of $\qm_{\tripgp}$, at most $12$. So the hypotheses of
Lemma~\ref{lemm:switchrel} hold for the tensor $\switch{w}$, with
the subgroup $\tripgp'$ of $\tripgp$ and the quasimorphism
$\qm_{\tripgp}$, by Lemma~\ref{lemm:triple}(2). The background constraints are tiles,
and $\EQ$ is tame by Lemma~\ref{lemm:fourier}; so
Corollary~\ref{coro:easyside} gives statement~(1) of
Theorem~\ref{theo:first}.

Let $w=1$, and let $\lettergp_{0}$ be the group presented by the
alphabet with duality and the words of $\check{R}$; its generators
are $\hat{t}_{0}$ and $s$, and its relators are $\hat{t}_{0}^{2}$,
$s^{3}$ and the words $r(\check{g}_{1},\dotsc,\check{g}_{m})$. These
relators hold in $\tripgp$, which is therefore a quotient of
$\lettergp_{0}$. The word $w$ is a consequence of the relators of
$\basegp$, so
$\check{w}=1$ in $\lettergp_{0}$, and then
$\testwordc{w}=\hat{a}\,\hat{a}^{2}\,\hat{a}^{-1}\,\hat{a}^{-2}=1$
there. Thus $v_{w}=1$ in $\lettergp_{0}$. The binary equality is a
wire for the alphabet, by Lemma~\ref{lemm:fourier}(2), and Lemmas
\ref{lemm:caps} and~\ref{lemm:capping} give a gadget of value a
nonzero multiple of $\payload$ with four legs hanging from
$\switch{w}$; Corollary~\ref{coro:hard} applies with $q=5$.
\end{proof}

With the same letters and the degrees $u$, $s$ and $\inv{s}$ in
$\cyc{2}*\cyc{3}$ itself, the tensors $F_{m}$ of
Section~\ref{subsec:example} are the tiles of the words
$(f_{2,1}f_{3,1})^{m}$, and Observation~\ref{obse:platonic} is the
statement that the word $(us)^{m}$ can be closed up in the plane by
itself if and only if $m\le5$.

With real entries a tile of planar \#CSP has letters of order at
most two, and positivity for a switch built on such a tile requires
six values (Section~\ref{subsec:limits}). There the group on three involutions
serves once more, for three involutions are what three blocks of two
values provide. Let the domain $\dom{6}$ consist of
the blocks $B_{i}\coloneqq\{2i,2i+1\}$ for $i\in\{0,1,2\}$, and let
$f_{i}$ be the Fourier letter of the nontrivial character of
$B_{i}$, with $\deg f_{i}\coloneqq t_{i}$ in the group $\lettergp$
of Section~\ref{subsec:threeinv}; the other three Fourier letters
have degree $1$. Let the strings of $R''$ and the string $v_{w}$ of
$\testwordb{w}^{3}$ be read as words in the letters
$f_{0},f_{1},f_{2}$, each of which is its own dual, and put
\[
\switch{w}\coloneqq\tile{v_{w}}\otimes\payload,
\qquad
\sigset{w}\coloneqq\{\tile{r},\tile{\widetilde{r}}:r\in R''\}
\cup\{\switch{w}\},
\]
where $\payload$ is now the loop tensor of the binary equality on
six values.

\begin{theo}[planar \#CSP on six values]
\label{theo:explicitsix}
The map $w\mapsto(\sigset{w},\switch{w})$ just defined is a switch
family for planar \#CSP on six values. When each letter $f_{i}$ is
replaced by its multiple with the values $1$ and $-1$ on $B_{i}$,
its tiles have entries in $\{0,\pm1\}$, and the arity of
$\switch{w}$ is bounded by a linear function of the length of $w$.
\end{theo}

\begin{proof}
The equalities and the payload read trivially, and $\EQ$ is tame,
by Lemma~\ref{lemm:fourier}; the tiles read relators and their
inverses. So every configuration of $\switch{w}$ reads $v_{w}$, an
element of $\lettergp'$.

If $w\neq1$, then $\homog{\windowcount}(v_{w})=6$ by
Corollary~\ref{coro:testsym}, which exceeds the defect of
$\homog{\windowcount}$. So the hypotheses of
Lemma~\ref{lemm:switchrel} hold for the tensor $\switch{w}$, with
the subgroup $\lettergp'$ and the quasimorphism
$\homog{\windowcount}$, and Corollary~\ref{coro:easyside} gives
statement~(1) of Theorem~\ref{theo:first}, the background
constraints being tiles.

If $w=1$, then $v_{w}=1$ in $\lettergp$. The three letters $f_{i}$
and the words of $R''$ present $\lettergp$, and the binary equality
is a wire for these letters, by Lemma~\ref{lemm:fourier}(2). Lemmas
\ref{lemm:caps} and~\ref{lemm:capping} give a gadget of value a
nonzero multiple of $\payload$ with four legs hanging from
$\switch{w}$, and Corollary~\ref{coro:hard} applies with $q=6$.
\end{proof}

\subsection{Entries, and the proof of Theorem~A}\label{subsec:entries}

The loop tensor has an entry $2$, where its two terms coincide. To
bring the entries of the switch into the sets named in Theorem~A we
replace the payload by a tensor in which further legs select one of
the two terms. For the standard lettering of $\dom{3}$ the
\emph{selector} is the tensor of arity six
\[
\Xi(x_{1},x_{2},x_{3},x_{4},y,z)\coloneqq
[y=z=0]\,[x_{1}=x_{4}][x_{2}=x_{3}]
+[y=z=1]\,[x_{1}=x_{2}][x_{3}=x_{4}],
\]
with entries in $\{0,1\}$; joining its last two legs by a binary
equality returns $\payload$. On two values the selector is written
on cables, as the payload was:
\[
\Xi^{\mathrm{c}}\coloneqq\sum_{i,j\in\{0,1\}}
\bigl(\tile{P_{i}P_{j}P_{j}P_{i}P_{0}P_{0}}
+\tile{P_{i}P_{i}P_{j}P_{j}P_{1}P_{1}}\bigr),
\]
a tensor on six cables, again with entries in $\{0,1\}$; joining
its last two cables by a junction returns $\payload^{\mathrm{c}}$.
In a lettering by Fourier letters the last two legs of $\Xi$ would
not read trivially. There we let two pairs of legs range over two
disjoint nonempty sets $B_{0}$ and $B_{1}$ of values, which for
Fourier letters will be two of the blocks:
\begin{multline*}
\Xi'(x_{1},x_{2},x_{3},x_{4},y,z,y',z')\coloneqq
[y=z\in B_{0}]\,[y'=z'\in B_{1}]\,[x_{1}=x_{4}][x_{2}=x_{3}]\\
+[y=z\in B_{1}]\,[y'=z'\in B_{0}]\,[x_{1}=x_{2}][x_{3}=x_{4}],
\end{multline*}
where a factor such as $[y=z\in B_{0}]$ is $1$ when $y$ and $z$ are
equal and lie in $B_{0}$, and $0$ otherwise. The entries of $\Xi'$
are $0$ and $1$, and joining $y$ to $z$ and $y'$ to $z'$ by binary
equalities returns
$\lvert B_{0}\rvert\,\lvert B_{1}\rvert\,\payload$, a nonzero
multiple of $\payload$ because neither set is empty; a single pair of
legs would return the two terms of $\payload$ with the weights
$\lvert B_{0}\rvert$ and $\lvert B_{1}\rvert$, which differ on five
values.

Suppose that the letters come with a duality
$\ell\mapsto\dual{\ell}$ under which a letter and its dual have
mutually inverse degrees, and that each of the three tensors
$\sum_{x}e_{x}\otimes e_{x}$, $\sum_{x\in B_{0}}e_{x}\otimes e_{x}$
and $\sum_{x\in B_{1}}e_{x}\otimes e_{x}$ is a combination of
tensors $\ell\otimes\dual{\ell}$. Then a configuration of $\Xi'$
consists of four letters $(\ell,\ell',\dual{\ell'},\dual{\ell})$ or
$(\ell,\dual{\ell},\ell',\dual{\ell'})$, followed by two pairs of
mutually dual letters. So $\Xi'$ reads trivially, and so does its
reflection, whose configurations are these in the reverse order.
For a lettering by Fourier letters and two of its blocks the
hypothesis holds with
$\dual{f_{B,\chi}}\coloneqq f_{B,\overline{\chi}}$, by
Lemma~\ref{lemm:fourier}(2).

\begin{proof}[Proof of Theorem~A]
In each of the three settings, replace the payload of the switch
by the selector: by $\Xi^{\mathrm{c}}$ on two values, by $\Xi$ on
three, and by $\Xi'$ on five, with the two blocks of the domain.
The entries are then as stated: on two and three values the switch
is a sum of tiles with distinct supports, and on five values its
entries are products of an entry of a rescaled tile and an entry of
$\Xi'$. We check that Theorems \ref{theo:boolean},
\ref{theo:holant} and~\ref{theo:csp} remain true.

For the hard side, joining the selecting legs in pairs, by
junctions, edges or variables of degree two according to the
setting, turns a capped switch into a gadget whose value is a
nonzero multiple of the former payload.

For the easy side we need the readings. On two values the new
configurations read $P_{i}P_{j}^{2}P_{i}P_{0}^{2}$ and
$P_{i}^{2}P_{j}^{2}P_{1}^{2}$, and on three values the
configurations of $\Xi$ are
$(e_{i},e_{j},e_{j},e_{i},e_{0},e_{0})$ and
$(e_{i},e_{i},e_{j},e_{j},e_{1},e_{1})$; all read $1$. On five
values $\Xi'$ reads trivially, as we have just seen. So in each
setting the switch reads what it read before, and nothing changes.

The three families are thus switch families with the stated
entries, and statements (1) and~(2) of Theorem~A are those of
Theorem~\ref{theo:first}.
\end{proof}

The same replacement, with $\Xi'$ for two of the three blocks,
applies to the family on six values of
Theorem~\ref{theo:explicitsix}; its entries then lie in
$\{0,\pm1\}$. In the families on two, three and six values the
switch carries the cube of a word whose length is linear in that of
$w$, and on five values the seventh power of such a word.

Theorem~B follows from Theorem~A by
Theorem~\ref{theo:undecidable}. Its fourth statement is about closed
networks, whose values are numbers, and in the three families it
carries over to the gadgets from which hardness was proved. Call a
gadget over $\sigset{w}$ \emph{hard} if its legs hang from
constraint vertices and its value is a nonzero multiple of the loop
tensor $\payload$ of the binary equality or, on two values, of
$\payload^{\mathrm{c}}$. By the proof just given, hard gadgets exist
when $w=1$ in $\basegp$. A hard gadget contains a copy of
$\switch{w}$. Otherwise all its constraint vertices would carry
tiles, which fix the letters on their legs, and its value would be a
multiple of a tensor product of letters, one for each leg; but
$\payload$ is not such a product, its entry at $(x,x,y,y)$ being $2$
for $x=y$ and $1$ for $x\neq y$, and no more is
$\payload^{\mathrm{c}}$, which is $\payload$ written on cables. Now
join the first leg of a hard gadget to the second, and the third to
the fourth, by two copies of the binary equality; on two values join
the first cable to the second, and the third to the fourth, by two
junctions. The result is a closed
network that contains $\switch{w}$, with two vertices more than the
gadget, and its value is the multiple in question of $q^{2}+q$,
where $q=2$ on two values. So hard gadgets exist only when $w=1$, by
Theorem~A(1); and no computable function of $w$ bounds the number of
vertices of the smallest hard gadget over $\sigset{w}$, as $w$
ranges over the words that are trivial in $\basegp$, since it would
give such a bound for the networks of Theorem~B(4).

Finally, a switch family on
$\dom{q}$ gives one on every larger domain, by \emph{padding}:
extend every constraint tensor, and in the bipartite framework every
structural tensor, by zero. Every edge of a network has a constraint
end, so a state that takes a new value on some edge contributes
nothing, and the values of closed networks are unchanged; this holds
in planar Holant and in planar \#CSP too, although there the
equalities of the larger domain are not extensions by zero. A gadget
over the padded signature set differs from one over the original signature set
only in that its value is extended by zero, and in that it may have
further components consisting of a single equality all of whose
edges dangle, of which there are finitely many for a given number of
legs; so finite type is unchanged as well. This gives the remaining
cells of Table~\ref{tab:results}.

\subsection{Reflection}\label{subsec:reflection}

In all the families constructed so far a tensor may be rotated and
may not be reflected. We now admit reflections. We say that a
signature set is \emph{closed under
reflection} if each of its two sides contains the reflection of each
of its tensors, in the sense of Section~\ref{subsec:tensors}; we
also call the reflection of a tensor its \emph{mirror image}. The
problems of such signature sets are those in which a tensor may be
drawn in either rotational sense.

\begin{theo}[families closed under reflection]
\label{theo:reflection}
In each of the following settings there is a switch family
$w\mapsto(\sigset{w},\switch{w})$ all of whose signature sets are
closed under reflection, and in which the arity of $\switch{w}$ is
bounded by a linear function of the length of $w$:
\begin{enumerate}
\item bipartite planar Holant on two values, with entries in
  $\{0,1\}$;
\item planar Holant on three values, with entries in
  $\{0,\pm1,\pm i\}$;
\item planar \#CSP on five values, with entries in
  $\{0,\pm1,\pm\omega,\pm\omega^{2}\}$.
\end{enumerate}
\end{theo}

By the proof of Theorem~\ref{theo:undecidable} the four statements
of Theorem~B therefore hold in these three settings for signature
sets that are closed under reflection. In the third statement a
tensor and its reflection are replaced by zero tensors together:
over a signature set that is closed under reflection the reflection
of a tensor vanishes when the tensor does, the mirror image of a
network being a network with the same value. In
these families two tensors depend on $w$, the switch and its mirror
image, where the signature sets of Theorem~A differ in a single
tensor. Like the families of Theorem~A, the three families are explicit, and
their quasimorphisms are counts on normal forms. On five values the
count is taken in forty-eight coordinates, and the switch carries a
hundredth power where the family of Theorem~\ref{theo:csp} carries a
seventh.

Entries that are not real are needed in the second and third
settings. In
planar Holant and planar \#CSP a signature set with real entries
that is closed under reflection contains, with each tensor, the
complex conjugate of its reflection, and no nonzero tensor vanishes
in it, by the remark that follows Lemma~\ref{lemm:switch}. The
bipartite framework imposes no such condition, and there the
entries $0$ and $1$ suffice.

The proof rests on two observations. First,
Lemma~\ref{lemm:switchrel} admits several tensors at once, and we
shall apply it to a tensor together with its reflection. Secondly,
the
reflection of a tile $\tile{v}$ is the tile $\tile{\widetilde{v}}$
of the reversed word. In the families on three and on six values the
degrees of the letters are involutions, the reversal of a word
spells the inverse element, and a quasimorphism that is positive on
the one is negative on the other; and the construction of
Section~\ref{subsec:csp} on five values gives no control over the
reversal of a word. What we need are letters for which reversal
preserves both the triviality of a word and the sign of its value.
For the first two settings the group $\lettergp'$ of
Section~\ref{subsec:threeinv} provides them, with its generators $a$
and $u_{0}$, its automorphism $\flip$, and the pair count. For the
third the group $\mirrorgp$ of Section~\ref{subsec:mirror} does,
with its generators $u$ and $s$, its symmetry, and the quasimorphism
$\oddcount$. Two lemmas prepare the three constructions. The first
records what the first two settings use of $\lettergp'$, and the
second sets up the form that the second and the third setting
share.

\begin{lemm}[reversal]\label{lemm:reversal}
The group $\lettergp'$ of Section~\ref{subsec:threeinv} has the
following properties.
\begin{enumerate}
\item It is presented by the generators $a$ and
  $u_{0}$ and the relators $u_{0}^{2}$, $R'$ and $\flip(R')$, where
  $R'$ consists of the relators of $\basegp$ with each $g_{j}$
  replaced by the word $\inv{a}\,\stem{j}\,a\,\inv{\pad{j}}$ in $a$
    and $u_{0}$, and $\flip(R')$ of the words of $R'$ with $a$ and
  $\inv{a}$ exchanged.
\item Let $v$ be a word in $a$, $\inv{a}$ and $u_{0}$. Then its
  reversal $\widetilde{v}$ represents the element $\inv{\flip(v)}$
  of $\lettergp'$. Consequently $\widetilde{v}=1$ in $\lettergp'$ if
  and only if $v=1$, and
  $\homog{\paircount}(\widetilde{v})=\homog{\paircount}(v)$.
\end{enumerate}
\end{lemm}

\begin{proof}
(1) The relations of the HNN extension that were displayed in
Section~\ref{subsec:threeinv} express $u_{\pm1}$, $g_{j}$ and
$g'_{j}$ by $a$ and $u_{0}$. Eliminating these generators leaves the
relator $u_{0}^{2}$, of which $u_{\pm1}^{2}$ are conjugates, the
relators of $\basegp$, which become the words of $R'$, and those of
$\basegp'$, which become the words of $\flip(R')$, because
$\flip(g_{j})=g'_{j}$.

(2) The automorphism $\flip$ exchanges $a$ with $\inv{a}$ and fixes
$u_{0}$. Inversion reverses the order of the letters of a word,
exchanges $a$ with $\inv{a}$ once more, and replaces $u_{0}$ by
$\inv{u_{0}}=u_{0}$. Thus the word $\widetilde{v}$ represents
$\inv{\flip(v)}$. The first consequence is clear, and the second
follows from \eqref{eq:flipcounts}:
$\homog{\paircount}(\inv{\flip(v)})=-\homog{\paircount}(\flip(v))
=\homog{\paircount}(v)$.
\end{proof}

In planar Holant and in planar \#CSP the binary equality belongs to
the structural side, and the second and the third family are built
on it in the same way; we set the common form up once. Let a
lettering of $\dom{q}$, with $q\ge2$, have its degrees in a group
$\lettergp$, and let the letters come with a duality
$\ell\mapsto\dual{\ell}$ under which a letter and its dual have
mutually inverse degrees. Suppose that the structural side, which is
$\{\eqk{2}\}$ or $\EQ$, reads trivially and is tame, and that
$B_{0}$ and $B_{1}$ are disjoint nonempty sets of values for which
the hypothesis of Section~\ref{subsec:entries} holds: each of the
tensors $\sum_{x}e_{x}\otimes e_{x}$,
$\sum_{x\in B_{0}}e_{x}\otimes e_{x}$ and
$\sum_{x\in B_{1}}e_{x}\otimes e_{x}$ is a combination of tensors
$\ell\otimes\dual{\ell}$. The selector $\Xi'$ of these two sets and
its reflection then read trivially, as we saw there.

Let $\alphabet_{0}$ be a set of letters that is closed under the
duality, and for which the binary equality is a wire in the sense of
\eqref{eq:wire}. For a word $v$ over $\alphabet_{0}$ we write
$\dual{v}$ for its \emph{dual}, the word in which every letter of
$v$ has been replaced by its dual. The inverse of $v$, in the sense
of Section~\ref{subsec:caps}, is the reversal of $\dual{v}$, and so
the reversal $\widetilde{v}$ is the inverse of $\dual{v}$. Finally,
let $R$ be a finite set of nonempty words over $\alphabet_{0}$ which
contains the dual of each of its words and all of whose words spell
$1$ in $\lettergp$, and let $\lettergp_{0}$ be the group that
$\alphabet_{0}$ and $R$ present, as in Section~\ref{subsec:caps}.

\begin{lemm}[a switch and its mirror image]\label{lemm:mirrorswitch}
Let $v$ be a nonempty word over $\alphabet_{0}$, put
$F\coloneqq\tile{v}\otimes\Xi'$, and consider the signature set
whose constraint side consists of the tiles $\tile{r}$ and
$\tile{\inv{r}}$ for $r\in R$, of the tensor $F$, and of the
reflection of $F$.
\begin{enumerate}
\item This signature set is closed under reflection. Its tensors
  other than $F$ and the reflection of $F$ read trivially, every
  configuration of $F$ reads the element that $v$ spells, and every
  configuration of the reflection of $F$ reads the element that
  $\widetilde{v}$ spells.
\item Let $\lettergp'$, $\qm$, $D$ and $\mu$ be as in
  Lemma~\ref{lemm:switchrel}, and suppose that the elements that
  $v$ and $\widetilde{v}$ spell lie in $\lettergp'$, and that $\qm$
  is at least $\mu$ on both. Then every closed network containing a
  copy of $F$ or of its reflection has value $0$, the problem of the
  signature set is computable in polynomial time, and the signature
  set has finite type.
\item Suppose that $v=1$ in $\lettergp_{0}$. Then some closed
  network containing a copy of $F$ has nonzero value, the problem of
  the signature set is $\sharpP$-hard, and the signature set has
  infinite type.
\end{enumerate}
\end{lemm}

\begin{proof}
(1) The equalities are symmetric, so each of them is its own
reflection. For $r\in R$ the reversal of $r$ is the inverse of
$\dual{r}$, and the reversal of $\inv{r}$ is $\dual{r}$ itself; as
$\dual{r}\in R$, reflection permutes the tiles of the constraint
side, and it exchanges $F$ with its reflection. So the signature set
is closed under reflection. The words of $R$ spell $1$, and the
inverse of a word spells the inverse element; so the tiles read
trivially, and the structural side does so by hypothesis. As $\Xi'$
reads trivially, every configuration of $F$ reads the element that
$v$ spells. The reflection of $F$ is a rotation of the tensor
product of $\tile{\widetilde{v}}$ with the reflection of $\Xi'$,
which reads trivially as well; so each of its configurations reads
the element that $\widetilde{v}$ spells.

(2) By (1) the hypotheses of Lemma~\ref{lemm:switchrel} hold for the
set that consists of $F$ and its reflection. The other constraint
tensors are tiles and the structural side is tame, so the assertion
is Corollary~\ref{coro:easyside}.

(3) The binary equality is a wire for $\alphabet_{0}$, and $v=1$ in
$\lettergp_{0}$. So Lemmas \ref{lemm:caps} and~\ref{lemm:capping}
give a gadget whose value is a nonzero multiple of $\Xi'$, with
eight legs hanging from a copy of $F$. Joining its selecting legs in
pairs by copies of the binary equality turns $\Xi'$ into
$\lvert B_{0}\rvert\,\lvert B_{1}\rvert\,\payload$, where $\payload$
is the loop tensor of the binary equality
(Section~\ref{subsec:entries}). Neither of the two sets is empty; so
this gives a gadget, with four legs hanging from that copy, whose
value is a nonzero multiple of $\payload$, and
Corollary~\ref{coro:hard} applies.
\end{proof}

\subsubsection{Two values}\label{subsubsec:refltwo}

We repeat the construction of Section~\ref{subsec:boolean} with
$\lettergp'$ in place of the group on two letters. The lettering of
$\dom{2}$ is again $\deg e_{0}\coloneqq a$ and
$\deg e_{1}\coloneqq\inv{a}u_{0}$. The equations \eqref{eq:positive}
hold in $\lettergp'$ as well, so that every word in $a$, $u_{0}$ and
their inverses can be written as a string of bits. Let $R^{+}$
consist of the string $0101$ and of a string of bits for each word
of $R'$ and of $\flip(R')$, and let $v_{w}$ be such a string for
$\testword{w}^{3}$; its length is bounded by a linear function of
that of $w$. By Lemma~\ref{lemm:reversal}(1) the strings of $R^{+}$
present $\lettergp'$ on the generators $a$ and $\inv{a}u_{0}$. The
cables, the junction and the selector $\Xi^{\mathrm{c}}$ are those
of Sections \ref{subsec:boolean} and~\ref{subsec:entries}. We put
$\switch{w}\coloneqq\tile{v_{w}}\otimes\Xi^{\mathrm{c}}$, and we let
$\sigset{w}$ have as its constraint side the tiles $\tile{r}$ and
$\tile{\widetilde{r}}$ for $r\in R^{+}$, the tensor $\switch{w}$ and
its reflection, and as its structural side the tensors $\cotile{r}$
and $\cotile{\widetilde{r}}$ for $r\in R^{+}$ and the junction. This
signature set is closed under reflection: the reflection of
$\tile{r}$ is $\tile{\widetilde{r}}$, that of $\cotile{r}$ is
$\cotile{\widetilde{r}}$, and the junction is its own reflection,
since $\widetilde{P_{0}}=P_{1}$. All its tensors are sums of tiles,
or of their structural counterparts, with distinct supports, so the
entries are $0$ and $1$.

\begin{proof}[Proof of Theorem~\ref{theo:reflection}(1)]
The map $g\mapsto\inv{a}\,\inv{\flip(g)}\,a$ of $\lettergp'$
reverses products, and it fixes $a$ and $\inv{a}u_{0}$. Hence, if a
string of bits spells the element $g$, then its reversal spells
$\inv{a}\,\inv{\flip(g)}\,a$, a conjugate of $\inv{\flip(g)}$; so
the reversal spells $1$ exactly when the string does, and the two
have the same value under $\homog{\paircount}$, by
\eqref{eq:flipcounts}. In particular the tiles
$\tile{\widetilde{r}}$ and the tensors $\cotile{r}$ read trivially,
as $\tile{r}$ and $\cotile{\widetilde{r}}$ do. The two states of a
cable, and their reversals, read the involutions $u_{0}$ and
$\inv{a}u_{0}a$. It follows that the junction, the selector and the
reflection of the selector read trivially, the last being the sum of
the tiles of the strings
$\widetilde{P_{0}}\widetilde{P_{0}}\widetilde{P_{i}}\widetilde{P_{j}}
\widetilde{P_{j}}\widetilde{P_{i}}$ and
$\widetilde{P_{1}}\widetilde{P_{1}}\widetilde{P_{j}}\widetilde{P_{j}}
\widetilde{P_{i}}\widetilde{P_{i}}$. Consequently every
configuration of $\switch{w}$ reads $v_{w}$, and every configuration
of its reflection reads the element spelt by $\widetilde{v_{w}}$.

If $w\neq1$, both elements have the value $3$ under
$\homog{\paircount}$, by Corollary~\ref{coro:testsym}, and its
defect is at most $2$. The background constraints are tiles and
the structural side is finite; so Corollary~\ref{coro:easyside},
applied to $\switch{w}$ and its reflection together, with the whole
group of the lettering as the subgroup of finite index, gives
statement~(1) of Theorem~\ref{theo:first}. If $w=1$ then $v_{w}=1$
in $\lettergp'$. By Lemma~\ref{lemm:capstring} there is a gadget
whose value is $\Xi^{\mathrm{c}}$, on six cables hanging from a copy
of $\switch{w}$; joining its last two cables by a junction gives a
gadget whose value is $\payload^{\mathrm{c}}$, and
Lemma~\ref{lemm:cablehard} gives statement~(2).
\end{proof}

\subsubsection{Three values}\label{subsubsec:reflthree}

On $\dom{3}$ let
\[
\ell_{+}\coloneqq(1,i,0),\qquad\ell_{-}\coloneqq(1,-i,0),
\]
which with $e_{2}$ form a basis of $V$, and give $\ell_{+}$,
$\ell_{-}$ and $e_{2}$ the degrees $a$, $\inv{a}$ and $u_{0}$ in
$\lettergp'$, with the duality in which $\dual{\ell_{+}}=\ell_{-}$
and $\dual{e_{2}}=e_{2}$. For the standard bilinear form we have
$\langle\ell_{+},\ell_{+}\rangle=\langle\ell_{-},\ell_{-}\rangle=0$,
$\langle\ell_{+},\ell_{-}\rangle=2$ and
$\langle e_{2},e_{2}\rangle=1$, and $e_{2}$ is orthogonal to
$\ell_{+}$ and $\ell_{-}$. So the binary equality reads trivially,
and it is a wire for the three letters. Moreover, for the sets
$B_{0}\coloneqq\{0,1\}$ and $B_{1}\coloneqq\{2\}$ of values,
\[
\sum_{x\in B_{0}}e_{x}\otimes e_{x}
=\tfrac12\bigl(\ell_{+}\otimes\ell_{-}+\ell_{-}\otimes\ell_{+}\bigr),
\qquad
\sum_{x\in B_{1}}e_{x}\otimes e_{x}=e_{2}\otimes e_{2},
\]
and $\sum_{x}e_{x}\otimes e_{x}$ is the sum of these two tensors; so
the hypothesis on the selector $\Xi'$ holds for these two sets. A
word in $a$, $\inv{a}$ and $u_{0}$ is a word in the three letters,
and its dual is its image under $\flip$, which exchanges $a$ with
$\inv{a}$ and fixes $u_{0}$. Let $v_{w}$ be the word
$\testword{w}^{3}$, and let the words of $R'$ and of $\flip(R')$ be
written in the three letters as well. We put
\[
\switch{w}\coloneqq\tile{v_{w}}\otimes\Xi',
\qquad
\sigset{w}\coloneqq\{\tile{r},\tile{\inv{r}}:
r\in R'\cup\flip(R')\}\cup\{\switch{w},\ \text{the reflection of }
\switch{w}\}.
\]
The tiles are tensor products of the three letters and have entries
in $\{0,\pm1,\pm i\}$, the entries of $\Xi'$ are $0$ and $1$, and
the length of $v_{w}$ is bounded by a linear function of that of
$w$.

\begin{proof}[Proof of Theorem~\ref{theo:reflection}(2)]
We are in the situation of Lemma~\ref{lemm:mirrorswitch}, with
$\lettergp'$ as the group of the lettering, the three letters as
$\alphabet_{0}$, and the set $R'\cup\flip(R')$ as $R$: the
structural side $\{\eqk{2}\}$ is finite and therefore tame, the set
contains the dual of each of its words, and its words are relators
of $\lettergp'$, by Lemma~\ref{lemm:reversal}(1). So $\sigset{w}$ is
closed under reflection. If $w\neq1$, the elements that $v_{w}$ and
$\widetilde{v_{w}}$ spell have the value $3$ under
$\homog{\paircount}$, by Corollary~\ref{coro:testsym} and
Lemma~\ref{lemm:reversal}(2), and the defect of $\homog{\paircount}$
is at most $2$. So part~(2) of the lemma, with the whole group as
the subgroup of finite index, gives statement~(1) of
Theorem~\ref{theo:first}. If $w=1$, then $v_{w}=1$ in $\lettergp'$,
which is the group that the three letters and these words present,
by Lemma~\ref{lemm:reversal}(1); and part~(3) of the lemma gives
statement~(2).
\end{proof}

\subsubsection{Five values}\label{subsubsec:reflfive}

Let $\basegp$ be perfect, and let $\mirrorgp$ be the group of
Section~\ref{subsec:mirror}, generated by the involution $u$ and the
element $s$ of order three, with its subgroup $\mirrorgp'$, its
symmetry $\flip$, which fixes $u$ and inverts $s$, and the
quasimorphism $\oddcount$. On the domain $\dom{5}$ we take the
blocks $B_{0}$ and $B_{1}$ and the Fourier letters of
Section~\ref{subsec:csp}, with the duality
$\dual{f_{B,\chi}}=f_{B,\overline{\chi}}$ and with the degrees
$\deg f_{2,1}\coloneqq u$, $\deg f_{3,1}\coloneqq s$,
$\deg f_{3,2}\coloneqq\inv{s}$ and
$\deg f_{2,0}=\deg f_{3,0}\coloneqq1$, now in $\mirrorgp$. By
Lemma~\ref{lemm:fourier} the equalities read trivially, $\EQ$ is
tame, the binary equality is a wire for the three letters
$f_{2,1},f_{3,1},f_{3,2}$, and the hypothesis on the selector $\Xi'$
holds for the two blocks. A word in $u$, $s$ and $\inv{s}$ is a word
in these three letters, and its dual is its image under $\flip$. Let
$R_{\ast}$ consist of the word $f_{3,1}f_{3,1}f_{3,1}$, of the words
$r(\codeword{1},\dotsc,\codeword{m})$ for the relators $r$ of
$\basegp$, and of the duals of these words, and let $v_{w}$ be the
word $\testwordd{w}^{100}$. We put
\[
\switch{w}\coloneqq\tile{v_{w}}\otimes\Xi',
\qquad
\sigset{w}\coloneqq\{\tile{r},\tile{\inv{r}}:r\in R_{\ast}\}
\cup\{\switch{w},\ \text{the reflection of }\switch{w}\}.
\]
When the letters are replaced by their multiples $(1,-1,0,0,0)$,
$(0,0,1,\omega,\omega^{2})$ and $(0,0,1,\omega^{2},\omega)$, the
tiles have entries in $\{0,\pm1,\pm\omega,\pm\omega^{2}\}$, and the
entries of $\Xi'$ are $0$ and $1$. The word $\testwordd{w}$ consists
of four copies of the word $w$, in which every generator has been
replaced by its word $\codeword{j}$, and of six copies of
$\codeword{0}$ or of its inverse. So $v_{w}$ has at most
$100\,(4\lvert w\rvert+6)$ times as many letters as the longest of
the words $\codeword{0},\dotsc,\codeword{m}$, where
$\lvert w\rvert$ is the length of $w$, and the arity of $\switch{w}$
is bounded by a linear function of the length of $w$.

As in Section~\ref{subsec:csp}, two groups enter the proof. The
degrees lie in $\mirrorgp$, where the quasimorphism $\oddcount$
certifies the easy side; the hard side is capped in the finitely
presented group given by the three letters and the words of
$R_{\ast}$, of which $\mirrorgp$ is a quotient.

\begin{proof}[Proof of Theorem~\ref{theo:reflection}(3)]
The word $f_{3,1}f_{3,1}f_{3,1}$ spells $s^{3}=1$, and the word
$r(\codeword{1},\dotsc,\codeword{m})$ spells the tuple
$\one{(\one{g})}$ of the element $g=r(g_{1},\dotsc,g_{m})$ of
$\basegp$, which is trivial. Their duals spell the images of these
elements under $\flip$, which maps $\mirrorgp$ onto itself
(Lemma~\ref{lemm:mirror}(1)); hence they spell $1$ as well. We are
therefore in the situation of Lemma~\ref{lemm:mirrorswitch}, with
$\mirrorgp$ as the group of the lettering, the three letters as
$\alphabet_{0}$, and $R_{\ast}$ as $R$; and $\sigset{w}$, with the
structural side $\EQ$, is closed under reflection.

Let $w\neq1$ in $\basegp$. By \eqref{eq:mirrortest} the element that
$v_{w}$ spells lies in $\mirrorgp'$, and
$\oddcount(v_{w})=100\,\oddcount(\testwordd{w})=200$; by
Lemma~\ref{lemm:mirror}(4) the same holds for $\widetilde{v_{w}}$.
The value $200$ exceeds the defect of $\oddcount$, which is at most
$192$, and $\oddcount$ is invariant under conjugation by $\mirrorgp$
(Lemma~\ref{lemm:mirror}(3)). So part~(2) of
Lemma~\ref{lemm:mirrorswitch} gives statement~(1) of
Theorem~\ref{theo:first}.

Let $w=1$ in $\basegp$, and let $\lettergp_{0}$ be the group that
the three letters and the words of $R_{\ast}$ present; its
generators are $u$ and $s$, and its relators are $u^{2}$, $s^{3}$,
the words $r(\codeword{1},\dotsc,\codeword{m})$, and the duals of
these words. The word $w$ is a consequence of the relators of
$\basegp$. So the word obtained from it on replacing every generator
by its word $\codeword{j}$ is trivial in $\lettergp_{0}$, and then
$\testwordd{w}=\codeword{0}\,\codeword{0}^{2}\,
\inv{\codeword{0}}\,\codeword{0}^{-2}=1$ there. Thus $v_{w}=1$ in
$\lettergp_{0}$, and part~(3) of Lemma~\ref{lemm:mirrorswitch} gives
statement~(2).
\end{proof}

\FloatBarrier
\section{Below the thresholds}\label{sec:below}

This section concerns the domains smaller than those of Theorem~A.
We prove Theorem~D, by which no nonzero tensor vanishes in planar
\#CSP on at most four values, so that none can serve there as the
switch of a family; and we then record what a lettering can and
cannot do when its degrees generate a virtually abelian group, as
Theorem~C says they must below the three thresholds if the lettering
grades the structural side. The last subsection returns to five
values: with entries in $\{0,\pm1\}$ the vanishing of a designated
tensor of a signature set is undecidable there
(Theorem~\ref{theo:integer}); and a single real tensor of rank one
can vanish there, of arity ten and of no smaller arity
(Observation~\ref{obse:ten} and Lemma~\ref{lemm:nine}).

\subsection{Operators and uncrossing}\label{subsec:uncrossing}

Recall that a tensor of a signature set vanishes if every closed
network containing a copy of it has value $0$
(Section~\ref{subsec:switchlemma}). We show that on at most four
values no nonzero tensor $F$ vanishes, even among the closed planar
networks built from its own copies and equalities. The value of
such a network with $k$ copies of $F$ is a homogeneous polynomial of
degree $k$ in the entries of $F$. The strategy is to find a
homogeneous polynomial in these entries that does not vanish at $F$
and is a linear combination of values of such networks: one of the
networks then has a nonzero value, and the degree of the polynomial
is the number of its copies of $F$. The polynomials will be
invariants, of the symmetric group on at most three values and of
$2\times2$ matrices on four. To write them as combinations of values
of planar networks we set the copies of $F$ side by side and lead
their legs to the variables through a permutation, in which the legs
cross; we give each crossing a meaning, and then replace the
crossings, one at a time, by combinations of planar pieces.

Let $n\ge0$. An \emph{operator of width $n$} is a function $M(x;y)$
of two $n$-tuples of values of $\dom{q}$. We think of $n$ wires
which enter a rectangle at $n$ points of its upper side, with the
states $y_{1},\dotsc,y_{n}$ from left to right, and leave it at $n$
points of its lower side, with the states $x_{1},\dotsc,x_{n}$ from
left to right. Operators of one width are multiplied as matrices
are,
\[
(M'M)(x;y)\coloneqq\sum_{z}M'(x;z)\,M(z;y),
\]
which corresponds to placing the rectangle of $M$ on that of $M'$;
the identity operator is $[x=y]$. An operator acts on the functions
of $n$ values, by $(Mf)(x)\coloneqq\sum_{y}M(x;y)\,f(y)$, and the
product of two operators acts as the composite. The
\emph{juxtaposition} of operators $M$ and $M'$ of widths $n$ and
$n'$ is the operator of width $n+n'$
\[
(M\otimes M')(x,x';y,y')\coloneqq M(x;y)\,M'(x';y'),
\]
for which the two rectangles are placed side by side.

For a partition $\pi$ of a finite set, and values of $\dom{q}$
assigned to its elements, let $\delta_{\pi}$ be $1$ if the values
are constant on each block of $\pi$, and $0$ otherwise. Consider the
$2n$ points at which the wires of an operator meet the boundary of
the rectangle. A partition of these points is \emph{noncrossing} if
there are no four of them, met in this order on going once round the
boundary, of which the first and the third lie in one block and the
second and the fourth in another. For a noncrossing partition $\pi$
the function $\delta_{\pi}$ is an operator of width $n$, and we call
the linear combinations of these operators the \emph{planar
operators} of width $n$. For $n=2$ the four points are met in the
order upper left, lower left, lower right, upper right. All their
partitions but one are noncrossing, and the exception is the
partition into the two diagonal pairs, whose operator
$[x_{2}=y_{1}][x_{1}=y_{2}]$ lets the two wires pass through each
other.

\begin{figure}[htbp]
\centering
\begin{tikzpicture}[
  str/.style={circle,draw,fill=white,inner sep=1.5pt},
  lab/.style={font=\small},
  num/.style={font=\scriptsize},
  box/.style={gray,thin}]
  \def\ends{%
    \draw[box] (-0.95,-0.57) rectangle (0.95,0.57);
    \coordinate (e1) at (-0.57,0.57);
    \coordinate (e2) at (-0.57,-0.57);
    \coordinate (e3) at (0.57,-0.57);
    \coordinate (e4) at (0.57,0.57);
    \node[num,above] at (e1) {$1$};
    \node[num,below] at (e2) {$2$};
    \node[num,below] at (e3) {$3$};
    \node[num,above] at (e4) {$4$};}
  \begin{scope}
    \ends
    \draw (e1) -- (e3);
    \draw (e4) -- (e2);
    \node[lab] at (0,-1.55) {two wires};
  \end{scope}
  \begin{scope}[shift={(2.9,0)}]
    \ends
    \node[str] (a) at (-0.57,0) {};
    \node[str] (b) at (0.57,0) {};
    \draw (e1) -- (a) -- (e2);
    \draw (e4) -- (b) -- (e3);
    \node[lab] at (0,-1.55) {$\{1,2\},\{3,4\}$};
  \end{scope}
  \begin{scope}[shift={(5.8,0)}]
    \ends
    \node[str] (c) at (0,0) {};
    \node[str] (n) at (-0.57,-0.25) {};
    \node[str] (s) at (0.57,0.25) {};
    \draw (e1) -- (c) -- (e3);
    \draw (e2) -- (n);
    \draw (e4) -- (s);
    \node[lab] at (0,-1.55) {$\{1,3\},\{2\},\{4\}$};
  \end{scope}
  \begin{scope}[shift={(8.7,0)}]
    \ends
    \node[str] (c) at (-0.12,0) {};
    \node[str] (s) at (0.57,0.25) {};
    \draw (e1) -- (c) -- (e3);
    \draw (e2) -- (c);
    \draw (e4) -- (s);
    \node[lab] at (0,-1.55) {$\{1,2,3\},\{4\}$};
  \end{scope}
  \begin{scope}[shift={(11.6,0)}]
    \ends
    \node[str] (c) at (0,0) {};
    \draw (e1) -- (c) -- (e3);
    \draw (e2) -- (c) -- (e4);
    \node[lab] at (0,-1.55) {$\{1,2,3,4\}$};
  \end{scope}
\end{tikzpicture}
\caption{Two wires that pass through each other, with their four
ends numbered in the order of the boundary, and the drawings of four
of the fourteen noncrossing partitions of the ends.}
\label{fig:uncross}
\end{figure}
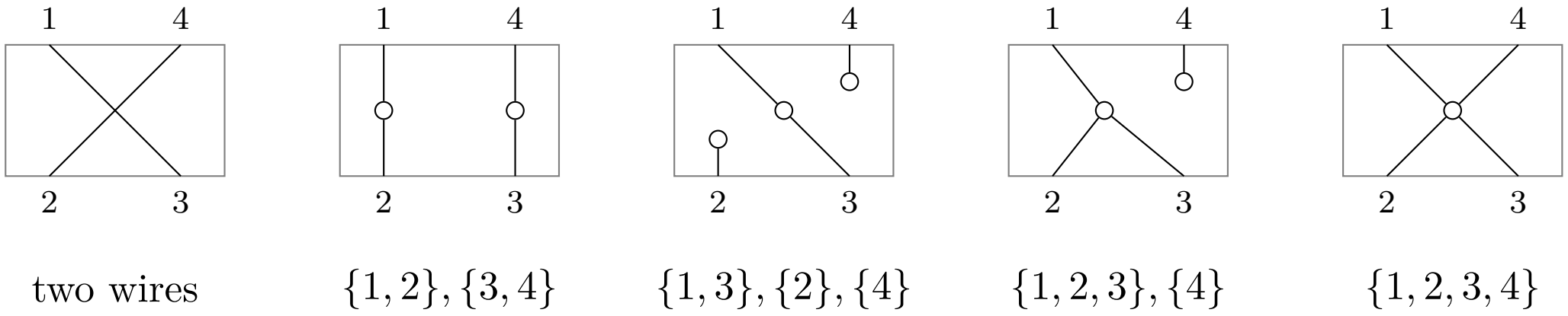

Planar operators are those that can be drawn. By a \emph{drawing}
over $(\{F\}\mid\EQ)$ we mean what a planar gadget over
$(\{F\}\mid\EQ)$ is, except that an edge may also join two
variables, or a variable to itself; the value of a drawing is
defined as that of a gadget. Contracting an edge that joins two
distinct variables changes neither the value, the state of the edge
being forced, nor the planarity of the drawing, nor its constraint
vertices and the cyclic orders at them, nor its legs; and the same
is true of deleting a loop at a variable. A component of the drawing
that is reduced in this way to a variable without edges has the
value $q$, the number of states of the variable, and is removed.
Hence the value of a drawing is a power of $q$ times the value of a
planar gadget over $(\{F\}\mid\EQ)$ with the same constraint
vertices and the same legs; we refer to this as \emph{contraction}.
A noncrossing partition $\pi$ of the $2n$ points has a drawing in
the rectangle, without constraint vertices: one variable for each
block, joined to the points of the block by dangling edges, which
can be drawn without crossings because of the condition on $\pi$
(Figure~\ref{fig:uncross}). Its value is $\delta_{\pi}$.

Wires will be led across one another by permutations. By a
\emph{routing} we mean a rule that assigns to every permutation
$\sigma$ of $\{1,\dotsc,n\}$, for every $n\ge0$, an operator
$M_{\sigma}$ of width $n$, in such a way that $M_{\sigma}$ is the
identity operator when $\sigma$ is the identity, that
$M_{\sigma'\sigma}=M_{\sigma'}M_{\sigma}$ for two permutations of
one set, and that
$M_{\sigma\oplus\sigma'}=M_{\sigma}\otimes M_{\sigma'}$; here
$\sigma\oplus\sigma'$ is the permutation of $\{1,\dotsc,n+n'\}$ that
acts as $\sigma$ on the first $n$ numbers and as $\sigma'$, shifted
by $n$, on the last $n'$. The \emph{plain routing} consists of the
operators
\[
\route{\sigma}(x;y)\coloneqq\prod_{i=1}^{n}[x_{\sigma(i)}=y_{i}],
\]
by which the wire that enters at the upper point with the number $i$
leaves at the lower point with the number $\sigma(i)$. For the
transposition $(1\,2)$ of $\{1,2\}$ this is the operator that was
found not to be one of the functions $\delta_{\pi}$ with $\pi$
noncrossing.

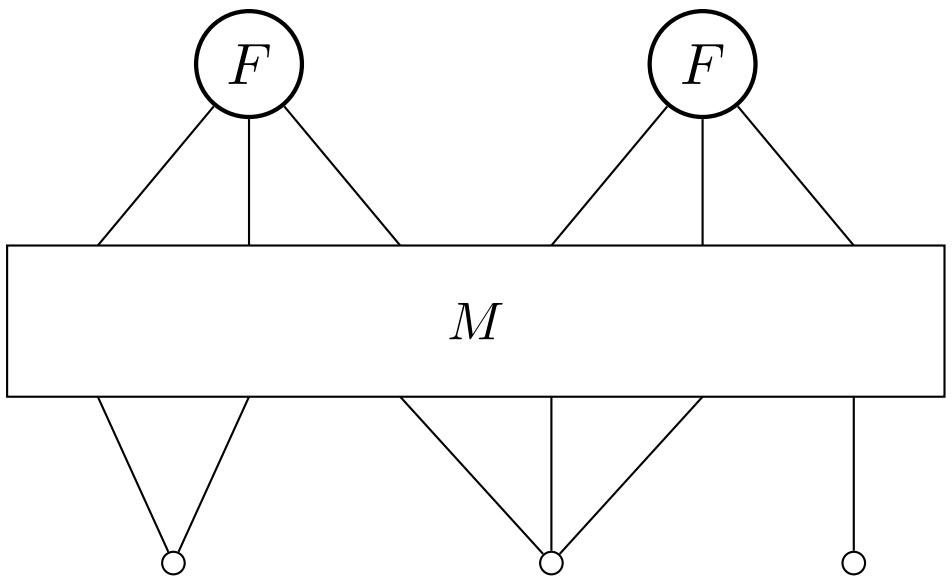
\begin{figure}[htbp]
\centering
\begin{tikzpicture}[
  tilenode/.style={circle,draw,thick,minimum size=7mm,inner sep=0pt},
  var/.style={circle,draw,fill=white,inner sep=1.5pt},
  lab/.style={font=\small}]
  \draw (0.4,0) rectangle (6.6,1.0);
  \node[lab] at (3.5,0.5) {$M$};
  \node[tilenode] (a) at (2,2.2) {$F$};
  \node[tilenode] (b) at (5,2.2) {$F$};
  \foreach \i/\v in {1/a,2/a,3/a,4/b,5/b,6/b}{
    \draw (\v) -- (\i,1.0);}
  \node[var] (p) at (1.5,-1.1) {};
  \node[var] (q) at (4,-1.1) {};
  \node[var] (s) at (6,-1.1) {};
  \foreach \i/\v in {1/p,2/p,3/q,4/q,5/q,6/s}{
    \draw (\i,0) -- (\v);}
\end{tikzpicture}
\caption{The closure of $F^{\otimes2}$ through an operator $M$, for
a tensor $F$ of arity three and a partition into three intervals.}
\label{fig:strip}
\end{figure}

Finally, copies of $F$ are placed above an operator and variables
below it. Let $\Omega$ be a planar gadget over $(\{F\}\mid\EQ)$ with
$n$ legs, $M$ an operator of width $n$, and $\pi$ a partition of
$\{1,\dotsc,n\}$ into intervals, that is, into sets of consecutive
numbers. We put
\[
\closure{\pi}{M}{\Omega}\coloneqq
\sum_{x,y}\delta_{\pi}(x)\,M(x;y)\,\val(\Omega)(y),
\]
and call this number the \emph{closure} of $\Omega$ through $M$ on
$\pi$: the legs of $\Omega$ enter the rectangle of $M$ from above,
and below it the wires of each interval of $\pi$ end in one variable
(Figure~\ref{fig:strip}). The gadgets that we close are mostly of
one kind. For $k\ge1$ we write $F^{\otimes k}$ also for the gadget
that consists of $k$ constraint vertices carrying $F$, side by side,
all of whose edges dangle; its legs are those of the first vertex,
in their order, followed by those of the second, and so on, and its
value is the tensor $F^{\otimes k}$.

\begin{lemm}[uncrossing]\label{lemm:uncrossing}
Let $F$ be a tensor on $\dom{q}$.
\begin{enumerate}
\item The identity operators are planar, and so are the products
  and the juxtapositions of planar operators.
\item If the operator that a routing assigns to the transposition
  $(1\,2)$ of $\{1,2\}$ is planar, then all the operators of the routing are
  planar.
\item Let $M$ be a planar operator of width $n$, let $\Omega$ be a
  planar gadget over $(\{F\}\mid\EQ)$ with $n$ legs, and let $\pi$
  be a partition of $\{1,\dotsc,n\}$ into intervals. Then the
  closure $\closure{\pi}{M}{\Omega}$ is a linear combination of the
  values of closed planar networks over $(\{F\}\mid\EQ)$ that have
  the constraint vertices of $\Omega$ and no others.
\item Let $M$ be a planar operator of width $n+1$, and let $\Omega$
  be a planar gadget over $(\{F\}\mid\EQ)$ with $n$ legs. Then the
  tensor of arity $n$
  \[
  x\mapsto\sum_{y\in\dom{q}^{n}}\,\sum_{z\in\dom{q}}
  M(z,x;\,y,z)\,\val(\Omega)(y)
  \]
  is a linear combination of the values of planar gadgets over
  $(\{F\}\mid\EQ)$ with $n$ legs that have the constraint vertices
  of $\Omega$ and no others.
\end{enumerate}
In (3) and~(4) the networks, the gadgets and the coefficients do not
depend on the entries of $F$.
\end{lemm}

\begin{proof}
(1) The identity operator of width $n$ is $\delta_{\pi}$ for the
partition that pairs each upper point with the lower point below
it. For the products it suffices to consider
$\delta_{\pi'}\,\delta_{\pi}$, where $\pi$ and $\pi'$ are
noncrossing partitions of the $2n$ points. Place the drawing of
$\pi$ on that of $\pi'$, and join each lower dangling edge of the
first to the upper dangling edge of the second that ends at the same
point. The result is a drawing without constraint vertices, in the
union of the two rectangles, whose value is the product. By
contraction this value is a power of $q$ times that of a planar
gadget without constraint vertices, drawn in the same rectangle
with the same $2n$ legs. Such a gadget consists of variables, each
joined by dangling edges to some of the $2n$ points; its value is
$\delta_{\pi''}$ for the partition $\pi''$ of the points according
to their variables, and $\pi''$ is noncrossing because the gadget is
drawn without crossings. For juxtapositions,
$\delta_{\pi}\otimes\delta_{\pi'}=\delta_{\pi\cup\pi'}$, and the
partition $\pi\cup\pi'$ of the points of the two rectangles placed
side by side is noncrossing.

(2) The transposition of two consecutive numbers $i$ and $i+1$ of
$\{1,\dotsc,n\}$ is the permutation
$\sigma\oplus(1\,2)\oplus\sigma'$, where $\sigma$ and $\sigma'$ are
the identity permutations of $i-1$ and of $n-i-1$ numbers. The
routing assigns to it the juxtaposition of an identity operator, of
the operator of $(1\,2)$ and of another identity operator, which is
planar by (1). Every permutation of $\{1,\dotsc,n\}$ is a product of such transpositions, and its
operator is the product of theirs, or an identity operator.

(3) We may assume that $M=\delta_{\pi'}$ for a noncrossing partition
$\pi'$. Place $\Omega$ above the drawing of $\pi'$, and join its
legs, which are numbered anticlockwise, to the upper dangling edges
from left to right. Below the rectangle place a variable for each
interval of $\pi$, and let the lower dangling edges of the interval
end there. The result is a closed drawing which has the constraint
vertices of $\Omega$ and whose value is
$\closure{\pi}{M}{\Omega}$, and the assertion follows by
contraction.

(4) Again let $M=\delta_{\pi'}$. Place $\Omega$ above the drawing of
$\pi'$ and join its legs to the first $n$ upper dangling edges, from
left to right. Join the last upper dangling edge to the first lower
one by a curve that passes over $\Omega$ and round the left of the
rectangle, and crosses nothing. The result is a drawing with $n$
legs, the remaining lower dangling edges from left to right, whose
value is the tensor in question, and the assertion follows by
contraction.
\end{proof}

\subsection{Three values}\label{subsec:three}

On at most three values the plane imposes no restriction on \#CSP,
at the level of linear combinations: the operators of the plain
routing are planar. For the transposition of $\{1,2\}$ its operator
$\route{(1\,2)}$ is the \emph{plain crossing}
$[x_{1}=x_{3}][x_{2}=x_{4}]$ of the states $x_{1},\dotsc,x_{4}$ at
the four ends of two wires, taken in the order of the boundary.

\begin{lemm}[the crossing identity]\label{lemm:crossing}
For $x_{1},x_{2},x_{3},x_{4}$ in a domain of at most three values,
\begin{multline*}
[x_{1}=x_{3}][x_{2}=x_{4}]
=-1+\sum_{i<j}[x_{i}=x_{j}]
-[x_{1}=x_{2}][x_{3}=x_{4}]-[x_{1}=x_{4}][x_{2}=x_{3}]\\
-2\sum_{i<j<k}[x_{i}=x_{j}=x_{k}]
+6\,[x_{1}=x_{2}=x_{3}=x_{4}].
\end{multline*}
\end{lemm}

\begin{proof}
The four values $x_{1},\dotsc,x_{4}$ show one of four patterns of
coincidence; a fifth, in which they are pairwise distinct, is
excluded by the size of the domain. If all four are equal, the right
side is $-1+6-1-1-8+6=1$, as is the left. If exactly three are
equal, both sides are $0$, the right being $-1+3-2$. If they are
equal in two pairs with distinct values, the right side is
$-1+2-1=0$ when the pairs are $\{1,2\},\{3,4\}$ or
$\{1,4\},\{2,3\}$, and $-1+2=1$ when they are $\{1,3\},\{2,4\}$, in
agreement with the left. If exactly two are equal and the other two
differ from them and from each other, both sides are $0$, the right
being $-1+1$.
\end{proof}

The identity is the inclusion--exclusion formula for the indicator
that four values are pairwise distinct, solved for the one crossing
term; every function on its right side is a combination of functions
$\delta_{\pi}$ with $\pi$ noncrossing. So the plain crossing is a
planar operator when $q\le3$, and with it every operator
$\route{\sigma}$, by Lemma~\ref{lemm:uncrossing}(2). This is the
elementary form of the fact that the quantum permutation group on at
most three points is the classical one
\cite[remark after Theorem~3.1]{Wan98}.

Let $q\le3$. The symmetric group of $\dom{q}$ acts on $V$ by
permuting the values, and hence on tensors.

\begin{lemm}[invariants]\label{lemm:invariants}
Let $q\le3$, $n\ge1$ and $k\ge1$. For every homogeneous polynomial
$Q$ of degree $k$ in the entries of a tensor $F$ of arity $n$ that
is invariant under the symmetric group, $Q(F)$ is a linear
combination of the values of planar networks over $(\{F\}\mid\EQ)$
with exactly $k$ constraint vertices, with coefficients that do not
depend on $F$.
\end{lemm}

\begin{proof}
A homogeneous polynomial of degree $k$ on $V^{\otimes n}$ is the
composite of the map $F\mapsto F^{\otimes k}$ with a linear form on
$V^{\otimes kn}$, and if the polynomial is invariant then the linear
form may be taken invariant, by averaging. The invariant linear forms on a
tensor power of $V$ are spanned by the indicators of the orbits of
the symmetric group on tuples of values, and two tuples lie in one
orbit if and only if they have the same pattern of coincidences,
that is, the same partition of the positions into the sets on which
the tuple is constant. For a partition $\pi$ of the positions, the
indicator of the tuples that are constant on each block of $\pi$ is
the sum of the indicators of the orbits whose partitions are refined
by $\pi$; so, by induction on the number of blocks, beginning with
the partition into one block, every orbit indicator is an integer
combination of indicators of the former kind. This is the
description of the invariant tensors of the symmetric group by
partitions \cite[Theorem~1.10]{BS09}. The value of such an
indicator on $F^{\otimes k}$ is a closure. Indeed, let $\pi'$ be a
partition of $\{1,\dotsc,kn\}$ into intervals of the sizes of the
blocks of $\pi$, and $\sigma$ a permutation that carries each block
of $\pi$ onto an interval of $\pi'$. Then the sum of
$\delta_{\pi'}(x)\,\route{\sigma}(x;y)$ over $x$ is
$\delta_{\pi}(y)$, so that the value in question is
$\closure{\pi'}{\route{\sigma}}{F^{\otimes k}}$. Hence $Q(F)$ is a
combination of closures of $F^{\otimes k}$ through operators of the
plain routing, which are planar, and the lemma follows from
Lemma~\ref{lemm:uncrossing}(3).
\end{proof}

\begin{theo}[no vanishing tensor on three values]\label{theo:three}
Let $q\le3$, and let $F$ be a nonzero tensor on $\dom{q}$. Then
there is a closed planar network over $(\{F\}\mid\EQ)$ with one, two
or three constraint vertices whose value is not $0$. The number
three cannot be improved.
\end{theo}

\begin{proof}
We may assume that $q=3$. A tensor on fewer values becomes a tensor
on three when it is extended by zero, and this changes the value of
no closed network: every edge has an end at a constraint vertex, so
a state that takes a new value on some edge contributes nothing. Let
$s$ be the cyclic permutation of
the values $0,1,2$ that maps $0$ to $1$, and $u$ the transposition
of $1$ and $2$, so that $s\,u=u\,\inv{s}$. A permutation $g$ of the
values acts on tuples of values, entry by entry, and we write
$F^{g}$ for the tensor $y\mapsto F(gy)$; a polynomial in the entries
of a tensor is invariant if it takes the same value at $F$ and at
$F^{g}$, for every $g$. Fix a tuple $x$ with $F(x)\neq0$, and for
$j\in\{0,1,2\}$ consider the linear forms
\[
Q_{j}(F)\coloneqq\sum_{i=0}^{2}\omega^{ij}\,F(s^{i}x),
\qquad
Q'_{j}(F)\coloneqq\sum_{i=0}^{2}\omega^{ij}\,F(u\,s^{i}x)
\]
in the entries of a tensor of the arity of $F$. They satisfy
\begin{align*}
Q_{j}(F^{s})&=\omega^{-j}\,Q_{j}(F),&
Q'_{j}(F^{s})&=\omega^{j}\,Q'_{j}(F),\\
Q_{j}(F^{u})&=Q'_{j}(F),&
Q'_{j}(F^{u})&=Q_{j}(F),
\end{align*}
the second because $s\,u\,s^{i}=u\,s^{i-1}$. Hence the polynomials
$Q_{j}Q'_{j}$ and $Q_{j}^{3}+Q_{j}'^{\,3}$, which are homogeneous of
degrees two and three, are unchanged when $F$ is replaced by $F^{s}$
or by $F^{u}$; and as $s$ and $u$ generate the symmetric group, they
are invariant. Suppose that both vanish at $F$, for each $j$. Then
$Q_{j}(F)=0$, since otherwise $Q'_{j}(F)=0$ and $Q_{j}(F)^{3}=0$.
But the sum of the three numbers $Q_{j}(F)$ is $3F(x)$, because
$1+\omega^{i}+\omega^{2i}=0$ for $i=1$ and for $i=2$; so $F(x)=0$,
contrary to the choice of $x$. Thus an invariant homogeneous
polynomial of degree two or three in the entries of a tensor does
not vanish at $F$, and Lemma~\ref{lemm:invariants} gives a closed
planar network with that number of constraint vertices, each a copy
of $F$, whose value is not $0$.

For the last assertion let $F$ be the unary tensor
$(1,\omega,\omega^{2})$ on three values. A closed network of $k$
copies of $F$ has value the product over its variables of
$1+\omega^{j}+\omega^{2j}$, where $j$ is the degree of the variable,
and this is $0$ unless $3$ divides $j$; so a nonzero value requires
$k\ge3$.
\end{proof}

In terms of representations, the forms $Q_{j}$ and $Q'_{j}$ with
$j\neq0$ span a copy of the irreducible representation of dimension
two of the symmetric group, and the two polynomials are its
invariants of degrees two and three. That the invariants of degree
at most three of this group have no common zero but the origin, in
any of its representations, is a case of a result of Cziszter and
Domokos \cite[Proposition~6.3]{CD13}, whose proof uses the same two
invariants; Lemma~\ref{lemm:invariants} realises them by planar
networks.

\subsection{Four values}\label{subsec:four}

On four values the crossing identity fails, at the quadruples of
four distinct values, and the plain crossing is not a planar
operator at all: on a domain of at least four values the fifteen
patterns of coincidence of a quadruple all occur, their indicators
are linearly independent, and the fifteen functions $\delta_{\pi}$
are related to them by a triangular matrix. A crossing with a sign
serves instead. What it brings into play is not the symmetric group
of the domain but the group $\GLtwo$, acting on $2\times2$ matrices
by conjugation.

The proof has four steps. The twisted crossing is a planar
operator, and it belongs to a routing, in which wires pass through
one another with a sign (Lemmas \ref{lemm:twisted}
and~\ref{lemm:characters}). A wire led round two copies of a tensor
$F$ makes of them one tensor $F^{\circ}$ of twice the arity, whose
expansion in characters has total degree zero
(Lemma~\ref{lemm:encircling}). For tensors of total degree zero the
closures through the signed routing are the invariants of
$2\times2$ matrices under simultaneous conjugation
(Lemma~\ref{lemm:dictionary} and Corollary~\ref{coro:traceforms}).
Finally, an invariant of degree at most $16\,n^{3}$ does not vanish
at the image of $F^{\circ}$, where $n$ is the arity of $F$
(Lemma~\ref{lemm:nullform}, with Appendix~\ref{app:cubic}); it gives
a closure of at most that number of copies of $F^{\circ}$, hence a
planar network of at most twice as many copies of $F$, whose value
is not $0$.

The reader need know nothing of quantum groups to follow these
steps; but the reason why they exist is a theorem of Banica and
Bichon. They show that the
algebra of the quantum permutation group on four points is a
deformation of that of the rotation group in three dimensions by a
$2$-cocycle on a subgroup of order four
\cite[Theorems~3.1 and~5.1]{BB09}; and, the twisted group algebra of
that subgroup being $\Mtwo$, they embed it by means of the Pauli
matrices in the tensor product of two copies of $\Mtwo$ and the
algebra of the rotation group \cite[Theorem~5.2]{BB09}. The group
$\GLtwo$ acts on $\Mtwo$ by conjugation through its quotient by the
scalar matrices, which is the rotation group: it fixes the scalar
matrices and rotates the space of matrices of trace zero, of
dimension three, preserving the determinant. Our proof is an
elementary form of their theorem, written out for planar networks:
the cocycle becomes the sign at a crossing, and the Pauli matrices
are, up to scalars, the matrices $U_{g}$ introduced below.

\subsubsection{The twisted crossing}

Identify the domain with the group $\klein$, written additively. For
$g\in\klein$ let $\chi_{g}$ be the character
$x\mapsto(-1)^{g_{1}x_{1}+g_{2}x_{2}}$. The four characters form a
basis of $V$; they satisfy $\chi_{g}\chi_{h}=\chi_{g+h}$, and the
sum of the values of $\chi_{g}$ is $4$ if $g=0$ and $0$ otherwise.
Put
\[
\nu(g,h)\coloneqq(-1)^{g_{1}h_{2}+g_{2}h_{1}}
\qquad(g,h\in\klein).
\]
The sign $\nu$ is symmetric and multiplicative in each argument, and
$\nu(g,h)=-1$ exactly when $g$ and $h$ are distinct and nonzero. The
\emph{twisted crossing} is the function
\[
\twcross(x_{1},x_{2},x_{3},x_{4})\coloneqq
\tfrac14\,\nu(x_{1}+x_{3},\,x_{2}+x_{4})
\]
on quadruples of values, which is invariant under rotation of its
arguments.

\begin{lemm}[the twisted crossing]\label{lemm:twisted}
For $x_{1},x_{2},x_{3},x_{4}\in\klein$, with indices taken modulo
$4$,
\begin{align}
\twcross(x_{1},x_{2},x_{3},x_{4})
&=\frac1{16}\sum_{g,h\in\klein}\nu(g,h)\,
\chi_{g}(x_{1})\chi_{h}(x_{2})\chi_{g}(x_{3})\chi_{h}(x_{4})
\label{eq:twfourier}\\
&=\frac14-\frac12\sum_{i=1}^{4}[x_{i}=x_{i+1}]
+\sum_{i=1}^{4}[x_{i}=x_{i+1}=x_{i+2}]
+[x_{1}=x_{2}][x_{3}=x_{4}]\notag\\
&\qquad{}+[x_{2}=x_{3}][x_{4}=x_{1}]
-4\,[x_{1}=x_{2}=x_{3}=x_{4}].
\label{eq:twplanar}
\end{align}
\end{lemm}

\begin{proof}
Write $y=x_{1}+x_{3}$ and $z=x_{2}+x_{4}$. In \eqref{eq:twfourier}
the product of the four characters is $\chi_{g}(y)\chi_{h}(z)$, and
for fixed $g$ the sum over $h$ of $\nu(g,h)\chi_{h}(z)$ is the sum
of $(-1)^{h_{1}(g_{2}+z_{1})+h_{2}(g_{1}+z_{2})}$, which is $4$ if
$g=(z_{2},z_{1})$ and $0$ otherwise. For this $g$ we have
$\chi_{g}(y)=(-1)^{z_{2}y_{1}+z_{1}y_{2}}=\nu(y,z)$, and
\eqref{eq:twfourier} follows.

Both sides of \eqref{eq:twplanar} are invariant under rotation of
the arguments, and up to rotation the four values show one of the
following patterns. If all are equal, then $y=z=0$, the left side is
$\tfrac14$, and the right side is $\tfrac14-2+4+2-4$. If exactly
three are equal, say all but $x_{4}$, then $y=0$, the left side is
$\tfrac14$, and the right side is $\tfrac14-1+1$. If they are equal
in two pairs with distinct values, then either the pairs are
$\{1,2\},\{3,4\}$, in which case $y=z$ and the right side is
$\tfrac14-1+1$, or they are $\{1,3\},\{2,4\}$, in which case $y=z=0$
and the right side is $\tfrac14$; the left side is $\tfrac14$ in
both cases. If exactly two are equal and three values occur, then
either the two are neighbours, say $x_{1}=x_{2}$, in which case
$y=x_{1}+x_{3}$ and $z=x_{1}+x_{4}$ are distinct and nonzero and both
sides are $-\tfrac14$, or they are opposite, say $x_{1}=x_{3}$, in
which case $y=0$ and both sides are $\tfrac14$. Finally, if the four
values are distinct, their sum is the sum of all the elements of
$\klein$, which is $0$; so $y=z$, the left side is $\tfrac14$, and
so is the right, all its brackets vanishing.
\end{proof}

By \eqref{eq:twfourier}, the twisted crossing is the plain crossing
$\tfrac1{16}\sum\chi_{g}(x_{1})\chi_{h}(x_{2})\chi_{g}(x_{3})
\chi_{h}(x_{4})$ with the sign $\nu(g,h)$ inserted between the
characters carried by its two wires. By \eqref{eq:twplanar}, it is a
combination of functions $\delta_{\pi}$ for twelve noncrossing
partitions $\pi$. So the operator on two wires whose value is
$\twcross(x_{1},x_{2},x_{3},x_{4})$, where $x_{1},\dotsc,x_{4}$ are
the states of the four ends in the order of the boundary, is planar.
For the remainder of this subsection the domain has four values.

The sign $\nu$ is the symmetrisation of a simpler one. Put
\[
\varepsilon(g,h)\coloneqq(-1)^{g_{2}h_{1}}\qquad(g,h\in\klein),
\]
which is multiplicative in each argument and satisfies
$\varepsilon(g,h)\,\varepsilon(h,g)=\nu(g,h)$. For a tuple
$g=(g_{1},\dotsc,g_{n})$ of elements of $\klein$ write
$\lvert g\rvert\coloneqq g_{1}+\dotsb+g_{n}$, and put
$\varepsilon(g)\coloneqq\prod_{i<j}\varepsilon(g_{i},g_{j})$. The
pairs of entries of a concatenated tuple $(g,g')$, taken in order,
are the pairs within $g$, the pairs within $g'$, and the pairs of an
entry of $g$ and an entry of $g'$; as $\varepsilon$ is
multiplicative in each argument,
\begin{equation}\label{eq:epsconcat}
\varepsilon(g,g')=\varepsilon(g)\,\varepsilon(g')\,
\varepsilon(\lvert g\rvert,\lvert g'\rvert).
\end{equation}
For $g\in(\klein)^{n}$ let
$\chi_{g}\coloneqq\chi_{g_{1}}\otimes\dotsb\otimes\chi_{g_{n}}$.
These functions are a basis of the functions of $n$ values, and the
sum of $\chi_{g}(y)\,\chi_{g'}(y)$ over $y$ is $4^{n}$ if $g=g'$ and
$0$ otherwise. For a permutation $\sigma$ of $\{1,\dotsc,n\}$ let
$\sigma g$ be the tuple with $(\sigma g)_{\sigma(i)}=g_{i}$, so that
$\route{\sigma}\chi_{g}=\chi_{\sigma g}$. The functions
$\varepsilon(g)\,\chi_{g}$, the \emph{signed characters}, are a
basis as well, and the \emph{signed routing} permutes them: its
operator $\sroute{\sigma}$ sends the signed character of $g$ to that
of $\sigma g$, that is,
\[
\sroute{\sigma}\chi_{g}\coloneqq
\varepsilon(g)\,\varepsilon(\sigma g)\,\chi_{\sigma g}
\qquad\bigl(g\in(\klein)^{n}\bigr).
\]

\begin{lemm}[the signed routing]\label{lemm:characters}
The operators $\sroute{\sigma}$ form a routing, and for the
transposition of $\{1,2\}$
\[
\sroute{(1\,2)}(x_{1},x_{2};y_{1},y_{2})
=\twcross(y_{1},x_{1},x_{2},y_{2}).
\]
Consequently every operator of the signed routing is planar.
\end{lemm}

\begin{proof}
The operators $\sroute{\sigma}$ permute the signed characters as
the permutations $\sigma$ permute the tuples. So the operator of an
identity permutation is the identity, and
$\sroute{\sigma'}\sroute{\sigma}=\sroute{\sigma'\sigma}$ for two
permutations of one set. For permutations $\sigma$ of $\{1,\dotsc,n\}$ and $\sigma'$ of
$\{1,\dotsc,n'\}$, and tuples $g$ and $g'$ of the two lengths, we
have $(\sigma\oplus\sigma')(g,g')=(\sigma g,\sigma'g')$, and the
total degrees of $\sigma g$ and $\sigma'g'$ are those of $g$ and
$g'$. So by \eqref{eq:epsconcat}
\[
\varepsilon(g,g')\,\varepsilon(\sigma g,\sigma'g')
=\varepsilon(g)\,\varepsilon(\sigma g)\cdot
\varepsilon(g')\,\varepsilon(\sigma'g'),
\]
the two factors $\varepsilon(\lvert g\rvert,\lvert g'\rvert)$
cancelling, and therefore
$\sroute{\sigma\oplus\sigma'}(\chi_{g}\otimes\chi_{g'})
=\sroute{\sigma}\chi_{g}\otimes\sroute{\sigma'}\chi_{g'}$. Thus the
operators form a routing. For the transposition,
\[
\sroute{(1\,2)}(\chi_{g}\otimes\chi_{h})
=\varepsilon(g,h)\,\varepsilon(h,g)\,\chi_{h}\otimes\chi_{g}
=\nu(g,h)\,\chi_{h}\otimes\chi_{g}
\qquad(g,h\in\klein).
\]
On the other hand, by \eqref{eq:twfourier} the operator
$\twcross(y_{1},x_{1},x_{2},y_{2})$ is
\[
\frac1{16}\sum_{g,h\in\klein}\nu(g,h)\,
\chi_{h}(x_{1})\chi_{g}(x_{2})\,\chi_{g}(y_{1})\chi_{h}(y_{2}),
\]
which sends $\chi_{g}\otimes\chi_{h}$ to the same function. Here
$y_{1}$, $x_{1}$, $x_{2}$, $y_{2}$ are the states of the four ends
in the order of the boundary; so this operator is planar, as we have
seen, and the last assertion is Lemma~\ref{lemm:uncrossing}(2).
\end{proof}

A wire led round two copies of a tensor projects their product onto
total degree zero. For a tensor $F$ of arity $n$ write
\[
F=\sum_{g\in(\klein)^{n}}\widehat{F}(g)\,\chi_{g},
\]
call $\lvert g\rvert$ the \emph{total degree} of the term of $g$,
and say that $F$ has \emph{total degree zero} if $\widehat{F}(g)=0$
whenever $\lvert g\rvert\neq0$. Let $F^{\circ}$ be the tensor of
arity $2n$ with
\[
\widehat{F^{\circ}}(g,g')\coloneqq\widehat{F}(g)\,\widehat{F}(g')\,
[\lvert g\rvert=\lvert g'\rvert]
\qquad\bigl(g,g'\in(\klein)^{n}\bigr),
\]
the part of total degree zero of $F\otimes F$. It is not zero if $F$
is not, as $\widehat{F^{\circ}}(g,g)=\widehat{F}(g)^{2}$.

\begin{lemm}[encircling]\label{lemm:encircling}
Let $F$ be a tensor of arity $n$. Then $4F^{\circ}$ is a linear
combination of the values of planar gadgets over $(\{F\}\mid\EQ)$
with $2n$ legs and exactly two constraint vertices, with
coefficients that do not depend on the entries of $F$.
\end{lemm}

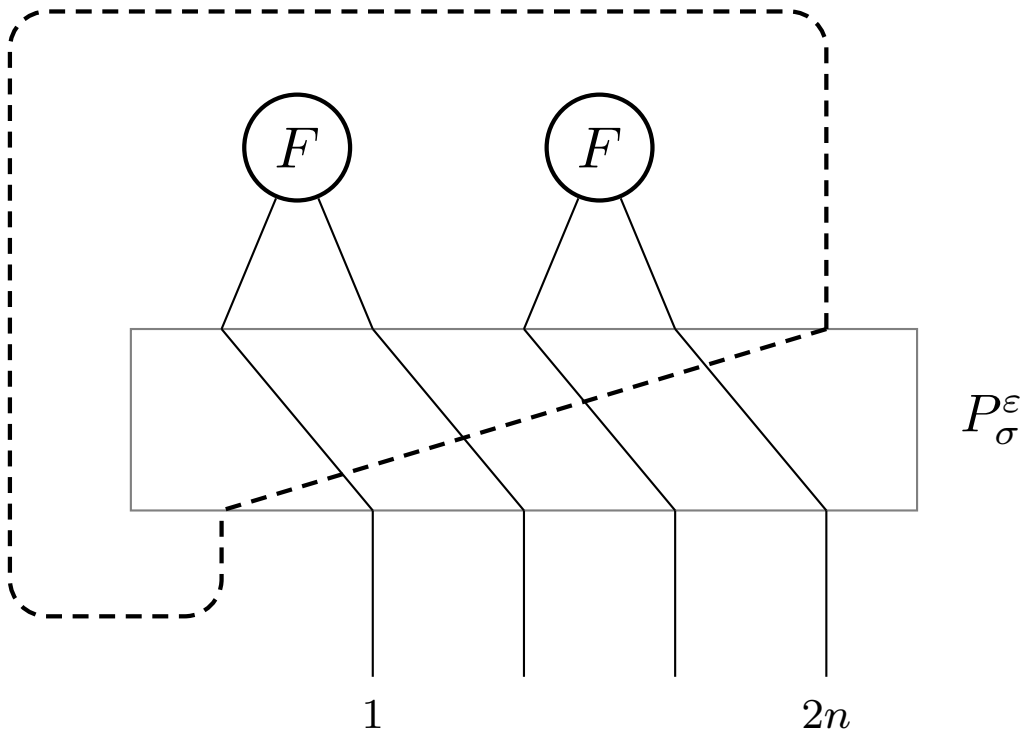
\begin{figure}[htbp]
\centering
\begin{tikzpicture}[
  tilenode/.style={circle,draw,thick,minimum size=7mm,inner sep=0pt},
  lab/.style={font=\small},
  leglab/.style={font=\scriptsize},
  box/.style={gray,thin}]
  \draw[box] (0.4,0) rectangle (5.6,1.2);
  \node[lab,anchor=west] at (5.75,0.6) {$\sroute{\sigma}$};
  \foreach \i/\j in {1/2,2/3,3/4,4/5}{
    \draw (\i,1.2) -- (\j,0);}
  \draw[thick,densely dashed] (5,1.2) -- (1,0);
  \node[tilenode] (a) at (1.5,2.4) {$F$};
  \node[tilenode] (b) at (3.5,2.4) {$F$};
  \draw (a) -- (1,1.2);
  \draw (a) -- (2,1.2);
  \draw (b) -- (3,1.2);
  \draw (b) -- (4,1.2);
  \draw[thick,densely dashed,rounded corners=7pt]
    (5,1.2) -- (5,3.3) -- (-0.4,3.3) -- (-0.4,-0.7) -- (1,-0.7) -- (1,0);
  \foreach \i in {2,3,4,5}{
    \draw (\i,0) -- (\i,-1.1);}
  \node[leglab] at (2,-1.35) {$1$};
  \node[leglab] at (5,-1.35) {$2n$};
\end{tikzpicture}
\caption{A wire led round two copies of $F$ through the signed
routing, which makes of them the tensor $4F^{\circ}$.}
\label{fig:ring}
\end{figure}

\begin{proof}
Let $\sigma$ be the permutation of $\{1,\dotsc,2n+1\}$ that maps $i$
to $i+1$ for $i\le2n$, and $2n+1$ to $1$; it leads the last wire
across all the others (Figure~\ref{fig:ring}). The operator
$\sroute{\sigma}$ is planar, by Lemma~\ref{lemm:characters}. By
Lemma~\ref{lemm:uncrossing}(4), applied to this operator and to the
gadget $F^{\otimes2}$, it suffices to show that
\begin{equation}\label{eq:ringed}
\sum_{y}\sum_{z}\sroute{\sigma}(z,x;\,y,z)\,(F\otimes F)(y)
=4\,F^{\circ}(x)
\end{equation}
for all $x\in\dom{4}^{2n}$. For $a\in(\klein)^{2n}$ and
$h\in\klein$ we have $\sigma(a,h)=(h,a)$, and by
\eqref{eq:epsconcat}
\[
\varepsilon(a,h)\,\varepsilon(h,a)
=\varepsilon(a)^{2}\,\varepsilon(\lvert a\rvert,h)\,
\varepsilon(h,\lvert a\rvert)=\nu(h,\lvert a\rvert);
\]
so $\sroute{\sigma}(\chi_{a}\otimes\chi_{h})
=\nu(h,\lvert a\rvert)\,\chi_{h}\otimes\chi_{a}$. On the last upper
wire the indicator of the state $z$ is the function
$\tfrac14\sum_{h}\chi_{h}(z)\,\chi_{h}$. Expanding $F\otimes F$ in
the characters $\chi_{a}$, with coefficients that we write
$\widehat{F\otimes F}(a)$, we therefore find for the left side of
\eqref{eq:ringed}
\[
\sum_{a}\widehat{F\otimes F}(a)\,\chi_{a}(x)\cdot
\frac14\sum_{h}\nu(h,\lvert a\rvert)\sum_{z}\chi_{h}(z)^{2}
=\sum_{a}\widehat{F\otimes F}(a)\,\chi_{a}(x)
\sum_{h}\nu(h,\lvert a\rvert).
\]
The sum of $\nu(h,\lvert a\rvert)$ over $h$ is $4$ if
$\lvert a\rvert=0$, and $0$ otherwise. For $a=(g,g')$ the
coefficient is $\widehat{F}(g)\,\widehat{F}(g')$, and
$\lvert a\rvert=0$ means that $\lvert g\rvert=\lvert g'\rvert$. This
gives \eqref{eq:ringed}.
\end{proof}

\subsubsection{Matrices}

On tensors of total degree zero the closures through the signed
routing turn out to be invariants of matrices. Let $\Mtwo$ be the
algebra of $2\times2$ matrices, with trace $\operatorname{tr}$, and
let
\[
U_{00}\coloneqq\begin{pmatrix}1&0\\0&1\end{pmatrix},\quad
U_{10}\coloneqq\begin{pmatrix}0&1\\1&0\end{pmatrix},\quad
U_{01}\coloneqq\begin{pmatrix}1&0\\0&-1\end{pmatrix},\quad
U_{11}\coloneqq U_{10}U_{01},
\]
a basis of $\Mtwo$ indexed by $\klein$. Since $U_{10}$ and $U_{01}$
are involutions that anticommute, we have
$U_{g}U_{h}=\varepsilon(g,h)\,U_{g+h}$ with the sign $\varepsilon$
introduced above, so that $U_{g}U_{h}=\nu(g,h)\,U_{h}U_{g}$; and
$\operatorname{tr}U_{g}$ is $2$ if $g=0$ and $0$ otherwise. For a
tuple $g=(g_{1},\dotsc,g_{n})$ of elements of $\klein$,
\begin{equation}\label{eq:pauliproduct}
U_{g_{1}}U_{g_{2}}\dotsm U_{g_{n}}
=\varepsilon(g)\,U_{\lvert g\rvert}.
\end{equation}

\begin{lemm}[signs]\label{lemm:signs}
The sign $\varepsilon$ and the matrices $U_{g}$ have the following
properties.
\begin{enumerate}
\item If each of the tuples $g^{(1)},\dotsc,g^{(k)}$ of elements of
  $\klein$ has total degree zero, then the concatenated tuple
  satisfies $\varepsilon\bigl(g^{(1)},\dotsc,g^{(k)}\bigr)
  =\prod_{j}\varepsilon\bigl(g^{(j)}\bigr)$.
\item For a tuple $g=(g_{1},\dotsc,g_{n})$ of elements of $\klein$,
  the trace of $U_{g_{1}}\dotsm U_{g_{n}}$ is $2\,\varepsilon(g)$
  if $\lvert g\rvert=0$, and $0$ otherwise.
\end{enumerate}
\end{lemm}

\begin{proof}
The first assertion follows from \eqref{eq:epsconcat} by induction
on $k$, because $\varepsilon(0,h)=\varepsilon(h,0)=1$ for every $h$;
the second from \eqref{eq:pauliproduct}.
\end{proof}

For a tensor $F$ of arity $n$ and total degree zero, put
\[
F^{\flat}\coloneqq\sum_{g}\widehat{F}(g)\,\varepsilon(g)\,
U_{g_{1}}\otimes\dotsb\otimes U_{g_{n}}
\in\Mtwo^{\otimes n}.
\]
It is fixed when all its tensor factors are conjugated by $U_{10}$,
and likewise by $U_{01}$: conjugation by $U_{h}$ multiplies $U_{g}$
by $\nu(h,g)$, hence the term of $g$ by
$\nu(h,\lvert g\rvert)=1$. Let $k\ge1$, let $\sigma$ be a
permutation of $\{1,\dotsc,kn\}$ and $\pi$ a partition of this set
into intervals. The \emph{trace form}
$\operatorname{tr}_{\sigma,\pi}$ is the function of $k$ elements of
$\Mtwo^{\otimes n}$, linear in each, defined as follows on tensor
products of $n$ matrices. Number the $kn$ matrices of the $k$
products from $1$ to $kn$, those of the first product in their
order, then those of the second, and so on; move the matrix with
the number $i$ to the place $\sigma(i)$, for every $i$; and take the
product, over the intervals of $\pi$, of twice the trace of the
product of the matrices at the places of the interval, in
increasing order. Thus each matrix travels along its wire from an
upper point to a lower one, and each variable takes twice the trace
of the product of the matrices that reach it. The trace form is
invariant under simultaneous conjugation of all the matrices by an
element of $\GLtwo$.

\begin{lemm}[values as trace forms]\label{lemm:dictionary}
Let $F$ be a tensor of arity $n$ and total degree zero, let
$k\ge1$, and let $\sigma$ be a permutation of $\{1,\dotsc,kn\}$ and
$\pi$ a partition of this set into intervals. Then
\[
\closure{\pi}{\sroute{\sigma}}{F^{\otimes k}}
=\operatorname{tr}_{\sigma,\pi}(F^{\flat},\dotsc,F^{\flat}).
\]
\end{lemm}

\begin{proof}
The tensor $F^{\otimes k}$ is the sum of the functions
$\prod_{j}\widehat{F}(g^{(j)})\,\chi_{g}$ over the tuples
$g=(g^{(1)},\dotsc,g^{(k)})$ with $g^{(j)}\in(\klein)^{n}$, and only
those in which every $g^{(j)}$ has total degree zero contribute. The
operator $\sroute{\sigma}$ sends $\chi_{g}$ to
$\varepsilon(g)\,\varepsilon(\sigma g)\,\chi_{\sigma g}$. The sum of
$\delta_{\pi}(x)\,\chi_{\sigma g}(x)$ over $x$ is the product, over
the intervals of $\pi$, of the sum over one value of the product of
the characters $\chi_{(\sigma g)_{i}}$ with $i$ in the interval,
which is $4$ if the part of $\sigma g$ on the interval has total
degree zero, and $0$ otherwise. So the left side is the sum, over
the tuples $g$ for which all the tuples $g^{(j)}$ and all the parts
of $\sigma g$ on the intervals have total degree zero, of
\[
\varepsilon(g)\,\varepsilon(\sigma g)\,
\prod_{j}\widehat{F}(g^{(j)}),
\]
multiplied by $4$ for each interval. For these tuples
$\varepsilon(g)$ is the product of the signs
$\varepsilon(g^{(j)})$, and $\varepsilon(\sigma g)$ the product of
the signs of the parts of $\sigma g$ on the intervals, by
Lemma~\ref{lemm:signs}(1). On the right side, expanding each copy of
$F^{\flat}$ gives the sum, over all $g$, of the product of the
numbers $\widehat{F}(g^{(j)})\,\varepsilon(g^{(j)})$ and of the
numbers $2\operatorname{tr}\bigl(\prod_{i}U_{(\sigma g)_{i}}\bigr)$,
one for each interval, since the matrix at the place $i$ is then
$U_{(\sigma g)_{i}}$. By Lemma~\ref{lemm:signs}(2) the latter
number is $4$ times the sign of the part of $\sigma g$ on the
interval if that part has total degree zero, and $0$ otherwise. So
the two sides agree term by term.
\end{proof}

Conversely, the trace forms account for all invariants. We use the
first fundamental theorem for the invariants of matrices, in the
form given by Procesi.

\begin{theo}[Procesi {\cite[Theorem~1.3]{Pro76}}]\label{theo:fft}
Every polynomial function of finitely many $2\times2$ matrices that
is invariant under their simultaneous conjugation by $\GLtwo$ is a
polynomial in the traces of products of these matrices.
\end{theo}

\begin{coro}[invariants are trace forms]\label{coro:traceforms}
Let $Q$ be a homogeneous polynomial function of degree $k\ge1$ on
$\Mtwo^{\otimes n}$, invariant under simultaneous conjugation of the
tensor factors by $\GLtwo$. Then $Q$ is a linear combination of the
functions $Y\mapsto\operatorname{tr}_{\sigma,\pi}(Y,\dotsc,Y)$,
where $\sigma$ ranges over the permutations of $\{1,\dotsc,kn\}$ and
$\pi$ over the partitions of this set into intervals.
\end{coro}

\begin{proof}
There is a unique symmetric function of $k$ elements of
$\Mtwo^{\otimes n}$, linear in each, whose value at
$(Y,\dotsc,Y)$ is $Q(Y)$, and by its uniqueness it is invariant. Its
value at $k$ tensor products of $n$ matrices each is an invariant
function of the $kn$ matrices, linear in each. By
Theorem~\ref{theo:fft} it is a polynomial in traces of products, and
its part that is linear in each of the $kn$ matrices is a linear
combination of products of traces of products in which every matrix
occurs exactly once. Such a product is, up to a power of $2$, a
trace form: let the intervals of $\pi$ have the lengths of its
traces, one after another, and let $\sigma$ map the indices of the
matrices in each trace, in the order of the product, to the numbers
of the corresponding interval, in increasing order.
\end{proof}

\subsubsection{A nonvanishing invariant}\label{subsubsec:nullform}

It remains to find an invariant of small degree that does not
vanish.

\begin{lemm}[a nonvanishing invariant]\label{lemm:nullform}
Let $n\ge1$, and let $Y$ be a nonzero element of $\Mtwo^{\otimes n}$
that is fixed when all its tensor factors are conjugated by
$U_{10}$, and likewise by $U_{01}$. Then there is a homogeneous
polynomial function on $\Mtwo^{\otimes n}$, of some degree between
$1$ and $2\,n^{3}$, which is invariant under simultaneous
conjugation of the tensor factors by $\GLtwo$ and does not vanish at
$Y$.
\end{lemm}

\begin{proof}
The group $\mathrm{SL}_{2}$ acts on $\Mtwo^{\otimes n}$ by
simultaneous conjugation, and the invariants of $\GLtwo$ are those
of $\mathrm{SL}_{2}$. A \emph{binary form} of degree $k$ is a
homogeneous polynomial of degree $k$ in two indeterminates
$\mathsf{x}$ and $\mathsf{y}$, and $\mathrm{SL}_{2}$ acts on binary
forms by linear substitution: a matrix carries a form $\Theta$ to
the form whose value at a column vector is the value of $\Theta$ at
the image of that vector under the inverse of the matrix. The proof
is in five steps, of which the last uses the appendix.

\emph{A binary form.} We construct a number $j$ with
$0\le j\le n$ and a linear map $\varpi$ from $\Mtwo^{\otimes n}$ to
the binary forms of degree $2j$, commuting with the actions of
$\mathrm{SL}_{2}$, such that $\Theta\coloneqq\varpi(Y)$ is not zero.
Let $W$ be the space of column vectors with two entries, and for
$x,y\in W$ let $\det(x,y)$ be the determinant of the matrix with
columns $x$ and $y$; it is unchanged when an element of
$\mathrm{SL}_{2}$ is applied to both vectors. The linear map from
$W\otimes W$ to $\Mtwo$ that sends $x\otimes y$ to the matrix
$z\mapsto\det(y,z)\,x$ is bijective, and it carries the action of
$\mathrm{SL}_{2}$ on both factors to conjugation. So we may regard
$Y$ as a nonzero element of $W^{\otimes2n}$, with $\mathrm{SL}_{2}$
acting on every factor. The \emph{contraction} of two consecutive
factors of a tensor in $W^{\otimes k}$ applies $\det$ to them and
leaves a tensor in $W^{\otimes(k-2)}$; it commutes with the action
of $\mathrm{SL}_{2}$. The difference between a tensor and the tensor
obtained from it by exchanging two consecutive factors is
antisymmetric in these factors; and as the antisymmetric tensors in
$W\otimes W$ are the multiples of a single one, on which $\det$ does
not vanish, this difference is zero as soon as the contraction of
the two factors is. Hence a tensor all of whose contractions vanish
is symmetric. Starting from $Y$, pass to a contraction that is not
zero, for as long as there is one. This ends at a nonzero symmetric
tensor in $W^{\otimes2j}$, for some $j$ with $0\le j\le n$. Finally,
the linear map from $W^{\otimes2j}$ to the binary forms of degree
$2j$ that sends $x_{1}\otimes\dotsb\otimes x_{2j}$ to the product of
the linear forms $\det\bigl(x_{i},(\mathsf{x},\mathsf{y})\bigr)$
commutes with the action of $\mathrm{SL}_{2}$, and it is injective
on symmetric tensors: the sum of the tensor products of $i$ factors
$(1,0)$ and $2j-i$ factors $(0,1)$, in all orders, goes to a nonzero
multiple of $\mathsf{y}^{i}\mathsf{x}^{2j-i}$, and these sums are a
basis of the symmetric tensors. We take for $\varpi$ the composite
of the contractions and of this map.

If $j=0$, then $\varpi$ itself is the required function. Let
$j\ge1$. It suffices to find a homogeneous invariant polynomial
function on the binary forms of degree $2j$, of positive degree at
most $2\,j^{3}$, that does not vanish at $\Theta$, and to compose
it with $\varpi$.

\emph{The roots.} Write $\Theta$ as a product
$\theta_{1}\dotsm\theta_{2j}$ of linear forms, and call the point of the projective line at which a linear
form vanishes its \emph{root}. The matrices $\sqrt{-1}\,U_{10}$ and
$\sqrt{-1}\,U_{01}$ lie in $\mathrm{SL}_{2}$ and fix $Y$, hence
$\Theta$. The roots of $\theta_{1},\dotsc,\theta_{2j}$, counted with
multiplicity, are therefore permuted by the group of four transformations
of the projective line induced by the matrices $U_{g}$. Its three
nontrivial elements are involutions with two fixed points each, the
lines spanned by their eigenvectors $(1,\pm1)$; $(1,0)$ and $(0,1)$;
$(1,\pm\sqrt{-1})$. As these six points are distinct, no point is
fixed by the whole group, every orbit has two or four points, and a
point that is the root of more than $j$ of the forms would account,
with its orbit, for more than $2j$ of them. So no point is the root
of more than $j$ of the forms.

\emph{An explicit invariant.} We first construct an invariant of
positive degree that does not vanish at $\Theta$, without regard to
its degree, and we begin with the claim that the indices
$1,\dotsc,2j$ can be divided into pairs
in such a way that the two forms of each pair have different roots.
Take a largest family of disjoint pairs of indices with different
roots. If some index is in none of its pairs, then at least two are, as
$2j$ is even; any two such indices have the same root, because the
family is largest, so all of them have one root; and every pair of the
family contains an index with that root, since otherwise its two
indices could be paired with two of the unpaired ones, and the
family enlarged. That root is then the root of more than $j$ of the
forms, which is impossible.

For two linear forms $\theta$ and $\theta'$ let
$\det(\theta,\theta')$ be the determinant of their coefficients; it
is unchanged when $\mathrm{SL}_{2}$ acts on both, and it vanishes
exactly when they have the same root. For a division of the
indices into pairs, consider the product of the numbers
$\det(\theta_{i},\theta_{i'})^{2}$ over its pairs $\{i,i'\}$, and for
$k\ge1$ let $I_{k}$ be the sum of the $k$th powers of these products
over all the divisions. By the claim, not all the
products vanish, so by Newton's identities $I_{k}\neq0$ for some
$k$, which is at most the number of divisions. As a function of the
linear forms, $I_{k}$ is a
polynomial in their coefficients which is symmetric in the forms,
homogeneous of degree $2k$ in the coefficients of each, and
unchanged when $\mathrm{SL}_{2}$ acts on all of them. It remains to
show that such a function is a homogeneous polynomial of degree $2k$
in the coefficients of the product $\theta_{1}\dotsm\theta_{2j}$; it
is then an invariant polynomial function on binary forms of degree
$2j$, since every form is a product of linear forms, and its value
at $\Theta$ is $I_{k}\neq0$.

\emph{From the roots to the coefficients.} What remains to be shown
is the classical expression of the symmetric functions of the roots
by the coefficients, in the homogeneous form that binary forms
require \cite[Proposition~4.1]{KR84}; we give the argument. Where the coefficient of $\mathsf{x}$ in
each form is not zero, write
$\theta_{i}=\gamma_{i}(\mathsf{x}+\mathsf{z}_{i}\mathsf{y})$; then
the function in question is $\prod_{i}\gamma_{i}^{2k}$ times a
symmetric polynomial in $\mathsf{z}_{1},\dotsc,\mathsf{z}_{2j}$ of
degree at most $2k$ in each variable, and such a polynomial is a
polynomial of degree at most $2k$ in the elementary symmetric
polynomials of the $\mathsf{z}_{i}$: in the usual proof of the
fundamental theorem on symmetric polynomials, a leading monomial is
removed by a product of as many elementary symmetric polynomials as
the exponent of its first variable. On the other hand the
coefficients of the product of the forms are $\prod_{i}\gamma_{i}$
and its multiples by the elementary symmetric polynomials.
Hence, where no $\gamma_{i}$ vanishes, the function agrees with a
homogeneous polynomial of degree $2k$ in these coefficients. Both
are polynomials in the coefficients of the forms $\theta_{i}$, so
they agree everywhere.

\emph{The cubic bound.} It remains to bring the degree down to
$2\,j^{3}$. Suppose
first that $\Theta$ has only two distinct roots. Then each of them
is the root of exactly $j$ of the forms $\theta_{i}$, the divisions
of the indices into pairs with different roots are the $j!$
divisions that pair the forms of the one root with those of the
other, and the products that belong to these divisions are equal,
the determinant being linear in each of its two forms. So
$I_{1}\neq0$, and the invariant just constructed may be taken of
degree $2$, which is at most $2\,j^{3}$. Otherwise $\Theta$ has at
least three distinct roots, and some homogeneous invariant of
positive degree does not vanish at it, as we have just seen.
Moreover $\Theta$ is not altered when the column vector
$(\mathsf{x},\mathsf{y})$ is replaced by its image under
$\sqrt{-1}\,U_{10}$ or under $\sqrt{-1}\,U_{01}$: these two matrices
fix $\Theta$, their inverses are their negatives, and the degree of
$\Theta$ is even. So the second assertion of
Lemma~\ref{lemm:cubic} of Appendix~\ref{app:cubic} applies, and
gives an invariant of positive degree at most $2\,j^{3}$.
\end{proof}

The proof has two parts of different kinds. The first writes down
an invariant that does not vanish, and uses nothing beyond Newton's
identities; in it the division into pairs takes the place of the
criterion of Hilbert and Mumford, by which a nonzero binary form of
degree $2j$ has a nonvanishing invariant of positive degree exactly
when none of its roots has multiplicity greater than $j$
\cite[Example~2.5.4]{DK15}. The degree of that invariant may be as
large as twice the number of divisions of $2j$ indices into pairs.
The second part lowers the degree of an invariant that is already
known. For forms of even degree the cube of the degree is a bound of
Derksen and Kemper \cite[\S4.7.1]{DK15}, after one of Derksen
\cite[Example~2.1]{Der01} with twice the cube; the symmetry of $\Theta$ divides
it by four, and Appendix~\ref{app:cubic} gives the proof.

\begin{theo}[no vanishing tensor on four values]\label{theo:four}
Let $F$ be a nonzero tensor of arity $n\ge1$ on $\dom{4}$. Then
there is a closed planar network over $(\{F\}\mid\EQ)$ with at least
one and at most $32\,n^{3}$ constraint vertices whose value is not
$0$. For $n=1$ there is one with at most $4$ constraint vertices,
and for $n=2$ one with at most $16$.
\end{theo}

\begin{proof}
Let first $n\le2$. For $k\ge1$ take $k$ constraint vertices
carrying $F$ and $n$ variables, and for each $i\le n$ join the $i$th
leg of every constraint vertex to the $i$th variable. This network
is planar: for $n=2$ the constraint vertices can be placed in a row
between the two variables, a vertex with two legs imposing no order
on them. Its value is the sum of the $k$th powers of the $4^{n}$
entries of $F$. These are not all $0$, so by Newton's identities one
of the sums with $k\le4^{n}$ is not $0$.

Now let $n$ be arbitrary. The tensor $F^{\circ}$ has arity $2n$ and
total degree zero, and is not zero. Hence $(F^{\circ})^{\flat}$ is a
nonzero element of $\Mtwo^{\otimes2n}$, because the tensors
$U_{g_{1}}\otimes\dotsb\otimes U_{g_{2n}}$ are linearly independent,
and it is fixed under conjugation of its factors by $U_{10}$ and by
$U_{01}$. By Lemma~\ref{lemm:nullform} there is a homogeneous
invariant polynomial function, of some degree $k$ with
$1\le k\le2\,(2n)^{3}=16\,n^{3}$, that does not vanish at
$(F^{\circ})^{\flat}$. By Corollary~\ref{coro:traceforms} there are
a permutation $\sigma$ of $\{1,\dotsc,2kn\}$ and a partition $\pi$
of this set into intervals such that the trace form
$\operatorname{tr}_{\sigma,\pi}$ does not vanish at
$\bigl((F^{\circ})^{\flat},\dotsc,(F^{\circ})^{\flat}\bigr)$, and by
Lemma~\ref{lemm:dictionary} its value there is the closure
$\closure{\pi}{\sroute{\sigma}}{(F^{\circ})^{\otimes k}}$. By
Lemma~\ref{lemm:encircling} the tensor $(F^{\circ})^{\otimes k}$ is
a linear combination of the values of planar gadgets over
$(\{F\}\mid\EQ)$ with $2kn$ legs and $2k$ constraint vertices, each
of which consists of $k$ gadgets of that lemma side by side. The
closure depends linearly on the value of the gadget that is closed;
so the closure of one of these gadgets through $\sroute{\sigma}$ on
$\pi$ is not $0$. The operator $\sroute{\sigma}$ is planar
(Lemma~\ref{lemm:characters}), and by Lemma~\ref{lemm:uncrossing}(3)
this closure is a linear combination of values of closed planar
networks over $(\{F\}\mid\EQ)$ with $2k$ constraint vertices. One of
these values is not $0$, and $2k\le32\,n^{3}$.
\end{proof}

For $n=1$ the bound $4$ cannot be improved: for the unary tensor
$(1,i,-1,-i)$ a variable of degree $j$ contributes
$1+i^{j}+(-1)^{j}+(-i)^{j}$, which is $0$ unless $4$ divides $j$.
The bound $32\,n^{3}$ grows with the arity, whereas on three values
three copies always suffice; whether the growth is necessary is
Question~\ref{q:bound} of Section~\ref{subsec:questions}. The first
paragraph of the proof uses nothing of the domain: on $q$ values a
nonzero tensor of arity $n\le2$ has a closed planar network of at
most $q^{n}$ of its copies with nonzero value. So a nonzero tensor
that vanishes in planar \#CSP, on a domain of any size, has arity at
least three.

Theorem~D is Theorems \ref{theo:three} and~\ref{theo:four} together
with the case $m=6$ of Observation~\ref{obse:platonic}: the tensor
$F_{6}$ is a nonzero tensor on five values with entries in
$\{0,\pm1,\pm\omega,\pm\omega^{2}\}$. In particular, on at most four
values no signature set contains a nonzero tensor that vanishes, and
no construction resting on such a tensor, with any payload and
any background, can establish undecidability there.

\subsection{Letterings below the thresholds}\label{subsec:limits}

Theorem~D concerns all tensors. The rest of this section concerns
letterings. Below the thresholds the degrees of a lettering that
grades the structural side generate a virtually abelian group, by
Theorem~C, and we determine what a lettering can do with such a
group: which tiles
vanish, why they never make a family, and
how the entries of a tile bear on the degrees of its letters. The
discussion of entries
leaves one case open on five values, to which
Section~\ref{subsec:integer} returns.

\subsubsection{Charges}\label{subsubsec:charges}

On a virtually abelian group a homogeneous quasimorphism is a
homomorphism; a quasimorphism of the kind that
Lemma~\ref{lemm:switchrel} admits, defined on a subgroup of finite
index, is the restriction of one. We prove this by means of the
transfer, which will serve again in the next subsection.

Let $\lettergp_{0}$ be a group with an abelian normal subgroup
$\lettergp'$ of finite index $n$, and fix representatives
$h_{1},\dotsc,h_{n}$ of its cosets. For $g\in\lettergp_{0}$ and each
index $i$ there is a unique index $i'$ with
$h_{i}\,g\in\lettergp'h_{i'}$; the map $i\mapsto i'$ is a
permutation, and we put
\[
\operatorname{ver}(g)\coloneqq
\prod_{i=1}^{n}h_{i}\,g\,\inv{h_{i'}},
\]
a product of elements of $\lettergp'$, in which the order of the
factors is immaterial. This is the \emph{transfer} of
$\lettergp_{0}$ to $\lettergp'$. Parts (1) and~(2) of the following
lemma are classical \cite[Chapter~10]{Rob96}. The average over
cosets in the proof of part~(3) is that by which Ishida extends a
quasimorphism from a subgroup of finite index
\cite[Lemma~3.1]{Ish14}; for the extension of invariant
quasimorphisms from normal subgroups of finite index in general see
\cite[\S3]{KKMMM24}.

\begin{lemm}[the transfer]\label{lemm:transfer}
Let $\operatorname{ver}$ be the transfer of $\lettergp_{0}$ to
$\lettergp'$.
\begin{enumerate}
\item The map $\operatorname{ver}\colon\lettergp_{0}\to\lettergp'$
  is a homomorphism.
\item For $g\in\lettergp_{0}$, the element $\operatorname{ver}(g)$
  is the product, over the cycles of the permutation $i\mapsto i'$,
  of the elements $h_{i_{1}}\,g^{j}\,\inv{h_{i_{1}}}$ of
  $\lettergp'$, where $i_{1}$ is an index of the cycle and $j$ is
  its length.
\item Let $\lettergp_{1}$ be a normal subgroup of finite index in
  $\lettergp_{0}$. Every homogeneous quasimorphism on
  $\lettergp_{1}$ that is invariant under conjugation by every
  element of $\lettergp_{0}$ is the restriction of a homomorphism
  from $\lettergp_{0}$ to $\mathbb{R}$. In particular every
  homogeneous quasimorphism on $\lettergp_{0}$ is a homomorphism to
  $\mathbb{R}$.
\end{enumerate}
\end{lemm}

\begin{proof}
(1) If $h_{i}\,g\in\lettergp'h_{i'}$ and
$h_{i'}\,g'\in\lettergp'h_{i''}$, then
$h_{i}\,gg'\,\inv{h_{i''}}
=(h_{i}\,g\,\inv{h_{i'}})(h_{i'}\,g'\,\inv{h_{i''}})$, and the
product over $i$ of the right side is
$\operatorname{ver}(g)\operatorname{ver}(g')$.

(2) Let $i_{1},i_{2},\dotsc,i_{j}$ be a cycle of the permutation.
The factors of $\operatorname{ver}(g)$ with these indices have the
product
\[
\bigl(h_{i_{1}}\,g\,\inv{h_{i_{2}}}\bigr)
\bigl(h_{i_{2}}\,g\,\inv{h_{i_{3}}}\bigr)\dotsm
\bigl(h_{i_{j}}\,g\,\inv{h_{i_{1}}}\bigr)
=h_{i_{1}}\,g^{j}\,\inv{h_{i_{1}}}.
\]

(3) Let $\qm$ be such a quasimorphism on $\lettergp_{1}$, with
defect $D$. The group $\lettergp'\cap\lettergp_{1}$ is again an
abelian normal subgroup of finite index in $\lettergp_{0}$, and the
assertion does not involve $\lettergp'$; so we may assume that
$\lettergp'\subseteq\lettergp_{1}$. If two elements $g$ and $h$ of
$\lettergp_{1}$ commute, then
$\qm\bigl((gh)^{k}\bigr)=\qm(g^{k}h^{k})$ differs from
$k\,\qm(g)+k\,\qm(h)$ by at most $D$ for every $k\ge1$, and
therefore $\qm(gh)=\qm(g)+\qm(h)$. So $\qm$ is a homomorphism on the
abelian group $\lettergp'$. Let $g\in\lettergp_{1}$. By (2) and the
invariance of $\qm$, the number $\qm(\operatorname{ver}(g))$ is the
sum, over the cycles, of the numbers
$\qm(h_{i_{1}}\,g^{j}\,\inv{h_{i_{1}}})=\qm(g^{j})=j\,\qm(g)$, that
is, $n\,\qm(g)$. Hence $\qm$ is the restriction to $\lettergp_{1}$
of $1/n$ times the composite of the homomorphisms
$\operatorname{ver}$ and $\qm$ restricted to $\lettergp'$. For the
last assertion take $\lettergp_{1}=\lettergp_{0}$: a homogeneous
quasimorphism on $\lettergp_{0}$ is invariant under conjugation, by
Lemma~\ref{lemm:classfn}(1).
\end{proof}

A virtually abelian group has an abelian normal subgroup of finite
index, so the lemma applies to the group generated by the degrees of
a lettering below the thresholds. Positivity, in the form (S2) or in
the more general form of Lemma~\ref{lemm:switchrel}, then asks for a
homomorphism to $\mathbb{R}$ that is positive on every element read
by the switch, and by its reflection where the signature set
contains it. Such a homomorphism gives every letter a real number,
and the group may be forgotten. Let $\cF_{1}$ be a set of constraint
tensors of a signature set. A \emph{system of charges} for $\cF_{1}$
is a basis of $V$ together with a real number for each of its
vectors, the \emph{charge} of that letter, such that, for the
expansions in this basis, the charges of the letters of a
configuration add up to $0$ for every configuration of a tensor
outside $\cF_{1}$, on either side, and to a positive number for
every configuration of a tensor of $\cF_{1}$. The tensors of the
background then have charge $0$, every copy of a tensor of $\cF_{1}$
has a positive charge, and a closed network has charge $0$. This is
the argument of the Boolean Holant literature that was recalled in
Section~\ref{subsec:idea}.

\begin{lemm}[charges]\label{lemm:charges}
Let $\cF_{1}$ be a set of constraint tensors of a signature set.
\begin{enumerate}
\item If $\cF_{1}$ has a system of charges, then $\cF_{1}$ is inert.
\item If the hypotheses of Lemma~\ref{lemm:switchrel} hold for
  $\cF_{1}$ in a lettering whose degrees generate a virtually
  abelian group, then $\cF_{1}$ has a system of charges, on the
  alphabet of that lettering.
\item There is an algorithm which, given the tables of a signature
  set and a set $\cF_{1}$ of its constraint tensors, halts if and
  only if $\cF_{1}$ has a system of charges.
\end{enumerate}
\end{lemm}

\begin{proof}
(1) A system of charges is a lettering in the additive group
$\mathbb{R}$, with the charge as the degree. In it a configuration
of a constraint tensor reads the sum of its charges, and one of a
structural tensor the negative of that sum; so the tensors outside
$\cF_{1}$ read trivially. The identity map of $\mathbb{R}$ is a
homogeneous quasimorphism with defect $0$, and the configurations of
the tensors of $\cF_{1}$, which are finite in number, read numbers
that are at least some $\mu>0$. So Lemma~\ref{lemm:switchrel}
applies, with the whole group as the subgroup of finite index.

(2) Let $\lettergp_{0}$ be the group generated by the degrees, and
let $\lettergp'$, $\qm$ and $\mu$ be as in
Lemma~\ref{lemm:switchrel}. The subgroup
$\lettergp_{1}\coloneqq\lettergp'\cap\lettergp_{0}$ is normal of
finite index in $\lettergp_{0}$, and the restriction of $\qm$ to it
is a homogeneous quasimorphism that is invariant under conjugation
by $\lettergp_{0}$. By Lemma~\ref{lemm:transfer}(3) it is the
restriction of a homomorphism $\chi$ from $\lettergp_{0}$ to
$\mathbb{R}$. Give each letter $\ell$ the charge $\chi(\deg\ell)$. A
configuration of a tensor outside $\cF_{1}$ reads $1$, so its
charges add up to $\chi(1)=0$; and a configuration of a tensor of
$\cF_{1}$ reads an element $g$ of $\lettergp_{1}$, so its charges
add up to $\chi(g)=\qm(g)\ge\mu>0$.

(3) The bases of $V$, whose vectors have algebraic coordinates, can
be enumerated. For a given basis the configurations of the
constraint tensors, and of the structural tensors if $\cS$ is
finite, are found by exact computation, and the conditions on the
charges are then finitely many linear equations and strict
inequalities with integer coefficients; whether real numbers satisfy
them is decided by linear programming. If $\cS=\EQ$, the equations
for $\eqk{1}$, $\eqk{2}$ and $\eqk{3}$ imply those for all the
equalities. Indeed, by the first two steps of the proof of
Theorem~\ref{theo:alphabets}(2), applied to the lettering in
$\mathbb{R}$, the product of $k$ letters is then a combination of
letters whose charge is the sum of the charges of the $k$ letters,
and the values of a letter of nonzero charge add up to $0$; so
$\eqk{k}$, whose value on $k$ letters is the sum of the values of
their product, vanishes on them unless their charges add up to $0$.
The algorithm tries the bases in turn, and halts at the first for
which the conditions can be met.
\end{proof}

A system of charges cannot tell the two cases of a family apart.
Suppose that in a switch family, for every word $w$ that is not
trivial in $\basegp$, some set of constraint tensors of $\sigset{w}$
that contains $\switch{w}$ had a system of charges. Then the word
problem of $\basegp$ would be decidable. Given $w$, one would run
the algorithm of part~(3) on each of the finitely many sets of
constraint tensors of $\sigset{w}$ that contain $\switch{w}$, and at
the same time enumerate the closed networks over $\sigset{w}$ that
contain $\switch{w}$, until one of nonzero value is met. If
$w\neq1$ the first search ends, and the second does not, because
$\switch{w}$ vanishes; if $w=1$ the second ends, and the first does
not, because by part~(1) a system of charges would make
$\switch{w}$ vanish. Nothing is assumed here of the letterings,
which may depend on $w$ in any manner, nor of their groups. Below
the thresholds the degrees of a lettering that grades the structural
side generate a virtually abelian group, by Theorem~C. So by
part~(2) no switch family there has its easy side established by
positivity, in the form (S2) or in that of
Lemma~\ref{lemm:switchrel}; in particular no lettering carries a
family of the kind constructed in Sections \ref{sec:first}
and~\ref{sec:families}.

\subsubsection{Closing up}

Positivity is sufficient for a tile to vanish, and it is not
necessary. The exact condition can be read off from the two halves
of van Kampen's lemma. We say that a tile \emph{closes up} over a
signature set if some closed network over that signature set has
nonzero value and contains a copy of the tile.

\begin{lemm}[closing up]\label{lemm:closing}
Let $\alphabet_{0}$ be an alphabet with duality, $R$ a finite set of
nonempty words over it, and $\beta$ a wire for it as in
Section~\ref{subsec:caps}, and suppose that
$\beta(\ell,\ell')=0$ for all $\ell,\ell'\in\alphabet_{0}$ with
$\ell'\neq\dual{\ell}$. Let $v$ be a nonempty word over
$\alphabet_{0}$. Then
the tile $\tile{v}$ closes up over the signature set consisting of
$\tile{v}$, the tiles of the words of $R$ and of their inverses, and
the wire, if and only if $1$ is a product of $k$ conjugates of $v$
in $\lettergp_{0}$ for some $k\ge1$.
\end{lemm}

\begin{figure}[htbp]
\centering
\begin{tikzpicture}[
  hub/.style={circle,fill=black,inner sep=1.8pt},
  lab/.style={font=\small}]
  \def\rad{1.7}    
  \def\out{2.25}   
  \begin{scope}
    \draw[dashed,gray] (0,0) circle[radius=\rad];
    \foreach \ang in {20,40,70,90,110,140,160,215,250,270,290,325}{
      \draw (0,0) -- (\ang:\out);}
    \node[hub] at (0,0) {};
    \node[lab] at (30:2.6) {$w_{1}$};
    \node[lab] at (90:2.55) {$v$};
    \node[lab] at (150:2.65) {$\inv{w_{1}}$};
    \node[lab] at (215:2.55) {$w_{2}$};
    \node[lab] at (270:2.55) {$v$};
    \node[lab] at (325:2.65) {$\inv{w_{2}}$};
  \end{scope}
  \begin{scope}[shift={(7.4,0)}]
    \draw[dashed,gray] (0,0) circle[radius=\rad];
    \node[hub] (p1) at (0,1.2) {};
    \node[hub] (p2) at (0,-1.2) {};
    \draw (p1) to[out=45,in=250] (70:\rad) -- (70:\out);
    \draw (p1) -- (90:\out);
    \draw (p1) to[out=135,in=290] (110:\rad) -- (110:\out);
    \draw (p2) to[out=-135,in=70] (250:\rad) -- (250:\out);
    \draw (p2) -- (270:\out);
    \draw (p2) to[out=-45,in=110] (290:\rad) -- (290:\out);
    \draw (40:\out) -- (40:\rad) .. controls (40:0.6) and (140:0.6)
      .. (140:\rad) -- (140:\out);
    \draw (20:\out) -- (20:\rad) .. controls (20:0.45) and (160:0.45)
      .. (160:\rad) -- (160:\out);
    \draw (215:\out) -- (215:\rad) .. controls (215:0.55) and (325:0.55)
      .. (325:\rad) -- (325:\out);
    \node[lab] at (30:2.6) {$w_{1}$};
    \node[lab] at (90:2.55) {$v$};
    \node[lab] at (150:2.65) {$\inv{w_{1}}$};
    \node[lab] at (215:2.55) {$w_{2}$};
    \node[lab] at (270:2.55) {$v$};
    \node[lab] at (325:2.65) {$\inv{w_{2}}$};
  \end{scope}
\end{tikzpicture}
\caption{An example for the proof of Lemma~\ref{lemm:closing}, with
$k=2$.}
\label{fig:arcs}
\end{figure}
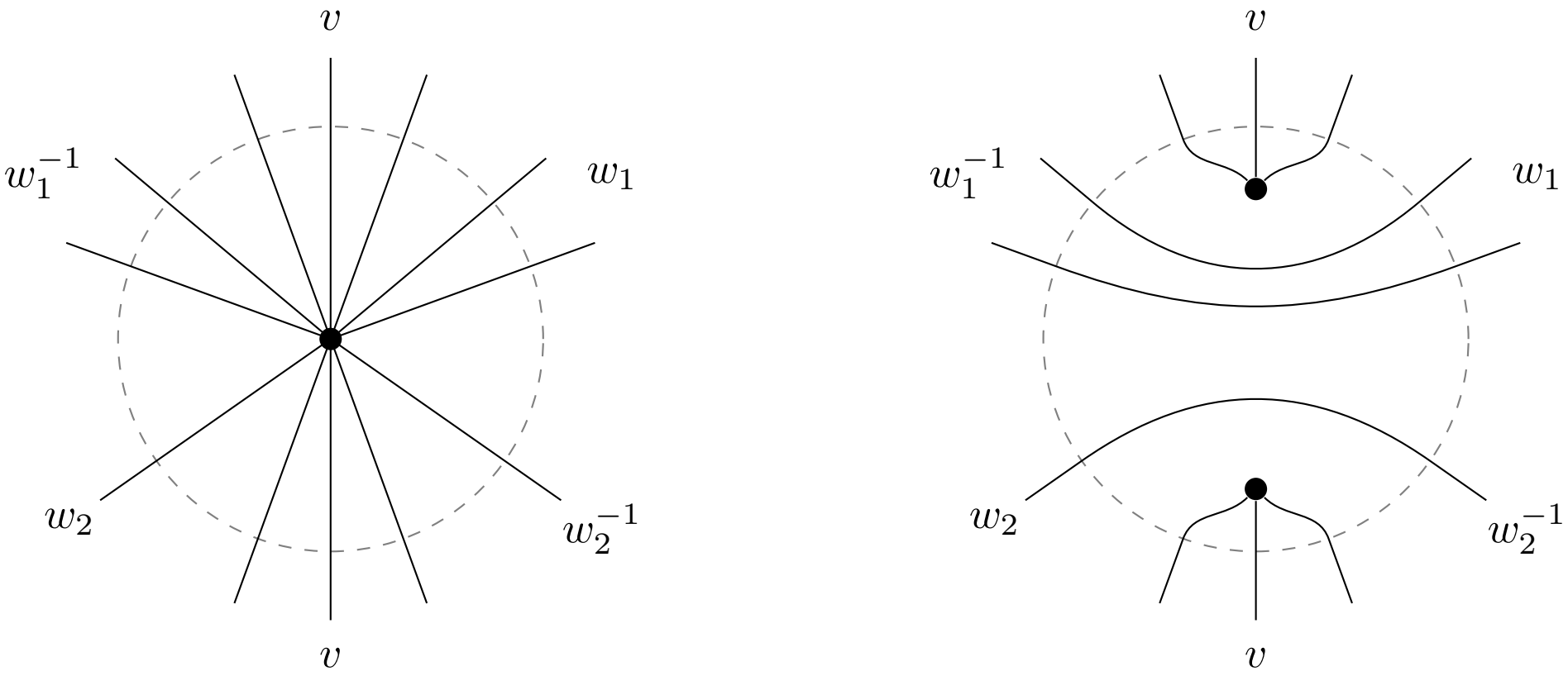

\begin{proof}
Suppose that a closed network of nonzero value contains a copy of
$\tile{v}$, and consider the connected component of that copy, whose
value is not $0$ either. In its supported configuration the edges at
each tile carry the letters of the word of the tile, so every copy
of the wire meets two letters $\ell,\ell'$ of $\alphabet_{0}$ with
$\beta(\ell,\ell')\neq0$, that is, with $\ell'=\dual{\ell}$.
Suppress the copies of the wire, which have degree two. What
remains is a connected plane graph with a tile at each vertex, in
which the two ends of each edge carry mutually dual letters. Label
each end by the element of $\lettergp_{0}$ that its letter
represents. This is a closed $\lettergp_{0}$-labelled gadget in
which the copies of $\tile{v}$ read $v$ and all other vertices read
$1$, and Lemma~\ref{lemm:pictures} exhibits $1$ as a product of
conjugates of $v$, one for each copy.

Conversely, let $1$ be a product of $k\ge1$ conjugates of $v$ in
$\lettergp_{0}$. Writing the conjugating elements as words over
$\alphabet_{0}$, we obtain words $w_{1},\dotsc,w_{k}$ such that the
word $w_{1}v\inv{w_{1}}\dotsm w_{k}v\inv{w_{k}}$ is trivial in
$\lettergp_{0}$, and by Lemma~\ref{lemm:caps} it is the hub word of
a picture over $(\alphabet_{0},R)$. Replace the hub by $k$ vertices,
drawn inside a small disc around it, of which the $i$th takes over
the ends that carried the $i$th occurrence of $v$. The ends that
carried $w_{i}$ and $\inv{w_{i}}$ lie on either side of these, and
the $j$th letter of $w_{i}$ from the end is dual to the $j$th letter
of $\inv{w_{i}}$ from the beginning. Join the two edges at each such
pair of ends into one edge, by arcs inside the disc that pass round
the $i$th new vertex, nested one within the other; the arcs for
different $i$ lie in different sectors of the disc and do not meet
(Figure~\ref{fig:arcs}).
The two ends of a joined edge carry mutually dual letters, since
each of the two edges did, and an edge that is closed up on itself
by the joining is discarded. In the plane graph that results every
vertex reads $v$, a word of $R$, or the inverse of a word of $R$.
Placing the corresponding tiles at its vertices and a copy of the
wire on each edge gives a closed network with $k$ copies of
$\tile{v}$. Its expansion \eqref{eq:expansion} has a single term,
the product of the scalars of the tiles and of the values
$\beta(\ell,\dual{\ell})\neq0$ of the wires, and so its value is
not $0$.
\end{proof}

The condition of the lemma is not that $v$ be trivial, nor that
some power of $v$ be: it concerns the submonoid generated by the
conjugates of $v$, in which no inverse of a conjugate is supplied.
For a nontrivial $v$ it says that $v$ is a generalised torsion
element, in the terminology recalled in
Section~\ref{subsec:related}. It is this that positivity controls in
the groups of Section~\ref{sec:groups}. A tile may fail to close
up, however, although no homogeneous quasimorphism is positive on
its word; here is an example. Consider
the alphabet $\{a,\dual{a},t,\dual{t}\}$ with the single relator
$t\,a\,\dual{t}\,\dual{a}\,\dual{a}$, whose group is
$\langle a,t\mid t\,a\,\inv{t}=a^{2}\rangle$. Send $a$ to the
translation $x\mapsto x+1$ of the rational line and $t$ to the
multiplication $x\mapsto2x$; the relation holds, and every conjugate
of $a$ goes to a translation $x\mapsto x+2^{i}$ with $i\in\mathbb{Z}$.
A product of $k\ge1$ conjugates of $a$ therefore goes to a
translation by a positive number and is not trivial, and the tile
$\tile{a}$ does not close up. Yet no homogeneous quasimorphism is
positive on $a$: such a function $\qm$ is constant on conjugacy
classes, so that
$\qm(a)=\qm(t\,a\,\inv{t})=\qm(a^{2})=2\,\qm(a)$, and $\qm(a)=0$.

In a virtually abelian group, on the other hand, the condition
takes a simple form, and positivity is necessary as well as
sufficient. For finitely generated groups the equivalence in the
following lemma is due to Bastos and Mendon\c{c}a
\cite[Theorem~1.1]{BM25}, who also prove it by the transfer; when
moreover the abelian subgroup is torsion-free and the abelianisation
finite, they show that $n$ conjugates suffice
\cite[Theorem~1.2]{BM25}, at most the number given below. Our
proof makes no assumption of finite generation.

\begin{lemm}[virtually abelian groups]\label{lemm:rational}
Let $\lettergp_{0}$ be a group with an abelian normal subgroup of
finite index $n$, and let $v\in\lettergp_{0}$. Then $1$ is a product
of $k$ conjugates of $v$ for some $k\ge1$ if and only if the image
of $v$ in the abelianisation of $\lettergp_{0}$ has finite order. If
this order is $m$, one may take $k=nm$.
\end{lemm}

\begin{proof}
If $1$ is a product of $k\ge1$ conjugates of $v$, then $k$ times
the image of $v$ in the abelianisation is $0$; this holds in every
group. For the converse let $\lettergp'$ be the subgroup of the
statement, with the transfer
$\operatorname{ver}\colon\lettergp_{0}\to\lettergp'$ of
Section~\ref{subsubsec:charges}, and suppose that the image of $v$
in the abelianisation has finite order $m$. Then $v^{m}$ is a
product of commutators, and
$\operatorname{ver}(v)^{m}=\operatorname{ver}(v^{m})=1$, by
Lemma~\ref{lemm:transfer}(1), because $\lettergp'$ is abelian. By
Lemma~\ref{lemm:transfer}(2), $\operatorname{ver}(v)$ is the
product, over the cycles of the permutation that belongs to $v$, of
the elements $h_{i_{1}}\,v^{j}\,\inv{h_{i_{1}}}$ of $\lettergp'$,
which commute. Hence
\[
1=\operatorname{ver}(v)^{m}
=\prod_{\text{cycles}}\bigl(h_{i_{1}}\,v\,\inv{h_{i_{1}}}\bigr)^{jm},
\]
a product of $nm$ conjugates of $v$, since the lengths of the cycles
add up to $n$.
\end{proof}

Lemma~\ref{lemm:rational} applies to every virtually abelian group,
since such a group has an abelian normal subgroup of finite index.
In the setting
of Lemma~\ref{lemm:closing} with $\lettergp_{0}$ virtually abelian,
a tile therefore vanishes if and only if the image of its word in the
abelianisation of $\lettergp_{0}$ has infinite order, that is, if
and only if some homomorphism from
$\lettergp_{0}$ to $\mathbb{R}$ is positive on the word. Such a
homomorphism charges the letters of $\alphabet_{0}$, and the tiles
that vanish are those whose letters receive a positive total from
some charge of this kind. In particular it is decidable
whether a tile vanishes there, by linear algebra in the
abelianisation, which is presented by the same generators and
relators.

The Boolean domain in planar Holant shows both outcomes. There a
lettering that grades the binary equality has, by
Theorem~\ref{theo:alphabets}(1), either two letters whose degrees
have order at most two or two letters of mutually inverse degrees.
An instance of the first kind is the standard lettering, with each
letter its own dual and the binary equality as the wire. Its group
$\lettergp_{0}$ is a quotient of the infinite dihedral group
$\cyc{2}*\cyc{2}$, in which every element is conjugate to its
inverse: the powers of the product of the two generators are
inverted by either generator, and all other elements are
involutions. So $1=v\cdot g\,v\,\inv{g}$ for a suitable $g$, and by
Lemma~\ref{lemm:closing} two copies of any tile close up against
each other, whatever the relators; Figure~\ref{fig:closing} shows
the smallest case. An instance of the second kind is the lettering
by the isotropic vectors $(1,i)$ and $(1,-i)$, which are dual to
each other. Its group is cyclic, and a tile closes up if and only if
its word has finite order there, a condition on a single integer;
this is the charge of Section~\ref{subsubsec:charges}.

\subsubsection{Entries}\label{subsubsec:entries}

In planar \#CSP the entries of a tile restrict the degrees of its
letters. As in the proof of Theorem~\ref{theo:alphabets} we write
$\langle\xi,\xi'\rangle\coloneqq\sum_{x}\xi(x)\xi'(x)$ for the
standard bilinear form on $V$, which is the form $\eqk{2}$.

\begin{lemm}[entries and degrees]\label{lemm:entries}
Let $F$ be a tile in a lettering of $\dom{q}$.
\begin{enumerate}
\item If the lettering grades $\eqk{1}$ and the entries of $F$ are
  nonnegative real numbers, then every letter of $F$ has degree $1$.
\item If the lettering grades $\eqk{2}$ and the entries of $F$ are
  real, then the degree of every letter of $F$ has order at most
  two.
\end{enumerate}
\end{lemm}

\begin{proof}
Let $\ell$ be the letter of $F$ at one of its legs, and fix values
of the other legs at which the other letters do not vanish. The
entries of $F$ with these values are those of a function $\xi$ on
the domain, a nonzero multiple of $\ell$. If the entries of $F$ are
nonnegative, the values of $\xi$ have a positive sum; so $\eqk{1}$
does not vanish on $\ell$, and the degree of $\ell$ is $1$ when the
lettering grades $\eqk{1}$. If the entries of $F$ are real, then
$\langle\xi,\xi\rangle>0$; so $\eqk{2}$ does not vanish on the pair
$(\ell,\ell)$, and the square of the degree of $\ell$ is $1$ when
the lettering grades $\eqk{2}$.
\end{proof}

A tile with nonnegative entries therefore reads the trivial element,
and with such tiles a lettering of planar \#CSP encodes no group at
all, on a domain of any size. More is true, and for a simpler reason:
in planar \#CSP no nonzero tensor with nonnegative entries vanishes,
on any domain, for joining each leg of a single copy to a variable
of its own gives a closed network whose value is the sum of the
entries. So planar \#CSP has no switch family with nonnegative
entries, on any domain: the switch would be the zero tensor for the
words that are not trivial and for no others, and the word problem
of $\basegp$ could be decided by inspecting a table. The unary
equality is what makes the difference. In planar Holant a leg must
be joined to another leg, and there are nonzero tensors with entries
in $\{0,1\}$ that vanish.

With real entries the letters of a tile have degrees of order at
most two, in planar Holant and in planar \#CSP alike. In planar
Holant this leaves room for a family on three values, that of
Section~\ref{subsec:holant}. In planar \#CSP it leaves no room for positivity on fewer than six
values, and what stands in the way there is not peculiar to tiles:
positivity fails for every real switch that is a tensor of rank one
tensored with a payload of which some configuration reads the
identity, although such a tensor may have many configurations. For
the proof we recall what the proof of
Theorem~\ref{theo:alphabets}(2) established for a lettering in a
group $\lettergp$ that grades $\eqk{1}$, $\eqk{2}$ and $\eqk{3}$.
The domain is partitioned into blocks; to each block $B$ belongs an
abelian subgroup $\lettergp_{B}$ of $\lettergp$, of order
$\lvert B\rvert$; and the degree of a letter lies in $\lettergp_{B}$
for every block $B$ on which the letter does not vanish identically.

\begin{lemm}[real switches on at most five values]\label{lemm:realtiles}
Let $q\le5$, let a lettering of $\dom{q}$ in a group $\lettergp$
grade $\eqk{1}$, $\eqk{2}$ and $\eqk{3}$, and let $F=T\otimes P$ be
a nonzero tensor with real entries, where $T$ is a tensor of rank
one and $P$ is a tensor on further legs, possibly none, one of whose
configurations reads $1$. Then $F$ has two configurations, possibly
equal, such that the element read by the one is conjugate in
$\lettergp$ to the inverse of the element read by the other.
Consequently there are no normal subgroup $\lettergp'$ of finite
index in $\lettergp$ and homogeneous quasimorphism $\qm$ on
$\lettergp'$, invariant under conjugation by every element of
$\lettergp$, such that every element read by a configuration of $F$
lies in $\lettergp'$ and has a positive value under $\qm$.
\end{lemm}

\begin{proof}
The second assertion follows from the first. If the two
configurations read $g$ and a conjugate of $\inv{g}$, and both
elements lie in $\lettergp'$, then the values of $\qm$ on them are
$\qm(g)$ and $-\qm(g)$, by the invariance and the homogeneity of
$\qm$, and they are not both positive.

For the first assertion fix values of the legs of $P$ at which $P$
does not vanish. The entries of $F$ with these values are those of a
nonzero multiple of $T$, a real tensor of rank one. It is the tensor
product $\xi_{1}\otimes\dotsb\otimes\xi_{n}$ of real functions on
the domain, none of which is zero: fix a place at which it does not
vanish, and let $\xi_{i}$ consist of its entries at the places that
differ from this one in the $i$th leg at most, the first of these
functions being divided by the $(n-1)$th power of the entry at that
place. As
$\langle\xi_{i},\xi_{i}\rangle>0$, the expansion of $\xi_{i}$ in the
letters contains two letters, possibly equal, on which $\eqk{2}$
does not vanish; and the lettering grades $\eqk{2}$, so their
degrees are mutually inverse. Let them be $g_{i}$ and
$\inv{g_{i}}$. A configuration of $T$ takes one letter from the
expansion of each $\xi_{i}$. So at every leg we may choose a letter
of degree $g_{i}$ or one of degree $\inv{g_{i}}$, independently of
the other legs; and such a choice, followed by a configuration of
$P$ that reads $1$, is a configuration of $F$, which reads the
product of the chosen degrees in the order of the legs. We look for
two choices whose products are conjugate to each other's inverses.
Note that the product passes to a conjugate when the legs are taken
in their cyclic order from another starting point.

Every $g_{i}$ lies in one of the groups $\lettergp_{B}$. If at most
one of these groups is not trivial, all the $g_{i}$ commute; we
choose $g_{i}$ at every leg, and then $\inv{g_{i}}$ at every leg.
Otherwise exactly two of them are not trivial, and as $q\le5$ their
orders are $2$ and $2$, or $2$ and $3$. In the first case the
elements $g_{i}$ lie in a group generated by two elements of order
two, a quotient of the infinite dihedral group, in which every
element is conjugate to its inverse, as we saw in the discussion of
the Boolean domain; so one choice serves twice.

In the second case let $u$ and $s$ generate the groups of orders $2$
and $3$. These groups have only the identity in common, so every
$g_{i}$ is $1$, $u$, $s$ or $\inv{s}$. We call a leg with $g_{i}=u$
a $u$-leg, and one with $g_{i}=s$ or $g_{i}=\inv{s}$ an $s$-leg; at
an $s$-leg letters of both the degrees $s$ and $\inv{s}$ are at our
disposal, and the remaining legs contribute nothing. If there is no
$u$-leg, or no $s$-leg, the degrees commute again. Otherwise we take
the legs from an $s$-leg onwards, as the remark on the starting
point allows, and consider in the sequence of the $u$-legs and the
$s$-legs the maximal runs of consecutive $u$-legs. The degrees of such
a run multiply to $1$ if its length is even, and to $u$ if it is
odd. Let $m$ be the number of the runs of odd length. If $m=0$, the
product is a power of $s$ for every choice; we choose $s$ at every
$s$-leg, and then $\inv{s}$ at every $s$-leg. Let $m\ge1$. The runs
of odd length divide the $s$-legs into $m$ groups, none of which is
empty. In each group choose the letters so that their degrees
multiply to $s$: take the degree $s$ once if the group has an odd
number of legs, and the degree $\inv{s}$ twice if it has an even
number, and for the remaining legs, two by two, the degrees $s$ and
$\inv{s}$. With this choice the product of all the degrees is
conjugate to $(us)^{m}$. With the opposite choice at every $s$-leg
the degrees of each group multiply to $\inv{s}$, and the product is
conjugate to $(u\inv{s})^{m}$, hence to $(\inv{s}u)^{m}$, which is
the inverse of $(us)^{m}$.
\end{proof}

A payload has a configuration that reads the identity, in every
lettering that grades the equalities, as soon as some closed planar
network of one copy of it and of equalities has nonzero value, by
Lemma~\ref{lemm:pictures}; the loop tensor and the selectors are of
this kind. In planar \#CSP a switch family with real entries whose
switch is a tensor of rank one tensored with such a payload, and
whose easy side rests on positivity, therefore requires six values,
and the family
of Section~\ref{subsec:csp}, with three blocks of size two, is the
smallest of this kind. On five values a real tensor of rank one can
still vanish, for another reason (Observation~\ref{obse:ten}), and a
real tensor of higher rank can satisfy positivity
(Theorem~\ref{theo:integer}); whether there is a switch family with
real entries on five values is Question~\ref{q:realfive} of
Section~\ref{subsec:questions}.

Table~\ref{tab:entries}
summarises the situation. Its lower bounds hold for every switch
family whose easy side rests on positivity in some lettering, in the
form (S2) or in that of Lemma~\ref{lemm:switchrel}, by Theorems C
and~D and Lemma~\ref{lemm:charges}, and `none' means that there is
no switch family at all; the one exception, marked in the table, is
the bound $6$ for real entries in planar \#CSP, which is for
switches that are a tensor of rank one tensored with a payload one
of whose configurations reads the identity
(Lemma~\ref{lemm:realtiles}). When reflections are
admitted the last column of the table is unchanged, by
Theorem~\ref{theo:reflection}; in planar Holant and planar \#CSP the
entries cannot then all be real, as was noted after that theorem.

\begin{table}[htbp]
\centering
\begin{tabular}{@{}lcccc@{}}
 & $\{0,1\}$ & nonnegative & real & complex\\
\hline
bipartite planar Holant & $2$ & $2$ & $2$ & $2$\\
planar Holant & $3$ & $3$ & $3$ & $3$\\
planar \#CSP & none & none & $6^{\ast}$ & $5$
\end{tabular}
\caption{The least domain size on which positivity in a lettering
gives a switch family, for each kind of entries; the entry marked
$\ast$ is
for switches that are a tensor of rank one tensored with a payload
one of whose configurations reads the identity.}
\label{tab:entries}
\end{table}

\subsection{Integer entries on five values}\label{subsec:integer}

We end the section with planar \#CSP on five values and real
entries, the case that Table~\ref{tab:entries} leaves open for
switches of other kinds. Nonzero tensors with real entries can
vanish there, and for a designated tensor of a signature set with entries in
$\{0,\pm1\}$ it is undecidable whether it does. In the family that
shows this, every problem is $\sharpP$-hard and every signature set has
infinite type: of the three properties that a switch family ties
together, vanishing alone depends on the word. A single real tensor
of rank one can vanish on five values as well, and ten is the least
arity of such a tensor (Observation~\ref{obse:ten} and
Lemma~\ref{lemm:nine}). The family uses tensors that are the
difference of a tile
and of its complex conjugate, divided by $\omega-\omega^{2}$, a
square root of $-3$; their entries
are $0$, $1$ and $-1$. With five values we are at the
threshold, not below it, and the group is one of those of
Section~\ref{sec:groups}: the group $\mirrorgp$ of
Section~\ref{subsec:mirror}, built from a perfect group $\basegp$,
with its generators $u$ and $s$, its subgroup $\mirrorgp'$ and its
symmetry $\flip$, which fixes $u$ and inverts $s$. Of its two
quasimorphisms we now use the second, $\evencount$, which is
invariant under $\flip$ (Lemma~\ref{lemm:mirror}(3)).

On the domain $\dom{5}$ let
\[
\xi\coloneqq(0,0,1,\omega,\omega^{2}),\qquad
\overline{\xi}=(0,0,1,\omega^{2},\omega),\qquad
\xi'\coloneqq(1,-1,0,0,0),
\]
the second being the complex conjugate of the first. These are
multiples of the Fourier letters $f_{3,1}$, $f_{3,2}$ and $f_{2,1}$
of Section~\ref{subsec:csp}, and we use them as letters in their
place, with the degrees $s$, $\inv{s}$ and $u$ in $\mirrorgp$; the
letters $f_{2,0}$ and $f_{3,0}$ have degree $1$ as before. The three
letters form an alphabet with duality, in which $\xi$ and
$\overline{\xi}$ are dual to each other and $\xi'$ is its own dual,
and
\[
\langle\xi,\overline{\xi}\rangle=3,\qquad
\langle\xi',\xi'\rangle=2,\qquad
\langle\xi,\xi\rangle=\langle\overline{\xi},\overline{\xi}\rangle
=\langle\xi',\xi\rangle=\langle\xi',\overline{\xi}\rangle=0.
\]
A word in $u$, $s$ and $\inv{s}$ is a word in the three letters, on
which $\flip$ acts by exchanging $\xi$ with $\overline{\xi}$. The
complex conjugate of the tile $\tile{v}$ of such a word is therefore
$\tile{\flip(v)}$, and we call
\[
\frac{\tile{v}-\tile{\flip(v)}}{\omega-\omega^{2}}
\]
the \emph{real tensor of} $v$. An entry of the tile is $0$ or of the
form $\pm\omega^{i}$, and the entry of the real tensor at the same
place is then $0$ or
$\pm(\omega^{i}-\omega^{-i})/(\omega-\omega^{2})$, where the
quotient is $0$, $1$ or $-1$ according as $i$ is congruent to $0$,
$1$ or $2$ modulo $3$. So the entries of the real tensor lie in
$\{0,\pm1\}$. If $v$ contains the letter $\xi$ or $\overline{\xi}$,
the real tensor of $v$ is not zero, and its configurations are $v$
and $\flip(v)$: at the value $0$ on the legs of the letter $\xi'$,
the value $3$ on one leg of a letter $\xi$ or $\overline{\xi}$, and
the value $2$ on all other legs, the tile has the entry $\omega$ or
$\omega^{2}$.

We say that a word in the three letters is \emph{odd} if the number
of its letters $\xi$ and $\overline{\xi}$ is odd. A word that is not
odd becomes odd when the word $\xi\xi\xi$ is appended to it, and it
then reads the same element of $\mirrorgp$ as before, since
$s^{3}=1$. The \emph{relator words} are the word $\xi\xi\xi$ and,
for each relator $r$ of $\basegp$, the word
$r(\codeword{1},\dotsc,\codeword{m})$, followed by $\xi\xi\xi$ if it
is not odd. For a word $w$ in the generators of $\basegp$ let
$v_{w}$ be the word $\testwordd{w}^{100}$ of
Section~\ref{subsubsec:reflfive}, followed by $\xi\xi\xi$; the
hundredth power has an even number of letters $\xi$ and
$\overline{\xi}$, so $v_{w}$ is odd. Let $\switch{w}$ be the real tensor of $v_{w}$, and let
$\sigset{w}$ consist of $\switch{w}$ and of the real tensors of the
relator words and of their inverses. All these words are odd, the
inverse of a word having as many letters $\xi$ and $\overline{\xi}$
as the word itself.

\begin{theo}[integer entries on five values]\label{theo:integer}
The map $w\mapsto(\sigset{w},\switch{w})$ just defined is
computable. Its signature sets, for planar \#CSP on five values,
have entries in $\{0,\pm1\}$ and differ from one another only in the
tensor $\switch{w}$, whose arity is bounded by a linear function of
the length of $w$. For every word $w$ in the generators of $\basegp$
the following hold.
\begin{enumerate}
\item The tensor $\switch{w}$ is not zero, and it vanishes if and
  only if $w\neq1$ in $\basegp$.
\item The problem of $\sigset{w}$ is $\sharpP$-hard, and
  $\sigset{w}$ has infinite type.
\end{enumerate}
\end{theo}

\begin{proof}
The entries were determined above, where we saw also that
$\switch{w}$ is not zero. Its arity is the length of $v_{w}$, which
is at most $100\,(4\lvert w\rvert+6)$ times the length of the
longest of the words $\codeword{0},\dotsc,\codeword{m}$, plus
three.

(1) The equalities read trivially, by Lemma~\ref{lemm:fourier},
which the rescaling of the letters does not affect. The real tensor
of a relator word $r$ has the configurations $r$ and $\flip(r)$, and
both read the identity of $\mirrorgp$: the first as in the proof of
Theorem~\ref{theo:reflection}(3), the appended word reading
$s^{3}=1$, and the second because $\flip$ maps $\mirrorgp$ onto
itself. Likewise for the inverse of $r$. So the background reads
trivially. The configurations of $\switch{w}$ are $v_{w}$ and
$\flip(v_{w})$, which read $\testwordd{w}^{100}$ and its image under
$\flip$.

Let $w\neq1$ in $\basegp$. By \eqref{eq:mirrortest} the element
$\testwordd{w}^{100}$ lies in $\mirrorgp'$, and $\evencount$ takes
the value $100\,\evencount(\testwordd{w})=200$ on it; its image
under $\flip$ lies in $\mirrorgp'$ and has the same value, by
Lemma~\ref{lemm:mirror}(3). This exceeds the defect of $\evencount$,
which is at most $192$. So the hypotheses of
Lemma~\ref{lemm:switchrel} hold for the tensor $\switch{w}$, with
the subgroup $\mirrorgp'$ of $\mirrorgp$ and the quasimorphism
$\evencount$, and $\switch{w}$ vanishes.

Let $w=1$ in $\basegp$, and let $\lettergp_{0}$ be the group
presented by the three letters, as an alphabet with duality, and the
relator words. The word $\xi\xi\xi$ is one of these, so the words
$r(\codeword{1},\dotsc,\codeword{m})$ are trivial in
$\lettergp_{0}$. The word $w$ is a consequence of the relators of
$\basegp$; so the word obtained from it on replacing every generator
by its word $\codeword{j}$ is trivial in $\lettergp_{0}$, and
$v_{w}=1$ there, as in the proof of
Theorem~\ref{theo:reflection}(3). By Lemma~\ref{lemm:caps} there is
a picture over the three letters and the relator words with hub word
$v_{w}$. Put a copy of $\switch{w}$ at its hub; at every other
vertex put the real tensor of the word that the vertex reads; and
put a variable of degree two on every edge. The result is a closed
network over $\sigset{w}$. The tensor at each of its constraint
vertices is $1/(\omega-\omega^{2})$ times the difference of the tile
of the word that the vertex reads and of the complex conjugate of
that tile. Expanding every constraint tensor accordingly expresses
the value of the network, multiplied by one factor
$\omega-\omega^{2}$ for each constraint vertex, as a sum over the
choices of one of the two tiles at each constraint vertex, the tile
of its word or the conjugate tile. The term of a choice is a product
of numbers $\langle\ell,\ell'\rangle$, one for each edge of the
picture, where $\ell$ and $\ell'$ are the letters that the chosen
tiles place at the two ends of the edge, with the sign $-1$ if the
conjugate tile is chosen at an odd number of vertices.

The two ends of an edge of the picture carry mutually dual letters.
If they carry $\xi'$, the number of the edge is $2$, whatever the
choice. If they carry $\xi$ and $\overline{\xi}$, it is
$\langle\xi,\overline{\xi}\rangle=3$ when the conjugate tile is
chosen at both ends of the edge or at neither, and it is
$\langle\xi,\xi\rangle=0$ or
$\langle\overline{\xi},\overline{\xi}\rangle=0$ when it is chosen at
one of them. So the term of a choice is not zero exactly when no edge
of the second kind has the conjugate tile at one of its ends only.
All the terms that are not zero have the same absolute value, and
the choice of the tile of the word at every vertex has such a term.
Take a choice whose term is not zero, and count the ends of the
edges of the second kind at the vertices where the conjugate tile is
chosen. Their number is even, each of these edges having two such
ends or none. It is also a sum of odd numbers, one for each of these
vertices: every vertex of the picture reads $v_{w}$, a relator word
or the inverse of one, and these words are odd. So the conjugate
tile is chosen at an even number of vertices, and the term is
positive. The terms that are not zero are thus equal and positive.
Hence the value of the network is not $0$, and $\switch{w}$ does not
vanish.

(2) The real tensor of the relator word $\xi\xi\xi$ is
$(\xi\otimes\xi\otimes\xi
-\overline{\xi}\otimes\overline{\xi}\otimes\overline{\xi})
/(\omega-\omega^{2})$, and it is invariant under all permutations
of its legs. Join two copies of it by two variables of degree two,
so that one leg of each copy is left dangling. The terms of the
expansion in which both copies contribute the same tile vanish,
since
$\langle\xi,\xi\rangle=\langle\overline{\xi},\overline{\xi}\rangle=0$;
the other two carry the sign $-1$, and
$(\omega-\omega^{2})^{2}=-3$. So the value of this gadget is
\[
3\,\bigl(\xi\otimes\overline{\xi}+\overline{\xi}\otimes\xi\bigr).
\]
Its entry at $(x,y)$ is $3\,(\omega^{x-y}+\omega^{y-x})$ for $x$ and
$y$ in the block $B_{1}=\{2,3,4\}$, that is, $6$ if $x=y$ and $-3$
otherwise; and it is $0$ if $x$ or $y$ lies outside the block.

Let $H$ be a connected plane graph with at least one edge. Put a
variable at each vertex of $H$, and along each edge a copy of the
gadget, with its two legs at the variables at the ends of the edge.
The result is a closed network over $\sigset{w}$, of size linear in
that of $H$, which does not contain $\switch{w}$. Its value is
\[
(-3)^{\lvert E(H)\rvert}\sum_{\sigma}\;\prod_{pp'\in E(H)}
\bigl(1-3\,[\sigma(p)=\sigma(p')]\bigr)
=(-3)^{\lvert E(H)\rvert}\sum_{A\subseteq E(H)}
(-3)^{\lvert A\rvert}\,3^{\comp(A)},
\]
where $\sigma$ runs over the maps from the vertices of $H$ to
$B_{1}$, and the product is over the edges of $H$, with ends $p$ and
$p'$: on expanding the product, the maps that are constant along
every edge of a set $A$ number $3^{\comp(A)}$. By the definition of
the Tutte polynomial this equals
\[
-(-3)^{\lvert E(H)\rvert}\,(-3)^{\lvert H\rvert}\;\tutte{H}{0}{-2}.
\]
So the evaluation of $\tutte{H}{0}{-2}$ for connected planar graphs
reduces to the problem of $\sigset{w}$. That evaluation is
$\sharpP$-hard, by the theorem of Vertigan in the general form
recalled after Theorem~\ref{theo:vertigan}: at the point $(0,-2)$
the product $(x-1)(y-1)$ is $3$, and the point is none of the four
exceptional ones.

For infinite type, let two variables, each with one dangling edge,
be joined by $k\ge1$ copies of the gadget. The value of the
resulting gadget with two legs is $6^{k}$ at $(x,x)$ and $(-3)^{k}$
at $(x,y)$, for distinct $x$ and $y$ in $B_{1}$. The quotient of
these two numbers is $(-2)^{k}$, so the values for different $k$ are
pairwise non-proportional.
\end{proof}

By the proof of Theorem~\ref{theo:undecidable}, part~(1) gives
statements (3) and~(4) of Theorem~B for planar \#CSP on five values
with entries in $\{0,\pm1\}$. For signature sets with such entries
it is $\Pi^{0}_{1}$-complete to decide whether a designated tensor
vanishes, and whether two signature sets take the same value on
every closed network; and no computable function of $w$ bounds the
number of vertices of the smallest closed network over $\sigset{w}$
that contains $\switch{w}$ and has nonzero value, as $w$ ranges over
the words that are trivial in $\basegp$. With nonnegative entries no nonzero tensor vanishes in planar \#CSP
(Section~\ref{subsubsec:entries}); so for the vanishing of a tensor
the set $\{0,\pm1\}$ cannot be replaced by $\{0,1\}$.

The hard background is not an accident of the list of relator words.
A signature set makes the problem hard, and has infinite type, as
soon as it contains the real tensors of a word $r$ that reads the
identity of $\mirrorgp$ and of the inverse of $r$, and these tensors
are not zero; and with whatever words the hub is capped in such a
construction, the real tensors of these words and of their inverses
are of this kind. Such a word $r$ has at least two letters that are
$\xi$ or $\overline{\xi}$: it has one, its real tensor not being
zero; and as it reads the identity, the number of its letters $\xi$,
less that of its letters $\overline{\xi}$, is divisible by three, as
one sees on the permutations of the coordinates. Join every leg of
the first tensor
but one, at which $r$ has such a letter, to the leg of the second
that carries the dual letter, by a variable of degree two. In the
expansion of this gadget the terms that take the tile of one word
and the conjugate tile of the other vanish, because they contain a
factor $\langle\xi,\xi\rangle$ or
$\langle\overline{\xi},\overline{\xi}\rangle$, and the other two
have the same sign; so its value is a nonzero multiple of
$\xi\otimes\overline{\xi}+\overline{\xi}\otimes\xi$, and the proof
of part~(2) used nothing else. A switch family with real entries on
five values, if there is one, cannot have a background of this
kind.

Even a single real constraint of rank one can vanish on five values,
and by Lemma~\ref{lemm:realtiles} positivity cannot be what shows
it. Euler's formula shows it, as it did for $F_{6}$ in
Observation~\ref{obse:platonic}; no group is needed.

\begin{obse}[a real tensor of rank one and arity $10$]\label{obse:ten}
The tensor
\[
\bigl((e_{0}-e_{2})\otimes(e_{1}-e_{3})\otimes(e_{2}-e_{4})
\otimes(e_{3}-e_{0})\otimes(e_{4}-e_{1})\bigr)^{\otimes2}
\]
of arity $10$ on $\dom{5}$ is not zero, its entries lie in
$\{0,\pm1\}$, and every closed planar network that contains a copy
of it, and all of whose constraints are copies of it, has value $0$;
yet it has a closed network with crossings whose value is $32$.
\end{obse}

\begin{proof}
The entry of the tensor at $(0,1,2,3,4,0,1,2,3,4)$ is $1$, and every
entry is a product of numbers $0$, $1$ and $-1$. We read the five
values modulo $5$. The first five legs of the tensor carry the
functions $e_{i}-e_{i+2}$ for $i=0,\dotsc,4$, in this order, and so
do the last five; we call $i$ the \emph{index} of the leg. The
function of a leg of index $i$ takes the value $1$ at $i$ and the
value $-1$ at $i+2$, and it vanishes elsewhere. From each leg to the
next in the cyclic order the index increases by one, also from the
fifth leg to the sixth and from the tenth to the first.

As in the proof of Observation~\ref{obse:platonic}, a network all of
whose constraints are copies of the tensor has value equal to the
product, over its variables, of the sums over $x\in\dom{5}$ of the
products of the values at $x$ of the functions of the legs attached
to the variable. Join the $j$th leg of one copy to the $(j+5)$th by
a variable, for $1\le j\le5$. Each of the five variables meets two
legs of one index, so its sum is $1+1=2$, and the value is
$2^{5}=32$; the network is not planar, the legs of any two of the
variables alternating around the constraint.

Suppose now that a closed planar network of copies of the tensor has
nonzero value and contains a constraint, and consider a connected
component with $k\ge1$ constraints, as a connected bipartite plane
graph on its constraints and variables. It has $10k$ edges, each of
them a leg of a constraint. No variable has degree one, because the
values of the function of a leg add up to $0$. So there are at most
$5k$ variables and at most $6k$ vertices, and by Euler's formula the
component has at least $2+4k$ faces.

The sum of every variable is not zero. So for each variable there is
a value at which the functions of all the legs attached to it do not
vanish; choose one. At a leg of index $i$ the value chosen at its
variable is then $i$ or $i+2$, and we call the leg \emph{plain} in
the first case and \emph{shifted} in the second. Let the
\emph{label} of a leg be twice the value chosen at its variable, a
residue modulo $5$; it is $2i$ for a plain leg of index $i$ and
$2i+4=2i-1$ for a shifted one, and two legs attached to one variable
have the same label. Now let two legs of a constraint follow one
another in the cyclic order, and give the corner between them the
\emph{weight} $2$ if the two legs are of the same kind, the weight
$3$ if the first is shifted and the second plain, and the weight $1$
if the first is plain and the second shifted. As the index of the
second leg exceeds that of the first by one, the label of the second
is that of the first increased by the weight of the corner. In a
full turn round a constraint the legs pass from plain to shifted as
often as from shifted to plain; so the weights of its ten corners
add up to $20$.

Walk round a face of the component in the direction in which, at
each vertex, the edge by which we leave follows the edge by which we
came in the anticlockwise order of the edges at the vertex. At a
variable these two edges are legs with the same label. At a
constraint the second is the leg that follows the first in the
cyclic order, and its label is that of the first increased by the
weight of the corner of the face between them. When the walk has
returned to its first edge, the label has been increased, in all, by
the sum of the weights of the corners of the face at constraints; so
this sum is divisible by $5$. It is positive, because the walk
passes a constraint. Hence it is at least $5$. Every corner at a
constraint belongs to one face, and the weights of all these corners
add up to $20k$. So the component has at most $4k$ faces, contrary
to the bound just found.
\end{proof}

The tensor is real and of rank one, so Lemma~\ref{lemm:realtiles}
applies to it, with no payload: in every lettering of $\dom{5}$ that
grades the equalities it has two configurations that read elements
conjugate to each other's inverses, and positivity is out of the
question. The proof used the orientation of the
plane through the index, which increases from each leg to the next
and would decrease in the reflection of the tensor. In a signature
set that contains this reflection the tensor does not vanish, by the
remark that follows Lemma~\ref{lemm:switch}, its entries being real;
whereas the reflection of $F_{6}$ is one of its rotations
(Section~\ref{subsec:scope}).

The arity ten is the least at which a real tensor of rank one
vanishes on five values, whether its entries are restricted to
$\{0,\pm1\}$ or not.

\begin{lemm}[real tensors of rank one of arity at most nine]
\label{lemm:nine}
Let $F$ be a nonzero tensor of rank one on $\dom{5}$ with real
entries, of arity at most $9$. Then there is a closed planar network
over $(\{F\}\mid\EQ)$ with at least one and at most four constraint
vertices whose value is not $0$.
\end{lemm}

\begin{proof}
By a \emph{list} we mean a cyclic sequence of $n\ge1$ real functions
on $\dom{5}$, none of which is zero. Its tensor is the tensor
product of its functions, which is determined up to rotation, and we
say that the list \emph{closes with $k$ copies} if some closed
planar network of $k$ constraints that carry its tensor, and of
variables, has nonzero value. The tensor $F$ is the tensor of a
list, as we saw in the proof of Lemma~\ref{lemm:realtiles}. The
value of such a network is the product over its variables that was
described in the proof of Observation~\ref{obse:ten}; in particular
a variable of degree two contributes the number
$\langle\eta,\eta'\rangle$, where $\eta$ and $\eta'$ are the
functions of its two legs. We use three constructions.

\emph{Deleting.} Let the values of a function of a list have a
nonzero sum. If it is the only function, the list closes with one
copy, a variable being attached to the single leg. Otherwise, if the
list without this function closes with $k$ copies, so does the list:
restore the missing leg at every constraint, in its place, and
attach to it a variable of its own, which multiplies the value by
the sum.

\emph{Merging.} Let two functions stand at consecutive places of a
list, and let their supports meet, so that their product is not
zero. If the list in which the two are replaced by their product
closes with $k$ copies, so does the list: replace the leg that
carries the product, at every constraint, by two legs side by side,
which carry the two functions and are attached to the variable to
which that leg was attached. The value is the same.

\emph{Joining.} Take two constraints that carry the tensor of a list
of length $n$, and join $t\ge1$ consecutive legs of the one to $t$
consecutive legs of the other by variables of degree two, the first
to the last, the second to the last but one, and so on. The legs are
met in opposite orders at the two constraints, so the drawing is
planar. If $t=n$ it is a closed network. If $t<n$ and the legs that
are joined stand at the same $t$ places at the two constraints, it
is a gadget whose legs dangle from the constraints, and its value is
the product of the numbers contributed by the variables times the
tensor of the list $YY$; here $Y$ is the sequence of the functions
at the remaining $n-t$ places, taken in the cyclic order from the
place that follows the $t$ places, and $YY$ is $Y$ followed by $Y$,
the dangling legs of the one constraint being followed round the
gadget by those of the other. So if these numbers are not zero and
the list $YY$ closes with $k$ copies, then the given list closes
with $2k$ copies, by the customary use of gadgets
(Section~\ref{subsec:gadgets}).

We call a list \emph{reduced} if the values of each of its functions
add up to $0$ and the functions at any two consecutive places have
disjoint supports; for a list of length one the second condition is
void. A reduced list has no function with a support of a single
value, and none with a support of more than three if its length is
at least two. Deleting and merging shorten a list, and
they can be applied until the list either closes with one copy or is
reduced. The following fact will be used several times: if two
functions
with sum zero have supports of two values each, and these supports
meet, then $\langle\eta,\eta'\rangle\neq0$. Indeed, if the supports
are equal the functions are proportional, and if they have one value
in common the sum that defines $\langle\eta,\eta'\rangle$ has a
single term that is not zero.

\emph{Short periods.} We show first that the list $YY$ closes with
at most two copies for every sequence $Y$ of at most four functions.
As long as $Y$ has at least three functions, we may delete a
function of $Y$ whose values have a nonzero sum, or merge two
consecutive functions of $Y$ whose supports meet, at both places of
$YY$ at once; here the last function of $Y$ counts as followed by
the first, as it is in $YY$. The result is again of the form $YY$.
So we may assume that $Y$ has at most two functions, or that it has
three or four and $YY$ is reduced. If $Y$ has at most two functions,
the list $YY$ read backwards from a suitable place is $YY$ itself.
All the legs of two constraints can therefore be joined in such a
way that the two legs of each variable carry the same function, and
the value is a product of numbers $\langle\eta,\eta\rangle>0$. If
$Y$ has three functions and $YY$ is reduced, the three supports are
pairwise disjoint and have at least two values each, which is
impossible on five values. Let $Y$ consist of four functions
$\eta_{1},\dotsc,\eta_{4}$, and let $YY$ be reduced. Then
$\langle\eta_{1},\eta_{3}\rangle\neq0$ or
$\langle\eta_{2},\eta_{4}\rangle\neq0$. For if one of the supports
has three values, the two neighbouring functions both have the
complementary two values as their support, and they are
proportional; and if all four supports have two values, those of
$\eta_{1}$ and $\eta_{3}$ lie in the complement of that of
$\eta_{2}$, which has three values, so that they meet. Beginning $Y$
at its second function if necessary, which does not change the list
$YY$, we may assume that $\langle\eta_{1},\eta_{3}\rangle\neq0$. Now
join the eight legs of one constraint, taken from a leg with the
function $\eta_{1}$ onwards, to the eight legs of a second, taken
from a leg with the function $\eta_{4}$ onwards, the first to the
last and so on. The legs with the functions $\eta_{1}$ and
$\eta_{3}$ meet one another, and those with $\eta_{2}$ and
$\eta_{4}$ meet legs with the same function; so the value is
$\langle\eta_{1},\eta_{3}\rangle^{4}
\langle\eta_{2},\eta_{2}\rangle^{2}
\langle\eta_{4},\eta_{4}\rangle^{2}\neq0$.

\emph{Reduced lists.} Let now a reduced list consist of $n\le9$
functions $\eta_{1},\dotsc,\eta_{n}$, with indices read modulo $n$.
If $n\le5$, join two constraints at one leg of each, at the same
place; the variable contributes a positive number. If $n=1$ the list
closes with two copies; otherwise $Y$ has
$n-1\le4$ functions, and the list closes with at most four. Let
$n\ge6$. It suffices to find an index $i$ such that
\[
\langle\eta_{i-1},\eta_{i+1}\rangle\neq0
\qquad\text{and}\qquad
\langle\eta_{i-2},\eta_{i+2}\rangle\neq0;
\]
for joining two constraints at the five legs of the indices $i-2$ to
$i+2$ then leaves a sequence $Y$ of $n-5\le4$ functions, and the
list closes with at most four copies.

Suppose first that every support has two values. The supports of
$\eta_{i-1}$ and $\eta_{i+1}$ lie in the complement of that of
$\eta_{i}$, so they meet, and the first condition holds for every
$i$. If the second held for none, the supports of $\eta_{j}$ and
$\eta_{j+4}$ would be disjoint for every $j$. Then the supports of
$\eta_{j}$ and of $\eta_{j+5}$ would both be disjoint from those of
$\eta_{j+1}$ and of $\eta_{j+4}$. These two are not equal, since
otherwise the supports of $\eta_{j+1}$, $\eta_{j+2}$ and
$\eta_{j+3}$ would be pairwise disjoint; so their union has at least
three values, and $\eta_{j}$ and $\eta_{j+5}$ would have the same
support, the two values that are left. As $n$ is prime to $5$, all
the supports would be equal, whereas those of consecutive functions
are disjoint.

Suppose now that the support of some $\eta_{i}$ has three values.
Then $\eta_{i-1}$ and $\eta_{i+1}$ have the complementary two values
as their support and are proportional, so the first condition holds
at $i$. The functions $\eta_{i-2}$ and $\eta_{i+2}$ vanish on these
two values; with $\eta_{i}$ they lie in the plane of the functions
with sum zero whose support is contained in that of $\eta_{i}$. If
$\langle\eta_{i-2},\eta_{i+2}\rangle\neq0$, the index $i$ will do.
Otherwise these two functions are an orthogonal basis of the plane.
One of them, at least, has a support of three values, since by the
fact above two functions of the plane with supports of two values
are not orthogonal. And one with a support of three values is not
orthogonal to $\eta_{i}$: if both have such supports this is so
because $\eta_{i}$ is not zero, and if only one has, and were
orthogonal to $\eta_{i}$, then $\eta_{i}$ would be proportional to
the other, whose support has two values. Let it be $\eta_{i+2}$; the
other case is the mirror image of this one. The neighbours of
$\eta_{i+2}$ have the same support as those of $\eta_{i}$, the two
values on which both vanish, so
$\langle\eta_{i-1},\eta_{i+3}\rangle\neq0$; and
$\langle\eta_{i},\eta_{i+2}\rangle\neq0$. Hence the index $i+1$
will do.
\end{proof}

The number four of the lemma cannot be lowered, and the tensor of
arity five of which the tensor of Observation~\ref{obse:ten} is the
square shows it. The count of that observation applies to all the
tensor powers of this tensor, the index increasing by one from each
leg to the next in each of them. For the $p$th power, of arity $5p$,
a connected component with $k\ge1$ constraints of a closed planar
network of nonzero value has $5pk$ edges, at most $5pk/2$ variables,
hence at least $2+(5p/2-1)k$ faces, and its corners at constraints
have the total weight $10pk$, so that it has at most $2pk$ faces.
Thus
\[
(2-p)\,k\ge4 .
\]
The first three powers behave in three different ways, as the tiles
$F_{m}$ of Section~\ref{subsec:example} do for $m\le5$, for $m=6$
and for $m\ge7$ (Section~\ref{subsec:switchlemma}); but here
positivity is available for none of them, by
Lemma~\ref{lemm:realtiles}.

The tensor of arity five does not vanish: it closes with four
copies, by Lemma~\ref{lemm:nine}, and with no fewer, by the
inequality.

The square vanishes, and it is not inert. Place $L^{2}$ copies of it
at the points of a square grid of $L$ rows and $L$ columns. Let a
copy in the $a$th row from below send three consecutive legs of the indices
$a$, $a+1$, $a+2$ towards the east, the next two, of the indices
$a+3$ and $a+4$, towards the north, the next three, which have the
indices of the first three, towards the west, and the last two
towards the south. Join the legs that two neighbouring copies send
towards each other by variables of degree two, in opposite orders.
Between neighbours in a row the three variables join legs of the
indices $a$ and $a+2$, $a+1$ and $a+1$, $a+2$ and $a$, and they
contribute $-1$, $2$ and $-1$; between a copy in the $a$th row and
the copy above it the two variables join legs of the indices $a+3$
and $a$, $a+4$ and $a+4$, and they contribute $-1$ and $2$. The
result is a connected planar gadget with $10L$ legs, which dangle
from constraints, and its value is not zero. So (I2) fails for the
square, as it does for $F_{6}$.

The cube is inert. It vanishes, by the inequality. Let a connected
gadget with $n\ge1$ legs and nonzero value contain $k\ge1$ copies of
the cube, and fix values of its dangling edges at which its value is
not zero. The dangling edges at each variable then have one value,
at which the functions of the legs attached to the variable do not
vanish, and we choose this value at the variable; at the other
variables we choose values as in the proof of
Observation~\ref{obse:ten}; and a dangling leg of a constraint has a
value at which its function does not vanish. So every leg is plain
or shifted, and the weights of the fifteen corners of a constraint
add up to $30$. Every variable has degree at least two, the dangling
edges included: one that met a single leg and no dangling edge would
make the value zero, and one that met no leg would be a component by
itself. Now add a vertex outside the disc of the gadget and
prolong the dangling edges to it. This gives a connected plane
graph. If $c$ of the dangling edges hang from constraints, it has
$15k+n-c$ edges, and its variables, whose degrees add up to
$15k+n-2c$, number at most half of that; so it has at least
$1+13k/2+n/2$ faces. At most $n$ of them have a corner at the new
vertex. Round each of the others the walk of the proof of
Observation~\ref{obse:ten} passes constraints and variables only,
and the weights of its corners at constraints add up to at least
$5$, as they did there. Hence $5\,(1+13k/2-n/2)\le30k$, that is,
\[
k\le n-2 .
\]
So both conclusions of the switch lemma hold for the cube, although
its hypotheses, and those of Lemma~\ref{lemm:switchrel}, can be met
in no lettering that grades the equalities.

The least arity of a nonzero tensor that vanishes on five values
thus lies between three, as was noted after Theorem~\ref{theo:four},
and ten.

\FloatBarrier
\section{Remarks and questions}\label{sec:remarks}

We collect remarks on the scope of the results: where the two
recognition problems lie in the arithmetical hierarchy, what the
method requires of the tensors and of the conventions, and a second
route to groups of the kind on which Theorem~A rests. We then say
what has been formalised, and the last subsection lists open
questions.

\subsection{Where recognition lies}\label{subsec:hierarchy}

Theorem~B(3) determines the complexity of the vanishing problem
exactly. For the two recognition problems themselves we have upper
and lower bounds. In the exact model of Section~\ref{subsec:model}, the
signature sets whose problem is computable in polynomial time form a
$\Sigma^{0}_{2}$ set: the problem of a signature set is in $\FP$ if and
only if there are a machine, an exponent and a constant such that,
on every network, the machine halts within the corresponding
polynomial number of steps with the value of the network as output,
and the condition on a single network is decidable. The signature sets of
finite type form a $\Pi^{0}_{3}$ set: for every $n$ there is a
bound such that the value of every gadget with $n$ legs is a scalar
multiple of the value of a gadget with at most that number of
vertices, and proportionality of two tensors with algebraic entries
is decidable; the gadgets with $n$ legs and at most a given number
of vertices are finite in number, also when the structural side is
$\EQ$, because every edge that does not dangle has an end at a
constraint vertex. On the switch families of this paper finite type
coincides with the nontriviality of a word, and so does tractability unless
$\FP=\sharpP$; the nontrivial words form a $\Pi^{0}_{1}$-complete
set, which gives the lower bounds.

\subsection{Arity, symmetry, and reflection}\label{subsec:scope}

The arity of the switch grows with the word, and in the settings of
Theorem~A this cannot be avoided: with the domain, the set of
permitted entries and a bound on the arity all fixed and finite,
there are finitely many signature sets, and every property of
signature sets is decidable; and whether two signature sets with
matching labels agree is not affected when labels that carry the
same pair of tables are merged, after which finitely many pairs
remain. For arbitrary algebraic entries this
argument is not available, and whether tractability and finite type
are then decidable is open (Section~\ref{subsec:questions}). For the
two problems of Theorem~B(3), however, a bound on the arity suffices
whatever the entries.

On a fixed domain, and for tensors of bounded arity with arbitrary
algebraic entries, it is decidable whether a designated constraint
tensor of a signature set vanishes, and whether two signature sets
take the same value on every closed network. To see this, fix first
the labels of the tensors, with their sides and arities, and regard
the entries of the tables as indeterminates. The value of a closed
network is then a polynomial in the indeterminates with integer
coefficients, and for given entries the designated tensor vanishes
exactly when the polynomials of the networks that contain it all
vanish at these entries. By Hilbert's basis theorem finitely many of
these polynomials generate the ideal that all of them generate, and
it suffices to evaluate those. For the second problem one takes, for
each network, the difference of its two polynomials in the entries
of the two signature sets. Signature sets with many tensors are
first reduced to sets with boundedly many. The value of a network is
linear in the tensor at each of its vertices separately. For each
side and each arity, choose among the tensors other than the
designated one some that form a basis of their span, and expand
every occurrence of a tensor that was not chosen in this basis. The
value of a network over the given signature set is thereby expressed
by the values of networks with the same drawing over the chosen
tensors and the designated one, in which the copies of the
designated tensor are the same. For the second problem the same is
done with the pairs of tensors that carry one label, in the direct
sum of two copies of the space of tensors, so that the two
expansions have the same coefficients. Nothing is lost, since the
chosen tensors belong to the given set; and on each side at most
$q^{j}$ tensors of arity $j$ remain, or $2q^{j}$ pairs, besides the
designated tensor. So finitely many lists of labels need be
considered. The procedure is not explicit, since the
proof does not provide the finite sets of networks; and in the
settings of Theorem~A they cannot be computed from the bound on the
arity, by Theorem~B(3).

The method needs tensors that are not symmetric. A tile invariant
under all permutations of its legs is a multiple of
$\ell\otimes\dotsb\otimes\ell$ for a single letter $\ell$ and reads
a power of one element; tiles of this kind present free products of
cyclic groups, whose word problems are decidable. In planar Holant
and planar \#CSP it needs also that the signature set be not closed
under reflection combined with complex conjugation, as was noted
after Lemma~\ref{lemm:switch}; reflection alone it can accommodate
(Theorem~\ref{theo:reflection}).

Reflection is where the conventions of the literature part. In the
planar instances of Cai and Young \cite[\S2.3]{CY24} a constraint
may meet its variables in either rotational sense; in our terms,
their problems are those of the signature sets that are closed under
reflection (Section~\ref{subsec:reflection}). Their theorem, that
two sets of constraints agree on all planar instances exactly when
they are quantum isomorphic, is proved for sets that are also closed
under complex conjugation, and in such a set no nonzero tensor
vanishes, by the remark that follows Lemma~\ref{lemm:switch}.
Adjoining mirror images to our signature sets with real entries, in
planar Holant on three values and in planar \#CSP on six, therefore
destroys the vanishing on which their tractable side rests.

Without closure under conjugation the picture is the opposite. By
Theorem~\ref{theo:reflection} the statements of Theorem~B hold under
the convention of Cai and Young, in planar \#CSP on five values and
in planar Holant on three, for constraints with complex entries. The
example of Section~\ref{subsec:example} already shows that closure
under conjugation cannot be dropped from their theorem, although it
can for constraints of arity at most two, as the journal version of
their paper shows \cite[Theorem~8]{CY24}. The
mirror image of $F_{m}=(u\otimes s)^{\otimes m}$ is
$(s\otimes u)^{\otimes m}$, a rotation of $F_{m}$. So under their
convention too every planar instance with at least one constraint,
all of whose constraints are copies of $F_{6}$, has value $0$, by
Observation~\ref{obse:platonic}, as it has when $F_{6}$ is replaced
by the zero tensor of arity twelve; and a nonzero tensor is not
quantum isomorphic to a zero tensor, a quantum permutation matrix
being unitary. The journal version also proves their theorem for arbitrary sets of
constraints under a second convention \cite[Appendix~C, Theorem~10]{CY24}, in which a constraint
is drawn
anticlockwise and its complex conjugate clockwise. In our terms the
signature set then contains the conjugate of the mirror image of
each of its tensors, and again no nonzero tensor vanishes.

A third convention imposes no order at all: an instance is any
planar incidence graph, and the arguments of a constraint may meet
its variables in any order. Meng and Pan
\cite[\S\S1.2--1.3]{MP25} call the requirement that we make the
variable ordering restriction, and note, for constraints on Boolean
variables, that without it the problem of a set of constraints is
the planar problem of the set of all rearrangements of its
constraints \cite[Theorem~11]{MP25}. Such a set contains, with a
tile, the tiles of all rearrangements of its word, and what a tile
reads is then no better defined than in a network with crossings
(Section~\ref{subsec:idea}).

\subsection{An inexplicit route}\label{subsec:carriers}

The groups on which Theorem~A rests, those of Sections
\ref{subsec:twoletters} to~\ref{subsec:twothree}, were built by
hand. That groups with the properties which that theorem requires
exist follows also, though not in explicit form, from the theory of
relatively hyperbolic groups.
Let $\carrier$ be one of the free products $\cyc{2}*\cyc{3}$ and
$\cyc{2}*\cyc{2}*\cyc{2}$, with generators $u,s$ and
$t_{0},t_{1},t_{2}$ respectively. The free product
$\freeext*\carrier$ is hyperbolic relative to $\freeext$
\cite[Introduction, Example~(II)]{Osi06}, \cite[Lemma~8.2]{Osi10},
and $\carrier$ is a suitable subgroup of it in the sense of Osin
\cite[Definition~2.2]{Osi10}: the conditions of that definition can
be verified on the elements $us$ and $ususus^{2}$ in the first case,
and on $t_{0}t_{1}t_{2}$ and $t_{0}t_{1}t_{0}t_{1}t_{2}$ in the
second, by the standard facts on conjugacy and centralisers in free
products, and we omit the details. By his
theorem on small cancellation over relatively hyperbolic groups
\cite[Theorem~2.4]{Osi10}, applied with the generators of $\freeext$
as the elements that are to be carried into the image of $\carrier$,
the group $\freeext*\carrier$ then has a quotient in which $\freeext$ embeds, which is hyperbolic relative to
the image of $\freeext$, and which is generated by the image of
$\carrier$; this is the pattern of his embedding theorem
\cite[Theorem~2.6]{Osi10}, with $\carrier$ in place of a free group
of rank two. The image of $\freeext$ is hyperbolically embedded in
the quotient \cite[Proposition~4.28]{DGO17}, so that the syllable
count of Section~\ref{subsec:sylcount} extends from it to an
antisymmetric quasimorphism on the quotient, by a theorem of Hull
and Osin \cite[Theorem~1.4]{HO13}.

These theorems give no presentation of the quotient, and none is
needed. Choose words in the generators of $\carrier$ that represent
the generators of $\freeext$ in the quotient, and consider the group
presented by the generators
and relators of $\carrier$ together with the relators of $\basegp$,
in which each generator is replaced by its word. This group is
finitely presented; the quotient map factors through it, so that
$\freeext$ embeds in it; and the quasimorphism pulls back to it. Its
homogenisation there agrees with $\homog{\sylcount}$ on $\freeext$,
the extension of Hull and Osin restricting to the given function,
and so takes the value $1$ on $\testword{w}$ when $w\neq1$. Let $k$
be an integer greater than the defect of the homogenisation. The
word $\testword{w}^{k}$, written in
the generators of $\carrier$ by means of the chosen words, can then
take the place of the words of Section~\ref{sec:groups} in the
constructions of Sections \ref{subsec:boolean}
to~\ref{subsec:entries}, with this group as the group of the
lettering. On two values one detail changes. The letters $e_{0}$ and
$e_{1}$ then have the degrees $u$ and $s$, and the strings $01$ and
$10$ spell $us$ and $su$, which are not involutions, the group being
infinite; so they cannot be the states of a cable. Cables of three
edges in the states $000$ and $111$, which spell $u$ and the
identity, serve in their place, and the junction, the payload and
the selector are written on them as in
Section~\ref{subsec:boolean}.

This gives a second proof of Theorem~A, shorter than the first. Its
families are
computable, as those of the first proof are: the chosen words and
the exponent are finitely many constants, which do not depend on
$w$, and $w$ is substituted into them as before. But the proof does
not say what the constants are, and for Theorem~A we have preferred
the explicit route, which quotes none of these theorems. For the
families closed under reflection one needs in addition a symmetry of
the group under which the quasimorphism changes sign. The theorems
quoted do not provide one as they stand; the constructions of
Sections \ref{subsec:threeinv} and~\ref{subsec:mirror} do.

\subsection{The formal development}\label{subsec:formal}

Theorems A to~D and all the numbered statements of the paper have
been machine-checked in Lean~4 over mathlib, with no assumed
mathematical input \cite{Whi26}: Theorems A and~B in each of the three settings of
Theorem~A, with the entries named there, Theorem~C, Theorem~D with
the bound $32\,n^{3}$ on four values, and
Theorem~\ref{theo:reflection} in its three settings, with the four
statements of Theorem~B for signature sets that are closed under
reflection. The development states complexity for Turing machines,
with exact values given by rational coordinates in a number field
that contains the entries of the signature set, and planarity
through rotation systems of genus zero. In the recognition problems
a signature set is given by the tables of its tensors, with entries
from a fixed finite list of algebraic numbers, and hardness is under
polynomial-time Turing reductions, adaptive ones included, as in
Section~\ref{subsec:model}. The development includes proofs of the
theorem of Novikov and Boone (Theorem~\ref{theo:novikovboone}), of
Vertigan's theorem at the points of Theorem~\ref{theo:vertigan}, of
Procesi's theorem (Theorem~\ref{theo:fft}), and of the two facts
that Appendix~\ref{app:cubic} quotes, some of them in libraries of
other authors that it incorporates and credits; for the first it
builds on the formalisation of Kegel, Li and Ren \cite{KLR26}.

\needspace{31\baselineskip}
\subsection{Questions}\label{subsec:questions}

We close with the questions that the results leave open.
\begin{enumerate}
\item Is recognition of tractability decidable for planar Holant
  problems on two values? By Theorem~C the degrees of a lettering
  that grades the binary equality generate a virtually abelian group
  there.
\item Is it decidable for planar \#CSP on three and on four values?
    By Theorem~D an undecidability result there could not rest on a
  nonzero tensor that vanishes.
\item\label{q:bound} Is the number of copies in
  Theorem~\ref{theo:four} bounded independently of the arity, as it
  is on three values?
\item Is recognition of tractability decidable for planar \#CSP with
  nonnegative entries, or with entries in $\{0,1\}$, on domains of
  any size? No nonzero tensor vanishes there
  (Section~\ref{subsec:limits}). For a single symmetric binary
  constraint Cai and Tang \cite[Theorem~1.2]{CT26} and Liu and Meng
  \cite[Theorem~1.1]{LM26b} give an explicit criterion.
\item Are tractability and finite type decidable on a fixed domain
  when the arity is bounded and the entries are arbitrary algebraic
  numbers? The two problems of Theorem~B(3) are
  (Section~\ref{subsec:scope}).
\item Is recognition of tractability decidable for signature sets
  with real entries that are closed under reflection, in planar Holant and in planar \#CSP? No
  nonzero tensor vanishes in such a set, and the families of
  Theorem~\ref{theo:reflection} in these two frameworks have entries
  that are not real.
\item\label{q:realfive} Is there a switch family for planar \#CSP
    with real entries on five values? Vanishing is undecidable there,
  but in the construction that shows it the problems are
  $\sharpP$-hard and the signature sets have infinite type for every
  word (Theorem~\ref{theo:integer}).
\item Is recognition of tractability $\Sigma^{0}_{2}$-complete,
  unless $\FP=\sharpP$, and where does recognition of finite type
  lie between $\Pi^{0}_{1}$ and $\Pi^{0}_{3}$?
\item Does finite type imply tractability?
\end{enumerate}

\clearpage
\appendix
\section{A degree bound for the invariants of binary forms}
\label{app:cubic}

This appendix proves the bound on which Lemma~\ref{lemm:nullform}
rests: if some homogeneous invariant of positive
degree does not vanish at a binary form of even degree, then one
whose degree is at most the cube of that of the form does not; and
for a form that is fixed by the eight matrices which fix the forms
of that lemma, a quarter of the cube suffices. It does so for forms with at least three distinct roots; the forms
with two that occur in Lemma~\ref{lemm:nullform} were dealt with in
its proof, where an invariant of degree two does not vanish at them.
The
bound is due to Derksen \cite[Example~2.1]{Der01}, who proves it,
for forms of every degree, with twice the cube. For even degree the
cube itself is what the book of Derksen and Kemper gives
\cite[Propositions~4.7.12 and~4.7.14, Example~4.7.19]{DK15}; there
the bound is the degree of the image of the group, which is computed
by a formula of Kazarnovskii. The proof below follows the outline of
theirs \cite[Proposition~4.7.12]{DK15}, an approach that they
attribute to Hiss: the orbit of the form is projected to a
hypersurface, and an equation of the hypersurface is averaged over
the group. It differs in two places. That the hypersurface does not
pass through the origin is read off from the invariant that is
given; and the degree of the hypersurface is bounded by a count of
monomials, of which the symmetry of the forms of
Lemma~\ref{lemm:nullform} keeps a quarter, up to terms of lower
order. Apart from standard
commutative
algebra the appendix uses two facts, which are quoted where they are
needed: Noether's normalisation lemma, and the complete reducibility
of the representations of $\mathrm{SL}_{2}$.

Throughout the appendix $j\ge1$ is an integer and all binary forms
have degree $2j$ and coefficients in $\alg$. As in
Section~\ref{subsubsec:nullform}, by an invariant we mean a
polynomial function on the space of these forms that is unchanged by
the action of $\mathrm{SL}_{2}$, and the roots of a form are those
of its linear factors. We write a $2\times2$ matrix $\mathsf{g}$
with the entries $\mathsf{a}$, $\mathsf{b}$ in its first row and
$\mathsf{c}$, $\mathsf{d}$ in its second, and for a binary form
$\Theta$ we put
\[
\Theta_{\mathsf{g}}(\mathsf{x},\mathsf{y})\coloneqq
\Theta(\mathsf{a}\mathsf{x}+\mathsf{b}\mathsf{y},\,
\mathsf{c}\mathsf{x}+\mathsf{d}\mathsf{y}).
\]
The coefficients of $\Theta_{\mathsf{g}}$ are homogeneous polynomials
of degree $2j$ in the four entries. The forms $\Theta_{\mathsf{g}}$
with $\mathsf{g}$ in $\mathrm{SL}_{2}$ make up the \emph{orbit} of
$\Theta$, and an invariant is constant on it. In
Section~\ref{subsubsec:nullform} a matrix acts on the forms
$\det\bigl(x,(\mathsf{x},\mathsf{y})\bigr)$ by the substitution of
its inverse; this makes no difference to the orbits, to the
invariants, or to the forms that a group of matrices fixes. The
polynomial
functions on $\mathrm{SL}_{2}$ form a domain, which the substitution
$\mathsf{d}=(1+\mathsf{b}\mathsf{c})/\mathsf{a}$ embeds in the field
of rational functions in $\mathsf{a}$, $\mathsf{b}$ and
$\mathsf{c}$; so its field of fractions has transcendence degree
three.

\begin{lemm}[the cubic bound]\label{lemm:cubic}
Let $\Theta$ be a binary form with at least three distinct roots,
and suppose that some homogeneous invariant of positive degree does
not vanish at $\Theta$. Then some homogeneous invariant of positive
degree at most $(2j)^{3}$ does not vanish at $\Theta$. If moreover
$\Theta_{\mathsf{h}}=\Theta$ for the two matrices
$\mathsf{h}=\sqrt{-1}\,U_{10}$ and $\mathsf{h}=\sqrt{-1}\,U_{01}$ of
Section~\ref{subsec:four}, then there is one of positive degree at
most $2\,j^{3}$.
\end{lemm}

\begin{proof}
We have
$(\Theta_{\mathsf{g}})_{\mathsf{g}'}=\Theta_{\mathsf{g}\mathsf{g}'}$
for all matrices $\mathsf{g}$ and $\mathsf{g}'$. The proof is in six
steps.

\emph{Transcendence degrees.} Let $A$ be the algebra of polynomials
in the four entries that is generated by the coefficients of
$\Theta_{\mathsf{g}}$, and let $A'$ be the algebra of functions on
$\mathrm{SL}_{2}$ that is generated by their restrictions. We show
that $A$ has transcendence degree four, and $A'$ transcendence
degree three. In this step, and in no other, we may assume that
$\Theta$ is divisible by the forms $\mathsf{x}$, $\mathsf{y}$ and
$\mathsf{x}+\mathsf{y}$. Indeed, a suitable matrix $\mathsf{g}_{0}$
of determinant one carries the roots of these forms to three of the
roots of $\Theta$, so that $\Theta_{\mathsf{g}_{0}}$ is divisible by
them; and the coefficients of
$(\Theta_{\mathsf{g}_{0}})_{\mathsf{g}}
=\Theta_{\mathsf{g}_{0}\mathsf{g}}$ are those of
$\Theta_{\mathsf{g}}$ with the entries of
$\mathsf{g}_{0}\mathsf{g}$ substituted for those of $\mathsf{g}$.
This substitution is an automorphism of the algebra of polynomials
in the four entries, and of the algebra of functions on
$\mathrm{SL}_{2}$, the determinant being unchanged. It carries $A$
and $A'$ onto the algebras that belong to $\Theta_{\mathsf{g}_{0}}$,
which therefore have the same transcendence degrees. Let $K$ be the
field of fractions of $A$ or of $A'$;
in the second case the entries stand for their restrictions to
$\mathrm{SL}_{2}$. The form $\Theta_{\mathsf{g}}$ is divisible by
the three linear forms $\mathsf{a}\mathsf{x}+\mathsf{b}\mathsf{y}$,
$\mathsf{c}\mathsf{x}+\mathsf{d}\mathsf{y}$ and
$(\mathsf{a}+\mathsf{c})\mathsf{x}+(\mathsf{b}+\mathsf{d})\mathsf{y}$.
So the polynomial $\Theta_{\mathsf{g}}(\mathsf{x},1)$ in the single
indeterminate $\mathsf{x}$, which is not zero and has its
coefficients in $K$, vanishes at $-\mathsf{b}/\mathsf{a}$, at
$-\mathsf{d}/\mathsf{c}$ and at
$-(\mathsf{b}+\mathsf{d})/(\mathsf{a}+\mathsf{c})$, and these three
ratios are algebraic over $K$. Now
\[
\frac{\mathsf{c}}{\mathsf{a}}
\Bigl(\frac{\mathsf{d}}{\mathsf{c}}
-\frac{\mathsf{b}+\mathsf{d}}{\mathsf{a}+\mathsf{c}}\Bigr)
=\frac{\mathsf{b}+\mathsf{d}}{\mathsf{a}+\mathsf{c}}
-\frac{\mathsf{b}}{\mathsf{a}},
\]
both sides being equal to the quotient of
$\mathsf{a}\mathsf{d}-\mathsf{b}\mathsf{c}$ by
$\mathsf{a}(\mathsf{a}+\mathsf{c})$, and the second factor on the
left is not zero. Hence $\mathsf{c}/\mathsf{a}$ is algebraic over
$K$, and so is
$\mathsf{d}/\mathsf{a}
=(\mathsf{d}/\mathsf{c})(\mathsf{c}/\mathsf{a})$. In the case of
$A$, a coefficient of $\Theta_{\mathsf{g}}$ that is not zero is the
product of $\mathsf{a}^{2j}$ and a polynomial in
$\mathsf{b}/\mathsf{a}$, $\mathsf{c}/\mathsf{a}$ and
$\mathsf{d}/\mathsf{a}$; so $\mathsf{a}^{2j}$ is algebraic over
$K$, and with it all four entries. In the case of $A'$ the equation
$\mathsf{a}\mathsf{d}-\mathsf{b}\mathsf{c}=1$ shows that
$\mathsf{a}^{2}$ is the inverse of
$\mathsf{d}/\mathsf{a}
-(\mathsf{b}/\mathsf{a})(\mathsf{c}/\mathsf{a})$; so
$\mathsf{a}^{2}$ is algebraic over $K$, and again all four entries
are. This gives the two transcendence degrees.

\emph{Four linear functions.} The algebra $A$ is generated by
finitely many homogeneous polynomials of one and the same degree,
and its transcendence degree is four. By Noether's normalisation
lemma, in the form in which the new generators are linear
combinations of the given ones \cite[Lemma~3.2]{Der01}, there are
four linear combinations of the coefficients of
$\Theta_{\mathsf{g}}$ over which $A$ is integral. They are the
polynomials $\Phi_{0}(\Theta_{\mathsf{g}}),\dotsc,
\Phi_{3}(\Theta_{\mathsf{g}})$ for four linear functions
$\Phi_{0},\dotsc,\Phi_{3}$ on the space of binary forms. Restricting
to $\mathrm{SL}_{2}$, we see that $A'$ is integral over the algebra
generated by the four functions
$\mathsf{g}\mapsto\Phi_{i}(\Theta_{\mathsf{g}})$ on
$\mathrm{SL}_{2}$, which therefore has transcendence degree three.

\emph{The relation.} Consider the polynomials in four indeterminates
that give, when $\Phi_{0},\dotsc,\Phi_{3}$ are substituted for the
indeterminates, a function on binary forms that vanishes on the
orbit of $\Theta$. They are the relations among the four functions
just named. So they form a prime ideal, the functions on
$\mathrm{SL}_{2}$ being a domain; and the ideal has height one, the
four functions generating an algebra of transcendence degree three.
A prime ideal of height one in a polynomial ring is generated by a
single polynomial. Let $\Psi$ be such a generator, and let $m$ be
its degree. As the field is infinite, we may replace
$\Phi_{0},\dotsc,\Phi_{3}$ by linear combinations of themselves in
such a way that the $m$th power of the first indeterminate occurs in
$\Psi$; this affects nothing that has been said. Every nonzero
multiple of $\Psi$ then has degree at least $m$ in the first
indeterminate.

\emph{The origin.} Let $Q$ be a homogeneous invariant of degree
$k\ge1$ that does not vanish at $\Theta$; we may assume that
$Q(\Theta)=1$. The polynomial $Q(\Theta_{\mathsf{g}})$ in the four
entries lies in $A$, and it is homogeneous of degree $2jk$. It is
integral over the algebra generated by the polynomials
$\Phi_{i}(\Theta_{\mathsf{g}})$, which are homogeneous of degree
$2j$. Taking homogeneous parts in an equation of integral
dependence, of degree $l$ say, we may assume that the equation is
\[
Q(\Theta_{\mathsf{g}})^{l}+\sum_{i=1}^{l}
\Psi_{i}\bigl(\Phi_{0}(\Theta_{\mathsf{g}}),\dotsc,
\Phi_{3}(\Theta_{\mathsf{g}})\bigr)\,
Q(\Theta_{\mathsf{g}})^{l-i}=0,
\]
where $\Psi_{i}$ is a homogeneous polynomial of degree $ik$ in four
indeterminates; every term then has the degree $2jkl$ in the four
entries. For $\mathsf{g}$ in $\mathrm{SL}_{2}$ we have
$Q(\Theta_{\mathsf{g}})=1$. So the polynomial
$1+\Psi_{1}+\dotsb+\Psi_{l}$ is a relation, hence a multiple of
$\Psi$, and its constant term is $1$. Consequently $\Psi$ does not
vanish at the origin.

\emph{The count.} We now bound $m$. Let $i\ge0$, and consider the
products of powers of the four functions of the second step, on
$\mathrm{SL}_{2}$, in which the exponent of the first is less than
$m$ and the exponents of the other three add up to at most $i$. They
are $m\binom{i+3}{3}$ in number, and they are linearly independent,
because a linear relation among them would be a nonzero multiple of
$\Psi$ of degree less than $m$ in the first indeterminate. Put
$n\coloneqq2j(m-1+i)$. Each of the products is the restriction to
$\mathrm{SL}_{2}$ of a homogeneous polynomial in the four entries
whose degree is a multiple of $2j$ and at most $n$. Multiply that
polynomial by a power of the determinant
$\mathsf{a}\mathsf{d}-\mathsf{b}\mathsf{c}$, which is $1$ on
$\mathrm{SL}_{2}$: as the difference of the two degrees is even,
this gives a homogeneous polynomial of degree exactly $n$ with the
same restriction. The homogeneous polynomials of degree $n$ in four
indeterminates form a space of dimension $\binom{n+3}{3}$. Hence
\[
m\binom{i+3}{3}\le\binom{2j(m-1+i)+3}{3}
\qquad\text{for every }i\ge0.
\]
Both sides are polynomials of degree three in $i$, with the leading
coefficients $m/6$ and $(2j)^{3}/6$; so $m\le(2j)^{3}$.

For the second assertion we count more closely. Let $\mathsf{h}$ be
one of the two matrices $\sqrt{-1}\,U_{10}$ and $\sqrt{-1}\,U_{01}$,
whose determinant is $1$. As $\Theta_{\mathsf{h}}=\Theta$, we have
$\Theta_{\mathsf{h}\mathsf{g}}=(\Theta_{\mathsf{h}})_{\mathsf{g}}
=\Theta_{\mathsf{g}}$ for every matrix $\mathsf{g}$. So the four
polynomials
$\Phi_{0}(\Theta_{\mathsf{g}}),\dotsc,\Phi_{3}(\Theta_{\mathsf{g}})$
are not altered when $\mathsf{h}\mathsf{g}$ is substituted for
$\mathsf{g}$, nor is the determinant, nor are the polynomials of
degree $n$ just obtained. It therefore suffices to bound the
dimension of the space of the homogeneous polynomials of degree $n$
that neither of these two substitutions alters. The first replaces
the entries
$\mathsf{a}$, $\mathsf{b}$, $\mathsf{c}$, $\mathsf{d}$ by
$\sqrt{-1}\,\mathsf{c}$, $\sqrt{-1}\,\mathsf{d}$,
$\sqrt{-1}\,\mathsf{a}$, $\sqrt{-1}\,\mathsf{b}$, and the second
replaces them by $\sqrt{-1}\,\mathsf{a}$, $\sqrt{-1}\,\mathsf{b}$,
$-\sqrt{-1}\,\mathsf{c}$, $-\sqrt{-1}\,\mathsf{d}$.

Let a monomial of degree $n$ have the degree $r$ in $\mathsf{a}$ and
$\mathsf{b}$ together. The second substitution multiplies it by
$(\sqrt{-1})^{r}(-\sqrt{-1})^{n-r}=(-1)^{r-n/2}$. So a polynomial
that it does not alter is a combination of the monomials in which
$r$ has the parity of $n/2$; we call them \emph{admissible}. The
first substitution carries an admissible monomial to $(-1)^{n/2}$
times the monomial in which the exponents of $\mathsf{a}$ and
$\mathsf{c}$, and those of $\mathsf{b}$ and $\mathsf{d}$, have been
exchanged, and this monomial is admissible as well. So a polynomial
that neither substitution alters is determined by its coefficients
at one monomial of each pair of admissible monomials that are
exchanged in this way, and at the admissible monomials that the
exchange leaves in place. The latter are the monomials in which
$\mathsf{a}$ and $\mathsf{c}$ have the same exponent, and likewise
$\mathsf{b}$ and $\mathsf{d}$, and there are $n/2+1$ of them. Hence
the dimension in question is at most half the sum of $n/2+1$ and the
number of admissible monomials.

The admissible monomials are half of all, nearly. To see this, give
each monomial of degree $n$ a partner as follows. If the exponent of
$\mathsf{a}$ is odd, lower it by one and raise that of $\mathsf{c}$
by one; if it is even and $\mathsf{c}$ occurs, raise it by one and
lower that of $\mathsf{c}$ by one; and if it is even and
$\mathsf{c}$ does not occur, treat $\mathsf{b}$ and $\mathsf{d}$ in
the same way. A monomial that has a partner is the partner of its
partner, and the
two differ by one in the degree $r$, so that exactly one of them is
admissible. The monomials without a partner are those in
$\mathsf{a}$ and $\mathsf{b}$ alone in which both exponents are
even, and there are $n/2+1$ of them. So the admissible monomials
number at most half the sum of $\binom{n+3}{3}$ and $n/2+1$, and
\[
m\binom{i+3}{3}\le\frac14\Bigl(\binom{n+3}{3}+3\,(n/2+1)\Bigr)
\qquad\text{for every }i\ge0.
\]
The right side is a polynomial of degree three in $i$ with the
leading coefficient $(2j)^{3}/24$; so $m\le(2j)^{3}/4=2\,j^{3}$.

\emph{Averaging.} The polynomial function
$\Psi(\Phi_{0},\dotsc,\Phi_{3})$ on binary forms has degree $m$; it
vanishes on the orbit of $\Theta$, and its value at the form $0$ is
$\Psi(0)\neq0$. The group $\mathrm{SL}_{2}$ acts on the space of the
polynomial functions of degree at most $m$ on binary forms, and its
representations are completely reducible
\cite[Theorems~2.2.5 and~2.2.13]{DK15}. So there is a projection of
this space onto its invariants that commutes with the action, the
Reynolds operator, and it maps every subspace that is stable under
the action into itself \cite[Corollary~2.2.7]{DK15}. Let $Q'$ be the
image of $\Psi(\Phi_{0},\dotsc,\Phi_{3})$ under it. It is an
invariant of degree at most $m$. It vanishes on the orbit of
$\Theta$, the functions that vanish on the orbit forming a stable
subspace; and $Q'(0)=\Psi(0)$, the functions that vanish at $0$
forming a stable subspace and the constants being invariant. The
homogeneous parts of $Q'$ are invariants as well, since the action
preserves degrees. As $Q'(0)\neq0$ and $Q'(\Theta)=0$, some
homogeneous part of $Q'$ of positive degree does not vanish at
$\Theta$; and its degree is at most $m$, which is at most $(2j)^{3}$,
and at most $2\,j^{3}$ under the hypothesis of the second assertion.
\end{proof}

The evenness of the degree of the forms entered the proof only in
the count, where it made the degrees of all the polynomials even, so
that powers of the determinant could bring them to one degree. For
forms of odd degree the polynomials have degrees of both parities
and are brought to two consecutive degrees; the bound that the count
then gives is twice the cube, as in the theorem of Derksen.

The second count can also be made with traces. The two matrices of the
second assertion generate a group of eight, which consists of the
matrices $\pm1$ and of six matrices with the eigenvalues $\sqrt{-1}$
and $-\sqrt{-1}$. The dimension of the space of the homogeneous
polynomials of even degree $n$ that the eight substitutions do not
alter is the average of their traces, and it comes to
$\frac14\bigl(\binom{n+3}{3}+3\,(-1)^{n/2}(n/2+1)\bigr)$; of the
three terms $n/2+1$, two come from the monomials that the exchange
leaves in place and one from the monomials without a partner.

What a symmetry gains is also given by a formula of Vust for the
degree of the orbit of a binary form, which Moser-Jauslin presents
\cite[\S8]{MJ92} and Popov records \cite[Example~2.15]{Pop09}. It
applies to the forms of degree $d$ with at least three distinct
roots, none of multiplicity greater than $d/2$, among them the forms
of Lemma~\ref{lemm:cubic} \cite[Example~2.5.4]{DK15}, and gives the
product of the degree of
the orbit and of the number of the matrices of determinant one that
fix the form. This product is at most $2\,d(d-1)(d-2)$, with
equality when the roots are simple. The degree of the orbit bounds
the degree of an invariant that does not vanish at the form, by the
proof of \cite[Proposition~4.7.12]{DK15}. So the formula gives the
two bounds of the lemma again: every form of even degree is fixed by
the matrices $\pm1$, and the forms of the second assertion by eight
matrices.

\section*{Acknowledgements}

Claude Fable~5.2 and GPT-6 Astra Pro were used extensively in the
development and preparation of this paper.

\bibliographystyle{plain}
\bibliography{undec}

\end{document}